\documentclass[11pt,a4paper]{article}
\usepackage[T1]{fontenc}
\usepackage{lmodern}
\usepackage{jheppub}
\usepackage{mathtools,booktabs,tabularx,ragged2e,placeins}
\usepackage[protrusion=true,expansion=false]{microtype}
\usepackage{tikz}
\usepackage{etoolbox}
\makeatletter
\renewcommand{\@fpheader}{}
\patchcmd{\NAT@citexnum}{--\NAT@penalty}{-\NAT@penalty}{}{}
\makeatother
\usetikzlibrary{arrows.meta,calc,decorations.markings,positioning}
\definecolor{rayblue}{RGB}{11,60,245}
\definecolor{rayred}{RGB}{255,0,0}
\definecolor{guideline}{gray}{.69}
\definecolor{region}{gray}{.947}
\tikzset{
  blue line/.style={draw=rayblue,solid,line width=.95pt},
  red line/.style={draw=rayred,solid,line width=.95pt},
  directed/.style={postaction={decorate},decoration={markings,
      mark=at position .56 with {\arrow{Stealth[length=5pt,width=4.2pt]}}}},
  projection/.style={draw=black!64,line width=.42pt,densely dashed},
  event/.style={fill=black,draw=none,circle,inner sep=0pt,minimum size=3.3pt},
  panel/.style={font=\small}
}
\hypersetup{pdftitle={Spacetime Geometry of Integrability and Renormalization Group Flows},
 pdfauthor={Parameshwar R. Pasnoori},citecolor=blue,urlcolor=blue,linkcolor=blue,
 linktoc=all,bookmarksnumbered=true,bookmarksopen=false}
\let\originaltableofcontents\tableofcontents
\renewcommand{\tableofcontents}{%
  \begingroup
  \linespread{1.0}\small
  \let\tocnumberline\numberline
  \renewcommand{\numberline}[1]{\tocnumberline{##1}\color{black}}%
  \originaltableofcontents
  \endgroup}
\renewcommand{\afterTocRuleSpace}{\clearpage}
\allowdisplaybreaks[2]
\newcommand{\arxivref}[1]{\href{https://arxiv.org/abs/#1}{\texttt{arXiv:#1}}}

\newcolumntype{Y}{>{\RaggedRight\arraybackslash}X}
\newcommand{\dd}{\mathrm d}
\newcommand{\ii}{\mathrm i}
\newcommand{\B}{\mathcal B}
\newcommand{\bbeta}{\beta_{\mathrm B}}
\newcommand{\gb}{g_{\mathrm B}}
\newcommand{\mb}{m_{\mathrm b}}
\newcommand{\K}{\mathcal K_{\diamond}}
\newcommand{\D}{\Delta_{\diamond}}
\newcommand{\Pa}{\mathcal P}
\newcommand{\sba}{\sigma_{\mathrm{BA}}}
\newcommand{\smb}{\sigma_{\mathrm m}}

\newcommand{\ks}{Komatsu \emph{et al.}}
\newcommand{\bd}{\overline{\dd}_{\sigma}}
\newcommand{\OO}{\mathcal O}
\newcommand{\one}{\mathbf 1}

\newcommand{\pv}{p_{\mathrm m}}
\newcommand{\bmta}{\boldsymbol\beta}
\newcommand{\sgn}{\operatorname{sgn}}
\newcommand{\pR}{p_{\rm rat}}
\newcommand{\pT}{p_{\rm trig}}
\newcommand{\bt}{\widetilde\beta}

\title{Spacetime Geometry of Integrability and\\ Renormalization Group Flows}
\author{Parameshwar R. Pasnoori}
\affiliation{Mani L. Bhaumik Institute for Theoretical Physics, Department of Physics and Astronomy,\\
University of California, Los Angeles, CA 90095, USA}
\emailAdd{parmesh12@g.ucla.edu}
\abstract{In a number of $(1+1)$-dimensional field theories, the time dependence of the interaction strengths imposed by integrability can be obtained from the renormalization group (RG) flow of the corresponding static theories by identifying the logarithm of the ultraviolet cutoff with a function of time. In this paper we generalize this correspondence to field theories with spacetime-dependent interaction strengths. Keeping the ultraviolet cutoff fixed throughout spacetime, we determine the spacetime dependence of the interaction strengths imposed by integrability using the generalized Lax construction for classical field theories and the generalized Bethe ansatz for quantum field theories. On comparing our results with the RG flow of the corresponding static theories, we find that in several of the models considered, the interaction strengths depend on a common function $\sigma(t,x)$ in precisely the same way as the dimensionless interaction strengths of the static theory depend on the logarithm of the ultraviolet cutoff. Consequently, in these models integrability requires the interaction strengths at different spacetime points to lie on the same RG trajectory. For the marginal interactions we establish this correspondence at one loop and for the mass perturbation to leading order in the dimensionless mass.

We show that integrability further requires the logarithmic change of scale to be the sum of two functions, one of each of the two null coordinates of spacetime. We further show that in a previously studied class of classical field theories, the RG invariants distinguishing different trajectories can themselves vary in spacetime. Remarkably, even in this case the logarithmic change of scale inferred from the interaction between any fixed pair of left- and right-moving currents satisfies the same constraint. The geometrical significance of this constraint follows from the local RG of Jack and Osborn. When the bare and renormalized interaction strengths can be matched point by point without introducing additional operator sources, the local RG relates the logarithmic change of scale $\sigma(t,x)$ to a Weyl rescaling $g_{\mu\nu}\to e^{-2\sigma(t,x)}g_{\mu\nu}$ of the metric of the spacetime in which the fields propagate. We show that the constraint imposed by integrability on the spacetime dependence of $\sigma(t,x)$ is precisely the condition that the curvature density remain unchanged under this rescaling.}

\keywords{Integrable Field Theories, Renormalization Group, Bethe Ansatz, Field Theories in Lower Dimensions, Dimensionally Reduced Einstein Gravity}
\begin{document}
\maketitle
\raggedbottom

\section{Introduction}\label{sec:intro}

Integrability allows one to construct exact solutions of nonlinear classical field equations and to determine the spectrum and the many-body wavefunctions of interacting quantum systems. An interesting class of examples in which the interaction strength itself depends on space and time occurs in general relativity. For cylindrical gravitational waves the metric depends on time and a radial coordinate~\cite{AHgrav}. More generally, in the presence of two commuting Killing vectors one can use the inverse scattering method of Belinskii and Zakharov to generate solutions of the vacuum Einstein equations~\cite{BZwave,BZKerr}. In the reduction considered in section~\ref{sec:reduced}, the metric along the two symmetry directions determines both the fields of a two-dimensional nonlinear sigma model and its interaction strength. For the principal chiral model and symmetric-space sigma models with constant strengths, the Lax connection gives rise to infinitely many conserved quantities~\cite{Lax,ZM,EF}. A familiar application is to strings propagating in $\mathrm{AdS}_5\times S^5$~\cite{BPR}, where one can determine the energy of a rotating string in terms of its angular momenta~\cite{AFRT}. The Lax construction also extends to a class of deformations of the target spacetime~\cite{Klimcik,DMV,Sfetsos,HoareReview}. The AdS/CFT correspondence relates the string energies to the scaling dimensions of local operators in four-dimensional $\mathcal N=4$ super Yang-Mills theory~\cite{GKPstring,AdSInt}. In the planar limit, the one-loop mixing matrix of single-trace operators constructed from the six scalar fields is proportional to the Hamiltonian of an integrable $SO(6)$ spin chain~\cite{MZspin}. One can thus calculate their anomalous dimensions using the Bethe ansatz. The Bethe ansatz, originally introduced to solve the Heisenberg spin chain~\cite{Bethe}, and its generalizations have been used extensively in one-dimensional many-body systems~\cite{Yang}, statistical mechanics~\cite{Baxter} and relativistic quantum field theory~\cite{ZZ,ZamTBA}. In the massive Thirring~\cite{Bergknoff}, chiral-invariant Gross-Neveu~\cite{AndreiLow} and $U(1)$-symmetric Thirring~\cite{JNW} models, for instance, the exact solution determines how the masses of the excitations depend on the bare parameters of the Hamiltonian~\cite{AndreiLectures}. Keeping the masses fixed, we can ask how the bare interaction strengths must change when we vary the ultraviolet cutoff.

Suppose now that we keep the cutoff fixed and vary the interaction strengths in time. How should we vary them so that we can still solve the model exactly? Remarkably, in a number of field theories the answer to this question is given by the dependence of the strengths on the ultraviolet cutoff in the corresponding static theory. For several classes of nonlinear sigma models, Hoare, Levine and Tseytlin~\cite{HLT} showed that the existence of a generalized Lax connection constrains the time dependence of the couplings through the one-loop renormalization group (RG) equations of the static models. For quantum systems we established the time-dependent integrability-RG correspondence in ref.~\cite{PasRG} using the generalized Bethe ansatz (GBA)~\cite{Kondo,TimeGN}. Subsequently, in ref.~\cite{PWZW} we compared the classical and quantum integrability conditions for a time-dependent interaction between the left- and right-moving currents of the Wess-Zumino-Witten (WZW) model. Using four-dimensional Chern-Simons theory, Komatsu, Sakamoto, Wallberg and Yamazaki~\cite{KSWY} constructed a broad class of classical integrable field theories with spacetime-dependent interactions. On requiring the strengths to depend only on time, they recovered the one-loop RG equations of the corresponding static theories. In this paper we generalize the time-dependent integrability-RG correspondence~\cite{HLT,PasRG} to quantum field theories with spacetime-dependent interaction strengths. For both classical and quantum field theories we then ask how much of the spacetime dependence of the interaction strengths imposed by integrability can be accounted for by a local change of scale in the corresponding static theories. We show that the restriction imposed by integrability on this change of scale has a simple geometrical interpretation in terms of the local RG of Jack and Osborn~\cite{Osborn,JackOsborn}.

\subsection{The time-dependent interaction between the two chiral currents}

Let us first recall how one determines the time dependence of an interaction in the GBA.\footnote{In quantum mechanics, compatibility of a set of differential equations has been used to solve multistate Landau-Zener problems~\cite{Sinitsyn}. For Hamiltonians constructed from Gaudin magnets the relation to the differential Knizhnik-Zamolodchikov equations~\cite{KZ} also gives time-dependent wavefunctions, for instance in the BCS model with a pairing strength varying inversely with time~\cite{Yuz}.} In the coordinate Bethe ansatz we assign an amplitude to each ordering of the particles on the line~\cite{Bethe,Yang}. When two particles cross, the Schr\"odinger equation relates the amplitudes on either side of the collision by a bare two-particle $S$-matrix. There are two ways of reversing the order of three particles by three successive exchanges of neighbouring particles. Requiring that we obtain the same amplitude in both cases gives the Yang-Baxter equation~\cite{Yang,Baxter}. Now let the interaction strength depend on time. Two particles can scatter off a common third particle at different times. Since the strength entering each scattering matrix is to be evaluated at the time of the collision, the Yang-Baxter equation can now relate the interaction strengths at different times.

We introduced the GBA in ref.~\cite{Kondo} to solve the Kondo problem with a time-dependent exchange interaction. In ~\cite{PYK}, the most general time dependence of the isotropic exchange strength compatible with the GBA under periodic boundary conditions was determined and the exact many-body wavefunction was obtained by solving the resulting quantum Knizhnik-Zamolodchikov (qKZ) equations~\cite{FR}. For the anisotropic Kondo model we subsequently considered the fundamental solution of the integrability constraint, in which the spectral argument of the electron-impurity scattering matrix is a linear function of time. We showed in ref.~\cite{PasRG} that for this solution the equations governing the time dependence of the two exchange strengths reduce at weak coupling to the one-loop RG equations of the static model upon identifying the logarithm of the ultraviolet cutoff with a linear function of time. For a single impurity, however, the general solution of the isotropic problem~\cite{PYK} allows us to add an arbitrary $L$-periodic function of time to the spectral argument of the electron-impurity scattering matrix. Here $L$ is the length of the system and we have set the velocity of the electrons to one. As we show in section~\ref{sec:wind}, for a real exchange strength the correspondence with the one-loop RG equations still holds, although the function of time which we identify with the logarithm of the cutoff need no longer be linear or even monotonic.

In the Kondo problem the electrons interact with an impurity at a fixed position. To see how the time dependence is restricted when the particles interact throughout the system, let us consider the interaction between the two chiral currents of the $SU(2)_1$ WZW model~\cite{WZ,WittenGlobal,Witten}. By non-Abelian bosonization we can represent the currents by the spin densities of right- and left-moving fermions. We choose the $z$ axis as the axis of anisotropy and take the interaction Hamiltonian to be
\[
 H_{\rm int}^{(0)}(t)=8\int\dd x\,
 \left[g_\parallel^{(0)}(t)J_R^zJ_L^z+
       g_\perp^{(0)}(t)\big(J_R^xJ_L^x+J_R^yJ_L^y\big)\right].
\]
Here $J_R^a$ and $J_L^a$ are the two spin currents and the superscript $(0)$ denotes a spatially uniform interaction. The Hamiltonian is invariant under spin rotations about the $z$ axis and describes the $U(1)$-symmetric Thirring model. For equal strengths we obtain the interacting spin sector of the chiral-invariant $SU(2)$ Gross-Neveu model~\cite{AndreiLow} with time dependent strengths that we solved using GBA in \cite{TimeGN,PWZW}. The advantage of keeping the strengths distinct is that we can ask separately how the two strengths are related to each other and how each of them varies with time.

In the regime in which LeClair, Rom\'an and Sierra~\cite{RGcycle} proposed a cyclic RG flow for the static model, the bare interaction strengths obtained with the prescription of ref.~\cite{TimeXXZ} vary periodically in time. In section~\ref{sec:xxzrg} we shall see how the period of the normalized scattering matrix is related to the variation of the bare strengths in the prescription used here. We also used the boundary qKZ equations~\cite{RSV} to determine the time-dependent boundary conditions compatible with an integrable bulk interaction~\cite{PBQ}. Here we shall first determine what is required by the collisions in the bulk alone.

At a collision of a right mover with a left mover, the spin dependence of the bare $S$-matrix is given by the trigonometric matrix $R_\chi(f_0)$ of eq.~\eqref{eq:anisoR}. The crossing parameter $\chi$ and the spectral argument $f_0$ are determined by the strengths at the time of the collision through eq.~\eqref{eq:seedangles} in the contact prescription of section~\ref{sec:contactST}. We shall work on the regular XXZ branch connected to $0<g_\perp^{(0)}<g_\parallel^{(0)}\ll1$. In ref.~\cite{TimeXXZ} we found that consistency of the exchanges requires
\[
 \chi=\text{constant},\qquad f_0(t)=f_*+\alpha(t-t_0),
\]
where $f_*=f_0(t_0)$. To see why a linear function of time occurs, consider two right movers scattering off a common left mover. The time between the two collisions is fixed by the separation of the right movers. We can change the time of the first collision by changing the initial position of the left mover. The exchange of the two right movers must be independent of this choice. As we shall see below, this requires $f_0(t+\delta t)-f_0(t)$ to be independent of $t$ for every separation and hence for every $\delta t$.

On the branch $0<\chi<\pi/2$, $f_0>0$, it is convenient to express these restrictions in terms of the two redefined strengths
\[
 \widetilde g_\parallel=\frac{\chi}{2}\coth f_0,\qquad
 \widetilde g_\perp=\frac{\chi}{2}\operatorname{csch} f_0 .
\]
Their difference of squares is $\chi^2/4$. Differentiating with respect to time and putting $\nu=\pi\alpha/(2\chi)$ we obtain
\[
 \frac{\dd\widetilde g_\parallel}{\dd t}
      =-\nu\,\frac4\pi\widetilde g_\perp^2,\qquad
 \frac{\dd\widetilde g_\perp}{\dd t}
      =-\nu\,\frac4\pi\widetilde g_\parallel\widetilde g_\perp .
\]
We have obtained these equations without expanding either strength. In section~\ref{sec:xxzrg} we show that the redefined strengths first differ from those in the Hamiltonian at cubic order. To quadratic order we thus obtain the time derivatives of the Hamiltonian strengths by dropping the tildes.

Let us now keep the interaction independent of time and vary the ultraviolet cutoff from $\Lambda_*$ to $\Lambda$, keeping the physical parameters fixed. Writing $\ell=\log(\Lambda/\Lambda_*)$ and denoting the static strengths by $\bar g_\parallel(\ell)$ and $\bar g_\perp(\ell)$, we obtain at one loop from the current algebra in appendix~\ref{app:ope}
\[
 \frac{\dd\bar g_\parallel}{\dd\ell}=-\frac4\pi\bar g_\perp^2,
 \qquad
 \frac{\dd\bar g_\perp}{\dd\ell}=-\frac4\pi\bar g_\parallel\bar g_\perp .
\]
Thus the quantity fixed by the crossing parameter at weak coupling is precisely the one-loop RG invariant $\bar g_\parallel^2-\bar g_\perp^2$. Further, the same constant $\nu$ multiplies both beta functions in the time-dependent problem.

There are two distinct statements in this comparison. Let $b^a(t)$ be the dimensionless bare strengths determined by integrability at a fixed cutoff and $\bar b^a(\ell)$ the strengths of the static theory at fixed physical parameters. Write $\bbeta^a(\bar b)=\dd\bar b^a/\dd\ell$. If the strengths at different times lie on the same running RG trajectory, let $\ell_{\rm RG}(t)$ denote the change in the logarithm of the cutoff which reproduces the strengths at time $t$ in the static theory. To the accuracy of the comparison we then have
\[
 b^a(t)=\bar b^a\big(\ell_{\rm RG}(t)\big),\qquad
 \frac{\dd b^a}{\dd t}=\frac{\dd\ell_{\rm RG}}{\dd t}\,\bbeta^a(b).
\]
The function $\ell_{\rm RG}$ must be the same for all the strengths. Its derivative gives the rate at which we traverse the trajectory. For the spatially uniform interaction between the two currents, consistency of the exchanges for \emph{every} time separation required $f_0(t)$ to be linear in time. Consequently $\dd\ell_{\rm RG}/\dd t=\nu$ is constant and at one loop we have
\begin{equation}
 \frac{\dd b^a}{\dd t}=\nu\,\bbeta^a(b) .
 \label{eq:timeflow}
\end{equation}
Choosing $\bar b^a(0)=b^a(t_0)$, we obtain
\[
 b^a(t)=\bar b^a\big(\nu\,(t-t_0)\big),\qquad
 \log\frac{\Lambda}{\Lambda_*}\ \longleftrightarrow\ \nu\,(t-t_0).
\]
Thus all the strengths lie on a single RG trajectory and equal intervals of time correspond to equal changes in the logarithm of the cutoff in the static theory. The constant $\nu$ has dimensions of inverse time and its sign specifies the direction in which we traverse the trajectory.

Let us now allow the strengths to depend on space as well as time. Does integrability require the RG invariants distinguishing different trajectories to take the same values at all spacetime points? What restrictions does integrability impose on the dependence of the logarithmic change of scale on space and time?
In the classical theories we address these questions by requiring that the flatness of the generalized Lax connections considered below reproduce the equations of motion. In the quantum theories we require consistency of the many-body wavefunction in the GBA. In both cases we determine the restrictions on the strengths before comparing them with the static RG equations.

\subsection{From time-dependent to spacetime-dependent interactions}

Let us follow a right mover and a left mover to their collision. Taking their velocities to be $+1$ and $-1$, we see that $v=t-x$ is constant along the trajectory of the right mover and $u=t+x$ along that of the left mover. They meet at
\[
 t=\frac{u+v}{2},\qquad x=\frac{u-v}{2}.
\]
In the time-dependent solution the strengths at this collision are $g_a^{(0)}((u+v)/2)$, where $a=\parallel,\perp$. Thus two pairs of particles colliding at the same time at different positions scatter with the same strengths.

The form of the GBA suggests a simple way of distinguishing the two collisions. In each ordering the particles enter the amplitude through the coordinates which are constant along their trajectories. Assign to each left mover a function $U(u)$ of its coordinate and to each right mover a function $V(v)$ of its coordinate, using the same two functions for all the particles. The spectral argument at the collision becomes
\[
 f(u,v)=f_*+\frac{\alpha}{2}\big[U(u)+V(v)-2t_0\big].
\]
Consider again the two right movers. The difference of their scattering arguments with a common left mover is $\alpha[V(v_1)-V(v_2)]/2$. The function assigned to the left mover drops out. We can therefore change the arguments in the time-dependent solution while preserving the very property which determined their time dependence.

There is a subtlety in applying this argument to a many-body wavefunction. Since the particles are generally at different positions at a given time, there need not be a single transformed time at which to evaluate the original wavefunction. In section~\ref{sec:pull} we show how to change the argument of each particle separately in the ordering amplitude. When a pair of particles meet, the two arguments specify a single transformed time for that collision. For $U',V'>0$ we can also make the change of coordinates in the bare action. In either calculation we obtain
\[
 g_a(t,x)=g_a^{(0)}\big(\tau(t,x)\big),\qquad
 \tau(t,x)=\frac{U(t+x)+V(t-x)}{2} .
\]
Thus two collisions occurring at the same time at different positions can now correspond to different times in the original solution. Since we evaluate \emph{both} strengths at the same transformed time, the relation between them remains unchanged. Comparing with the static calculation as in eq.~\eqref{eq:timeflow}, we find at weak coupling
\[
 g_a(t,x)=\bar g_a\big(\sigma(t,x)\big),\qquad
 \log\frac{\Lambda}{\Lambda_*}\ \longleftrightarrow\
 \sigma(t,x)=\nu\big[\tau(t,x)-t_0\big] .
\]

Let the right mover with coordinate $v$ encounter two left movers with coordinates $u_1$ and $u_2$. The logarithmic change of cutoff in the static theory which takes the strengths at the first collision to those at the second is
\[
 \sigma(u_2,v)-\sigma(u_1,v)=\frac{\nu}{2}\big[U(u_2)-U(u_1)\big].
\]
This change is independent of $v$. Thus a second right mover encountering the same two left movers undergoes the same change of scale. For infinitesimally separated trajectories we obtain $\partial_v\partial_u\sigma=0$, or $(\partial_t^2-\partial_x^2)\sigma=0$.

To see how the periodic function encountered in the Kondo problem enters here, let us measure the change of scale from the collision at the origin. Writing $\ell_L(s)=\nu[U(s)-U(0)]$ and $\ell_R(s)=\nu[V(s)-V(0)]$ we obtain
\[
 \sigma(t,x)-\sigma(0,0)=\frac{1}{2}\big[\ell_L(t+x)+\ell_R(t-x)\big].
\]
On imposing periodic boundary conditions we have $\sigma(t,x+L)=\sigma(t,x)$ and hence
\[
 \ell_L(u+L)-\ell_L(u)=\ell_R(v)-\ell_R(v-L).
\]
Since we can vary $u$ and $v$ independently, both sides must be equal to a constant. For the transformations $U(s+L)=U(s)+L$ and $V(s+L)=V(s)+L$ considered in section~\ref{sec:generate}, this constant is $\nu L$. Thus on subtracting $\nu s$ from either $\ell_L(s)$ or $\ell_R(s)$ we are left with a function of period $L$. At a collision it is half the sum of $\ell_L$ and $\ell_R$ that gives the logarithmic change of scale common to both strengths. The consistency of the exchanges, however, allows for more general solutions. As we shall see in section~\ref{sec:wind}, even when the common increment vanishes, the two periodic functions can be chosen independently. In this case $\nu=0$ and changing the time argument of the spatially uniform solution would have given a constant interaction.

\subsection{The consistency of the exchanges at four collisions}

In obtaining these results we made use of a particular solution. By changing the time argument of both strengths in the same way we have ensured that the two strengths remain on the same curve. Further, the separation of the new time into a sum of two functions gave the wave equation. Would we have obtained either of these restrictions had we started with two independent functions $g_\parallel(t,x)$ and $g_\perp(t,x)$?

Let us return to the two successive collisions of a left mover with two right movers. The right movers have the same velocity and never overtake one another. The Schr\"odinger equation therefore leaves the relation between their two orderings undetermined. On the other hand, the two right-left scattering matrices are determined by the interaction strengths at the respective collisions. In the factorized wavefunction we require the exchange of the two right movers to be an invertible matrix acting on the full space of their two spins, independently of the other particles.

Denote the coordinate of the left mover by $u_l$ and those of the two right movers by $v_1,v_2$. At the two collisions we have, in general, two different crossing parameters $\chi_{l1},\chi_{l2}$ and two different spectral arguments $f_{l1},f_{l2}$, where $f_{lr}=f(u_l,v_r)$. In section~\ref{sec:crossing} we start with all the entries of the matrix exchanging the two right movers unknown. Solving the Yang-Baxter equation for these entries we find on the regular real XXZ branch that $\chi_{l1}=\chi_{l2}$. Since the separation of the right movers is arbitrary, $\chi$ is constant along the trajectory of the left mover. Repeating the calculation with two left movers and a common right mover we find that $\chi$ is constant along the other light ray as well. Hence the strengths at one collision fix the curve on which they lie throughout a connected region. The restriction to this branch matters. At $g_\perp=0$, for instance, the scattering matrices commute for arbitrary $g_\parallel(t,x)$ (appendix~\ref{app:exchange}).

The same calculation determines the spin dependence of the exchange of the two right movers. Up to a scalar factor the matrix is $R_\chi(a_l)$, where
\[
 a_l=f_{l1}-f_{l2}.
\]
Now let a second left mover scatter off the same two right movers. The four collisions are the vertices $(u_i,v_j)$ of a light-cone plaquette $\diamond$. Either left mover must give the same exchange of the two right movers. On our branch this requires $a_1=a_2$, or
\[
 \D f\equiv f_{11}-f_{12}-f_{21}+f_{22}=0 .
\]
The individual scattering matrices at all four vertices can be different. However, the change in the argument $f$ of the right-left scattering matrix between the two collisions must be the same for both right movers,
\[
 f_{21}-f_{11}=f_{22}-f_{12}.
\]

To see how much freedom this leaves, keep one vertex $(u_0,v_0)$ fixed and vary the opposite vertex. We obtain
\[
 f(u,v)=f(u,v_0)+f(u_0,v)-f(u_0,v_0) .
\]
For $\alpha\ne0$ we can absorb the two functions on the right hand side and the additive constant into $U$ and $V$. We have thus recovered the form of the argument in the transformed solution directly from the consistency of the exchanges. Conversely, given these two functions and a constant $\chi$, we can assign a spectral parameter to each particle and satisfy the local exchange equations. The particle orderings are always those in the laboratory coordinates. Interpreting the two functions as a regular change of spacetime coordinates imposes a further restriction. For instance, with $\alpha\ne0$ and $U',V'>0$ the gradient of $f$ is timelike. The exchange equations also admit a spacelike gradient and a dependence on a single light-cone coordinate, as we discuss in section~\ref{sec:causal}.

The two conditions $\dd\chi=0$ and $\D f=0$ were obtained at a fixed cutoff without using the RG equations. To compare the second condition with the static calculation, let us measure the change in $f$ from its value $f_*$ at a reference collision in the units used in the time-dependent problem,
\[
 \sba(t,x)=\frac{\pi}{2\chi}\big[f(t,x)-f_*\big].
\]
For a spatially uniform interaction this gives $\sba=\nu(t-t_0)$. At weak coupling the comparison of the two pairs of differential equations preceding eq.~\eqref{eq:timeflow} identifies the change in $\sba$ with the change in $\log(\Lambda/\Lambda_*)$ at one loop. Thus we recover both the constancy of the RG invariant and the equality of the two changes of scale, starting with independent interaction strengths.

\subsection{The change of scale and the curvature of spacetime}

Suppose we choose four pairs of strengths on the same trajectory. We can calculate the difference between the changes of scale along opposite edges of the plaquette directly from the strengths at the four vertices.
Consider, for instance, the one-loop trajectory of the two strengths in eq.~\eqref{eq:xxzH}. Once we have fixed $A^2=g_\parallel^2-g_\perp^2$, the beta function of $g_\parallel$ on this trajectory is $-4(g_\parallel^2-A^2)/\pi$. We can thus determine the change of cutoff from the values of $g_\parallel$ alone.

More generally, let $b$ denote a dimensionless strength which varies monotonically along a given trajectory and let $\bbeta(b)$ be its beta function restricted to this trajectory. On an interval on which $\bbeta(b)\ne0$, integration of the static RG equation gives
\[
 \ell=\log\frac{\Lambda}{\Lambda_*}
     =\int_{b_*}^{\bar b(\ell)}\frac{\dd b'}{\bbeta(b')} .
\]
Here $b_*=\bar b(0)$. Suppose the strength determined from the scattering problem at $(t,x)$ is $b(t,x)$. To find the change of cutoff which takes $b_*$ to this value in the static theory we simply change the upper limit of the integral. Thus
\begin{equation}
 \sigma(t,x)=\int_{b_*}^{b(t,x)}\frac{\dd b'}{\bbeta(b')},
 \qquad \partial_\mu b=\bbeta(b)\,\partial_\mu\sigma .
 \label{eq:introflow}
\end{equation}
For instance, if $\bbeta(b)=-a b^2$, we have
\[
 \frac{1}{\bar b(\ell)}=\frac{1}{b_*}+a\log\frac{\Lambda}{\Lambda_*},
 \qquad
 \frac{1}{b(t,x)}=\frac{1}{b_*}+a\sigma(t,x).
\]
This is the form of the one-loop comparison in the isotropic limit $A=0$, with $a=4/\pi$. In particular, it is the change of the \emph{inverse} strength which is the same for the two right movers in this limit.

For any one strength taking values in the above interval we can define $\sigma$ by eq.~\eqref{eq:introflow}. When there are several strengths we must also ask whether the value of $\sigma$ determined from one of them reproduces all the others. In the problem considered above it is the constancy of $\chi$ obtained in the three-particle calculation which allows us to do this at weak coupling. On a single trajectory we have
\[
 b^a(t,x)=\bar b^a\big(\sigma(t,x)\big),\qquad
 \dd b^a=\bbeta^a\,\dd\sigma .
\]
Throughout this comparison the ultraviolet cutoff of the Hamiltonian is the same at all spacetime points.

To give the change of scale inferred from the interaction strengths a geometrical interpretation, let us return to the two light rays meeting at each collision. To specify these rays we need the velocities of propagation. To compare lengths and proper times in the neighbourhoods of two different collisions we must in addition specify the local scale of the spacetime metric. A Weyl rescaling changes the lengths of infinitesimal spacelike intervals and the proper times of infinitesimal timelike intervals by the same factor, leaving the light rays unchanged.

To relate this rescaling to the interaction strengths, recall that in the generating functional the renormalized strengths are sources for local operators. Suppose the relation between the bare and renormalized strengths is pointwise and locally invertible, and the scalar sources form a closed set under renormalization. The local RG of Jack and Osborn~\cite{Osborn,JackOsborn} then relates the change of the sources along the RG trajectory to a Weyl rescaling of the metric, up to a local term in the generating functional (section~\ref{sec:localRG}). Denoting the metric governing the propagation of the fields by $g$, we obtain
\begin{equation}
 \widehat g_{\mu\nu}(t,x)=e^{-2\sigma(t,x)}g_{\mu\nu}(t,x).
 \label{eq:introWeyl}
\end{equation}
For the two chiralities considered above, the particles propagate with velocities $\pm1$. Taking $g$ to be the Minkowski metric $\eta_{\mu\nu}=\operatorname{diag}(-1,1)$, with the opposite overall sign to that in ref.~\cite{PWZW}, we have
\begin{equation}
 \dd\widehat s^{\,2}=e^{-2\sigma(t,x)}(-\dd t^2+\dd x^2)
       =-e^{-2\sigma(u,v)}\dd u\,\dd v,\qquad
 u=t+x,\quad v=t-x .
 \label{eq:intrometric}
\end{equation}
The local RG allows an arbitrary smooth $\sigma$. Consistency of the exchanges at the four collisions, however, restricts the curvature of the metric in eq.~\eqref{eq:intrometric}.

Denoting the components of the rescaled Minkowski metric by $\widehat\gamma_{\mu\nu}$, we find that the only possibly nonzero Christoffel symbols in null coordinates are $\widehat\Gamma^u_{uu}=-2\partial_u\sigma$ and $\widehat\Gamma^v_{vv}=-2\partial_v\sigma$. Hence $\widehat R_{uv}=2\partial_u\partial_v\sigma$. Contracting with the inverse metric, for which $\widehat\gamma^{uv}=\widehat\gamma^{vu}=-2e^{2\sigma}$, we find
\begin{equation}
 \widehat R_{\mu\nu}=\frac12\widehat\gamma_{\mu\nu}\widehat R,\qquad
 \widehat\gamma_{\mu\nu}=e^{-2\sigma}\eta_{\mu\nu},\qquad
 \widehat R=-8e^{2\sigma}\partial_u\partial_v\sigma .
 \label{eq:introRicci}
\end{equation}
The mixed derivative occurring in the curvature is precisely the one which vanished on comparing the two changes of scale. In two dimensions the Riemann tensor is determined entirely by the Ricci scalar. Thus the metric is locally flat and on a null rectangle we have
\begin{equation}
 \widehat R=0
 \quad\Longleftrightarrow\quad
 (\partial_t^2-\partial_x^2)\sigma=0
 \quad\Longleftrightarrow\quad
 \sigma(t,x)=F(t+x)+G(t-x).
 \label{eq:introwave}
\end{equation}
We can now compare the purely time-dependent and spacetime-dependent strengths on a single RG trajectory,
\[
 \begin{aligned}
 b^a(t)&=\bar b^a\big(\nu(t-t_0)\big),\\
 b^a(t,x)&=\bar b^a\big(F(t+x)+G(t-x)\big).
 \end{aligned}
\]
The same functions $\bar b^a$ describe the dependence of the dimensionless strengths of the static theory on $\log(\Lambda/\Lambda_*)$. It is their common argument which satisfies the wave equation. For instance, in the one-loop example following eq.~\eqref{eq:introflow} the strength itself is $b_*/[1+a b_*\sigma(t,x)]$. In the absence of spatial dependence $\ddot\sigma=0$ and we recover the time-dependent solution upon setting $\sigma(t_0)=0$.

Let us now keep the four collisions a finite distance apart. Suppose that we have imposed only the three-particle condition, so that we can choose a trial spectral argument $f(u,v)$ at fixed $\chi$. The exchange matrix of the two right movers can now depend on which left mover we use to determine it. With $u_1<u_2$, $v_1<v_2$ and $\sigma_{ij}=\sigma(u_i,v_j)$, integration of eq.~\eqref{eq:introRicci} gives
\begin{align}
 \K[\sigma]&=\int_\diamond\widehat R\,\dd\widehat V
       =-4\big(\sigma_{11}-\sigma_{12}-\sigma_{21}+\sigma_{22}\big),
 &\dd\widehat V&=\tfrac12 e^{-2\sigma}\dd u\,\dd v ,
 \label{eq:introdiamond}
\end{align}
where the conformal factor in the volume element cancels that in the Ricci scalar. Applying this identity to $\sba=\pi(f-f_*)/(2\chi)$ we obtain
\[
 a_1-a_2=\D f=-\frac{\chi}{2\pi}\K[\sba] .
\]
This relation holds for the bare scattering matrices. The comparison with the curvature of the metric obtained from the static RG is made at weak coupling. Indeed, using eq.~\eqref{eq:introflow} along the given trajectory and writing $b_{ij}=b(u_i,v_j)$, we have
\begin{equation}
 \frac14\K[\sigma]=
 \int_{b_{11}}^{b_{21}}\frac{\dd b}{\bbeta(b)}
 -
 \int_{b_{12}}^{b_{22}}\frac{\dd b}{\bbeta(b)} .
 \label{eq:introedges}
\end{equation}
The two integrals give the changes in the logarithm of the static cutoff between the collisions of the first and the second right mover, respectively. Thus the same four events which enter the many-body wavefunction allow us to measure the integrated curvature.

There is a further point concerning the transformation with which we generated the spacetime-dependent interaction. In the GBA we changed the arguments carried by the particles. If we make a change of coordinates $\widetilde u=U(u)$, $\widetilde v=V(v)$ with $U',V'>0$, the Minkowski line element $-\dd\widetilde u\,\dd\widetilde v$ becomes $-U'V'\dd u\,\dd v$. To use the Minkowski metric in both descriptions we must undo this rescaling.

Let $\sigma_0(\tau)$ specify the initial time dependence of the renormalized sources along a running trajectory. On restoring the Minkowski metric the local RG gives, as shown in section~\ref{sec:conformalRG},
\[
 \sigma_h(u,v)=\sigma_0\!\left(\frac{U(u)+V(v)}{2}\right)
                  -\frac12\log[U'(u)V'(v)] .
\]
The first term is the substitution made in the time-dependent solution. The second is the additional change of scale for the renormalized sources. Between the two collisions of either right mover this term contributes $-\tfrac12\log[U'(u_2)/U'(u_1)]$, independent of $v$. Consequently, if the changes of scale agreed before restoring the metric, they agree afterwards.

We can even start with constant sources, taking $\sigma_0=0$. Given any $\sigma=F(u)+G(v)$ we need only choose $U'=e^{-2F}$ and $V'=e^{-2G}$. These are positive irrespective of the signs of $F'$ and $G'$. This explains why every solution of eq.~\eqref{eq:introwave} can be obtained locally from constant sources in this way, whereas a regular change of the time coordinate in a nonconstant time-dependent solution requires a timelike gradient. The two constructions are compared in detail in sections~\ref{sec:conformalRG} and~\ref{sec:generate}.

\subsection{Spectral transport in classical field theories}

In the quantum calculation the four vertices of the plaquette were the positions and times of four collisions. The same plaquette enters the classical calculation when we transport the spectral argument of the Lax connection along the two paths joining opposite vertices.
For a classical field theory with constant couplings, the Lax connection $\mathcal L_\mu$ determines the change of an auxiliary vector $\Phi$ along the time and space directions through the equations
\[
 (\partial_t+\mathcal L_t)\Phi=0,\qquad
 (\partial_x+\mathcal L_x)\Phi=0 .
\]
Transporting $\Phi$ first in time and then in space must give the same vector as transporting it first in space and then in time. On an infinitesimal rectangle this requires
\[
 [\partial_t+\mathcal L_t,\partial_x+\mathcal L_x]
 =\partial_t\mathcal L_x-\partial_x\mathcal L_t+[\mathcal L_t,\mathcal L_x]=0 .
\]
The connection is chosen so that its flatness for all values of a spectral parameter $w$ gives the equations of motion.

When we allow an interaction strength to vary in space and time, the differentiations in the flatness condition act also on the strength. Following Hoare, Levine and Tseytlin~\cite{HLT} we replace the spectral argument of the connection by a function $z(t,x;w)$, keeping $w$ fixed. In matching the coefficients of the currents with those in the equations of motion we now obtain two equations for the derivatives of $z$. Starting with a value of $z$ at one vertex of the plaquette, we can integrate these equations along either of the two paths to the opposite vertex.

Consider first the principal chiral model with interaction strength $h(t,x)$ in the normalization of eq.~\eqref{eq:pcmact}. In section~\ref{sec:pcm} we derive the two equations for $z$ from the Hamiltonian. The static one-loop beta function of $h$ is a constant $c$. Choosing the origin of RG time so that $\sigma=h/c$ and introducing the spectral coordinate $Y$, we obtain
\[
 Y=\frac{h}{c}\frac{1+z^2}{1-z^2},\qquad
 \partial_uY=\partial_u\sigma,\qquad
 \partial_vY=-\partial_v\sigma .
\]
Along the path through $(u_2,v_1)$ the change in $Y$ is $(\sigma_{21}-\sigma_{11})-(\sigma_{22}-\sigma_{21})$. Subtracting the change along the path through $(u_1,v_2)$ gives
\[
 Y_{u\to v}-Y_{v\to u}=-2\D\sigma=\tfrac12\K[\sigma].
\]
Thus we obtain the same curvature integral as in the exchange of two right movers. We can calculate it for a trial strength before solving the field equations. Its vanishing on every plaquette allows us to assign the spectral argument consistently. Once this is done, the flatness of the matrix Lax connection for the whole spectral family gives the equations of motion of the currents.

In making this comparison we used the light rays of the Minkowski metric in both calculations. If the interaction itself changes the velocities of propagation, we must first determine the two families of light rays and use their intersections as the vertices of the plaquette. Even with constant strengths, parallel transport of a timelike vector around this plaquette can give a nonzero boost if the metric $g$ determining the light rays is curved. We can measure the effect of a local rescaling by comparing the boosts before and after the rescaling.

Let $s$ denote the function of the strengths whose derivatives enter the two transport equations. In the null coordinates $u,v$ of $g$ we normalize the spectral coordinate $Y$ so that its change is $\dd s$ along increasing $u$ and $-\dd s$ along increasing $v$. Comparing $g$ and $\widehat g=e^{-2s}g$ we find
\begin{equation}
 Y_{u\to v}-Y_{v\to u}=
 \frac12\int_\diamond\left(R[\widehat g]\,\dd V_{\widehat g}
                              -R[g]\,\dd V_g\right).
 \label{eq:introRelative}
\end{equation}
Here $u,v$ are null coordinates of $g$ and $\dd V_g$ denotes its volume element. In two dimensions the change in the curvature density under the rescaling $\widehat g=e^{-2s}g$ is given by
\[
 R[\widehat g]\,\dd V_{\widehat g}-R[g]\,\dd V_g
       =2(\Box_g s)\,\dd V_g,\qquad
 \Box_g s=\frac{1}{\sqrt{|g|}}\partial_\mu
          \big(\sqrt{|g|}\,g^{\mu\nu}\partial_\nu s\big),
\]
where $|g|=|\det g_{\mu\nu}|$. Thus agreement of the two answers in eq.~\eqref{eq:introRelative} on every sufficiently small plaquette requires $\Box_g s=0$. The two curvature densities are then equal, although each Ricci scalar can be nonzero.

To relate the condition on $s$ to the change of scale, recall that the consistency of the solution determines $s$ as a function of the interaction strengths. Using the beta functions of the static theory we can calculate how $s$ varies along an RG trajectory. If equal changes in the logarithm of the ultraviolet cutoff in the static theory give equal changes in $s$ along the chosen trajectory, we have $s=s_*+c\sigma$, where $s_*$ and $c$ are constants. Since $\Box_g s=c\Box_g\sigma$, for $c\ne 0$ we obtain
\[
 \Box_g\sigma=0 .
\]
This is the generalization of eq.~\eqref{eq:introwave} to a curved reference spacetime. It follows that the Weyl rescaling associated with the local change of scale in eq.~\eqref{eq:introWeyl} also leaves the curvature density unchanged. We derive eq.~\eqref{eq:introRelative} in section~\ref{sec:relative} and examine the identification of $s$ with RG time in section~\ref{sec:affine}. For the marginal interactions we make this comparison using the one-loop beta functions.

\subsubsection*{The propagation of the two chiral currents}

We can see how the metric $g$ arises by returning to the interaction between the two chiral currents, this time in the classical WZW model. The Poisson brackets of the currents give two commuting copies of the affine current algebra~\cite{Gawedzki,PS}. The central term in each bracket contains a derivative of a delta function. When the strength varies in space this derivative acts on the strength as well as on the current. The coefficients of the derivatives of the currents determine the propagation velocities, while the derivatives of the strength enter the equations for the spectral argument.

Let $0<q(t,x)<1$ denote the strength of the isotropic interaction relative to the quadratic terms in the Hamiltonian. The current equations give two velocities $\pm\sqrt{1-q^2}$ in laboratory time. Measuring the distance on an equal-time slice by $|\dd x|$, we obtain
\begin{equation}
 \dd\ell_g^2=-(1-q^2)\dd t^2+\dd x^2 .
 \label{eq:introccmetric}
\end{equation}
The equations for the spectral argument determine its variation along precisely the null rays of this metric. The two families of rays, and hence the four vertices, are thus fixed by the same calculation which gives the Lax connection.

For a spatially uniform interaction we showed in ref.~\cite{PWZW} that the change of time $\dd\tau=\sqrt{1-q^2}\,\dd t$ brings the Hamiltonian to that of the isotropic $\lambda$-model~\cite{Sfetsos,HMS}, with $q=2\lambda/(1+\lambda^2)$. For a spatially varying interaction this prescription assigns different changes of time to different points on the same spatial slice. We can, however, introduce conformal coordinates for the metric~\eqref{eq:introccmetric} by changing both space and time. Two currents at the same new time can now be at different laboratory times. In section~\ref{sec:canonical} we calculate their Poisson brackets starting with the data on a common initial slice. We recover the two current algebras at the original level and the $\lambda$-model Hamiltonian with the strength expressed in the new coordinates.

This canonical equivalence holds for smooth prescribed strengths on a common region of evolution. Requiring the spectral argument to be well defined imposes a further restriction. In both descriptions the function entering the transport equations is $s=\Theta$, where $\Theta=\log\lambda+(\lambda-\lambda^{-1})/2$. The static one-loop calculation in eq.~\eqref{eq:lamBeta} gives $\Theta-\Theta_*=-2\sigma/k$, where $k$ is the level of the current algebra. In section~\ref{sec:twometrics} we show how equality of the two curvature densities in laboratory coordinates gives the usual flatness condition in the $\lambda$-model.

\subsubsection*{When the interaction strength is a dynamical field}

In the field theories considered so far, the interaction strength is a prescribed function of space and time. In the reduction of four-dimensional vacuum Einstein gravity to two dimensions~\cite{MSgrav,NKSgrav,AHgrav}, the strength is itself a dynamical field. We show that path independence of the spectral argument gives the equation of motion for this field. Consider two commuting spacelike Killing vectors and assume that the two-planes orthogonal to their orbits are integrable. The metric $H_{AB}$ along the orbits determines both the area $\rho=\sqrt{\det H}$ of a unit coordinate cell and its shape. Upon dimensional reduction the shape is described by a nonlinear sigma model in which the area plays the role of the interaction strength.

Taking the metric $g$ on the two-dimensional quotient as our reference metric, let us put $s=\rho$ in eq.~\eqref{eq:introRelative}. If $R^{(4)}_{AB}$ denote the components of the four-dimensional Ricci tensor along the Killing orbits, we find
\[
 Y_{u\to v}-Y_{v\to u}=-\int_\diamond \rho H^{AB}R^{(4)}_{AB}\,\dd V_g .
\]
We derive this relation in section~\ref{sec:reduced} without using any field equation. Agreement on every small plaquette gives the trace of the equations $R^{(4)}_{AB}=0$. Once we have assigned the spectral argument consistently, flatness of the Lax connection gives the traceless part of the same equations. The remaining Einstein equations impose additional constraints. We shall also consider the split Yang-Baxter deformation of the two-dimensional theory studied by Ces\`aro and Osten~\cite{COgrav}. In this case the function of the dilaton selected by spectral transport is affine in the one-loop RG time of the corresponding static sigma model.

\subsection{Can the RG invariants vary in spacetime?}\label{sec:introCoupled}

Let us return to the first question raised after eq.~\eqref{eq:timeflow}. In the quantum problem the three-particle exchanges required the crossing parameter to be the same at all collisions. At weak coupling this fixed the value of the one-loop RG invariant $g_\parallel^2-g_\perp^2$ throughout spacetime.
Consider, however, the non-Hermitian Kondo model, where the two interaction strengths are the real and imaginary parts of the exchange coupling $J$. In the static model $\operatorname{Im}(1/J)$ is invariant under the one-loop RG flow. In ref.~\cite{TimeNHK} we found that this very combination can vary with time without spoiling integrability. No change in the rate at which we traverse a given RG trajectory can produce such a variation. If the invariants vary in the bulk of a field theory, the logarithmic change of cutoff $\sigma(t,x)$ can account for only part of the spacetime dependence of the strengths.

We can separate the two contributions explicitly in the classical coupled Gross-Neveu model of \ks~\cite{KSWY}. Let us briefly recall how the interactions between the different species of currents arise in four-dimensional Chern-Simons theory~\cite{Costello,CYang}. In the construction of Costello, Witten and Yamazaki~\cite{CWY1,CWY2}, the position of a Wilson line in a complex plane supplies its spectral parameter and a crossing of two lines in the topological plane gives a quantum $R$-matrix. Coupling the theory to surface defects gives two-dimensional field theories and their classical Lax connections~\cite{CY3}. In the coupled Gross-Neveu model one can keep the one-form entering the Chern-Simons action fixed, $\omega=\dd z$. The spacetime dependence of the interaction then enters through the positions of the chiral and antichiral surface defects.

Let $h_{rs}$ be the strength of the interaction between a left-moving current of species $r$ and a right-moving current of species $s$. By allowing the positions $a_r(u)$ and $-b_s(v)$ of the two defects to depend on their respective light-cone coordinates, \ks~\cite{KSWY} obtained
\[
 q_{rs}(u,v)\equiv\frac{1}{h_{rs}(u,v)}=a_r(u)+b_s(v) .
\]
In section~\ref{sec:coupled} we recover this result directly in two dimensions. We start with independent strengths $h_{rs}(t,x)$ and require the flatness of a Lax connection linear in the currents to reproduce the current equations. The same calculation gives $a_r(u)$ and $-b_s(v)$ as the positions of the poles of the connection.

In the description of the RG flow by \ks~\cite{KSWY}, a period is obtained by integrating $\omega=\dd z$ between the positions of two defects in the spectral plane. Here it is simply the difference of their positions. The authors distinguished the case in which the currents have the same chirality from the case in which they have opposite chiralities. To see why, let us vary the cutoff in the static theory. At one loop we obtain
\[
 \bar q_{rs}(\ell)-\bar q_{rs}(0)=c_G\log\frac{\Lambda}{\Lambda_*},
\]
where $c_G\ne0$ is the same for every pair of species. Thus the separations $q_{r1}-q_{11}=a_r-a_1$ and $q_{1s}-q_{11}=b_s-b_1$ are RG invariants. The first can vary from one left mover to another and the second from one right mover to another.

To separate the common change of scale from the variation of the RG invariants, let us choose the reference point on each trajectory by fixing $\bar q_{11}(0)=q_*$. Comparison with $q_{11}(u,v)$ gives $\sigma=(q_{11}-q_*)/c_G$. Subtracting $q_{11}$ from the other inverse strengths we obtain
\[
 \begin{aligned}
 q_{rs}(u,v)&=q_*+c_G\sigma(u,v)+I_r^{\rm L}(u)+I_s^{\rm R}(v),\\
 I_r^{\rm L}&=q_{r1}-q_{11},\qquad I_s^{\rm R}=q_{1s}-q_{11}.
 \end{aligned}
\]
Consider two events at which $q_{11}$ has the same value. The change of scale measured by this pair of currents is zero. Nevertheless, $q_{r1}$ can differ at the two events by the change in $I_r^{\rm L}$ and $q_{1s}$ by the change in $I_s^{\rm R}$. No change of cutoff starting with a single set of reference strengths can produce this variation.

Let us now compare the two opposite edges of the plaquette. In going from $u_1$ to $u_2$ the change in $I_r^{\rm L}$ is the same at $v_1$ and $v_2$, while $I_s^{\rm R}$ is unchanged along either edge. Consequently,
\[
 0=\D q_{rs}=c_G\D\sigma .
\]
We have recovered the same wave equation for the common change of scale even though the strengths can belong to different RG trajectories. Had we used a different pair of species to measure the scale, we would have added to $\sigma$ a function of $u$ and a function of $v$. A more general choice of reference point on each trajectory need not preserve the wave equation, as we show in eq.~\eqref{eq:refcurve}.

Suppose now that all the interaction strengths depend only on time. Since $I_r^{\rm L}(t+x)$ is independent of $x$, it must be constant. The same argument applies to $I_s^{\rm R}(t-x)$. Further, the wave equation reduces to $\ddot\sigma=0$, so that $\sigma(t)-\sigma(t_0)=\nu(t-t_0)$. Using $h_{rs}=1/q_{rs}$ we obtain
\[
 \frac{\dd h_{rs}}{\dd t}=-\nu c_G h_{rs}^2 .
\]
Thus in the spatially uniform limit we recover both restrictions in eq.~\eqref{eq:timeflow}. The strengths lie on a single one-loop RG trajectory and $\log(\Lambda/\Lambda_*)$ is again identified, up to the choice of origin, with $\nu(t-t_0)$. This also explains why replacing $t$ by a common function $\tau(t,x)$ in a time-dependent solution could never have produced the variation of the invariants along the two light rays.

\subsection{A locally flat metric with periodic boundary conditions}\label{sec:introPeriodic}

So far we have compared the changes of scale along opposite edges of an arbitrarily small plaquette. Suppose now that the strengths are periodic in space with period $L$. If the metric is locally flat, does a vector transported parallel to itself once around the system return to its original value?
To answer this question let us take the flat reference metric in eq.~\eqref{eq:intrometric} and suppose $\sigma=F(u)+G(v)$. On a simply connected patch we can introduce new null coordinates by $\dd U=e^{-2F}\dd u$ and $\dd V=e^{-2G}\dd v$. Then $\dd\widehat s^2=-\dd U\,\dd V$. In these coordinates all local dependence on $\sigma$ has disappeared from the metric. We are still free to add a constant to $F$ and subtract it from $G$. This rescales the null coordinates by reciprocal factors, which is a Lorentz boost. With periodic boundary conditions, we must compare the local frames at $x$ and $x+L$ at the same time.

\begin{figure}[tb]
\centering
\begin{tikzpicture}[>=Stealth,font=\small,line cap=round]
% The five constant-t curves have radii in geometric progression.
\begin{scope}
 \foreach \x in {-.905,0,.905}
   \draw[guideline] (\x,.62)--(\x,3.52);
 \foreach \y in {.62,1.345,2.795,3.52}
   \draw[guideline] (-1.81,\y)--(1.81,\y);
 \draw[->] (-2.38,.15)--(2.43,.15) node[right] {$x$};
 \draw[->] (-2.38,.15)--(-2.38,3.99) node[above] {$t$};
 \foreach \x in {-1.81,1.81} \draw[blue line,->] (\x,.62)--(\x,3.77);
 \draw[red line,directed] (-1.81,2.07)--(1.81,2.07);
 \node[above] at (0,2.12) {$t=t_0$};
 \node[event,label=above right:$A$] at (-1.81,2.07) {};
 \node[event,label=above right:$B$] at (1.81,2.07) {};
 \foreach \x/\lab in {-1.81/{-L/2},1.81/{L/2}}
  \draw (\x,.15)--(\x,.09) node[below] {$\lab$};
 \node[panel] at (0,-.7) {(a) Laboratory coordinates};
\end{scope}
\begin{scope}[shift={(7.35,.15)}]
 \foreach \q in {-.36,.36}
   \draw[guideline] ({.72*sinh(\q)},{.72*cosh(\q)})--({2.88*sinh(\q)},{2.88*cosh(\q)});
 \foreach \r in {.72,1.01824,2.03647,2.88}
   \draw[guideline] plot[domain=-.72:.72,samples=61] ({\r*sinh(\x)},{\r*cosh(\x)});
 \draw[->] (-2.82,0)--(2.82,0) node[right] {$X$};
 \draw[->] (0,0)--(0,3.84) node[above] {$T$};
 \foreach \a in {-.72,.72}
   \draw[blue line,->] (0,0)--({3.04*sinh(\a)},{3.04*cosh(\a)});
 \draw[red line,->] plot[domain=-.72:.34,samples=46] ({1.44*sinh(\x)},{1.44*cosh(\x)});
 \draw[red line] plot[domain=.34:.72,samples=23] ({1.44*sinh(\x)},{1.44*cosh(\x)});
 \foreach \a/\lab/\side in {-.72/A/left,.72/B/right}
   \node[event,label=\side:$\lab$] at ({1.44*sinh(\a)},{1.44*cosh(\a)}) {};
 \node[panel] at (0,-.85) {(b) Flat coordinates $(T,X)$};
\end{scope}
\end{tikzpicture}
\caption{The same region in the two coordinate systems of eq.~\eqref{eq:milne}. Cutting the cylinder at $x=\pm L/2$ gives the strip in (a). In (b) lines of constant $x$ become rays and lines of constant $t$ become hyperbolae. The red curve follows one spatial period at $t_0$. The points $A$ and $B$ on the two blue rays are related by a boost and represent the same event on the cylinder.}
\label{fig:wedge}
\end{figure}
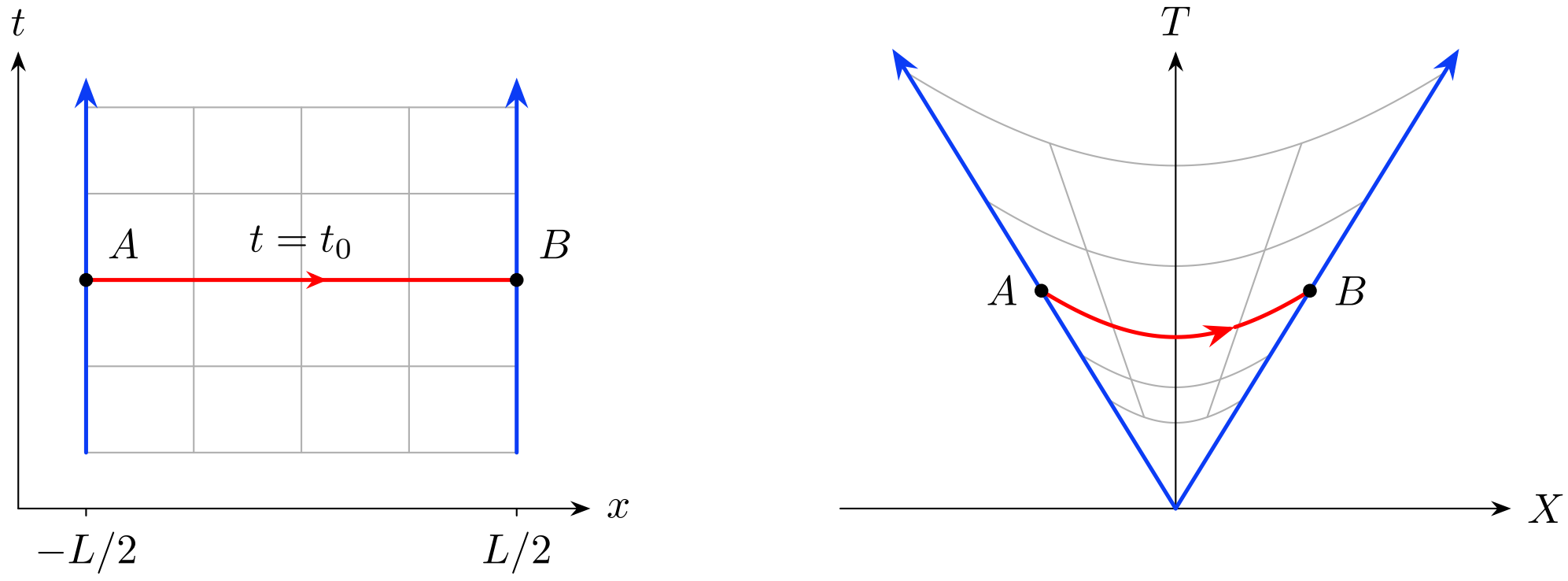

For example, keep all the RG invariants fixed, put $\sigma=-\omega t$ with $\omega>0$ and identify $x$ with $x+L$. For two points at equal time with separation $\dd x$ the distance measured with the metric~\eqref{eq:intrometric} is $e^{\omega t}|\dd x|$. Thus, even though the curvature vanishes, the proper length $Le^{\omega t}$ of the system increases exponentially with time. Introduce
\begin{equation}
 T=\frac{e^{\omega t}}{\omega}\cosh(\omega x),\qquad
 X=\frac{e^{\omega t}}{\omega}\sinh(\omega x).
 \label{eq:milne}
\end{equation}
We find $\dd\widehat s^2=-\dd T^2+\dd X^2$. The two ends of an interval of length $L$ at fixed $t$ lie on the same hyperbola $T^2-X^2=e^{2\omega t}/\omega^2$. On increasing $x$ by $L$,
\begin{equation}
 (T+X,T-X)\ \longmapsto\
 \big(e^{\omega L}(T+X),e^{-\omega L}(T-X)\big).
 \label{eq:introboost}
\end{equation}
A spatial translation in the original coordinates therefore identifies two rays in the new coordinates by a boost of rapidity $\omega L$, as shown in figure~\ref{fig:wedge}. The rapidity of the boost is independent of $t$. Let us transport a timelike vector from $A$ to $B$. Its components in the coordinates $T,X$ remain constant. To compare the vector at $B$ with its initial value at $A$, however, we must identify $B$ with $A$ by the inverse boost. Thus its rapidity changes by $-\omega L$.

The effect of the boost on the quantum mechanical wavefunction is particularly simple in the massive Thirring model, since the flat coordinates can be read off from the phase of a one-particle spinor. We keep the four-fermion interaction fixed and allow the bare mass $\mb$ to vary. The two-particle $S$-matrix is a scalar. Requiring that the factor relating the amplitudes on exchanging two rapidities be independent of the point of contact gives $\mb(t)=m_*e^{\kappa t}$ in the purely time-dependent problem~\cite{TimeMT}. In section~\ref{sec:mt} we start with an arbitrary $\mb(t,x)$ and find that
\[
 \smb=-\log\frac{\mb}{m_*},\qquad
 \partial_u\partial_v\smb=0,\qquad
 \dd s_{\rm m}^{\,2}=-\left(\frac{\mb}{m_*}\right)^2\dd u\,\dd v .
\]
The mass mixes the two chiral components of the spinor. Following their ratio along the two paths of the plaquette, we find that the two values of the logarithm of this ratio differ by half the integrated curvature of this metric. Comparing the dimensionless mass $\mb/\Lambda$ with the static scaling equation at fixed four-fermion coupling gives $\smb=y_m\sigma$ to scaling accuracy, where $y_m$ is the RG eigenvalue of the mass perturbation.

For the exponential mass we thus obtain $\smb=-\kappa t$ and $\sigma=-\kappa t/y_m$. Which of these two quantities determines the change in rapidity?
The metric obtained from the phase of the spinor gives the boost in figure~\ref{fig:wedge}. For $\kappa>0$ its flat coordinates are those of eq.~\eqref{eq:milne} with $\omega=\kappa$. Under $x\to x+L$ we find
\[
 \widehat f_\beta(x+L,t)=\widehat f_{\beta-\kappa L}(x,t),
\]
where $\widehat f_\beta$ is the one-particle spinor of rapidity $\beta$ in eq.~\eqref{mt:shift}. Repeated translations thus generate the rapidity lattice of ref.~\cite{TimeMT}.

For a mass depending on both space and time we can determine the shift from the ratio of the two components of the spinor. As we show in section~\ref{mt:rapidity}, this ratio is $R_\beta/L_\beta=\ii e^{\beta+Y(t,x)}$. Hence the change in the local rapidity is precisely the change in $Y$. The two transport equations $\partial_uY=\partial_u s$, $\partial_vY=-\partial_v s$ introduced in our discussion of the principal chiral model now hold with $s=\smb$. Let us integrate these equations along a spatial curve from $x$ to $x+L$. Denote the resulting change in $Y$ by $\Pa_g[s]$, where $u,v$ are the null coordinates of $g$. In Minkowski coordinates we have $\partial_xY=\partial_t s$. For a spatially periodic solution of the wave equation the shift is therefore
\[
 \Pa[s]=\int_0^L\partial_t s\,\dd x,\qquad
 \partial_t\Pa[s]=\int_0^L\partial_x^2s\,\dd x=0 .
\]
For instance, take $\mb=m_*e^{\kappa t+a(u)+b(v)}$, where $a$ and $b$ have period $L$. The two periodic functions change the mass at the collisions, but their contributions to the integral vanish separately. Thus $\Pa[\smb]=-\kappa L$, just as for the spatially uniform mass.

For the interaction between the two chiral currents the spectral parameters carried by the particles play the role of the rapidities. As we show in section~\ref{sec:wind}, the scattering argument at a collision can be written as $f(u,v)=w_L(u)-w_R(v)$. On translating the point of collision by $L$ at fixed time, both spectral parameters change by the same amount. Their difference, and hence the interaction strengths, remain unchanged. When we impose periodic boundary conditions on the many-body wavefunction, however, we translate the coordinate of one particle at a time. The change $\chi\Pa[\sba]/\pi$ in its spectral parameter under $x_i\to x_i+L$ gives the step of the qKZ equations~\cite{FR,TV,BJK}. For $f_0(t)=f_*+\alpha(t-t_0)$ we obtain $\alpha L/2$. Adding $L$-periodic functions of $u$ and $v$ to $f$ changes the strengths at the collisions while leaving the step unchanged.

\subsubsection*{Summary and organization of the paper}

We can now answer the two questions raised after eq.~\eqref{eq:timeflow}. On the regular XXZ branch the one-loop RG invariant must be constant throughout spacetime at weak coupling. In the classical coupled Gross-Neveu model the invariants can vary along the light rays. Even then, using any fixed pair of interacting currents, we identify $\log(\Lambda/\Lambda_*)$ with a solution $\sigma(t,x)$ of $\Box_g\sigma=0$. Table~\ref{tab:transport} summarizes our results.

\begin{table}[!htb]
\centering
\small
\setlength{\tabcolsep}{4pt}
\renewcommand{\arraystretch}{1.32}
\begin{tabularx}{\linewidth}{@{}Y c c c c@{}}
\toprule
Model & Metric & $s$ & $\dd s/\dd\sigma$ & $x\to x+L$\\
\midrule
Massive Thirring & $\eta$ & $-\log(\mb/m_*)$ & $y_m$ & $\beta\to\beta+\Pa$\\
Principal chiral model & $\eta$ & $h/c$ & $1$ & $w\to w+\Pa$\\
Classical WZW currents & $g_{\rm cc}$ & $\Theta(q)$ & $-2/k$ & $\Psi\to\Psi+\Pa$\\
Isotropic $\lambda$-model & $\eta$ & $\Theta(\lambda)$ & $-2/k$ & $\Psi\to\Psi+\Pa$\\
Reduced gravity & $g$ & $\rho$ & $-1$ & $Y\to Y+\Pa$\\
Split deformation & $g$ & $\Phi_C(\rho)$ & $-1$ & $Y_C\to Y_C+\Pa$\\
$SU(2)_1$ WZW (anisotropic) & $\eta$ & $\pi(f-f_*)/(2\chi)$ & $1$ & $w_i\to w_i+\chi\Pa/\pi$\\
$SU(2)_1$ WZW (isotropic) & $\eta$ & $\pi(C-C_*)/2$ & $1$ & $w_i\to w_i+\Pa/\pi$\\
Coupled Gross-Neveu & $\eta$ & $(q_{11}-q_*)/c_G$ & $1$ & $Y_{\rm GN}\to Y_{\rm GN}+\Pa$\\
\bottomrule
\end{tabularx}
\caption{Spectral transport in the examples studied in sections~\ref{sec:mt}-\ref{sec:coupled}. The second column is the reference metric, with $\eta$ the Minkowski metric. In each row $\Pa=\Pa_g[s]$ is the integral of the corresponding connection from $x$ to $x+L$ at fixed time. The fourth column gives the conversion at scaling accuracy for the mass and at one loop for the other models. In the first row the mass ratio is evaluated at a common cutoff. In taking the static RG derivative we keep the dimensionless reference mass fixed, as in eqs.~\eqref{eq:statMTbeta} and~\eqref{eq:massdisplacement}. For the anisotropic and isotropic current-current perturbations of the $SU(2)_1$ WZW model we make this comparison at weak coupling. For gravity it refers to the static hyperbolic sigma model and its split deformation at fixed external couplings.}
\label{tab:transport}
\end{table}

In section~\ref{sec:mt} we construct the periodic wavefunction of the massive Thirring model. In section~\ref{sec:rg} we relate the mass profile to the local RG and derive the plaquette relation for an arbitrary metric. In section~\ref{sec:pcm} we derive the spectral equations from the current algebra and establish the canonical equivalence with the isotropic $\lambda$-model (appendix~\ref{app:classical}). We then study dimensionally reduced Einstein gravity and its Yang-Baxter deformation.
In section~\ref{sec:wzw} we derive the restrictions imposed by the GBA on two independent interaction strengths and construct the periodic wavefunction. We solve the qKZ equations in appendix~\ref{app:qkz}. In section~\ref{sec:coupled} we determine what part of the spacetime dependence of the strengths can be accounted for by a change of scale when the one-loop RG invariants themselves vary. We discuss our results and their possible relation to holographic renormalization in section~\ref{sec:discussion}.

\FloatBarrier
\section{The massive Thirring model}\label{sec:mt}

We first consider the massive Thirring model with a spacetime-dependent bare mass and a constant four-fermion interaction. The bare two-particle $S$-matrix of this model is a scalar~\cite{Bergknoff}. Consequently the Yang-Baxter equation is satisfied identically. The restriction on the mass instead follows from requiring the exchange of two rapidities to be independent of the point at which the particles interact. We derive this condition from the one-particle Dirac equations and the two-particle contact. Once we have determined the mass profiles we shall construct the many-body wavefunction by imposing periodic boundary conditions. In particular, we shall see how the rapidity lattice obtained for the time-dependent massive Thirring model~\cite{TimeMT} arises for these more general profiles.

\subsection{The Hamiltonian and the one-particle equations}\label{mt:hamsec}

We denote the right- and left-moving components of the fermion field by $\psi_R$ and $\psi_L$, respectively. In units in which the velocity of propagation of a massless particle is one, the Hamiltonian is
\begin{equation}
 \begin{aligned}
 H(t)=\int\dd x\,\big[&
 -\ii\psi_R^\dagger\partial_x\psi_R
 +\ii\psi_L^\dagger\partial_x\psi_L
 +\ii\mb(t,x)(\psi_R^\dagger\psi_L-\psi_L^\dagger\psi_R)\\
 &+2g_0\psi_R^\dagger\psi_L^\dagger\psi_L\psi_R\big].
 \end{aligned}
 \label{mt:ham}
\end{equation}
Here $g_0$ is a real nonzero constant and $\mb$ is a smooth positive function. Following the symmetric prescription of Bergknoff and Thacker~\cite{Bergknoff}, we take the wavefunction at the point of contact to be the average of its limiting values from the two sides. At equal times
\begin{equation}
 \{\psi_\alpha(x),\psi_{\alpha'}^\dagger(x')\}
   =\delta_{\alpha\alpha'}\delta(x-x'),\qquad
 \{\psi_\alpha(x),\psi_{\alpha'}(x')\}=0,\qquad
 \alpha,\alpha'=R,L .
 \label{mt:car}
\end{equation}
Let $|0\rangle$ be annihilated by both fields. The mass term converts a right mover into a left mover and vice versa. It preserves the total particle number, as does the interaction. We may therefore solve the time-dependent Schr\"odinger equation in each sector of fixed bare particle number $N$.

In the one-particle sector we write the state as
\begin{equation}
 |f_a(t)\rangle=\int\dd x\,\big[
 R_a(x,t)\psi_R^\dagger(x)+L_a(x,t)\psi_L^\dagger(x)\big]|0\rangle ,
\end{equation}
where $a$ labels a solution. On substituting this expression in the Schr\"odinger equation and introducing the light-cone coordinates $u=t+x$, $v=t-x$, we obtain
\begin{equation}
 2\partial_u R_a=\mb L_a,\qquad
 2\partial_v L_a=-\mb R_a .
 \label{mt:dirac}
\end{equation}
For any prescribed smooth mass these are evolution equations for the two components of the spinor $f_a=(R_a,L_a)^{\mathsf T}$. The restriction on $\mb$ arises when we ask which families of solutions of~\eqref{mt:dirac} can be used to construct the interacting states.

\subsection{The contact condition and the spinor ratios}\label{mt:masssec}

In the coordinate Bethe ansatz for the static theory we assign one rapidity to each particle. In a given ordering of the particles, exchanging two adjacent rapidities relates the coefficients of two products of plane waves. In the generalized coordinate Bethe ansatz~\cite{TimeMT} we replace each plane wave spinor by a solution of~\eqref{mt:dirac}. We require the exchange factor to depend only on the two labels being exchanged. Thus, if we bring the same two solutions $f_a$ and $f_b$ into contact at different spacetime points, we must obtain the same factor.

To understand what this entails it is useful to anticipate one result of the two-particle calculation in section~\ref{mt:contactsec}. At the point of contact both $R_aL_b$ and $R_bL_a$ occur in the mixed component of the wavefunction. The exchange factor is an invertible function of
\begin{equation}
 \xi_{ab}=\frac{R_aL_b-R_bL_a}{R_aL_b+R_bL_a}
         =\frac{r_a-r_b}{r_a+r_b},\qquad
 r_a=\frac{R_a}{L_a}.
 \label{mt:xi}
\end{equation}
In particular, $r_a/r_b$ must be independent of the point of contact. Choosing one spinor as a reference we may write
\begin{equation}
 r_a(u,v)=c_a r(u,v)
 \label{mt:ratio}
\end{equation}
with $c_a$ constant. We work locally where the components and ratios used in this calculation are well defined.

Eliminating $R_a$ from~\eqref{mt:dirac} by means of~\eqref{mt:ratio} gives
\begin{equation}
 \partial_u\log L_a=\frac{\mb}{2c_ar}-\partial_u\log r,\qquad
 \partial_v\log L_a=-\frac{c_a}{2}\mb r .
 \label{mt:logeq}
\end{equation}
The two equations must determine the same $L_a$, irrespective of the order in which we integrate them. Equating the mixed derivatives gives
\begin{equation}
 c_a^2\partial_u(\mb r)-2c_a\partial_u\partial_v\log r
                 +\partial_v(\mb/r)=0 .
 \label{mt:poly}
\end{equation}
For a continuous family of distinct ratios all three coefficients of this polynomial must vanish. In fact three distinct values of $c_a$ suffice. Let us first consider the coefficients of $c_a^2$ and $c_a^0$. They give
\begin{equation}
 \partial_u(\mb r)=0,\qquad \partial_v(\mb/r)=0 .
 \label{mt:edge}
\end{equation}
The first equation determines the change in $r$ along a line of constant $v$. The second determines its change along a line of constant $u$. We shall now use these equations separately to find the condition under which they determine the same function $r$.

\subsection{Transport of the spinor ratio around a plaquette}\label{mt:plaquette}

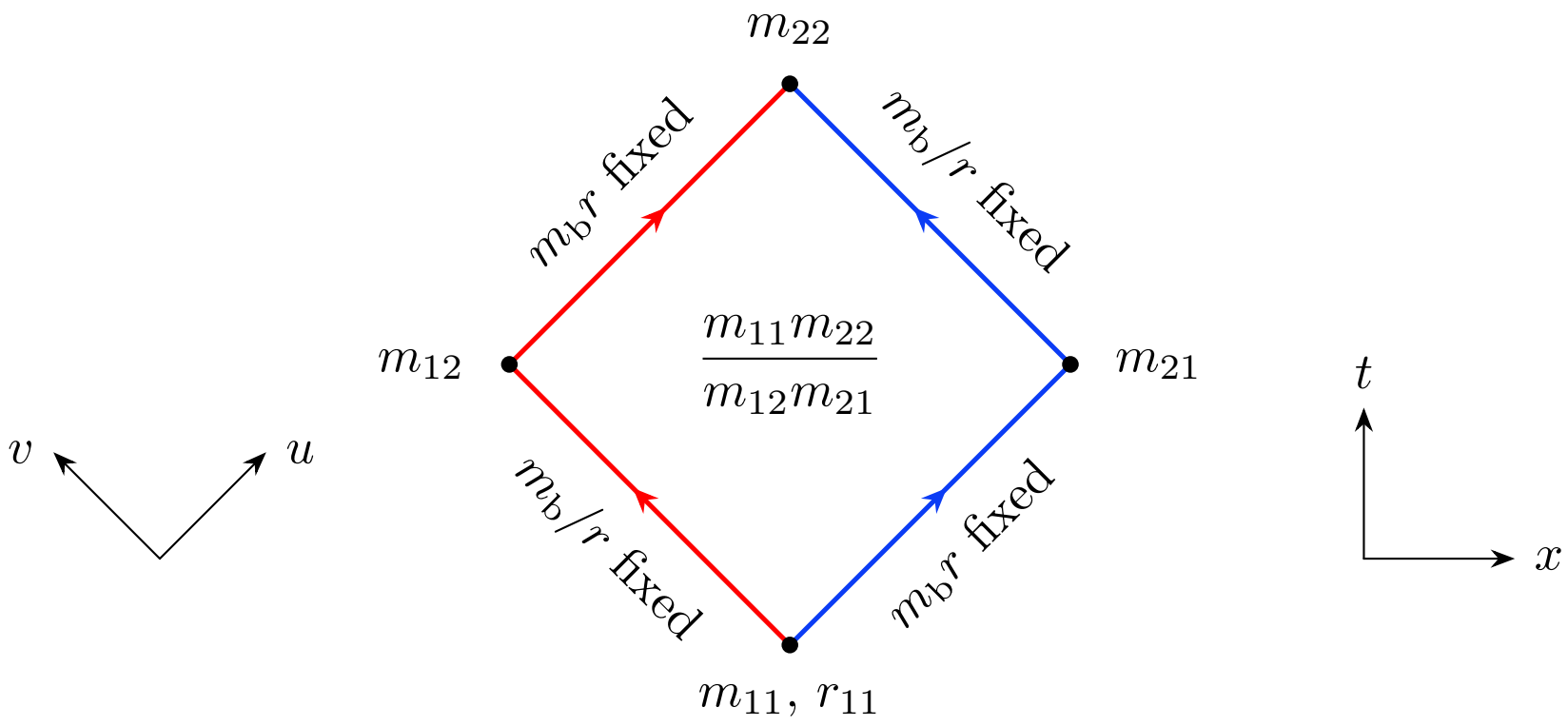
\begin{figure}[tb]
\centering
\begin{tikzpicture}[>=Stealth,font=\small,line cap=round]
 \coordinate (a) at (0,0);
 \coordinate (b) at (1.95,1.95);
 \coordinate (c) at (0,3.90);
 \coordinate (d) at (-1.95,1.95);
 \draw[blue line,directed] (a)--(b) node[midway,sloped,below=3pt] {$\mb r$ fixed};
 \draw[blue line,directed] (b)--(c) node[midway,sloped,above=3pt] {$\mb/r$ fixed};
 \draw[red line,directed] (a)--(d) node[midway,sloped,below=3pt] {$\mb/r$ fixed};
 \draw[red line,directed] (d)--(c) node[midway,sloped,above=3pt] {$\mb r$ fixed};
 \foreach \pt in {a,b,c,d} \node[event] at (\pt) {};
 \node[below=4pt] at (a) {$m_{11},\,r_{11}$};
 \node[above=4pt] at (c) {$m_{22}$};
 \node[right=5pt] at (b) {$m_{21}$};
 \node[left=5pt] at (d) {$m_{12}$};
 \node at (0,1.95) {$\displaystyle\frac{m_{11}m_{22}}{m_{12}m_{21}}$};
 \draw[->] (-4.38,.60)--(-3.64,1.34) node[right] {$u$};
 \draw[->] (-4.38,.60)--(-5.12,1.34) node[left] {$v$};
 \draw[->] (3.99,.60)--(3.99,1.65) node[above] {$t$};
 \draw[->] (3.99,.60)--(5.04,.60) node[right] {$x$};
\end{tikzpicture}
\caption{Transport of the spinor ratio in the massive Thirring model. Starting with $r_{11}$ we first vary $u$ on the blue path through $21$ and $v$ on the red path through $12$. The two values of $r$ at the upper vertex agree when the mass ratio at the centre is unity.}
\label{fig:mtplaq}
\end{figure}

Let the mass be an arbitrary smooth positive function. Denote its values at the four vertices of the plaquette in figure~\ref{fig:mtplaq} by $m_{ij}=\mb(u_i,v_j)$. We specify $r_{11}$ at the lower vertex. Along the first edge of the path through $21$ the product $\mb r$ remains constant, so that $r_{21}=r_{11}m_{11}/m_{21}$. Along the second edge it is $\mb/r$ that remains constant. Consequently $r_{22}=r_{21}m_{22}/m_{21}$ on this path. Following the other path reverses the order in which we use the two equations. We obtain
\begin{equation}
 r_{u\to v}=r_{11}\frac{m_{11}m_{22}}{m_{21}^2},\qquad
 r_{v\to u}=r_{11}\frac{m_{12}^2}{m_{11}m_{22}} .
 \label{mt:paths}
\end{equation}

The phase of $r$ is unchanged on each edge. We absorb this constant phase into the coefficients $c_a$. Taking $r$ positive, let $Y=\log r$ and $\smb=-\log(\mb/m_*)$, where $m_*$ is a positive reference mass. The significance of the two opposite powers of the mass in eq.~\eqref{mt:edge} is now apparent. Along increasing $u$ the change in $Y$ equals the change in $\smb$, whereas along increasing $v$ it has the opposite sign. On taking the logarithm of the quotient of the two expressions in eq.~\eqref{mt:paths} we find
\begin{equation}
 Y_{u\to v}-Y_{v\to u}
   =2\log\frac{m_{11}m_{22}}{m_{12}m_{21}}
   =-2\D\smb=\tfrac12\K[\smb] .
 \label{mt:K}
\end{equation}
Here $\D s=s_{11}-s_{12}-s_{21}+s_{22}$ and in the last step we used eq.~\eqref{eq:introdiamond} for the metric $-\exp(-2\smb)\dd u\,\dd v$. The initial spinor ratio has dropped out. We shall see directly from the phase of the spinor why this particular metric enters the solution.

For the common ratio in eq.~\eqref{mt:ratio} to be well defined we require $m_{11}m_{22}=m_{12}m_{21}$ on every sufficiently small plaquette. To solve this condition on a product neighbourhood, fix a reference vertex $(u_0,v_0)$. Then
\begin{equation}
 \mb(u,v)=\frac{\mb(u,v_0)\mb(u_0,v)}{\mb(u_0,v_0)} .
 \label{mt:factorcorner}
\end{equation}
Equivalently,
\begin{equation}
 \partial_u\partial_v\log(\mb/m_*)=0,\qquad
 \mb(t,x)=m_*A(t+x)B(t-x) .
 \label{mt:mass}
\end{equation}
The functions $A$ and $B$ are positive and dimensionless. Equations~\eqref{mt:edge} now give $\partial_u\partial_v\log r=0$, satisfying the remaining coefficient in eq.~\eqref{mt:poly}. Thus the plaquette measures the obstruction to constructing the family of spinors required by the two-particle exchange.

\subsection{The spinor and its rapidity}\label{mt:rapidity}

The ratio $r$ is proportional to $B/A$. We absorb the constant of proportionality in the labels and choose the branch which for a constant mass gives the positive-energy spinors of real rapidity $\beta$. On this branch
\begin{equation}
 \frac{R_\beta}{L_\beta}=\ii e^{\beta+Y},\qquad
 Y=\log\frac{B(v)}{A(u)} .
 \label{mt:Y}
\end{equation}
Thus $Y$ in eq.~\eqref{mt:K} shifts every rapidity by the same amount. In order to integrate~\eqref{mt:logeq} we introduce two functions $U,V$ such that
\begin{equation}
 U'(u)=A(u)^2,\qquad V'(v)=B(v)^2 .
 \label{mt:UV}
\end{equation}
We find, up to a normalization depending on the label,
\begin{equation}
 f_\beta(x,t)=
 \begin{pmatrix}B(v)e^{\beta/2}\\ -\ii A(u)e^{-\beta/2}\end{pmatrix}
 e^{-\ii\Phi_\beta(x,t)},\qquad
 \Phi_\beta=\frac{m_*}{2}\big[e^{-\beta}U(u)+e^\beta V(v)\big].
 \label{mt:spinor}
\end{equation}
Indeed, $2\partial_u R_\beta=-\ii m_* e^{-\beta}A^2R_\beta=\mb L_\beta$ and $2\partial_v L_\beta=-\ii m_* e^\beta B^2L_\beta=-\mb R_\beta$. Setting $A=B=1$, $U=u$ and $V=v$ gives $\Phi_\beta=m_*(t\cosh\beta-x\sinh\beta)$. For the general solution we have
\begin{equation}
 \big(\partial_t\Phi_\beta,-\partial_x\Phi_\beta\big)
 =\mb\big(\cosh(\beta+Y),\sinh(\beta+Y)\big).
 \label{mt:phasegrad}
\end{equation}
The rapidity entering the local phase gradient differs from the constant label $\beta$ by the same amount for all the particles at a given point.

\subsection{Periodic boundary conditions and the rapidity lattice}\label{mt:latticesec}

Let us now consider a system of length $L$ with periodic boundary conditions. For constant mass $m_*$ a translation of the coordinate by $L$ multiplies the one-particle wavefunction by $e^{\ii m_* L\sinh\beta}$. Requiring this phase to be unity quantizes the momentum. To see how the quantization condition changes when the mass depends on space and time, we first impose periodicity on the Hamiltonian.
Under $x\mapsto x+L$ at fixed $t$, the light-cone coordinates change to $u+L$ and $v-L$. Thus $\mb(t,x+L)=\mb(t,x)$ requires
\begin{equation}
 \frac{A(u+L)}{A(u)}=\frac{B(v)}{B(v-L)}=e^{\pv/2}.
 \label{mt:mult}
\end{equation}
The first ratio depends only on $u$ and the second only on $v$, so their common value is constant. We have parametrized it by a real number $\pv$. We can obtain this number directly from the mass by integrating its logarithmic time derivative from $x=0$ to $x=L$ at fixed $t$,
\begin{equation}
 \int_0^L\dd x\,\partial_t\log\frac{\mb(t,x)}{m_*}
 =\log\frac{A(t+L)}{A(t)}+\log\frac{B(t)}{B(t-L)}
 =\pv .
 \label{mt:p}
\end{equation}
For instance, the spatially uniform mass $\mb=m_*e^{\kappa t}$ corresponds to $A(u)=e^{\kappa u/2}$ and $B(v)=e^{\kappa v/2}$, giving $\pv=\kappa L$~\cite{TimeMT}.

\begin{figure}[t]
 \centering
 \begin{tikzpicture}[x=.92cm,y=.92cm,>=Stealth,font=\small]
 \draw[->] (-6.50,0)--(6.5,0) node[above left] {$\beta$};
 \foreach \j in {-2,-1,0,1,2}{
   \fill[rayblue] (2.52*\j,0) circle (2.45pt);
   \node[below=3pt] at (2.52*\j,0) {$\beta_{\j}$};}
 \foreach \j in {-1,0,1,2}
   \draw[red line,->] (2.52*\j-.06,.16) to[bend right=32] (2.52*\j-2.46,.16);
 \node at (0,1.11) {$x\longmapsto x+L$};
 \foreach \x in {0,2.52} \draw[guideline] (\x,-.59)--(\x,-.96);
 \draw[blue line,<->,line width=.65pt] (0,-.84)--(2.52,-.84) node[midway,below] {$|\pv|$};
 \node[below=1pt] at (-3.7,-.84) {$\beta_0=\bt$};
\end{tikzpicture}
\caption{The rapidities of the spinors related by the translation $x\to x+L$ at fixed time. The red arrows show the translation $n\mapsto n-1$ for $\pv>0$. For $\pv<0$ the order of the labels on the rapidity axis is reversed and the same translation takes the spinor to its right neighbor.}
\label{fig:mtlattice}
\end{figure}
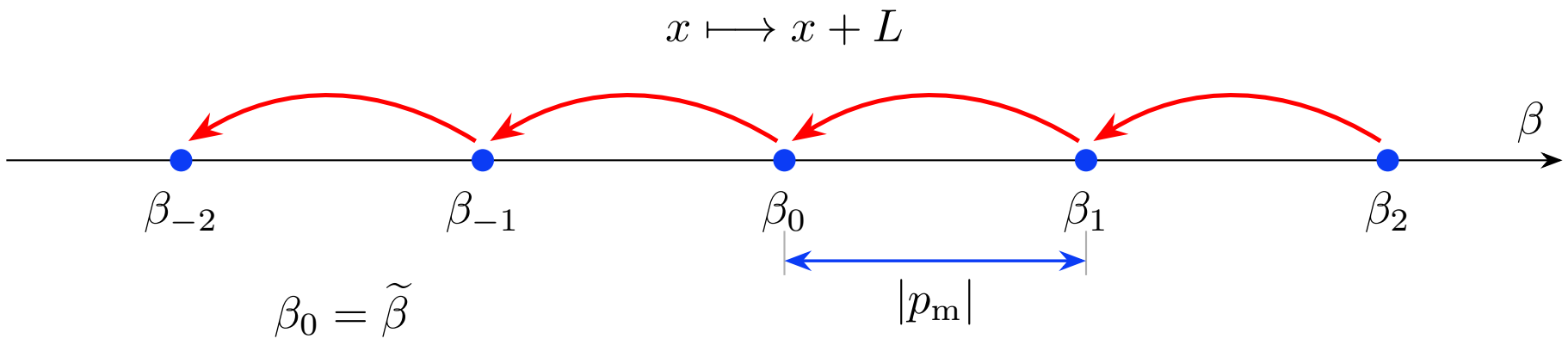

Suppose first that $\pv\ne0$. The integration constants in~\eqref{mt:UV} can be chosen so that the primitives themselves transform multiplicatively. To this end we take
\begin{equation}
 U(u)=\frac{1}{e^{\pv}-1}\int_u^{u+L} A(s)^2\,\dd s,\qquad
 V(v)=\frac{1}{e^{\pv}-1}\int_v^{v+L} B(s)^2\,\dd s .
 \label{mt:primitives}
\end{equation}
Differentiating the first integral gives $A(u+L)^2-A(u)^2=(e^{\pv}-1)A(u)^2$, and similarly for the second. These functions therefore satisfy~\eqref{mt:UV}, with
\begin{equation}
 U(u+L)=e^{\pv}U(u),\qquad V(v-L)=e^{-\pv}V(v).
 \label{mt:boost}
\end{equation}
With these integration constants we denote the spinor in~\eqref{mt:spinor} by $\widehat f_\beta(x,t)$, as in ref.~\cite{TimeMT}. In the phase of~\eqref{mt:spinor} the first term becomes $e^{-(\beta-\pv)}U$ and the second $e^{\beta-\pv}V$. The upper and lower components of the spinor acquire the factors $e^{-\pv/2}$ and $e^{\pv/2}$, respectively. Hence
\begin{equation}
 \widehat f_\beta(x+L,t)=\widehat f_{\beta-\pv}(x,t) .
 \label{mt:shift}
\end{equation}
Thus, with the normalization used for $\widehat f_\beta$, a translation of $x$ by $L$ shifts the rapidity by $-\pv$ without introducing an additional phase. Repeating the translation in both directions generates the rapidity lattice
\begin{equation}
 \beta_n=\bt+n\pv,\qquad n\in\mathbb Z ,
 \label{mt:lattice}
\end{equation}
shown in figure~\ref{fig:mtlattice}. The origin $\bt$ of the lattice is arbitrary modulo $|\pv|$. In fact, $A\mapsto e^{c/2}A$ and $B\mapsto e^{-c/2}B$ leave the mass unchanged. With the choice~\eqref{mt:primitives}, replacing $\beta$ by $\beta+c$ at the same time leaves the entire spinor unchanged. This freedom in the origin of rapidity does not affect the spacing.

For one particle we can restore periodicity by summing the spinors $\widehat f_{\bt+n\pv}$ with equal coefficients over $n\in\mathbb Z$. Equation~\eqref{mt:shift} then amounts to a relabeling of the summation index. We shall specify the sense in which the sum exists in section~\ref{mt:statesec}. With several particles, taking one particle around the system changes its position relative to all the others. We must therefore determine how to weight the terms in the sum. This brings us back to the two-particle contact.

\subsection{The two-particle \texorpdfstring{$S$}{S}-matrix}\label{mt:contactsec}

Consider two spinors $f_j=f_{\beta_j}$, $j=1,2$, of the form~\eqref{mt:spinor}. The normalization of each spinor drops out of the contact condition. In the region $x_1<x_2$ write
\begin{equation}
 \Psi^-=A_{12} f_1(x_1,t)\otimes f_2(x_2,t)
       -A_{21} f_2(x_1,t)\otimes f_1(x_2,t).
 \label{mt:two}
\end{equation}
We obtain the wavefunction in $x_1>x_2$ by interchanging the coordinates and component indices and including a minus sign. Let $\Psi^\pm$ denote the respective limits as $x_1-x_2\to0^\pm$. For the $RL$ component the relative velocity is two. Integrating the Schr\"odinger equation across the contact with our symmetric prescription gives~\cite{Bergknoff,TimeMT}
\begin{equation}
 -2\ii\big(\Psi^+_{RL}-\Psi^-_{RL}\big)
 +g_0\big(\Psi^+_{RL}+\Psi^-_{RL}\big)=0 .
 \label{mt:jump}
\end{equation}
The smooth mass produces no singular term. At coincidence the difference and sum in this equation are $(A_{21}-A_{12})(R_1L_2+R_2L_1)$ and $(A_{21}+A_{12})(R_1L_2-R_2L_1)$, respectively. Consequently
\begin{equation}
 \frac{A_{21}}{A_{12}}=\frac{2\ii+g_0\xi_{12}}{2\ii-g_0\xi_{12}} .
 \label{mt:mobius}
\end{equation}
This proves the assertion used in~\eqref{mt:xi} for a general pair of spinors. For the solutions~\eqref{mt:spinor} the two products $R_1L_2$ and $R_2L_1$ contain the common factor $-\ii AB e^{-\ii(\Phi_{\beta_1}+\Phi_{\beta_2})}$. The remaining factors are $e^{(\beta_1-\beta_2)/2}$ and $e^{-(\beta_1-\beta_2)/2}$. Thus the common factor cancels in $\xi_{12}$ at every point of contact, leaving a function of $\beta_1-\beta_2$ alone. Let $\theta_{jk}=\beta_j-\beta_k$ and introduce the parameter $\mu_{\rm MT}$ by $\cot\mu_{\rm MT}=-g_0/2$, with $0<\mu_{\rm MT}<\pi$~\cite{TimeMT}. We thus obtain the same scalar two-particle $S$-matrix as in the static model,
\begin{equation}
 \frac{A_{21}}{A_{12}}=S_{\mu_{\rm MT}}(\theta_{12}),\qquad
 S_{\mu_{\rm MT}}(\theta)=\frac{2\ii+g_0\tanh(\theta/2)}{2\ii-g_0\tanh(\theta/2)} =-\frac{\sinh(\theta/2-\ii\mu_{\rm MT})}{\sinh(\theta/2+\ii\mu_{\rm MT})} .
 \label{mt:S}
\end{equation}
The fermionic sign is already included in~\eqref{mt:two}. For real rapidities $S_{\mu_{\rm MT}}$ is a phase satisfying $S_{\mu_{\rm MT}}(-\theta)S_{\mu_{\rm MT}}(\theta)=1$.

\subsection{The many-body wavefunction on the line}\label{mt:linesec}

We now assign $N$ rapidities $\bmta=(\beta_1,\ldots,\beta_N)$ to $N$ particles. It is convenient to distinguish the ordering of the coordinates from the assignment of rapidities to these ordered coordinates. Let $\pi$ be the permutation for which $x_{\pi(1)}<\cdots<x_{\pi(N)}$ and let $Q$ list the rapidity labels from left to right. With $\alpha_j$ the component index at $x_j$ we write
\begin{equation}
 \Psi_{\boldsymbol\alpha}(\mathbf x,t\mid\bmta)=
 \sgn(\pi)\sum_{Q\in S_N}\sgn(Q) A_Q(\bmta)
 \prod_{a=1}^N
 \big[f_{\beta_{Q(a)}}(x_{\pi(a)},t)\big]_{\alpha_{\pi(a)}} .
 \label{mt:line}
\end{equation}
The first sign continues the wavefunction antisymmetrically to every coordinate ordering. Holding the other $N-2$ labels fixed, the terms in which two adjacent labels occur in opposite orders give precisely the two terms of~\eqref{mt:two}. Each such pair must obey~\eqref{mt:S}. Denote the amplitude of the ordering $(1,\ldots,N)$ by $A_N(\bmta)\equiv A_{12\cdots N}(\bmta)$. From this ordering we obtain
\begin{equation}
 A_Q(\bmta)=A_N(\bmta)
 \prod_{\substack{j<k\\ Q^{-1}(j)>Q^{-1}(k)}} S_{\mu_{\rm MT}}(\theta_{jk}),
 \qquad \theta_{jk}=\beta_j-\beta_k .
 \label{mt:inversions}
\end{equation}
The product includes once each pair whose order has been reversed. Since the factors commute and opposite exchanges cancel, any sequence of adjacent exchanges gives the same answer. Together with~\eqref{mt:dirac} this proves sufficiency of the mass profile~\eqref{mt:mass} on the line. We give the contact calculation for arbitrary $N$ in appendix~\ref{app:spinor}. The reference amplitude $A_N$ is still arbitrary. We next determine its dependence on the rapidities by imposing periodic boundary conditions.

\subsection{Transporting a particle around the system}\label{mt:seamsec}

Take the coordinates to lie in $[0,L)$ and consider the wavefunction as one of the coordinates approaches $L$ from below. A rapidity label $j$ assigned to this coordinate occurs at the right end of the ordered list of labels. At the other end of the interval the same coordinate approaches zero from above and its label occurs at the left end of the list. For $\pv\ne0$ we use $\widehat f_\beta$ in~\eqref{mt:line}. Equation~\eqref{mt:shift} tells us that the spinor to be matched there has rapidity $\beta_j-\pv$. There are two cyclic permutations, one of the coordinates and one of the rapidity labels. Their signs in~\eqref{mt:line} cancel. Denoting the ordered list of the remaining labels by $Q'$, we can thus match the two terms by imposing
\begin{equation}
 A_{j,Q'}(\bmta-\pv\mathbf e_j)=A_{Q',j}(\bmta),
 \label{mt:seam}
\end{equation}
where $\mathbf e_j$ is the $j$th unit vector in rapidity space.

For example, for two particles we can take either the spinor with label $1$ or the one with label $2$ through the end of the interval. The two equations for $A_{12}$ read
\begin{equation}
 \begin{gathered}
  A_{12}(\beta_1-\pv,\beta_2)=S_{\mu_{\rm MT}}(\theta_{12})A_{12}(\beta_1,\beta_2), \\
  S_{\mu_{\rm MT}}(\theta_{12}+\pv)A_{12}(\beta_1,\beta_2-\pv)=A_{12}(\beta_1,\beta_2).
 \end{gathered}
 \label{mt:twoseam}
\end{equation}
In the first equation the order of the two labels is reversed before the translation of the rapidity. In the second equation it is reversed afterwards. This accounts for the different arguments of $S_{\mu_{\rm MT}}$. Applying the two translations in either order brings the amplitude back to its initial value at the translated pair $(\beta_1-\pv,\beta_2-\pv)$.

For general $N$, take $Q'$ in increasing order in~\eqref{mt:seam}. On the right, moving $j$ to the end gives a factor $S_{\mu_{\rm MT}}(\theta_{jk})$ for every $k>j$. On the left, placing $j$ first gives a factor $S_{\mu_{\rm MT}}(\theta_{kj}+\pv)$ for every $k<j$. Moving these factors to the right we obtain
\begin{equation}
 A_N(\bmta-\pv\mathbf e_j)
 =\left[\prod_{k<j}S_{\mu_{\rm MT}}(\theta_{jk}-\pv)\prod_{k>j}S_{\mu_{\rm MT}}(\theta_{jk})\right]
 A_N(\bmta) .
 \label{mt:transport}
\end{equation}
Permuting the other labels multiplies both sides of~\eqref{mt:seam} by the same factors. To check the consistency of the transport operators, let $j<k$. Transporting the particles around the system in the order $j,k$ gives the mutual factors $S_{\mu_{\rm MT}}(\theta_{jk})S_{\mu_{\rm MT}}(-\theta_{jk})$. In the reverse order they are $S_{\mu_{\rm MT}}(-\theta_{jk}-\pv)S_{\mu_{\rm MT}}(\theta_{jk}+\pv)$. Both products are one, and the remaining factors are the same in the two calculations. This is the discrete zero-curvature condition for the scalar difference equations in rapidity space.

\subsection{Scalar difference equations and the periodic wavefunction}\label{mt:statesec}

The scalar difference equations~\eqref{mt:transport} relate the reference amplitudes at neighboring points of the lattice of bare rapidities. Their solution reduces to finding a function $h$ of the rapidity difference $\theta$ satisfying
\begin{equation}
 h(\theta-\pv)=S_{\mu_{\rm MT}}(\theta)h(\theta).
 \label{mt:h}
\end{equation}
For a fixed $\theta_0$ the value of $h(\theta_0)$ determines $h$ on the lattice of rapidity differences $\theta_0+\pv\mathbb Z$. For example,
\begin{equation}
 h(\theta_0+n\pv)=h(\theta_0)\prod_{r=1}^n S_{\mu_{\rm MT}}(\theta_0+r\pv)^{-1},
 \qquad n>0 .
\end{equation}
With this function we set
\begin{equation}
 A_N(\bmta)=\prod_{j<k}h(\theta_{jk}).
 \label{mt:aid}
\end{equation}
Under $\beta_j\mapsto\beta_j-\pv$ the factors in which $j$ occurs first change by $S_{\mu_{\rm MT}}(\theta_{jk})$. Those in which $j$ occurs second change by $1/S_{\mu_{\rm MT}}(\theta_{kj}+\pv)=S_{\mu_{\rm MT}}(\theta_{jk}-\pv)$. This proves~\eqref{mt:transport} simultaneously for all particles.

It is convenient to choose a single smooth solution $h$ on the real axis, so that the same formula applies to every choice of lattice origins. Put
\begin{equation}
 P=|\pv|,\qquad \epsilon=\sgn(\pv),\qquad q=e^{-P},
 \qquad z=\frac{2\ii+g_0}{2\ii-g_0}.
 \label{mt:q}
\end{equation}
Using $(a;q)_\infty=\prod_{n=0}^\infty(1-aq^n)$ and the principal logarithm of $z$, one such solution is
\begin{equation}
 H(y)=e^{-y\log z/P}
       \frac{(-qz^{-1}e^{-y};q)_\infty}{(-qz e^{-y};q)_\infty},
 \qquad h(\theta)=H(\epsilon \theta)^\epsilon .
 \label{mt:H}
\end{equation}
The ratio $H(y-P)/H(y)$ is $z(1+z^{-1}e^{-y})/(1+ze^{-y})=S_{\mu_{\rm MT}}(y)$. For $\pv<0$ the ratio in~\eqref{mt:h} is therefore $1/S_{\mu_{\rm MT}}(-\theta)=S_{\mu_{\rm MT}}(\theta)$, giving the same recursion for either sign. Multiplication of~\eqref{mt:aid} by a function periodic in each rapidity with period $P$ leaves all the equations unchanged.

We can now write the periodic many-body wavefunction at fixed lattice origins, as in the time-dependent problem of ref.~\cite{TimeMT}. Choose $\bt_1,\ldots,\bt_N$ distinct modulo $P$ and use the spinors $\widehat f_{\beta_j}$ in~\eqref{mt:line} with coefficients~\eqref{mt:inversions}, \eqref{mt:aid} and~\eqref{mt:H}. For $0\leq x_i<L$, $i=1,\ldots,N$, we sum independently over the rapidities on each lattice to obtain
\begin{equation}
 \Psi^{\rm per}(\mathbf x,t\mid\widetilde{\bmta})=
 \sum_{\mathbf n\in\mathbb Z^N}
 \Psi(\mathbf x,t\mid\widetilde{\bmta}+\pv\mathbf n) .
 \label{mt:sum}
\end{equation}
Here we have suppressed the component indices. Consider a term in which the rapidity label at $x_i$ is $j$. We compare the term with integer $n_j$ at $x_i=L$ with the one with integer $n_j-1$ at $x_i=0$. Equation~\eqref{mt:shift} identifies their spinors and Eq.~\eqref{mt:seam} identifies their amplitudes. Relabeling $n_j$ thus gives the same wavefunction at $x_i=0$ and $x_i=L$ for each $i$.

The translation $x_i\to x_i+L$ changes $n_j$ to $n_j-1$ and leaves $\bt_j$ unchanged. Neither the contact condition nor the periodic boundary condition relates amplitudes belonging to different choices of $\bt_j$ modulo $P$. The $\bt_j$ therefore remain arbitrary in eq.~\eqref{mt:sum}. At fixed origins the sum defines a distribution in time. In appendix~\ref{app:orbit} we justify the shifts of summation indices and show how to form regular wave packets by superposing these solutions. For a spatially uniform mass we shall see that the Fourier modes in the origin of a single lattice give states of definite momentum. We shall also see in this example that the wave packets constructed from real rapidities alone do not span the space of initial data for the one-particle Dirac equation.

When $\pv=0$, the mass factors $A,B$ are individually periodic. In this case the primitives in~\eqref{mt:UV} have additive increments $C_A=\int_0^L A(s)^2\dd s$ and $C_B=\int_0^L B(s)^2\dd s$. By rescaling $A$ and $B$ reciprocally we can make both increments equal to $\ell_{\rm eff}=\sqrt{C_A C_B}$. Translation by $L$ now multiplies the spinor $f_\beta$ in~\eqref{mt:spinor} by $e^{\ii m_*\ell_{\rm eff}\sinh\beta}$. Carrying out the same matching at the ends of the interval gives
\begin{equation}
 e^{\ii m_*\ell_{\rm eff}\sinh\beta_j}
 \prod_{k\ne j}S_{\mu_{\rm MT}}(\theta_{jk})=1,\qquad j=1,\ldots,N .
 \label{mt:zerop}
\end{equation}
For $A=B=1$ we recover the static Bethe equations for a system of length $L$ with periodic boundary conditions. More generally, Eq.~\eqref{mt:zerop} applies also to a spacetime-dependent mass for which the rapidity shift vanishes. Why do we now obtain the Bethe equations~\eqref{mt:zerop} in place of the difference equations~\eqref{mt:transport}? For $\pv\ne0$ we could choose the origins of $U$ and $V$ as in eq.~\eqref{mt:primitives} so that a translation by $L$ acted as a boost. For $\pv=0$ no choice of origins removes the additive increments of $U$ and $V$. These increments leave the rapidity unchanged and give precisely the phase in eq.~\eqref{mt:zerop}.

\subsection{Local flatness and the rapidity shift}\label{mt:geomsec}

The one-particle solution gives a simple geometric explanation of the results obtained above. In the coordinates $U,V$ its phase is that of a plane wave of mass $m_*$, and the two components are multiplied by $\sqrt{V'}$ and $\sqrt{U'}$. Define
\begin{equation}
 F_{\rm m}=-\log A,\qquad G_{\rm m}=-\log B,\qquad
 \smb=-\log(\mb/m_*)=F_{\rm m}+G_{\rm m}.
 \label{mt:sigma}
\end{equation}
It follows from~\eqref{mt:UV} that the line element in the coordinates of the plane wave, expressed in the original variables, is
\begin{equation}
 \dd s_{\rm m}^2=-\dd U\,\dd V
      =-e^{-2\smb}\dd u\,\dd v .
 \label{mt:metric}
\end{equation}
This metric arose in solving the spinor equations. The Hamiltonian~\eqref{mt:ham} describes a fermion with the prescribed mass in flat laboratory spacetime.

Consider first the local condition on the mass. The common shift of the rapidities in~\eqref{mt:Y} is $Y=F_{\rm m}-G_{\rm m}$. Hence $\dd Y=\alpha[\smb]$, where for a general function $s$ we have
\begin{equation}
 \alpha[s]=\partial_u s\,\dd u-\partial_v s\,\dd v
          =\partial_x s\,\dd t+\partial_t s\,\dd x,\qquad
 \dd\alpha[s]=-2\partial_u\partial_v s\,\dd u\wedge\dd v .
 \label{mt:alpha}
\end{equation}
In the orthonormal coframe $e^0=e^{-s}\dd t$, $e^1=e^{-s}\dd x$, the torsion-free connection satisfies $\omega^0{}_1=\omega^1{}_0=-\alpha[s]$, as follows from $\dd e^a+\omega^a{}_b\wedge e^b=0$. The metric deduced from the phase of the wavefunction is therefore precisely the metric whose integrated curvature we measured in eq.~\eqref{mt:K}. In particular, $\oint_{\partial\diamond}\alpha[\smb]=\K[\smb]/2$ for the contour traversed first along increasing $u$ and then along increasing $v$. The local condition on the mass makes this integral vanish on every contractible plaquette.

Even when the metric is locally flat and periodic in $x$, the function $Y$ need not be periodic. Denote the period of the one-form by $\Pa[s]=\oint_{+x}\alpha[s]$. Under the translation $x\to x+L$ at fixed $t$ we have $Y\mapsto Y+\Pa[\smb]$. By~\eqref{mt:p} and~\eqref{mt:alpha},
\begin{equation}
 \pv=-\Pa[\smb],\qquad
       \text{spacing on each lattice}=|\Pa[\smb]| \quad(\pv\ne0).
 \label{mt:period}
\end{equation}
Under this translation the null differentials transform as $(\dd U,\dd V)\mapsto(e^{-\Pa[\smb]}\dd U,e^{\Pa[\smb]}\dd V)$. This is a boost. To compare a parallel-transported tangent vector at the end of the path with its initial value in the same tangent space we apply the inverse boost. The sign in~\eqref{mt:period} refers to the action on the spinor under the positive spatial translation in~\eqref{mt:shift}.
For example, take $\mb=m_*e^{\kappa t+a(u)+b(v)}$ with $a,b$ smooth functions of period $L$. Both waves enter the one-particle spinor. Their contributions to~\eqref{mt:p} are endpoint differences and vanish separately. Thus $\pv=\kappa L$ for the entire family, including $\kappa=0$ where the mass can still vary in both space and time.

The same function $\smb$ entered the changes along the four edges and the boost under $x\to x+L$. The Dirac equations fixed its normalization. We shall first compare $\smb$ with the scale displacement in eq.~\eqref{eq:introflow} using the beta function of the dimensionless bare mass. We shall then compare the two paths across the plaquette for a curved reference metric. Parallel transport of a timelike vector around the plaquette can now change its rapidity even before we rescale the metric. We must therefore determine the additional change due to the Weyl rescaling.

\section{Local changes of scale and spacetime geometry}\label{sec:rg}

\subsection{The scaling dimension of the mass perturbation}

At zero mass the Thirring interaction is marginal. We choose a point on this fixed line and denote the scaling dimension of the mass operator by $\Delta_{\rm m}<2$. Under a rescaling of lengths by a factor $l$, the integration measure in the perturbation scales as $l^2$ and the operator as $l^{-\Delta_{\rm m}}$. The coupling therefore has RG eigenvalue $y_m=2-\Delta_{\rm m}$. In the bosonized description with kinetic term $\tfrac12(\partial\varphi)^2$, the operator is proportional to $\cos(\beta_{\rm SG}\varphi)$ and $\Delta_{\rm m}=\beta_{\rm SG}^2/(4\pi)$~\cite{Coleman}. We keep $y_m$ explicit since the relation of the boson radius to the four-fermion coupling depends on the current prescription.

Let $\Lambda$ be the ultraviolet cutoff and write $\lambda_{\rm B}=\mb/\Lambda$. Let us now increase the cutoff keeping the physical parameters of the static theory fixed. The resulting flow of $\lambda_{\rm B}$ has the opposite sign to the flow with increasing length. To linear order about the fixed line we obtain
\begin{equation}
 \frac{\dd\lambda_{\rm B}}{\dd\log\Lambda}=-y_m\lambda_{\rm B},
 \qquad
 \frac{\dd\mb}{\dd\log\Lambda}=(1-y_m)\mb .
 \label{eq:statMTbeta}
\end{equation}
For a free fermion $y_m=1$ and the dimensionful bare mass is independent of the cutoff. The displacement in eq.~\eqref{eq:introflow} is obtained from the first equation, which still has a nonzero right hand side for $\lambda_{\rm B}\ne0$.
Let us measure the change of $\lambda_{\rm B}$ from a fixed dimensionless reference value $\lambda_{\rm B,*}$. By the first equation in~\eqref{eq:statMTbeta}, the derivative of $-\log(\lambda_{\rm B}/\lambda_{\rm B,*})$ with respect to $\log\Lambda$ is $y_m$. In the spacetime-dependent problem we keep $\Lambda$ common to all events and take $\lambda_{\rm B,*}=m_*/\Lambda$. Working to scaling accuracy at fixed marginal coupling, we then obtain
\begin{equation}
 \sigma(t,x)=\int_{m_*/\Lambda}^{\mb(t,x)/\Lambda}
                      \frac{\dd\lambda'}{-y_m\lambda'}
             =-\frac{1}{y_m}\log\frac{\mb(t,x)}{m_*}=\frac{\smb(t,x)}{y_m}.
 \label{eq:massdisplacement}
\end{equation}
The factor $y_m$ enters only in converting the variable fixed by the spinor to RG units.

The metric in the spinor problem is $e^{-2\smb}\eta$. To the accuracy of eq.~\eqref{eq:massdisplacement} we can write it as $e^{-2y_m\sigma}\eta$ and compare it with the metric $e^{-2\sigma}\eta$ associated with RG time. Since $y_m$ is fixed, the two metrics are flat for precisely the same mass profiles. Their scalar curvatures need not be proportional. It is the curvature \emph{density} that is linear in the exponent. In particular,
\begin{equation}
 \K[\smb]=y_m\K[\sigma],\qquad
 \Pa[\smb]=y_m\Pa[\sigma],\qquad
 \pv=-y_m\Pa[\sigma].
 \label{eq:mtconvert}
\end{equation}
For the time-dependent mass $m_*e^{\kappa t}$ one obtains $\sigma=-\kappa t/y_m$ and $\pv=\kappa L$. The scaling dimension drops out of the answer expressed in terms of the bare drive rate.

At a fixed cutoff we can use the linearized flow for this comparison only as long as both $m_*/\Lambda\ll1$ and $\mb(t,x)/\Lambda\ll1$. For a general spatially periodic mass, advancing the time by $L$ at fixed $x$ increases \emph{both} light-cone coordinates by $L$. By eq.~\eqref{mt:mult} each of the factors $A$ and $B$ is multiplied by $e^{\pv/2}$. Hence
\[
 \mb(t+nL,x)=e^{n\pv}\mb(t,x),\qquad n\in\mathbb Z .
\]
For $\pv\ne0$ the mass eventually leaves the scaling regime in one direction of time. The spinor solution and the rapidity shift of section~\ref{sec:mt} were obtained directly from the bare equations and remain valid beyond this regime.

\subsection{The flow of the bare couplings}

Consider a static theory specified in a given regularization by dimensionless couplings $b^a$. We include the appropriate power of the cutoff in defining each dimensionless relevant coupling, as in eq.~\eqref{eq:statMTbeta}. Varying $\Lambda$ while keeping the physical parameters of the theory fixed, we define the bare beta functions and the corresponding RG flow by
\begin{equation}
 \bbeta^a(b)=\frac{\dd b^a}{\dd\log\Lambda},
 \qquad \frac{\dd}{\dd s}\Phi^{\rm B}_s(b)
        =\bbeta(\Phi^{\rm B}_s(b)),\qquad \Phi^{\rm B}_0(b)=b .
 \label{eq:bareflow}
\end{equation}
We work on a patch where this flow is defined and use the beta functions to the accuracy for which the static theory determines them. In a theory with a single running coupling we can measure the displacement by integrating $\dd b/\bbeta(b)$. For a set of couplings we must first check that the same displacement takes all the reference strengths to their prescribed values.

At a common cutoff throughout spacetime, let $b=b(t,x)$. Given a scale profile $\sigma$, define
\begin{equation}
 \bd b^a=\dd b^a-\bbeta^a(b)\,\dd\sigma .
 \label{eq:covsource}
\end{equation}
Both terms are ordinary one-forms in spacetime. To interpret their difference, run the couplings at every point back by $\sigma(t,x)$. Differentiating the resulting reference strengths gives
\begin{equation}
 b_0(t,x)=\Phi^{\rm B}_{-\sigma(t,x)}(b(t,x)),\qquad
 \dd b_0^a=\frac{\partial(\Phi^{\rm B}_{-\sigma})^a}{\partial b^c}
             \bd b^c .
 \label{eq:backflow}
\end{equation}
In deriving this equation we used the fact that the differential of a flow maps its generator at the initial point to its generator at the final point. Thus $\bd b=0$ is equivalent locally to $b=\Phi^{\rm B}_{\sigma}(b_*)$ with $b_*$ constant. If $I$ is an RG invariant, $\bbeta^a\partial_a I=0$, then $\dd I=\partial_a I\,\bd b^a$. A variation of $I$ survives every choice of the local scale. At a fixed point a constant set of couplings cannot determine the scale.

Let $\B$ denote the generator of the RG flow. On a regular patch choose a coordinate $S(b)$ along the flow and independent RG invariants $I^A(b)$ such that
\begin{equation}
 \B=\bbeta^a\partial_a,\qquad \B S=1,\qquad \B I^A=0 .
 \label{eq:generator}
\end{equation}
For example, one can assign the values of $I^A$ on a surface transverse to the flow and extend them along its integral curves. Taking $S=0$ on that surface fixes the origin on each trajectory. The equations $\bd b=0$ then become $\dd S=\dd\sigma$ and $\dd I^A=0$. Section~\ref{sec:coupled} will describe a situation in which the $I^A$ themselves vary over spacetime.

\subsection{Relation to the local renormalization group}\label{sec:localRG}

We next relate eq.~\eqref{eq:covsource} to the source derivative of Jack and Osborn~\cite{JackOsborn}. This step also specifies the assumptions under which the metric defined by the flow of the bare strengths is the Weyl-rescaled metric of the continuum functional. Let $g_{\rm R}^i$ be dimensionless renormalized sources at the subtraction scale $\mu$. Suppose first that the matching of the scalar sources is pointwise and locally invertible,
\begin{equation}
 b^a=\mathcal F^a(g_{\rm R},\ell_{\rm UV}),\qquad
 \ell_{\rm UV}=\log(\Lambda/\mu),\qquad
 \beta^i=\left.\frac{\dd g_{\rm R}^i}{\dd\log\mu}\right|_{\rm bare}.
\end{equation}
At fixed bare theory the total derivative of $\mathcal F$ with respect to $\log\mu$ is zero. At fixed $g_{\rm R},\mu$ its cutoff derivative gives $\bbeta$. Writing $\partial_i=\partial/\partial g_{\rm R}^i$, we obtain
\begin{equation}
 \partial_{\ell_{\rm UV}}\mathcal F^a=\beta^i\partial_i\mathcal F^a=\bbeta^a,
 \qquad
 \bd b^a=\partial_i\mathcal F^a\left(\dd g_{\rm R}^i-\beta^i\,\dd\sigma\right).
 \label{eq:sourcechange}
\end{equation}
The last equality is taken at a common $\Lambda,\mu$. In particular it is meaningful to impose the condition of a common local RG displacement directly on the bare strengths. A related cutoff derivative appears in the local Wilsonian formulation of ref.~\cite{Ellwanger}. Equation~\eqref{eq:sourcechange} uses only changes of source coordinates. It does not replace the subtractions required in a functional of local sources.

Let $W[\gamma,g_{\rm R}]$ denote the subtracted generating functional. In a closed scalar sector with no additional vector or redundant flow terms we use the convention
\begin{equation}
 \delta_\omega\gamma_{\mu\nu}=2\omega\gamma_{\mu\nu},\qquad
 \delta_\omega g_{\rm R}^i=\omega\beta^i,\qquad
 \delta_\omega W=\mathcal A_\omega[\gamma,g_{\rm R}] .
 \label{eq:weyl}
\end{equation}
The functional on the right is local and linear in $\omega$ and its derivatives. Let $g$ be a fixed background metric and let $\Phi$ be the flow of the renormalized sources. At a fixed smooth displacement $\sigma(t,x)$ consider
\begin{equation}
 \gamma_z=e^{2(z-1)\sigma}g,\qquad
 g_{{\rm R},z}=\Phi_{z\sigma}(g_{{\rm R},*}),\qquad 0\le z\le 1 .
 \label{eq:weylpath}
\end{equation}
At $z=0$ the sources take their reference values on the rescaled metric. At $z=1$ the metric is $g$ and the sources have moved along the RG flow. Differentiating $W[\gamma_z,g_{{\rm R},z}]$ with respect to $z$ gives precisely the variation~\eqref{eq:weyl} with $\omega=\sigma$. Hence
\begin{equation}
 W[g,\Phi_\sigma(g_{{\rm R},*})]-W[e^{-2\sigma}g,g_{{\rm R},*}]
       =\int_0^1\dd z\,\mathcal A_\sigma[\gamma_z,g_{{\rm R},z}] .
 \label{eq:finiteJO}
\end{equation}
This is the finite local RG identity in the form relevant here, cf.\ section 3 of ref.~\cite{JackOsborn}. We can set $g=\eta$ to recover the metric of eq.~\eqref{eq:intrometric}. The local term can survive even for a flat final metric. For relevant sources the Weyl generator includes their engineering dimensions and one must keep any further sources required by renormalization. The scaling relation~\eqref{eq:massdisplacement} is independent of a choice of local counterterms.

The bare scattering problem determines functions of the interaction strengths directly. To compare them with RG time we act on these functions with the generator of the static RG flow. Interpreting this comparison in $W$ requires in addition the source matching in eq.~\eqref{eq:sourcechange}. In particular, a small change in a weak coupling need not be small in its inverse, which enters a scattering argument below. We specify the needed accuracy in appendix~\ref{app:matching}. The construction of the bare wavefunction is independent of this continuum interpretation.

\subsection{Conformal transformations and the local renormalization group}\label{sec:conformalRG}

Let us work in the scalar sector of eq.~\eqref{eq:weyl} on a patch where the RG flow is defined. Consider first a theory with constant renormalized interaction strengths $g_{\rm R,*}$ in Minkowski spacetime. Let $\widetilde u=\tau+X$ and $\widetilde v=\tau-X$ be the two light-cone coordinates. Make the change of coordinates
\begin{equation}
 h:\quad \widetilde u=U(u),\qquad \widetilde v=V(v),\qquad
 u=t+x,\qquad v=t-x ,
 \label{eq:rgNullMap}
\end{equation}
where $U',V'>0$. The sources are scalars and hence remain constant. The line element becomes
\begin{equation}
 -\dd\widetilde u\,\dd\widetilde v
 =-U'(u)V'(v)\,\dd u\,\dd v
 =-e^{2\omega(u,v)}\dd u\,\dd v,\qquad
 \omega=\tfrac12\log U'+\tfrac12\log V' .
 \label{eq:rgJacobian}
\end{equation}
Let us now express the generating functional in terms of the Minkowski metric $-\dd u\,\dd v$. To do so we must change the metric by the factor $e^{-2\omega}$. It follows from eq.~\eqref{eq:weyl} that the displacement of the sources along the static flow is $-\omega$. In fact, setting $g=\eta$ and $\sigma=-\omega$ in eq.~\eqref{eq:finiteJO} relates $W[e^{2\omega}\eta,g_{\rm R,*}]$ to $W[\eta,\Phi_{-\omega}(g_{\rm R,*})]$, including the local term on the right hand side of that equation.

On a regular part of the trajectory through $g_{\rm R,*}$, the change of scale needed to reach the new strengths is
\begin{equation}
 \sigma(u,v)=-\tfrac12\log U'(u)-\tfrac12\log V'(v).
 \label{eq:rgConstant}
\end{equation}
It satisfies $\partial_u\partial_v\sigma=0$. Conversely, given $\sigma=F(u)+G(v)$, choose
\begin{equation}
 U'(u)=e^{-2F(u)},\qquad V'(v)=e^{-2G(v)} .
 \label{eq:rgConverse}
\end{equation}
For a given choice of $F$ and $G$, integration gives, up to translations, the flat coordinates of $e^{-2\sigma}\eta$ introduced in section~\ref{sec:introPeriodic}. Adding a constant to $F$ and subtracting it from $G$ gives a Lorentz boost. Thus, of all the local changes of scale allowed by eq.~\eqref{eq:finiteJO}, precisely those satisfying eq.~\eqref{eq:introwave} can be produced locally from constant sources by the two operations above. At an RG fixed point the sources remain constant for every choice of $U,V$ and we cannot infer the change of scale from their values.

Let us now return to a regular part of a running trajectory and suppose that the resulting strengths depend only on time. We must have $\partial_x\sigma=F'(u)-G'(v)=0$. Since $u$ and $v$ vary independently, both derivatives are equal to the same constant, say $\nu/2$. Choosing the reference strengths at $t=0$ and fixing the freedom to make a boost, we obtain
\begin{equation}
 U'(u)=e^{-\nu u},\qquad V'(v)=e^{-\nu v},\qquad
 \sigma=\nu t,\qquad
 \frac{\dd g_{\rm R}^i}{\dd t}=\nu\beta^i(g_{\rm R}) .
 \label{eq:rgHomogeneous}
\end{equation}
With the matching of eq.~\eqref{eq:sourcechange} we recover eq.~\eqref{eq:timeflow} for the bare strengths at a common cutoff. For $\nu\ne0$ we may take $U=-e^{-\nu u}/\nu$ and $V=-e^{-\nu v}/\nu$. On increasing $x$ by $L$ at fixed $t$, $U$ and $V$ are multiplied by $e^{-\nu L}$ and $e^{\nu L}$, respectively. Thus the construction starting with constant sources is local. As in figure~\ref{fig:wedge}, the identification of the endpoints in the flat coordinates involves a boost.

Let us next start with interaction strengths which already depend on space and time. Write $g_{\rm R}(\widetilde u,\widetilde v)=\Phi_{\sigma(\widetilde u,\widetilde v)}(g_{\rm R,*})$ on the same trajectory. The change of coordinates replaces the arguments of the strengths by $U(u),V(v)$. Restoring the Minkowski metric gives a further displacement $-\omega$ along the trajectory. Since two successive displacements along the same flow add, we obtain
\begin{align}
 g_{{\rm R},h}(u,v)&=\Phi_{-\omega(u,v)}\big(g_{\rm R}(U(u),V(v))\big)
                    =\Phi_{\sigma_h(u,v)}(g_{\rm R,*}),\notag\\
 \sigma_h(u,v)&=\sigma(U(u),V(v))-\tfrac12\log[U'(u)V'(v)] .
 \label{eq:rgCombined}
\end{align}
The first term in $\sigma_h$ gives the original change of scale at the corresponding event. The second accounts for the change in the lengths of intervals at this event. We can check the sign directly by writing the line element associated with $\sigma$ in the new coordinates,
\[
 -e^{-2\sigma(U,V)}\,\dd U\,\dd V
 =-e^{-2\sigma(U,V)}U'V'\,\dd u\,\dd v
 =-e^{-2\sigma_h(u,v)}\,\dd u\,\dd v .
\]

To compare the contributions of the logarithm in eq.~\eqref{eq:rgCombined} along the two opposite edges of the plaquette in eq.~\eqref{eq:introedges}, put $U_i=U(u_i)$ and $V_j=V(v_j)$. On going from $u_1$ to $u_2$ at fixed $v_j$ we have
\begin{equation}
 \sigma_h(u_2,v_j)-\sigma_h(u_1,v_j)
 =\sigma(U_2,V_j)-\sigma(U_1,V_j)
 -\frac12\log\frac{U'(u_2)}{U'(u_1)} .
 \label{eq:rgEdge}
\end{equation}
The last term is independent of which of the two light rays $v_1,v_2$ we follow. Subtracting the result for $j=1$ from that for $j=2$, and denoting the plaquette with vertices $(U_i,V_j)$ by $\widetilde\diamond$, we find
\begin{equation}
 \D\sigma_h=\Delta_{\widetilde\diamond}\sigma,\qquad
 \partial_u\partial_v\sigma_h
 =U'(u)V'(v)\,(\partial_{\widetilde u}\partial_{\widetilde v}\sigma)(U(u),V(v)) .
 \label{eq:rgPlaquette}
\end{equation}
This holds for an arbitrary smooth trial $\sigma$. In particular, the two operations preserve the condition of vanishing integrated curvature on every plaquette. The cancellation in eq.~\eqref{eq:rgPlaquette} concerns the change of scale. The local term in the generating functional in eq.~\eqref{eq:finiteJO} can still be nonzero.

The argument in this subsection applies to the sources of a theory whether or not it is integrable. To see whether the same restriction follows from the solution of a model, we must determine which function of its strengths enters the plaquette and how this function changes along the static RG flow. For the massive Thirring model the first step gave $\smb$ and the second gave the factor $y_m$ in eq.~\eqref{eq:massdisplacement}.

\subsection{The connection and its curvature}

The one-form $\alpha$ in eq.~\eqref{mt:alpha} was obtained by taking the logarithmic derivative of the ratio of the two spinor components. We can now identify it without using a spinor. Introduce an orthonormal coframe $e^0=e^{-\sigma}\dd t$, $e^1=e^{-\sigma}\dd x$ for the metric~\eqref{eq:intrometric}. The torsion-free connection satisfies
\begin{equation}
 \dd e^0+\omega^0{}_1\wedge e^1=0,\qquad
 \dd e^1+\omega^1{}_0\wedge e^0=0,\qquad
 \omega^0{}_1=\omega^1{}_0 .
\end{equation}
Substitution gives
\begin{equation}
 \omega^0{}_1=-\sigma_x\dd t-\sigma_t\dd x=-\alpha[\sigma],
 \qquad
 \dd\omega^0{}_1=\tfrac12\widehat R\,e^0\wedge e^1 .
 \label{eq:connection}
\end{equation}
The sign of the connection here refers to the coframe. A parallel vector with components proportional to $(\cosh Y,\sinh Y)$ satisfies $\dd Y=\alpha[\sigma]$ along its path. In this sense the variable $Y$ that entered the spinor construction is a local boost parameter, in the normalization $\smb$. For the orientation $\dd u\wedge\dd v$ of the rectangle in eq.~\eqref{eq:introdiamond}, $\dd t\wedge\dd x=-\tfrac12\dd u\wedge\dd v$. Thus
\begin{equation}
 \oint_{\partial\diamond}\alpha[\sigma]=\tfrac12\K[\sigma],\qquad
 \Pa[\sigma]=\oint_{+x}\alpha[\sigma]=\int_0^L\partial_t\sigma\,\dd x .
 \label{eq:twoloops}
\end{equation}
The first path can be shrunk to a point. The second goes once around the system at fixed $t$. Thus even for a closed one-form the second integral can be nonzero. These two integrals will occur again in the classical and quantum constructions.

\subsection{Spectral transport for an arbitrary reference metric}\label{sec:relative}

In obtaining eq.~\eqref{eq:twoloops} we used a constant frame in the reference spacetime. Consider now a pair of light rays through each point of a region in which the velocities of propagation depend on position and time. Following each family of rays defines a local null coordinate, constant on the rays of that family. In these coordinates a smooth Lorentzian reference metric $g$ and its Weyl rescaling $\widehat g=e^{-2s}g$ have the form
\begin{equation}
 \dd\ell_g^2=-e^{2\phi}\dd u\,\dd v,\qquad
 \dd\ell_{\widehat g}^2=-e^{2(\phi-s)}\dd u\,\dd v .
 \label{eq:nullpair}
\end{equation}
We use $s$ for the moment since the spinor calculation has already given us an example in which the exponent differs from $\sigma$ by a multiplicative constant. We take $\dd u\wedge\dd v$ positive and label the rays as in figure~\ref{fig:mtplaq}. Both metrics give the same four vertices and the same curves joining them.

At the lower vertex consider a vector of unit timelike norm in each metric, with the same components in the respective orthonormal frames. Transport each vector along the same path. To compare the answers at the endpoint we choose the coframes
\begin{equation}
 e^0=\frac{e^\phi}{2}(\dd u+\dd v),\qquad
 e^1=\frac{e^\phi}{2}(\dd u-\dd v),\qquad
 \widehat e^a=e^{-s}e^a .
 \label{eq:matchedframes}
\end{equation}
With $\omega=\omega^0{}_1$ the curvature convention in eq.~\eqref{eq:connection} gives $\dd\omega=R[g]\,e^0\wedge e^1/2=-R[g]\,\dd V_g/2$, since $\dd V_g=e^{2\phi}\dd u\wedge\dd v/2$. The torsion equations give
\begin{align}
 \omega&=\partial_u\phi\,\dd u-\partial_v\phi\,\dd v,\notag\\
 \widehat\omega&=\partial_u(\phi-s)\,\dd u-\partial_v(\phi-s)\,\dd v .
 \label{eq:twoconnections}
\end{align}
If the components of the first vector are $(\cosh\zeta,\sinh\zeta)$, parallel transport gives $\dd\zeta=-\omega$ along the path. Similarly $\dd\widehat\zeta=-\widehat\omega$. Thus the change of the relative rapidity $Y=\widehat\zeta-\zeta$ is
\begin{equation}
 \left.\dd Y\right|_{\rm path}=\alpha_g[s]\equiv\omega-\widehat\omega
       =\partial_u s\,\dd u-\partial_v s\,\dd v .
 \label{eq:relativeConnection}
\end{equation}
A common local boost of the two frames drops out of this difference. We have assigned a value of $Y$ at the end of a specified path. Whether this value can be assigned to the endpoint independently of the path is the consistency condition we wish to study.

\begin{figure}[tb]
\centering
\begin{tikzpicture}[>=Stealth,font=\small,line cap=round]
\foreach \dx/\field/\flux/\metric/\letter in {0/{\phi}/{2\D\phi}/{g}/a,7.1/{\widehat\phi}/{2\D\widehat\phi}/{\widehat g}/b}{
\begin{scope}[shift={(\dx,0)}]
 \coordinate (a) at (0,0);
 \coordinate (b) at (1.78,1.78);
 \coordinate (c) at (0,3.56);
 \coordinate (d) at (-1.78,1.78);
 \draw[blue line,directed] (a)--(b) node[midway,sloped,below=3pt] {$-\dd\field$};
 \draw[blue line,directed] (b)--(c) node[midway,sloped,above=3pt] {$+\dd\field$};
 \draw[red line,directed] (a)--(d) node[midway,sloped,below=3pt] {$+\dd\field$};
 \draw[red line,directed] (d)--(c) node[midway,sloped,above=3pt] {$-\dd\field$};
 \foreach \pt in {a,b,c,d} \node[event] at (\pt) {};
 \node[below=2pt] at (a) {$11$};
 \node[above=2pt] at (c) {$22$};
 \node[right=3pt] at (b) {$21$};
 \node[left=3pt] at (d) {$12$};
 \node at (0,1.78) {$\displaystyle\flux$};
 \node[panel] at (0,-.94) {(\letter) \enspace $\metric$};
\end{scope}}
\draw[->] (2.85,1.78)--(4.25,1.78) node[midway,above=3pt] {$e^{-2s}$};
\end{tikzpicture}
\caption{Parallel transport along the same light rays for the metrics in eq.~\eqref{eq:nullpair}. We write $\widehat\phi=\phi-s$. Each edge gives the change in rapidity. The value at the centre is the rapidity obtained along the blue path through $21$ minus that along the red path through $12$. Subtracting (a) from (b) gives $-2\D s$, even when neither boost vanishes.}
\label{fig:relative}
\end{figure}
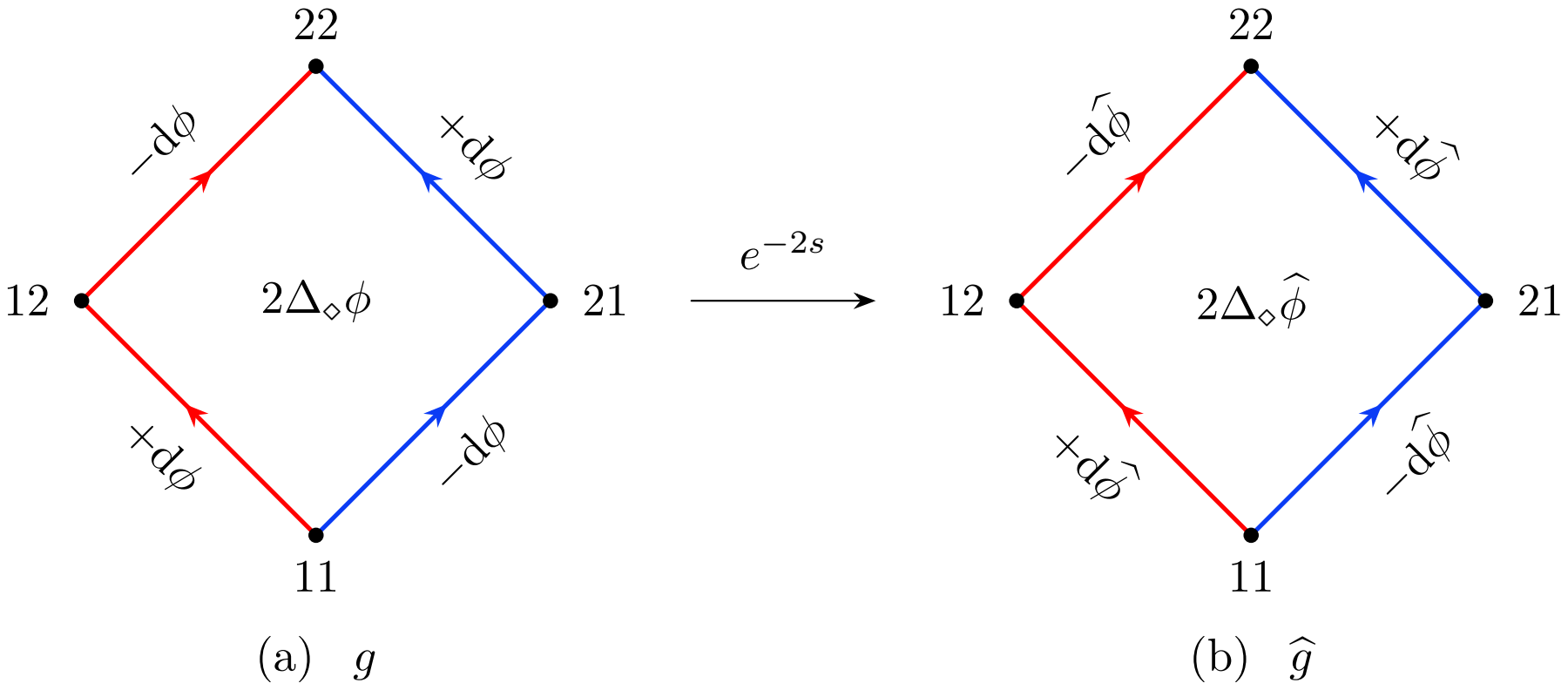

Along the first edge of the path through $21$ in figure~\ref{fig:relative} the relative rapidity changes by $s_{21}-s_{11}$. Along the next edge it changes by $-(s_{22}-s_{21})$. Subtracting the result on the path through $12$ gives $-2\D s$. We can evaluate the same difference directly from the curvatures. Equation~\eqref{eq:introRicci} with $\sigma=-\phi$ gives $R[g]=8e^{-2\phi}\partial_u\partial_v\phi$, so that
\begin{equation}
 \int_\diamond R[g]\,\dd V_g=4\D\phi,\qquad
 \int_\diamond R[\widehat g]\,\dd V_{\widehat g}=4\D(\phi-s).
\end{equation}
We shall denote the second integral minus the first by $\K[g;s]$. Thus on a finite plaquette
\begin{equation}
 Y_{u\to v}-Y_{v\to u}
 =\oint_{\partial\diamond}\alpha_g[s]=-2\D s
 =\frac12\K[g;s].
 \label{eq:relativePlaquette}
\end{equation}
In particular $\K[\eta;s]=\K[s]$ in our earlier notation. Differentiating eq.~\eqref{eq:relativeConnection} gives the local identity
\begin{equation}
 \dd\alpha_g[s]=\frac12\big(R[\widehat g]\,\dd V_{\widehat g}-R[g]\,\dd V_g\big)
             =(\Box_gs)\,\dd V_g,\qquad
 \Box_gs=-4e^{-2\phi}\partial_u\partial_v s .
 \label{eq:relativeLocal}
\end{equation}
Agreement on every sufficiently small plaquette is consequently equivalent to
\begin{equation}
 \sqrt{|\widehat g|}\,R[\widehat g]=\sqrt{|g|}\,R[g]
 \quad\Longleftrightarrow\quad\Box_gs=0.
 \label{eq:relativeDensity}
\end{equation}
We use $|g|=|\det g_{\mu\nu}|$ in the same coordinate system on both sides. When the condition holds, $R[\widehat g]=e^{2s}R[g]$. Thus it is only for a flat reference metric that we obtain Ricci flatness of $\widehat g$. In the null coordinates of $g$ the local solution is $s=F(u)+G(v)$, $Y=w+F(u)-G(v)$. The integration constant $w$ is fixed by the initial relative rapidity. For the two vectors chosen above, $Y(u_1,v_1)=0$ and hence $w=G(v_1)-F(u_1)$. If the light rays depend on the interaction, expressing these equations in the original laboratory variables still requires determining the null coordinates.

There is a useful freedom in the choice of the two metrics. Multiplying both by $e^{2\chi}$ adds the same $4\D\chi$ to each curvature integral. It follows that
\begin{equation}
 \alpha_{e^{2\chi}g}[s]=\alpha_g[s],\qquad
 \K[e^{2\chi}g;s]=\K[g;s],\qquad
 \Pa_{e^{2\chi}g}[s]=\Pa_g[s],\quad
 \Pa_g[s]\equiv\oint_{+x}\alpha_g[s].
 \label{eq:commonWeyl}
\end{equation}
In the last equality the path goes once around the system in the direction of increasing $x$. When $\dd\alpha_g[s]=0$, the period is the same on any two homologous spatial curves by Stokes' theorem. We shall use this freedom to compare the integrals over the boundary of the plaquette and over one spatial period in two Hamiltonian formulations of the classical WZW currents.

\subsection{Identification with the renormalization group}\label{sec:affine}

The geometric calculation applies to any scalar $s$. Its physical content in the models studied here comes from deriving eq.~\eqref{eq:relativeConnection} for a specific function of the interaction strengths. For example, the transport of the spinor ratio gave $s=\smb$ before we used any information about the static theory. To express such a result in RG units let us first work on a single running trajectory. If $\B s=c$ is a nonzero constant there, then
\begin{equation}
 s-s_*=c\sigma,\qquad
 \K[g;s]=c\,\K[g;\sigma],\qquad \Pa_g[s]=c\,\Pa_g[\sigma].
 \label{eq:affineConversion}
\end{equation}
The additive constant drops out. With $c=y_m$ this gives eq.~\eqref{eq:mtconvert}.

If the interaction strengths lie on the same RG trajectory throughout spacetime, does the corresponding change of scale necessarily satisfy the plaquette condition? Let us first take $g=\eta$ and put $b=\Phi^{\rm B}_\sigma(b_*)$. Even if the strengths lie on the same trajectory at every event, the metric $e^{-2\sigma}\eta$ can be curved. For example, take $\sigma=uv/\ell_0^2$ on a small patch. We have $\bd b=0$ while $\widehat R=-8e^{2\sigma}/\ell_0^2$. Such a change of scale is allowed by the local RG. It cannot be obtained from constant sources by the construction of section~\ref{sec:conformalRG}.

Consider now all the changes of scale that \emph{can} be obtained by this construction. By eqs.~\eqref{eq:rgConstant} and~\eqref{eq:rgConverse} we can choose $F(u)$ and $G(v)$ independently. Using the matching of eq.~\eqref{eq:sourcechange}, we have $b=\Phi^{\rm B}_{F(u)+G(v)}(b_*)$. We can now determine how the function $s(b)$ obtained from the solution must vary along the RG trajectory if $\D s=0$ for every such choice. Along the two light rays we have
\[
 \partial_u s=F'(u)\,\B s,\qquad \partial_v s=G'(v)\,\B s .
\]
For a fixed interval in $u$ the change in $\sigma$ is independent of $v$. The change in $s$ can nevertheless depend on $v$, since changing $v$ moves the initial strength to a different point on the trajectory. Indeed,
\begin{equation}
 \partial_u\partial_v s=F'(u)G'(v)\,\B^2 s .
 \label{eq:affinetest}
\end{equation}
At a given event we may keep $F+G$ fixed and choose both derivatives to be nonzero. Hence the plaquette condition for the full family requires $\B^2s=0$ along the trajectory. It follows that $\B s=c$, with $c$ constant on this trajectory. Conversely, for $c\ne0$ eq.~\eqref{eq:affineConversion} gives $\D s=0$ if and only if $\D\sigma=0$. If $c=0$ the variable $s$ is insensitive to the running of the strengths. Also, had we considered a wave travelling along only one light ray, eq.~\eqref{eq:affinetest} would have vanished for any function $s(b)$.

Thus the requirement that the two constructions give the same restriction on the strengths fixes the dependence of $s$ on RG time up to a slope and an additive constant. Whether the function obtained from a given Hamiltonian has this property is a question we can answer independently. We shall first determine $s$ from the Lax equations and then from the scattering of the bare particles. In each case we shall calculate $\B s$ using the beta functions of the static theory.

\section{Classical current algebra, spacetime geometry and spectral transport}\label{sec:pcm}

In the massive Thirring model we followed the ratio of the two components of a Dirac spinor along the two paths joining opposite vertices of a light-cone plaquette. Requiring that we obtain the same ratio along either path restricted the spacetime dependence of the bare mass. In the classical models considered below, the spectral argument of the Lax connection plays the role of the spinor ratio. Starting with the equal-time current algebra and the Hamiltonian, we shall derive the equations governing its variation along each light ray. We begin with the principal chiral model, where the coupling can vary without changing the velocities of propagation. We shall then consider two interacting WZW currents for which the light rays themselves have to be determined. In both cases we keep the interaction strength arbitrary while comparing the paths across the plaquette.

\subsection{The principal chiral model}

Let $Q(t,x)$ take values in a compact simple Lie group and put $J_i=Q^{-1}\partial_iQ$. We choose an invariant positive inner product and absorb its overall normalization into the coupling $h(t,x)>0$. The action is
\begin{equation}
 S=\frac12\int\dd t\,\dd x\, h(t,x)
       \left[\langle J_t,J_t\rangle-\langle J_x,J_x\rangle\right].
 \label{eq:pcmact}
\end{equation}
The momentum conjugate to a variation $\delta Q=Q\epsilon$ is $X=hJ_t$. Writing $j=J_x$, we obtain the Hamiltonian
\begin{equation}
 H=\frac12\int\dd x\left(\frac{\langle X,X\rangle}{h}
                             +h\langle j,j\rangle\right).
 \label{eq:pcmH}
\end{equation}
The usefulness of $X$ becomes clear when we consider the current algebra. For a test function $\epsilon$ write $B[\epsilon]=\int\dd x\,\langle B,\epsilon\rangle$. The momentum generates right multiplication, $\{Q,X[\epsilon]\}=Q\epsilon$. The equal-time brackets are~\cite{HLT}
\begin{align}
 \{X,X[\epsilon]\}&=[X,\epsilon],\qquad \{j,j[\epsilon]\}=0,\notag\\
 \{j,X[\epsilon]\}&=\{X,j[\epsilon]\}=\partial_x\epsilon+[j,\epsilon].
 \label{eq:pcmPB}
\end{align}
Indeed, varying $Q^{-1}\partial_xQ$ gives the first mixed bracket. Smearing this result and integrating by parts gives the second. The brackets are independent of $h$. The derivative of the test function acts on the full variational derivative of the Hamiltonian, which is $X/h$ or $hj$. Hamilton's equations therefore give
\begin{equation}
 \partial_t j=\partial_x(X/h)+[j,X/h],\qquad
 \partial_t X=\partial_x(hj).
 \label{eq:pcmcurr}
\end{equation}
The second equation contains the term $(\partial_x h)j$ even at a fixed instant of time. In terms of $J_u=(X/h+j)/2$ and $J_v=(X/h-j)/2$, the equations for $X$ and $j$ become, respectively,
\begin{align}
 \partial_u(hJ_v)+\partial_v(hJ_u)&=0,\label{eq:pcmE}\\
 \partial_uJ_v-\partial_vJ_u+[J_u,J_v]&=0.\label{eq:pcmMC}
\end{align}
The first is the equation of motion for $Q$ and the second is the Maurer-Cartan identity.

We now require the auxiliary equations $(\partial_\mu+\mathcal L_\mu)\Phi=0$, $\mu=t,x$, to be compatible for arbitrary solutions of~\eqref{eq:pcmcurr}. As in the current algebra construction of ref.~\cite{PWZW}, we take a connection linear in the currents,
\begin{equation}
 \mathcal L_x=a j+b X,\qquad \mathcal L_t=\widetilde a j+\widetilde b X .
 \label{eq:pcmlinear}
\end{equation}
The four scalar coefficients can depend on $t,x$ and on a constant spectral parameter $w$. They are independent of the dynamical fields. We seek a nontrivial family of connections within this ansatz.
In $\mathcal F_{tx}=\partial_t\mathcal L_x-\partial_x\mathcal L_t+[\mathcal L_t,\mathcal L_x]$ the coefficients of $\partial_x j$ and $\partial_x X$ fix $\widetilde a=hb$ and $\widetilde b=a/h$. The terms with explicit derivatives of $h$ then cancel. For example, $b\,\partial_x(hj)-\partial_x(hbj)=-h(\partial_x b)j$. The remaining coefficients of $j$, $X$ and $[j,X]$ give
\begin{equation}
 \partial_t a=h\,\partial_x b,\qquad h\,\partial_t b=\partial_x a,\qquad
 a^2-a=h^2 b^2 .
 \label{eq:pcmcoeff}
\end{equation}

The same comparison will be useful for the other classical models. Collect the currents into a column $\mathsf J$ and write their equations as $\partial_t\mathsf J=\partial_x(M\mathsf J)+\mathcal N$, where $M$ depends only on the external strengths and $\mathcal N$ is quadratic in the currents and contains their commutators. For $\mathcal L_x=\ell\mathsf J$ and $\mathcal L_t=m\mathsf J$ the same comparison gives the following equations for the rows $\ell,m$ of scalar coefficients,
\begin{equation}
 m=\ell M,\qquad \partial_t\ell=(\partial_x\ell)M,\qquad
 \ell\mathcal N+[m\mathsf J,\ell\mathsf J]=0 .
 \label{eq:currentrows}
\end{equation}
The first relation cancels the terms containing $\partial_x M$ together with those containing $\partial_x\mathsf J$. In the present case $\mathsf J=(j,X)^{\mathsf T}$ and $\ell M=(hb,a/h)$.

To solve~\eqref{eq:pcmcoeff}, notice that its last equation can be written as $(2a-1+2hb)(2a-1-2hb)=1$. Denoting the first factor by $z=z(u,v;w)$, we obtain
\[
 a=\tfrac14(2+z+z^{-1}),\qquad hb=\tfrac14(z-z^{-1}).
\]
Taking the half-sum and half-difference of $\mathcal L_t$ and $\mathcal L_x$ now gives
\begin{equation}
 \mathcal L_u=\tfrac12(1+z)J_u,\qquad
 \mathcal L_v=\tfrac12(1+z^{-1})J_v .
 \label{eq:pcmL}
\end{equation}
The two differential equations in~\eqref{eq:pcmcoeff} imply $\partial_v(a+hb)=b\,\partial_v h$ and $\partial_u(a-hb)=-b\,\partial_u h$. Hence
\begin{equation}
 \partial_u z=-\frac{z(1-z^2)}{2}\,\frac{\partial_u h}{h},
 \qquad
 \partial_v z=-\frac{1-z^2}{2z}\,\frac{\partial_v h}{h}.
 \label{eq:pcmpair}
\end{equation}
We have recovered the generalized Lax connection and the equations for its spectral argument obtained by Hoare, Levine and Tseytlin~\cite{HLT}. The factorization in~\eqref{eq:pcmcoeff} explains the reciprocal dependence of the two components on $z$.
Conversely, if $z$ satisfies~\eqref{eq:pcmpair}, the Maurer-Cartan identity~\eqref{eq:pcmMC} alone gives
\begin{equation}
 \mathcal F_{uv}=\frac{1-z^2}{4zh}\left[\partial_u(hJ_v)+\partial_v(hJ_u)\right].
 \label{eq:pcmcurv}
\end{equation}
On a regular patch with $z\ne0,\pm1,\infty$, flatness is thus equivalent to~\eqref{eq:pcmE}. It remains to determine when the two equations for $z$ admit a common solution.

\subsection{The two paths on a light-cone plaquette}\label{sec:pcmpaths}

Let us integrate the two equations in~\eqref{eq:pcmpair} separately. At fixed $v$ the first equation implies that $hz^2/(1-z^2)$ is constant. At fixed $u$ the second equation implies that $h/(1-z^2)$ is constant. Subtracting the first quantity from the second we obtain $h$. To obtain the analogue of the rapidity shift of the Dirac spinor, let us now follow the sum of these two quantities along the two light rays. At fixed $v$ only the second term varies, so that the sum changes by the same amount as $h$. At fixed $u$ only the first term varies and the change in the sum is opposite to that in $h$.

To express these changes in RG units we recall that the static one-loop beta function of $h$ is a constant, which we denote by $c$ in the normalization of eq.~\eqref{eq:pcmact}~\cite{HLT}. Thus the one-loop RG time is $h/c$ up to an additive constant. Choosing $\sigma=h/c$ and dividing the sum by $c$, we obtain the spectral coordinate
\begin{equation}
 Y=\frac{h}{c}\,\frac{1+z^2}{1-z^2}.
 \label{eq:pcmY}
\end{equation}
In terms of $Y$ and $\sigma$ the two transport equations become
\begin{equation}
 \partial_uY=\partial_u\sigma,\qquad
 \partial_vY=-\partial_v\sigma .
 \label{eq:pcmalpha}
\end{equation}
These are precisely the components of $\dd Y=\alpha[\sigma]$ in eq.~\eqref{mt:alpha}. At this stage each equation prescribes transport along its own direction.

Let the initial value at $(u_1,v_1)$ be $Y_0$. Transport first along $u$ from $u_1$ to $u_2$ at fixed $v_1$, and then along $v$ from $v_1$ to $v_2$ at fixed $u_2$. Interchanging the order gives the second path, just as in figure~\ref{fig:mtplaq}. Integrating eq.~\eqref{eq:pcmalpha} separately on the four sides yields
\begin{align}
 Y_{u\to v}&=Y_0+(\sigma_{21}-\sigma_{11})-(\sigma_{22}-\sigma_{21}),\notag\\
 Y_{v\to u}&=Y_0-(\sigma_{12}-\sigma_{11})+(\sigma_{22}-\sigma_{12}).
 \label{eq:pathanswers}
\end{align}
The initial value $Y_0$ cancels upon subtraction. We obtain
\begin{equation}
 Y_{u\to v}-Y_{v\to u}=-2\D\sigma=\tfrac12\K[\sigma].
 \label{eq:twoPaths}
\end{equation}
We thus recover eq.~\eqref{mt:K}, with the rapidity shift of the spinor replaced by the variable~\eqref{eq:pcmY} of the Lax connection. This equality holds on a finite rectangle as long as the two transports stay in the chosen patch. A vanishing integral on one rectangle could result from cancellation between regions of opposite curvature. Requiring that the spectral argument $z$ be well defined on every sufficiently small rectangle gives $h_{uv}=0$. Conversely, for $h/c=F(u)+G(v)$, direct integration gives
\begin{equation}
 Y=w+F(u)-G(v),\qquad
 z^2(u,v;w)=\frac{w-2G(v)}{w+2F(u)} .
 \label{eq:pcmsol}
\end{equation}
A continuous choice of square root recovers the family of generalized Lax connections in eq.~\eqref{eq:pcmL} and proves sufficiency locally. The freedom of adding a constant to $F$ and subtracting it from $G$ is absorbed in $w$.

Equation~\eqref{eq:twoPaths} explains the distinct roles of two flatness conditions. The scalar curvature tests whether a spectral argument $z$ satisfying eq.~\eqref{eq:pcmpair} can be assigned consistently in a given background. Once it has been assigned, the matrix curvature in eq.~\eqref{eq:pcmcurv} is the equation of motion for the group field. In particular, replacing $\eta$ by a conformally related worldsheet metric in a constant-coupling action would leave $\sqrt{-\gamma}\gamma^{ij}$ unchanged in two dimensions. The function $h$ in eq.~\eqref{eq:pcmact} is an actual coupling.

\subsection{The shift of the spectral parameter and the classical monodromy}

For a periodic interaction, $F(u+L)-F(u)=G(v)-G(v-L)=\Pa[\sigma]/2$. Substitution in eq.~\eqref{eq:pcmsol} gives
\begin{equation}
 z^2(u+L,v-L;w)=z^2(u,v;w+\Pa[\sigma]).
 \label{eq:pcmwind}
\end{equation}
On a common branch of the square root, increasing $x$ by $L$ at fixed $w$ gives the same spectral argument as replacing $w$ by $w+\Pa[\sigma]$ at fixed $x$. We take the currents $J_t$ and $J_x$ to be periodic in $x$ with period $L$. The monodromy matrix $T(w;t)$, obtained by transporting the auxiliary vector $\Phi(t,x;w)$ from $x=0$ to $x=L$, therefore satisfies
\begin{equation}
 \partial_tT(w;t)=T(w;t)\mathcal L_t(t,0;w)
             -\mathcal L_t(t,0;w+\Pa[\sigma])T(w;t).
 \label{eq:pcmmonod}
\end{equation}
This follows by transporting the auxiliary vector around an infinitesimal time interval at the two ends. For zero period it reduces to a commutator. For a general period the two ends carry different spectral arguments. Ordinary isospectral evolution at fixed $w$ does not follow from the flatness of the generalized Lax connection in this case~\cite{KSWY}.

\subsection{The classical current-current interaction}\label{sec:lambda}

In the principal chiral model it was the coupling $h$ itself that separated into a sum of two waves. We shall now determine the corresponding function of the interaction strength for the current-current perturbation of the $SU(2)$ WZW model at level $k$. Here the interaction also changes the propagation velocities. To locate the four vertices of the plaquette we must first determine the two light rays through each point.

\subsubsection{The current equations and the propagation metric}

In the time-dependent problem of ref.~\cite{PWZW} the classical current-current Hamiltonian and the isotropic $\lambda$-model Hamiltonian~\cite{Sfetsos,AH,HLT} are related by a redefinition of the coupling and a change of time. The factor relating the two Hamiltonians depends on the strength of the interaction. When the strength varies in space, this factor varies from one point to another at the same time. It is useful to keep it arbitrary at first.

As in ref.~\cite{PWZW}, we use the two commuting affine current algebras at fixed level $k$.
Let $t_a=-\ii\tau^a/2$ with $\tau^a$ the Pauli matrices, $R=J_R^a t_a$,
$L=J_L^a t_a$ and $\gamma=4\pi/k$. In the normalization of
ref.~\cite{PWZW}, eq.~(2.3), the brackets are
\begin{align}
 \{J_R^a(x),J_R^b(y)\}&=\epsilon^{abc}J_R^c(x)\delta(x-y)
                 -\gamma^{-1}\delta^{ab}\partial_x\delta(x-y),\notag\\
 \{J_L^a(x),J_L^b(y)\}&=\epsilon^{abc}J_L^c(x)\delta(x-y)
                 +\gamma^{-1}\delta^{ab}\partial_x\delta(x-y),\notag\\
 \{J_R^a(x),J_L^b(y)\}&=0 .
 \label{lam:PB}
\end{align}
We write the Hamiltonian in terms of two external coefficients. We denote the strength of the classical current-current interaction relative to the quadratic terms by $0<q(t,x)<1$, as in ref.~\cite{PWZW}, and the overall factor in the density by $n(t,x)>0$. Thus
\begin{equation}
 H[n,q]=\frac{\gamma}{2}\int\dd x\,n
 \left(\boldsymbol J_R^2+\boldsymbol J_L^2+
                         2q\,\boldsymbol J_R\cdot\boldsymbol J_L\right).
 \label{lam:H}
\end{equation}
The current-current Hamiltonian of ref.~\cite{PWZW} is $H[1,q]$. For the isotropic $\lambda$-model we have
\begin{equation}
 q=\frac{2\lambda}{1+\lambda^2},\qquad
 n=n_\lambda=\frac{1+\lambda^2}{1-\lambda^2},\qquad 0<\lambda<1 .
 \label{lam:map}
\end{equation}
In the latter case $t$ denotes the time of the $\lambda$-model. We write $\lambda$ for the coupling denoted by $\ell$ in ref.~\cite{PWZW}. Equations~\eqref{lam:H} and~\eqref{lam:map} follow from the reduced Hamiltonian of that reference, eq.~(2.41). In the gauged WZW action the deformation multiplies an algebraic term in the auxiliary fields. Their elimination in the Hamiltonian can therefore be performed at each point. Their conjugate momenta vanish and give no contribution to the reduced canonical one-form~\cite{HMS}. In particular, prescribing $\lambda(t,x)$ leaves the level and the brackets~\eqref{lam:PB} unchanged. We give a direct check against the auxiliary-field equations in appendix~\ref{app:classical}.

Consider the derivative of the delta function in the first bracket of~\eqref{lam:PB}. Its contribution to $\partial_t R$ is
\[
 -\int\dd y\,\partial_x\delta(x-y)\,
     n(t,y)\big[R(t,y)+q(t,y)L(t,y)\big]
 =-\partial_x\big[n(R+qL)\big].
\]
Thus the spatial derivatives of the prescribed strengths enter the equations with coefficients fixed by the central term. Including the Lie brackets, we obtain
\begin{align}
 R_t&=-\partial_x[n(R+qL)]-\gamma n q[R,L],\notag\\
 L_t&=\phantom{-}\partial_x[n(L+qR)]+\gamma n q[R,L].
 \label{lam:eom}
\end{align}
In particular, setting $n=1$ and $q_x=0$ recovers the time-dependent current equations of ref.~\cite{PWZW}.

Writing $\mathsf J=(R,L)^{\mathsf T}$, the matrix multiplying $\partial_x\mathsf J$ in eq.~\eqref{lam:eom} is $M=nM_0$. Introduce also the matrix $E$ of the signs of the central terms in eq.~\eqref{lam:PB}. We have
\begin{equation}
 M_0=\begin{pmatrix}-1&-q\\q&1\end{pmatrix},\qquad
 E=\begin{pmatrix}-1&0\\0&1\end{pmatrix},\qquad
 \rho=\sqrt{1-q^2}.
 \label{eq:WZWmatrices}
\end{equation}
Direct multiplication gives
\begin{equation}
 M_0^2=\rho^2\one,\qquad M_0^{\mathsf T}E=EM_0 .
 \label{eq:WZWidentities}
\end{equation}
The first identity gives the two propagation velocities $\pm N$, where $N=n\rho$. Hence a light ray through $(t,x)$ satisfies $\dd x=\pm N\,\dd t$. The rays determine a conformal class of metrics. Choosing $\dd x$ as the spatial line element on a surface of constant $t$, we obtain
\begin{equation}
 \dd\ell_N^2=-N^2\dd t^2+\dd x^2,\qquad R[g_N]=-\frac{2N_{xx}}{N}.
 \label{lam:metric}
\end{equation}
For $n=n_\lambda=1/\rho$ the velocities are $\pm1$. For $n=1$ they are $\pm\rho$ and the reference metric itself can have nonzero curvature. The second property in eq.~\eqref{eq:WZWidentities} will enter when we compare the Poisson brackets of the currents in the two descriptions.

\subsubsection{Construction of the generalized Lax connection}

Take $\mathcal L_x=aR+bL$ and $\mathcal L_t=cR+dL$, where $a,b,c,d$ depend on $t,x$ and $w$. The derivative terms in eq.~\eqref{lam:eom} have the form of eq.~\eqref{eq:currentrows} with $M=nM_0$.
Consequently
\begin{equation}
 c=n(-a+qb),\qquad d=n(b-qa).
 \label{lam:temp}
\end{equation}
For example, the coefficient of $R$ in the curvature is $a_t-a n_x+b(nq)_x-c_x$. Substituting for $c$ gives $a_t+n a_x-nq b_x$. The derivatives of the couplings in the current equations were essential for this cancellation. Similarly, the coefficient of $[R,L]$ is $\gamma n q(b-a)+cb-da$. Equating all three coefficients to zero yields
\begin{align}
 a_t&=n(-a_x+q b_x),\qquad b_t=n(b_x-q a_x),\label{lam:grad}\\
 0&=\gamma q(b-a)+q(a^2+b^2)-2ab .\label{lam:alg}
\end{align}
If $a=b$, the last equation gives the zero connection on the branch under consideration. Otherwise we may put $y=(a+b)/(b-a)$. Writing $a=(b-a)(y-1)/2$ and $b=(b-a)(y+1)/2$ reduces eq.~\eqref{lam:alg} to a linear equation for the difference $b-a$. We obtain
\begin{equation}
 D=(1-q)y^2-(1+q),\qquad
 a=\frac{\gamma q(y-1)}{D},\qquad b=\frac{\gamma q(y+1)}{D}.
 \label{lam:ab}
\end{equation}
This is the parametrization of ref.~\cite{PWZW}. The interaction is now a function of both coordinates. Substituting $a_t=a_q q_t+a_y y_t$ and the corresponding expressions for the other derivatives into eq.~\eqref{lam:grad} gives two linear equations for $y_t$ and $y_x$. With both unknowns on the left, the coefficient matrix is
\[
 \begin{pmatrix}a_y&n(a_y-q b_y)\\ b_y&-n(b_y-q a_y)\end{pmatrix},
 \qquad \det=\frac{2\gamma^2 n q^2(q-1)}{D^2}.
\]
Solving for the two derivatives gives
\begin{align}
 y_x&=\frac{y^2-1}{qD}
           \left(\frac{q_t}{n(1-q)}+yq_x\right),\notag\\
 y_t&=\frac{y^2-1}{qD}\left(yq_t+n(1+q)q_x\right).
 \label{lam:y}
\end{align}
We seek a function $\Psi(q,y)$ whose derivatives with respect to $x$ and $t$ are independent of $y$. To remove the $y$ dependence of the factor common to the two equations in~\eqref{lam:y}, let us put
\[
 \Psi_y=F_0(q)\frac{D}{y^2-1}.
\]
The terms proportional to $yq_x$ and $yq_t$ in $\Psi_y y_x$ and $\Psi_y y_t$ then cancel against $\Psi_q q_x$ and $\Psi_q q_t$, respectively, if we choose $\Psi_q=-F_0(q)y/q$. The function $F_0(q)$ is fixed up to a multiplicative constant by requiring that the two derivatives be those of the same function $\Psi$. Using the expression for $D$ in eq.~\eqref{lam:ab}, we obtain
\[
 0=\partial_q\Psi_y-\partial_y\Psi_q
   =\frac{D}{q(y^2-1)}\frac{\dd}{\dd q}\big[qF_0(q)\big].
\]
Thus $qF_0(q)$ is a constant, which we set equal to one. Integrating $\Psi_y=(1-q)/q-2/(y^2-1)$ and using $\Psi_q=-y/q^2$ gives, up to an additive constant,
\begin{equation}
 \Psi(q,y)=\frac{1-q}{q}\,y-\log\frac{y-1}{y+1},\qquad
 \Psi_q=-\frac{y}{q^2}.
 \label{lam:P}
\end{equation}
On a continuous branch with $D\ne0$ and $y\ne\pm1$, we find
\begin{equation}
 \Psi_x=\frac{q_t}{n q^2(1-q)},\qquad
 \Psi_t=\frac{n(1+q)}{q^2}\,q_x .
 \label{lam:tran}
\end{equation}
Equality of the mixed derivatives is necessary and locally sufficient.
Indeed a closed one-form determines $\Psi$ up to the constant $w$ on a
simply connected patch, and $\Psi_y\ne0$ determines $y$ there by local inversion.

The restriction to a nondegenerate family is essential. For instance,
$y=-1$ and $y=1$ in eq.~\eqref{lam:ab} give $(a,b)=(\gamma,0)$ and
$(0,-\gamma)$, respectively. Each solves eqs.~\eqref{lam:grad} and~\eqref{lam:alg} for any $q$ and gives just one connection independent of the spectral label. On the regular
branch, let $\mathcal E_R,\mathcal E_L$ denote the left hand sides of
eq.~\eqref{lam:eom} minus the corresponding right hand sides. With the
coefficients determined above, the curvature of the Lax connection is
$a\mathcal E_R+b\mathcal E_L$. Since $a/b=(y-1)/(y+1)$ varies with $w$,
flatness for the entire family recovers both current equations.

\subsubsection{Spectral transport in the propagation metric}

Let us determine the change of $\Psi$ as we move along one of the two light rays of eq.~\eqref{lam:metric}. On the ray $\dd x=N\dd t$, the two terms in $\dd\Psi$ give
\[
 \dd\Psi=\left[\frac{n(1+q)}{q^2}q_x+
              \frac{\rho}{q^2(1-q)}q_t\right]\dd t
        =\frac{1+q}{\rho q^2}(q_t+Nq_x)\dd t .
\]
We used $\rho^2=(1-q)(1+q)$. Thus the change in $\Psi$ along this ray is proportional to the change in $q$ on the same ray. On the other ray the proportionality factor has the opposite sign. Integrating with respect to $q$ gives
\begin{equation}
 \Theta'(q)=\frac{1+q}{\rho q^2}=\frac{\rho}{q^2(1-q)},\qquad
 \Theta(q)=\log\frac{q}{1+\rho}-\frac{\rho}{q}.
 \label{eq:thetaQ}
\end{equation}
The additive constant in $\Theta$ plays no role. We have found
\begin{equation}
 \Psi_t=N\Theta_x,\qquad \Psi_x=N^{-1}\Theta_t .
 \label{lam:N}
\end{equation}
For the orthonormal coframe $(N\dd t,\dd x)$ the torsion equations give $\omega=N_x\dd t$. Rescaling both legs of this coframe by $e^{-\Theta}$ gives
\begin{equation}
 \dd\Psi\big|_{\rm path}
    =N\Theta_x\,\dd t+N^{-1}\Theta_t\,\dd x
    =\omega-\widehat\omega=\alpha_{g_N}[\Theta].
 \label{eq:currentAlpha}
\end{equation}
The velocities entering this difference of spin connections were determined from the current equations before introducing the spectral argument. In particular, the equations for $y$ give the same light rays as the equations for the currents.

\subsubsection{The generalized plaquette}

Choose two rays of each family and consider the four events at which rays of opposite families meet. Denote by $u$ the coordinate increasing along $\dd x=N\dd t$ at fixed $v$ and by $v$ the one increasing along $\dd x=-N\dd t$ at fixed $u$. In general $u$ and $v$ differ from $t+x$ and $t-x$. The two edge rules we just derived give $+\dd\Theta$ on the first family and $-\dd\Theta$ on the second. By eq.~\eqref{eq:relativePlaquette}, the two values of the spectral coordinate obey
\begin{equation}
 \Psi_{u\to v}-\Psi_{v\to u}=-2\D\Theta=\tfrac12\K[g_N;\Theta].
 \label{eq:WZWplaquette}
\end{equation}
For $\widehat g_N=e^{-2\Theta}g_N$ we obtain from eq.~\eqref{eq:relativeLocal}
\begin{align}
 \sqrt{|\widehat g_N|}R[\widehat g_N]-\sqrt{|g_N|}R[g_N]
 &=2N\Box_{g_N}\Theta\notag\\
 &=2\left[\partial_x(N\Theta_x)-\partial_t(N^{-1}\Theta_t)\right].
 \label{lam:density}
\end{align}
Thus the two curvature densities agree precisely when the two prescriptions in eq.~\eqref{lam:N} are compatible.

To see the result explicitly in the time of the current-current Hamiltonian, take $n=1$ and write $g_{\rm cc}=g_N|_{N=\rho}$, $\widehat g_{\rm cc}=e^{-2\Theta}g_{\rm cc}$. For an arbitrary trial interaction put
\begin{equation}
 \mathcal E[q]=\partial_t\left(\frac{q_t}{q^2(1-q)}\right)
          -\partial_x\left(\frac{(1+q)q_x}{q^2}\right).
 \label{eq:ccResidual}
\end{equation}
Using eq.~\eqref{eq:thetaQ} in eq.~\eqref{lam:density} gives
\begin{equation}
 \sqrt{|\widehat g_{\rm cc}|}R[\widehat g_{\rm cc}]
       -\sqrt{|g_{\rm cc}|}R[g_{\rm cc}]=-2\mathcal E[q].
 \label{eq:trialCC}
\end{equation}
The one-form in eq.~\eqref{eq:currentAlpha} has exterior derivative
$\mathcal E[q]\,\dd t\wedge\dd x$. Locally we can write
$\dd u=f(\rho\,\dd t+\dd x)$ and $\dd v=h(\rho\,\dd t-\dd x)$
with positive integrating factors $f,h$. Hence
$\dd u\wedge\dd v=-2fh\rho\,\dd t\wedge\dd x$. For the same order of
paths as in eq.~\eqref{eq:twoPaths} we find
\begin{equation}
 \Psi_{u\to v}-\Psi_{v\to u}
  =-\int_\diamond \mathcal E[q]\,|\dd t\,\dd x|
  =\tfrac12\K[g_{\rm cc};\Theta].
 \label{eq:trialPlaquette}
\end{equation}
The integration is over the region bounded by the four light rays, which are in general curved in the $(t,x)$ plane. Agreement on every sufficiently small plaquette requires
\begin{equation}
 \partial_t\left(\frac{q_t}{q^2(1-q)}\right)
 -\partial_x\left(\frac{(1+q)q_x}{q^2}\right)=0 .
 \label{lam:cc}
\end{equation}
For $q_x=0$ this gives $\dot q=Kq^2(1-q)$ and $\Psi=Kx+w$, recovering
eqs.~(2.17) and (2.19) of ref.~\cite{PWZW}.

\subsection{Canonical equivalence with the isotropic \texorpdfstring{$\lambda$}{lambda}-model}\label{sec:canonical}

\subsubsection{The choice of space and time coordinates}

Consider first an interaction independent of $x$. At a given strength $q$ the two Hamiltonians satisfy $H[1,q]=\rho H[n_\lambda,q]$. Thus an interval $\dd t$ in the time of the current-current interaction corresponds to an interval $\dd\tau=\rho\,\dd t$ in the time of the $\lambda$-model~\cite{PWZW}. If $\rho_x\ne0$, the one-form $\rho\,\dd t$ is no longer closed. Such a change of time at fixed $x$ is then impossible even locally.

We can, however, use the two families of light rays to introduce both a new time $\tau$ and a new spatial coordinate $\xi$. Take $u=\tau+\xi$, $v=\tau-\xi$ and write the inverse transformation as $t=T(\tau,\xi)$, $x=X(\tau,\xi)$. We denote the strengths at the corresponding event by
$\widetilde q=q(T,X)$ and $\widetilde\rho=\sqrt{1-\widetilde q^{\,2}}$.
On a ray of constant $v$ we have $X_\tau+X_\xi=\widetilde\rho(T_\tau+T_\xi)$. Using the other ray as well gives
\begin{equation}
 X_\tau=\widetilde\rho\,T_\xi,\qquad X_\xi=\widetilde\rho\,T_\tau,\qquad
 \dd\ell_{\rm cc}^2=D_\Sigma(-\dd\tau^2+\dd\xi^2),\qquad
 D_\Sigma=X_\xi^2-\widetilde\rho^{\,2}T_\xi^2>0 .
 \label{eq:conformalChart}
\end{equation}
The factor $D_\Sigma$ is the squared norm of the tangent to the spatial curve $\Sigma$ parametrized by $\xi$. We choose $X_\xi>0$ and can arrange that $\tau=0$ coincides with $t=t_0$ and that $\xi=x$ on this initial line, as shown in appendix~\ref{app:slices}. We shall transport the initial data from this line to the curves of constant $\tau$.

\begin{figure}[tb]
\centering
\begin{tikzpicture}[>=Stealth,font=\small,line cap=round,x=2.32cm,y=1.63cm]
\pgfmathsetmacro{\xa}{0.18}
\pgfmathsetmacro{\xb}{1.75}
\pgfmathsetmacro{\ta}{1/sqrt(0.25+\xa/3)}
\pgfmathsetmacro{\tb}{1/sqrt(0.25+\xb/3)}
\pgfmathsetmacro{\xia}{\xa+\ta*\ta/12}
\pgfmathsetmacro{\xib}{\xb+\tb*\tb/12}
\fill[region] (\xia,0)-- plot[domain=0:\ta,samples=38] ({\xia-\x*\x/12},\x)
 -- plot[domain=\xa:\xb,samples=70] (\x,{1/sqrt(0.25+\x/3)})
 -- plot[domain=\tb:0,samples=38] ({\xib-\x*\x/12},\x)--cycle;
\draw[black,->](-.13,0)--(2.32,0) node[right]{$x$};
\draw[black,->](0,-.08)--(0,2.35) node[above]{$t$};
\draw[projection](0,\ta) node[left,text=black]{$t_A$}--(\xa,\ta)--(\xa,0);
\draw[projection](0,\tb) node[left,text=black]{$t_B$}--(\xb,\tb)--(\xb,0);
\draw[blue line]plot[domain=0:2,samples=70] (\x,{1/sqrt(0.25+\x/3)});
\draw[black,thick] (0,0)--(2,0);
\draw[red line,directed] plot[domain=0:\ta,samples=40] ({\xia-\x*\x/12},\x);
\draw[red line,directed] plot[domain=0:\tb,samples=40] ({\xib-\x*\x/12},\x);
\foreach \xval/\yval/\n in {\xa/\ta/A,\xb/\tb/B}{
\fill[black](\xval,\yval)circle(1.6pt) node[above right=1pt]{$\n$};}
\node at (1.05,1.69) {$\tau=\tau_1$};
\node[below=3pt] at (1,0) {$t=0$};
\begin{scope}[shift={(3.12,0)}]
\fill[region] (\xia,0) rectangle (\xib,1.55);
\draw[black,->](-.13,0)--(2.32,0)node[right]{$\xi$};
\draw[black,->](0,-.08)--(0,2.35)node[above]{$\tau$};
\draw[projection] (0,1.55) node[left,text=black]{$\tau_1$}--({1/3},1.55);
\draw[black,thick](0,0)--(2,0);
\draw[blue line]({1/3},1.55)--({2+1/11},1.55);
\foreach \s/\n in {\xia/A,\xib/B}{
\draw[red line,directed](\s,0)--(\s,1.55);
\fill[black](\s,1.55)circle(1.6pt)node[above=2pt]{$\n$};}
\node[below=3pt] at (1,0) {$\tau=0$};
\end{scope}
\end{tikzpicture}
\caption{The same two events in laboratory and conformal coordinates for eq.~\eqref{eq:exampleChart}, with $\rho_0=1/2$, $\kappa=1/6$ and $\tau_1=1$. The red arrows follow curves of constant $\xi$ from the common initial line to the blue curve $\tau=\tau_1$. The events $A$ and $B$ on this curve occur at different laboratory times $t_A$ and $t_B$.}
\label{fig:equalTau}
\end{figure}
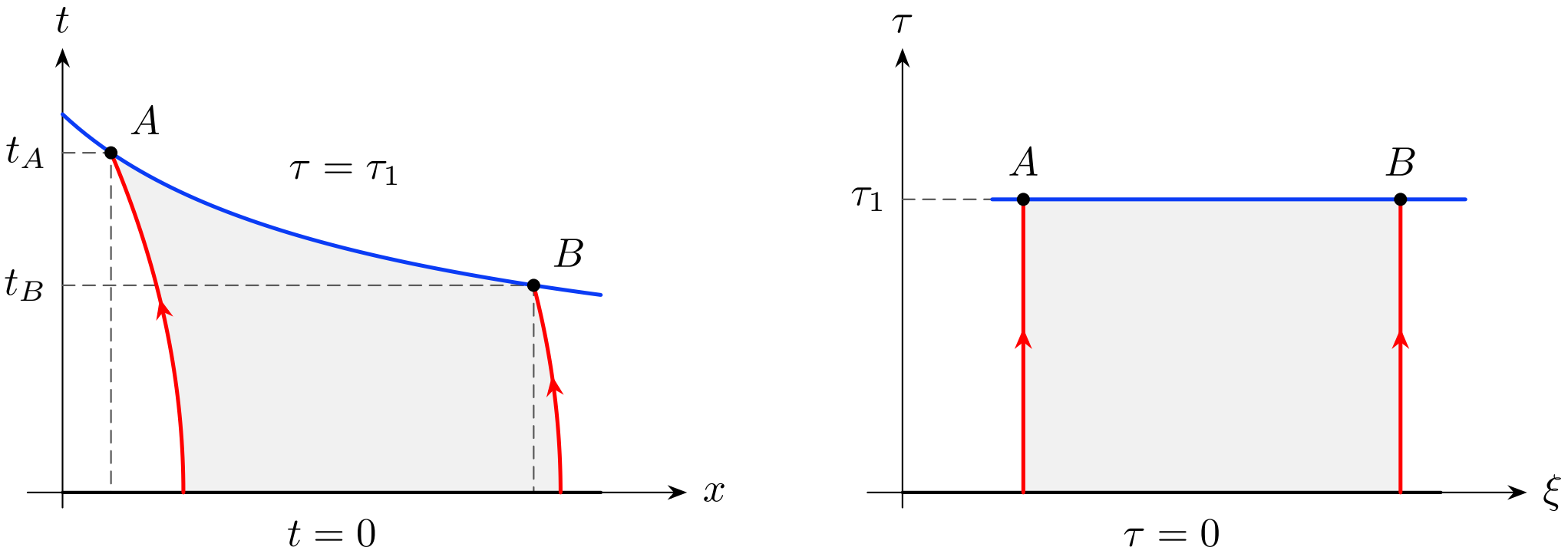

An example in which the new curves can be found explicitly is shown in figure~\ref{fig:equalTau}. Choose a static trial strength such that $\rho^2=\rho_0^2+2\kappa x$ on an interval with $0<\rho<1$. Set $t_0=0$. A choice of conformal coordinates agreeing with the laboratory coordinates on the initial line is
\begin{equation}
 \tau=\rho(x)t,\qquad \xi=x+\tfrac12\kappa t^2 .
 \label{eq:exampleChart}
\end{equation}
Indeed, $\partial_t\tau=\rho\,\partial_x\xi$ and $\partial_t\xi=\rho\,\partial_x\tau$, which give eq.~\eqref{eq:conformalChart} upon inversion for $|\kappa t|<\rho$. Two points at the same $\tau$ have laboratory times in the inverse ratio of the speeds at these points. Even for this time-independent interaction the two currents on the new curve must therefore be obtained by evolving the initial data for different amounts of laboratory time.

\subsubsection{Transformation of the currents}

To determine what quantities should be compared on two different curves, return to the equations of motion~\eqref{lam:eom} at $n=1$. The combinations inside the spatial derivatives suggest the two one-forms
\begin{equation}
 \mathcal C_R=R\,\dd x-(R+qL)\dd t,\qquad
 \mathcal C_L=L\,\dd x+(L+qR)\dd t .
 \label{eq:currentForms}
\end{equation}
Indeed, with $\varepsilon_R=-1$ and $\varepsilon_L=1$, both current equations can be written as $\dd\mathcal C_i=\gamma\varepsilon_i\mathcal C_i\wedge\mathcal C_i$. For instance, $[-R-qL,R]=q[R,L]$ gives the commutator in the first equation. The Lax connection also takes a simple form. Equation~\eqref{lam:temp} gives $\mathcal L=a\mathcal C_R+b\mathcal C_L$.

On a laboratory time slice the spatial components of $\mathcal C_R$ and $\mathcal C_L$ are $R$ and $L$. When the tangent to the curve has a time component each of these one-forms generally involves both currents. Let $s$ temporarily parametrize a smooth family of spacelike curves $(T(s,\xi),X(s,\xi))$ starting on the initial line. We denote a curve in this family by $\Sigma$ and set $s=\tau$ once the brackets have been determined. Writing $\mathcal C=(\mathcal C_R,\mathcal C_L)^{\mathsf T}=j\,\dd\xi+V\,\dd s$, we find
\begin{equation}
 \begin{aligned}
 j=\begin{pmatrix}j_R\\j_L\end{pmatrix}
  &=(X_\xi\one+T_\xi M_0)\mathsf J(T,X),\\
 V&=(X_s\one+T_s M_0)\mathsf J(T,X),
 \end{aligned}
 \qquad \mathsf J=\begin{pmatrix}R\\ L\end{pmatrix},
 \quad M_0=M_0(\widetilde q).
 \label{eq:sliceCurrent}
\end{equation}
Since the first matrix has determinant $D_\Sigma>0$, we can express $V$ in terms of $j$. Using $M_0^2=\widetilde\rho^{\,2}\one$ we obtain
\begin{equation}
 V=Bj,\qquad B=a_\Sigma\one+b_\Sigma M_0,\qquad
 a_\Sigma=\frac{X_sX_\xi-\widetilde\rho^{\,2}T_sT_\xi}{D_\Sigma},\quad
 b_\Sigma=\frac{T_s X_\xi-X_s T_\xi}{D_\Sigma}.
 \label{eq:surfaceB}
\end{equation}
The coefficients $a_\Sigma,b_\Sigma$ depend only on the curve, its motion and the prescribed strength. The equations of motion now read
\begin{equation}
 \partial_s j_i=\partial_\xi V_i+\gamma\varepsilon_i[V_i,j_i].
 \label{eq:surfaceEq}
\end{equation}

\subsubsection{The Poisson brackets on the new curve}

Even at a fixed value of $s$, the laboratory times $T(s,\xi)$ and $T(s,\xi')$ in eq.~\eqref{eq:sliceCurrent} can differ. Thus one cannot insert the equal-time brackets~\eqref{lam:PB} directly on the right hand side. We compute the brackets using the data at $t_0$ and the evolution~\eqref{eq:surfaceEq}.
For a pair of test functions $f_i$ with values in the Lie algebra introduce the operator
\begin{equation}
 (\mathcal P_j f)_i=\frac{\varepsilon_i}{\gamma}\partial_\xi f_i+[f_i,j_i].
\end{equation}
Its kernel on the initial line is the current bracket~\eqref{lam:PB}. Equation~\eqref{eq:surfaceEq} has the form $\partial_s j=\mathcal P_j h$ with $h=Sj$, where
\begin{equation}
 S=\gamma EB=\gamma
 \begin{pmatrix} b_\Sigma-a_\Sigma&b_\Sigma\widetilde q\\ b_\Sigma\widetilde q&b_\Sigma+a_\Sigma\end{pmatrix}.
 \label{eq:surfaceS}
\end{equation}
It is here that we use the second property in eq.~\eqref{eq:WZWidentities}. It gives $S^{\mathsf T}=S$, so $h$ is the variational derivative of a quadratic Hamiltonian. The coefficients in $S$ depend on the prescribed interaction and the curve. They are fixed when we vary the initial WZW data.

To see how the central terms are preserved, let $\Pi_s$ denote the bracket induced from the initial line and let $\mathcal L_{\rm lin}$ denote the linearization of the right hand side of eq.~\eqref{eq:surfaceEq}. Varying the currents gives $\mathcal L_{\rm lin}=\mathcal P_j S+\operatorname{ad}_h$. By the chain rule $\partial_s\Pi_s=\mathcal L_{\rm lin}\Pi_s+\Pi_s\mathcal L_{\rm lin}^\dagger$. Substitution of $\mathcal P_j$ on the right hand side yields
\begin{align}
 \mathcal L_{\rm lin}\mathcal P_j+\mathcal P_j\mathcal L_{\rm lin}^\dagger
 &=\mathcal P_j(S-S^{\mathsf T})\mathcal P_j+[\operatorname{ad}_h,\mathcal P_j]
 \notag\\
 &=-\operatorname{ad}_{\partial_s j}=\partial_s\mathcal P_j .
 \label{eq:surfaceCancel}
\end{align}
The first term vanishes as an operator, including the derivatives of $\widetilde q$. The second contains no derivatives acting on the test functions. Thus the coefficient of $\partial_\xi\delta(\xi-\xi^\prime)$ stays fixed. The initial conditions give $\Pi_0=\mathcal P_{j(0)}$, so $\Pi_s=\mathcal P_j$. In appendix~\ref{app:brackets} we derive the evolution equation for $\Pi_s$ and show that its solution is unique. Writing $\delta=\delta(\xi-\xi')$, we obtain
\begin{equation}
 \begin{aligned}
 \{j_R^a(\xi),j_R^b(\xi')\}
   &=\epsilon^{abc}j_R^c(\xi)\delta-\gamma^{-1}\delta^{ab}\partial_\xi\delta,\\
 \{j_L^a(\xi),j_L^b(\xi')\}
   &=\epsilon^{abc}j_L^c(\xi)\delta+\gamma^{-1}\delta^{ab}\partial_\xi\delta,\\
 \{j_R^a(\xi),j_L^b(\xi')\}&=0 .
 \end{aligned}
 \label{eq:inducedPB}
\end{equation}

\subsubsection{The Hamiltonian in conformal coordinates}

Integrating $h=Sj$ with respect to the currents gives the generator of the change of curve,
\begin{equation}
 \mathcal H_s=\frac{\gamma}{2}\int\dd\xi\,
 \left[(b_\Sigma-a_\Sigma)j_R^2+(b_\Sigma+a_\Sigma)j_L^2+2b_\Sigma\widetilde q\,j_R\cdot j_L\right].
 \label{eq:currentGenerator}
\end{equation}
Here $j_i\cdot j_l=-2\operatorname{tr}(j_i j_l)$. For $T=s$, $X=\xi$ we have $a_\Sigma=0$, $b_\Sigma=1$, which gives back $H[1,q]$. For the conformal coordinates~\eqref{eq:conformalChart} we have $s=\tau$, $a_\Sigma=0$ and $b_\Sigma=1/\widetilde\rho$. Putting $\lambda=\widetilde q/(1+\widetilde\rho)$ gives
\begin{equation}
 H_\tau=\frac{2\pi}{k}\int\frac{\dd\xi}{1-\lambda^2}
 \left[(1+\lambda^2)(j_R^2+j_L^2)+4\lambda\,j_R\cdot j_L\right].
 \label{eq:canonicalHamiltonian}
\end{equation}
This is the isotropic $\lambda$-model Hamiltonian with the interaction at $(\tau,\xi)$ determined by $q$ at $(T,X)$. The term in eq.~\eqref{eq:currentGenerator} proportional to the momentum density $\gamma(j_L^2-j_R^2)/2$ vanishes in these coordinates.
Equations~\eqref{eq:inducedPB} and~\eqref{eq:canonicalHamiltonian} establish the canonical equivalence on the corresponding symplectic leaves of the current algebra. In appendix~\ref{app:group} we show that the same generator transports the WZW group field, including its initial value. We assume smooth reversible evolution between the Cauchy surfaces in question and periodic data or boundary conditions for which the surface terms vanish. The construction applies to arbitrary smooth prescribed $q$ on this domain. We have used no restriction from eq.~\eqref{lam:cc}.

We started with a prescribed $q(t,x)$ and chose the new coordinates by following the characteristics of the coupled current equations. These are precisely the light rays along which we transport the spectral argument from one vertex of the plaquette to the next.

\subsection{The plaquette in the two Hamiltonian formulations}\label{sec:twometrics}

We can now compare the two spectral transports across the \emph{same} plaquette. Let $\Phi$ take $(\tau,\xi)$ to $(T,X)$, and write $\widetilde\Theta=\Theta\circ\Phi$ for the value of the additive variable at the corresponding event. In the coordinates of eq.~\eqref{eq:conformalChart} the two metrics are
\begin{equation}
 \Phi^*g_{\rm cc}=D_\Sigma\eta,\qquad
 \Phi^*\widehat g_{\rm cc}=D_\Sigma e^{-2\widetilde\Theta}\eta,\qquad
 \dd\ell_\eta^2=-\dd\tau^2+\dd\xi^2 .
 \label{eq:metricPair}
\end{equation}
The change of coordinates by itself leaves the curvature of each metric unchanged at the corresponding event. To pass to the conventional reference metric of the $\lambda$-model we divide \emph{both} metrics by $D_\Sigma$. The common factor cancels in the difference of spin connections and in the difference of curvature densities by eq.~\eqref{eq:commonWeyl}. Hence
\begin{equation}
 \Phi^*\alpha_{g_{\rm cc}}[\Theta]=\alpha_\eta[\widetilde\Theta],
 \qquad \K[g_{\rm cc};\Theta]=\K[\widetilde\Theta].
 \label{eq:canonicalPlaquette}
\end{equation}
The plaquette on the right is the inverse image under $\Phi$ of the one on the left. Here $\K[\widetilde\Theta]$ denotes the integrated curvature of $e^{-2\widetilde\Theta}\eta$ as in eq.~\eqref{eq:introdiamond}. The equality of the two curvature densities in the laboratory description is therefore equivalent to Ricci flatness of this last metric.

The first relation in eq.~\eqref{eq:canonicalPlaquette} can also be checked directly. Substituting for $\dd t$ and $\dd x$ in $\rho\Theta_x\,\dd t+\rho^{-1}\Theta_t\,\dd x$ and using eq.~\eqref{eq:conformalChart} gives $\widetilde\Theta_\xi\,\dd\tau+\widetilde\Theta_\tau\,\dd\xi$. Thus both the path difference for a trial interaction and, on a compatible profile, the spectral shift over one spatial period are preserved. To compare the shifts, the two paths must go around the system the same number of times and in the same direction.

We can also follow the matrix connection through the transformation. On a common regular branch put $\widetilde y=y\circ\Phi$ and denote the coefficients in eq.~\eqref{lam:ab} at $(\widetilde q,\widetilde y)$ by $\widetilde a,\widetilde b$. From $\mathcal L=a\mathcal C_R+b\mathcal C_L$ and eq.~\eqref{eq:surfaceB} we obtain
\begin{align}
 (\Phi^*\mathcal L)_\xi&=\widetilde a\,j_R+\widetilde b\,j_L,\notag\\
 (\Phi^*\mathcal L)_\tau&=\frac{1}{\widetilde\rho}
 \left[(-\widetilde a+\widetilde q\,\widetilde b)j_R
       +(\widetilde b-\widetilde q\,\widetilde a)j_L\right].
 \label{eq:pullLax}
\end{align}
These are precisely the two components obtained by taking $n=n_\lambda$ in the current algebra construction. The same transformation of the currents that gave the Hamiltonian~\eqref{eq:canonicalHamiltonian} thus gives the full spectral family when the strength satisfies eq.~\eqref{lam:cc}.

It is instructive to consider a static solution of eq.~\eqref{lam:cc} on a regular interval. Integrating once gives
\begin{equation}
 F(q)=\log q-\frac1q=\mu x+C,\qquad \Psi=\mu t+w .
 \label{eq:staticCC}
\end{equation}
For $\mu\ne0$ the reference metric is curved. Indeed, $q_x=\mu q^2/(1+q)$, and eq.~\eqref{lam:metric} gives
\begin{equation}
 R[g_{\rm cc}]=\frac{2\mu^2 q^4(3-q-q^2)}
                       {(1+q)^2(1-q^2)^2}>0 .
\end{equation}
In this example we can keep the time coordinate fixed and choose
\begin{equation}
 \tau=t,\qquad \dd\xi=\frac{\dd x}{\rho(x)},\qquad j_R=\rho R,\qquad j_L=\rho L .
 \label{eq:staticCoords}
\end{equation}
Here the spatial coordinate has been relabelled already on the initial line. The derivative of a test function in the central term acquires a factor $1/\rho$ which cancels the factor $\rho$ in $\dd x=\rho\,\dd\xi$. Using eq.~\eqref{eq:thetaQ} we find
\begin{equation}
 \partial_\xi\widetilde\Theta
 =\rho\,\Theta'(q)q_x=\partial_x F(q)=\mu,\qquad
 \widetilde\Theta=\mu\xi+\Theta_0 .
 \label{eq:staticLambda}
\end{equation}
Thus the nonlinear profile~\eqref{eq:staticCC} in laboratory space gives an additive variable linear in the spatial coordinate of the $\lambda$-model. If we had instead set $\Theta=\mu x+\Theta_0$ in the laboratory coordinate, we would have obtained $\partial_x F=\mu\rho(x)$, in disagreement with eq.~\eqref{lam:cc}. The change of spatial coordinate in eq.~\eqref{eq:staticCoords} is therefore essential.

\subsection{The isotropic \texorpdfstring{$\lambda$}{lambda}-model and the static RG flow}\label{sec:lamRG}

Let us now work entirely in the coordinates of the $\lambda$-model. We write $(t,x)$ for $(\tau,\xi)$, $(R,L)$ for $(j_R,j_L)$ and omit the tildes on the couplings. In these coordinates $n=n_\lambda$ and $N=1$. By eq.~\eqref{lam:map},
\begin{equation}
 \frac{1}{n_\lambda q^2(1-q)}\frac{\dd q}{\dd\lambda}
 =\frac{n_\lambda(1+q)}{q^2}\frac{\dd q}{\dd\lambda}
 =\frac{(1+\lambda)^2}{2\lambda^2}.
 \label{lam:deriv}
\end{equation}
The additive variable~\eqref{eq:thetaQ}, now expressed as a function of $\lambda$, and the corresponding transport equations are
\begin{equation}
 \Theta(\lambda)=\log\lambda+\tfrac12(\lambda-\lambda^{-1}),\qquad
 \partial_x\Psi=\partial_t\Theta,\qquad
 \partial_t\Psi=\partial_x\Theta .
 \label{lam:T}
\end{equation}
In particular we recover the flat-reference transport law~\eqref{mt:alpha},
\begin{equation}
 \dd\Psi\big|_{\rm path}=\alpha[\Theta].
 \label{eq:lamTransport}
\end{equation}
For $u=t+x$, $v=t-x$ the consistency condition $\Theta_{uv}=0$ gives
$\lambda_{uv}=2\lambda_u\lambda_v/[\lambda(1+\lambda)]$. Conversely, for
\begin{equation}
 \Theta=F_\lambda(u)+G_\lambda(v),\qquad
 \Psi=w+F_\lambda(u)-G_\lambda(v)
 \label{lam:sol}
\end{equation}
we can invert eq.~\eqref{lam:P} locally to obtain $y$. Equations~\eqref{lam:temp} and~\eqref{lam:ab} then give the two components of the Lax connection.

To compare with the Lax connection of ref.~\cite{HLT}, observe that
the matrix $n_\lambda\left(\begin{smallmatrix}-1&-q\\q&1\end{smallmatrix}\right)$
in the derivative part of \eqref{lam:eom} has left eigenvectors
$(\lambda,1)$ and $(1,\lambda)$ with eigenvalues $+1$ and $-1$.
This explains why $\mathcal L_u$ and $\mathcal L_v$ select $L+\lambda R$ and $R+\lambda L$.
Use the auxiliary-field normalization of ref.~\cite{PWZW}, eqs.~(2.38)-(2.39),
\begin{equation}
 A_u=-\frac{\gamma\lambda}{1-\lambda^2}(L+\lambda R),\qquad
 A_v=-\frac{\gamma\lambda}{1-\lambda^2}(R+\lambda L).
\label{lam:A}
\end{equation}
Factoring $D$ of eq.~\eqref{lam:ab} into its two linear factors suggests the change of spectral
coordinate
\begin{equation}
 z=\frac{1+\lambda+(1-\lambda)y}{1+\lambda-(1-\lambda)y}.
\end{equation}
Indeed, direct substitution in $(\mathcal L_t\pm\mathcal L_x)/2$ and in \eqref{lam:P} gives
\begin{align}
 &\mathcal L_u=\frac{1+z}{1+\lambda}A_u,\qquad
                     \mathcal L_v=\frac{1+z^{-1}}{1+\lambda}A_v,\label{eq:lamab}\\
 &\Psi=\frac{1-z}{2(1+z)}(\lambda-\lambda^{-1})
                -\log\frac{z\lambda-1}{z-\lambda} .\label{eq:lamPsi}
\end{align}
These are the generalized Lax connection and the spectral relation of ref.~\cite{HLT}, with a continuous choice of logarithm. In appendix~\ref{app:classical} we also check the terms containing derivatives of $\lambda$ directly against the auxiliary-field equations.

The function $\Theta$ was determined entirely by the classical equations. We can now compare its change with that of the static RG scale. To leading order in $1/k$ the static beta function, with the energy scale increasing, is~\cite{AH}
\begin{equation}
 \beta_1^\lambda=-\frac4k\frac{\lambda^2}{(1+\lambda)^2},
 \qquad \beta_1^\lambda\frac{\dd\Theta}{\dd\lambda}=-\frac2k .
 \label{eq:lamBeta}
\end{equation}
Thus $\Theta-\Theta_*=-2\sigma/k$ in this normalization. The group $\lambda$ flow in table~1 of ref.~\cite{HLT} has the opposite orientation for $k>0$. With the same ordering of the two paths as in eq.~\eqref{eq:twoPaths} we obtain
\begin{equation}
 \Psi_{u\to v}-\Psi_{v\to u}=-2\D\Theta
                           =-\frac1k\K[\sigma] .
 \label{eq:lamCurv}
\end{equation}
For a periodic interaction, increasing $x$ by $L$ at fixed $t$ changes $\Psi$ by $-2\Pa[\sigma]/k$ on a continuous branch. In terms of $Y_\lambda=-k\Psi/2$, both the path difference and the spatial shift have the same normalization as those of $Y$ in the principal chiral model. This comparison uses the static beta function of the $\lambda$-model. The canonical transformation determined how to compare events in the two classical descriptions. The normalization in RG units requires the independent comparison in eq.~\eqref{eq:lamBeta}.

\subsection{The one-loop condition for sigma models}\label{sec:sigmas}

We have obtained the plaquette condition for the principal chiral model and for the interacting WZW currents in the two choices of space and time coordinates. Let us return to the flat reference metric in the customary coordinates of the sigma models. For the remaining examples in table~\ref{tab:models} we can read off the geometric condition from the more general analysis of Hoare, Levine and Tseytlin~\cite{HLT}. For the five models with one running coupling in their table~1, the consistency condition for the two derivatives of the spectral argument takes the form
\begin{equation}
 h_{uv}-\frac{\beta_1'(h)}{\beta_1(h)}h_u h_v=0 .
 \label{eq:HLTone}
\end{equation}
Here $h$ denotes the running coupling of the model in question and the Wess-Zumino level, when present, is constant. On a regular interval let $S'(h)=1/\beta_1(h)$ and set $\sigma=S(h)-S(h_*)$. Then
\begin{equation}
 \widehat R=-\frac{8e^{2\sigma}}{\beta_1(h)}
       \left(h_{uv}-\frac{\beta_1'(h)}{\beta_1(h)}h_u h_v\right).
 \label{eq:hltr}
\end{equation}
The combination obtained by eliminating the spectral argument is precisely the one entering the Ricci scalar. The curvature in this statement is that of the two-dimensional spacetime on which the coupling varies. The target of the sigma model may have nonzero curvature.

\begin{table}[!hb]
\centering
\renewcommand{\arraystretch}{1.42}
\small
\begin{tabularx}{\linewidth}{@{}Y c c@{}}
\toprule
Model & Coupling & Additive variable\\
\midrule
Principal chiral model & $h$ & $h$\\
Principal chiral model with Wess-Zumino term & $h$ &
$h+\dfrac{k}{2}\log\left|\dfrac{h-k}{h+k}\right|$\\
Group $\lambda$-model & $\lambda$ &
$\log\lambda+\tfrac12(\lambda-\lambda^{-1})$\\
Symmetric space sigma model & $h$ & $h$\\
Symmetric space $\lambda$-model & $\lambda$ & $\log\lambda$\\
\bottomrule
\end{tabularx}
\caption{The five single-coupling examples of ref.~\cite{HLT}. The last column gives $S$ up to an affine transformation on each regular branch. The slopes used to calculate the curvature and the spectral shift in the two worked examples are fixed in eqs.~\eqref{eq:pcmY} and~\eqref{eq:lamBeta}.}
\label{tab:models}
\end{table}

The last column of table~\ref{tab:models} gives the function of the coupling that separates into two waves. To check the second entry, consider the principal chiral model with a Wess-Zumino term. In the conventions of ref.~\cite{HLT} its one-loop beta function is \mbox{$\beta_1(h)=c(1-k^2/h^2)$}. Differentiating the second entry gives $h^2/(h^2-k^2)$. Its product with $\beta_1$ is $c$, and the entry reduces to $h$ as $k\to0$. The fixed point $h=k$ is outside this running coordinate patch.

The group $\eta$-model in the same reference has two couplings. There the ratio $I_\eta=\eta/h$ is fixed in the construction and is a one-loop invariant. At fixed $I_\eta$, $\beta_1^h=c(1+I_\eta^2h^2)^2$. Hence the additive coordinate is
\begin{equation}
 S_{I_\eta}(h)=\frac{1}{2c}\left(\frac{h}{1+I_\eta^2h^2}
                        +\frac{\arctan(I_\eta h)}{I_\eta}\right).
\end{equation}
Its derivative is $1/\beta_1^h$ and its limit at $I_\eta=0$ is $h/c$. The restriction to one trajectory will have a quantum counterpart in section~\ref{sec:xxzrg}.

The order of the RG comparison matters. For example, the principal chiral model admits $h=h_0+au+bv$. If we used a different beta function in the integral for $S$, its mixed derivative would be $-ab\,\beta'(h)/\beta(h)^2$. For $ab\ne0$ the two-loop correction~\cite{HLT2} generally makes this nonzero. The unmodified classical Lax equations select the one-loop variable.

\subsection{Spectral transport and dimensionally reduced Einstein gravity}\label{sec:reduced}

Let us return to the two consistency conditions we encountered in section~\ref{sec:pcmpaths}. We first had to determine whether the spectral argument could be assigned the same value at the upper vertex of the plaquette by following either path. Having determined this argument, we required the matrix connection to be flat. The first condition gave an equation for the prescribed strength $h$ and the second gave the equation of motion of the group field. What happens if the strength itself is a dynamical field?
An example in which we can answer this question is provided by the reduction of the vacuum Einstein equations from four to two dimensions~\cite{MSgrav,NKSgrav,AHgrav}. The role of the strength is played by the area of an orbit of two Killing vectors. We shall see that the two conditions above can be obtained by taking the trace and the traceless part of the \emph{same} block of the four-dimensional Ricci tensor.

\subsubsection{The gravitational origin of the plaquette}\label{sec:orbit}

Consider two commuting spacelike Killing vectors and assume that the two-planes orthogonal to their orbits are integrable. We can then choose coordinates $y^1,y^2$ along the orbits and $x^a=(u,v)$ on the two-dimensional quotient so that
\begin{equation}
 \dd\ell_4^2=g_{ab}\dd x^a\dd x^b+H_{AB}\dd y^A\dd y^B,\qquad
 g_{ab}\dd x^a\dd x^b=-e^{2\phi}\dd u\,\dd v,\qquad H=\rho M .
 \label{eq:orbitmetric}
\end{equation}
All the fields depend only on $u,v$. We measure the area per unit coordinate cell in fixed units, so that $\rho=\sqrt{\det H}>0$ is dimensionless. The positive symmetric matrix $M$, with $\det M=1$, describes the shape of the cell. It parametrizes $SL(2,\mathbb R)/SO(2)$. Thus the target space here differs from the compact group in section~\ref{sec:pcm}.

To separate the equations for the area and the shape, define
\begin{equation}
 J_a=M^{-1}\partial_aM,\qquad
 \mathcal R^A{}_B=H^{AC}R^{(4)}_{CB}.
\end{equation}
Apart from the Christoffel symbols of $g$, the only nonvanishing types are
$\Gamma^a{}_{AB}=-g^{ab}\partial_bH_{AB}/2$ and
$\Gamma^A{}_{aB}=(H^{-1}\partial_aH)^A{}_B/2$. In particular $\Gamma^A{}_{aA}=\partial_a\log\rho$. Substituting in the Ricci tensor, and using $H^{-1}\partial_aH=\one\,\partial_a\log\rho+J_a$, we find
\begin{equation}
 \mathcal R=-\frac{1}{2\rho}\nabla_a\big(\rho H^{-1}\partial^a H\big)
 =-\frac{1}{2\rho}\left[(\Box_g\rho)\one+\nabla_a(\rho J^a)\right].
 \label{eq:orbitRic}
\end{equation}
Since $\operatorname{tr}J_a=\partial_a\log\det M=0$, the current drops out on taking the trace. We obtain $\Box_g\rho=-\rho\operatorname{tr}\mathcal R$. Let us now take $s=\rho$, so that $Y=\rho(1+z^2)/(1-z^2)$ as in eq.~\eqref{eq:pcmY} with $h/c$ replaced by $\rho$. Integrating eq.~\eqref{eq:relativeLocal} over the plaquette gives
\begin{equation}
 Y_{u\to v}-Y_{v\to u}
 =\frac12\K[g;\rho]
 =-\int_\diamond \rho\,\operatorname{tr}\mathcal R\,\dd V_g .
 \label{eq:orbitplaq}
\end{equation}
No field equation has been used. The factor $\rho$ in the integral converts the quotient area element into the four-volume element per unit Killing coordinate area. The two paths agree on every small plaquette precisely when the trace of the orbit equations $R^{(4)}_{AB}=0$ vanishes. In particular $g$ can be curved. The second metric $\widehat g=e^{-2\rho}g$ entering $\K[g;\rho]$ is the Weyl rescaling used to compare the two transports. It is $g$ that enters the line element~\eqref{eq:orbitmetric}.

For the traceless part, $\mathcal R_{\rm tf}=\mathcal R-\one\,\operatorname{tr}\mathcal R/2$, eq.~\eqref{eq:orbitRic} gives
\begin{equation}
 \mathcal R_{\rm tf}=\frac{e^{-2\phi}}{\rho}
 \left[\partial_u(\rho J_v)+\partial_v(\rho J_u)\right].
 \label{eq:orbitmatrix}
\end{equation}
The derivation of eq.~\eqref{eq:pcmcurv} used only the Maurer-Cartan identity and the two transport equations. It therefore applies to $M$ with $\rho$ in place of $h$. Once the scalar condition is satisfied, the matrix curvature of eq.~\eqref{eq:pcmL} is
\begin{equation}
 \mathcal F_{uv}=\frac{1-z^2}{4z}\,e^{2\phi}\mathcal R_{\rm tf}.
 \label{eq:orbitflat}
\end{equation}
This accounts for all three independent components of $R^{(4)}_{AB}$. For example, writing $\rho=F(u)+G(v)$ we recover eq.~\eqref{eq:pcmsol} with $Y=w+\widetilde\rho$, where $\dd\widetilde\rho=\alpha_g[\rho]$ and $\widetilde\rho=F-G$. On a cylinder $\rho$ can be periodic in space while its dual $\widetilde\rho$ changes by $\Pa_g[\rho]$ under $x\to x+L$ at fixed $t$. This is the shift of the spectral label in eq.~\eqref{eq:pcmwind}.

The remaining Einstein equations also involve $\phi$. For instance, putting $k_g=\phi+\tfrac14\log\rho$, the $uu$ and $vv$ equations give
\begin{equation}
 2\rho_u\partial_u k_g=\rho_{uu}+\frac{\rho}{4}\operatorname{tr}J_u^2,\qquad
 2\rho_v\partial_v k_g=\rho_{vv}+\frac{\rho}{4}\operatorname{tr}J_v^2 .
 \label{eq:orbitconstraints}
\end{equation}
Here subscripts on $\rho$ denote derivatives. At a zero of $\rho_u$ the first equation requires $\rho_{uu}\leq0$, since $J_u$ is similar to the symmetric matrix $M^{-1/2}(\partial_u M)M^{-1/2}$. A positive harmonic area with a strict quadratic minimum along this ray passes the plaquette test but fails the gravitational constraint.

\subsubsection*{The range of conformal time}

To see how the positivity of the area constrains the spectral shift, take $u=t+x$, $v=t-x$ with $x\sim x+L$ and let $t$ range over an interval. For any single-valued solution of $\Box_g s=0$ the conformal factor drops out of the wave equation. The spatial average $\overline s=L^{-1}\int_0^L s\,\dd x$ therefore satisfies
\begin{equation}
 L\,\partial_t\overline s=\int_0^L\partial_t s\,\dd x=\Pa_g[s],\qquad
 \overline s(t)=\overline s(t_0)+\frac{t-t_0}{L}\Pa_g[s].
 \label{eq:areaaverage}
\end{equation}
We used periodicity to set $\int_0^L\partial_x^2s\,\dd x=0$. For example, $\rho=t/\ell_0$ on $t>0$, with $\ell_0>0$ a fixed length, has period $\Pa_g[\rho]=L/\ell_0$. A nonzero period is possible because the area is positive only on one side of $t=0$. If the same conformal chart is valid for $-\infty<t<\infty$ and $\rho>0$ everywhere, eq.~\eqref{eq:areaaverage} instead requires $\Pa_g[\rho]=0$.

On this full cylinder the remaining equations give a stronger restriction. Vanishing of the period makes $F$ and $G$ in $\rho=F(u)+G(v)$ individually periodic. By eq.~\eqref{eq:orbitconstraints},
\begin{equation}
 \partial_u\!\left(e^{-2k_g}\rho_u\right)
 =-\frac{\rho}{4}e^{-2k_g}\operatorname{tr}J_u^2\leq0 .
 \label{eq:areamonotone}
\end{equation}
At fixed $v$, the function inside the derivative has the sign of $F'(u)$. A nonconstant smooth periodic $F$ would require this function to pass from negative to positive values, contrary to eq.~\eqref{eq:areamonotone}. The $vv$ equation gives the same conclusion for $G$. Hence the area is constant and both traces in eq.~\eqref{eq:orbitconstraints} vanish. By the symmetry property of the currents used above, $J_u=J_v=0$ and the shape is constant as well. It was the full range of conformal time that forced the period to vanish.

\subsubsection{The Yang-Baxter deformation of dilaton gravity}\label{sec:cosettransport}

We can now ask how the two quantities $\rho$ and $Y$ entering the plaquette change when we deform the model. We consider the split Yang-Baxter deformation of the two-dimensional coset theory studied by Ces\`aro and Osten~\cite{COgrav}. In this problem $\rho$ denotes the dilaton. Its interpretation as an orbit area in eq.~\eqref{eq:orbitmetric} was specific to the undeformed reduction. A construction of the deformed sigma model using four-dimensional Chern-Simons theory was given in ref.~\cite{ABgrav}.

It is convenient to use a coset representative $V$. In the undeformed problem write $M=VV^{\mathsf T}$ and decompose $V^{-1}\dd V$ into its antisymmetric and symmetric parts $B$ and $P$. Then $J_a=2V^{-\mathsf T}P_aV^{\mathsf T}$. Changing the frame of the auxiliary vector in eq.~\eqref{eq:pcmL} by writing it as $V^{-\mathsf T}$ times a new vector gives the two connections $B_u+zP_u$ and $B_v+z^{-1}P_v$.
In the deformed theory denote the two parts of the deformed current by $B$ and $P$ (respectively $K^{(0)}$ and $K^{(1)}$ of ref.~\cite{COgrav}). Put $\eta=C\rho$, with $C$ constant, and $b=1-C^2\rho^2$. We work on $0<C\rho<1$. With $D_a=\partial_a+[B_a,\,\cdot\,]$ the equations for the currents take the form~\cite{COgrav}
\begin{equation}
 \begin{gathered}
  F_{uv}(B)+b[P_u,P_v]=0, \\
  D_uP_v-D_vP_u=0, \\
  D_u(\rho P_v)+D_v(\rho P_u)=0 .
 \end{gathered}
 \label{eq:cosetcurrent}
\end{equation}
The first equation explains how to modify the two coefficients of $P$ in the Lax connection. Their product has to be $b$. We therefore take
\begin{equation}
 \mathcal L_u=B_u+\sqrt b\,z P_u,\qquad
 \mathcal L_v=B_v+\sqrt b\,z^{-1}P_v .
 \label{eq:cosetLax}
\end{equation}
This is eq.~(4.12) of ref.~\cite{COgrav} with $z=(1+\gamma)/(1-\gamma)$ and $\star\dd u=\dd u$, $\star\dd v=-\dd v$.

Let us keep $\rho(u,v)$ arbitrary in comparing the two paths. By eq.~\eqref{eq:cosetcurrent} the two covariant derivatives $D_uP_v$ and $D_vP_u$ are both equal to $-(\rho_u P_v+\rho_v P_u)/(2\rho)$. Substituting in the curvature of eq.~\eqref{eq:cosetLax} we obtain terms proportional to $P_u$ and $P_v$. Since the same evolution of the spectral argument must give a flat connection for arbitrary solutions of the current equations, the coefficients of $P_u$ and $P_v$ must vanish separately. We thus obtain
\begin{equation}
 \partial_u\log z=\frac{z^2-1}{2}\,\partial_u\log\rho
                     +\frac12\partial_u\log b,\qquad
 \partial_v\log z=\frac{1-z^{-2}}{2}\,\partial_v\log\rho
                     -\frac12\partial_v\log b .
 \label{eq:cosetpair}
\end{equation}
Only the last term in each equation is new compared to eq.~\eqref{eq:pcmpair}. To see its effect, start with the undeformed combination $X=\rho(1+z^2)/(1-z^2)$. The first equation gives
\begin{equation}
 \partial_u X
 =\left[1-\frac{4 C^2\rho^2 z^2}{b(1-z^2)^2}\right]\partial_u\rho
 =\frac{1-C^2 X^2}{1-C^2\rho^2}\,\partial_u\rho .
\end{equation}
The second gives the same expression with the opposite sign and $\partial_v$ in place of $\partial_u$. Thus the same function of $X$ and of $\rho$ will bring both transport equations to the form of eq.~\eqref{eq:pcmalpha}. Define
\begin{equation}
 f_C(x)=\frac{1}{2C}\log\frac{1+Cx}{1-Cx},\qquad
 \Phi_C=f_C(\rho),\qquad
 Y_C=f_C\!\left(\rho\,\frac{1+z^2}{1-z^2}\right).
 \label{eq:cosetvariables}
\end{equation}
We use a continuous branch on which the transports are regular, excluding $X=\pm1/C$. Since $f_C'(x)=(1-C^2x^2)^{-1}$, we obtain
\begin{equation}
 \partial_uY_C=\partial_u\Phi_C,\qquad
 \partial_vY_C=-\partial_v\Phi_C .
 \label{eq:cosettransport}
\end{equation}
We can now carry out the two integrations in eq.~\eqref{eq:pathanswers} without first solving the dilaton equation. Their difference is
\begin{equation}
 (Y_C)_{u\to v}-(Y_C)_{v\to u}
       =-2\D\Phi_C=\tfrac12\K[g;\Phi_C].
 \label{eq:cosetplaq}
\end{equation}
Here $g$ is the reference metric in the null coordinates $u,v$. The condition for a common answer on all small plaquettes is $\Box_g\Phi_C=0$, or $\dd\star(\dd\rho/b)=0$. This recovers the dilaton equation obtained as the compatibility condition in ref.~\cite{COgrav}. For a single-valued solution $\rho$ on the cylinder, the translation $x\to x+L$ at fixed $t$ changes $Y_C$ by $\Pa_g[\Phi_C]$ on a regular branch. In the original variable $X$ the same shift acts by
\begin{equation}
 X\ \longrightarrow\
 \frac{X+C^{-1}\tanh(C\Pa_g[\Phi_C])}{1+CX\tanh(C\Pa_g[\Phi_C])}.
 \label{eq:cosetwind}
\end{equation}
This follows by inverting eq.~\eqref{eq:cosetvariables}. On the branch continuous at $C=0$ with $\log 1=0$, we have $Y_C\to X$ and $\Phi_C\to\rho$ as $C\to0$. Equation~\eqref{eq:cosetwind} then reduces to the translation $X\to X+\Pa_g[\rho]$.

The same restriction on the period follows from eq.~\eqref{eq:areaaverage} with $s=\Phi_C$. On the branch $0<C\rho<1$ this function has a fixed sign. A solution which stays on this branch for all conformal times has $\Pa_g[\Phi_C]=0$. On a shorter time interval the transformation in eq.~\eqref{eq:cosetwind} can be nontrivial. This argument uses only the dilaton equation. The further restriction on the shape in eq.~\eqref{eq:areamonotone} used the metric equations of the undeformed theory.

\subsubsection{The dilaton and the local RG}\label{sec:dilatonRG}

There are two different curvatures that enter the comparison with the RG. Equation~\eqref{eq:cosetplaq} involves the curvature of spacetime. To find the normalization of $\Phi_C$ in RG units, we have to calculate the curvature of the \emph{target} at constant couplings.
The target space $SL(2,\mathbb R)/SO(2)$ of the undeformed model in section~\ref{sec:orbit} is the hyperbolic plane. To determine how $\Phi_C(\rho)$ varies along an RG trajectory, we now consider the split Yang-Baxter deformation of this sigma model, treating the dilaton $\rho$ as an external coupling. In the static theory both $\rho$ and $C$ are independent of space and time. In the normalization of ref.~\cite{HLTgeom}, with kinetic term $(4\pi)^{-1}\int G_{ij}\partial_a \xi^i\partial^a \xi^j\,\dd^2x$ in Euclidean signature, the metric in their eq.~(2.24) is
\begin{equation}
 G=f G_0,\qquad
 G_0=\frac{\dd r^2}{1+r^2}+(1+r^2)\dd y^2,\qquad
 f=\frac{\rho}{1+C^2\rho^2 r^2}.
 \label{eq:targetsplit}
\end{equation}
Here $\xi^i=(r,y)$ are target coordinates and $(h,\kappa)$ of that reference are $(\rho,C\rho)$. The field strength of the antisymmetric two-form vanishes on this two-dimensional target.

We can thus use $\B_1 G_{ij}=R_{ij}[G]$ for the static one-loop flow in these coordinates~\cite{Friedan,HLTgeom}. Since $\det G_0=1$ and $G_0$ has Gaussian curvature $-1$, we have
\begin{equation}
 R_{ij}[G]=\left[-1-\frac12\partial_r\big((1+r^2)\partial_r\log f\big)\right](G_0)_{ij}
 =-(1-C^2\rho^2)\left.\partial_\rho G_{ij}\right|_C .
 \label{eq:targetric}
\end{equation}
Consequently $\B_1 C=0$, $\B_1\rho=-(1-C^2\rho^2)$ and $\B_1\Phi_C=-1$. In the notation of eq.~\eqref{eq:affineConversion} the local change of scale is $\sigma=\Phi_{C,*}-\Phi_C$ along this trajectory. The sign can be checked by setting $C=0$, in which case the target is the hyperbolic plane of curvature $-1/\rho$. For the group $\eta$-model of section~\ref{sec:sigmas} both the target and the choice of real deformation differ. In particular the first power of $1-C^2\rho^2$ here replaces the squared factor in the group example.

This calculation compares a classical transport law with the one-loop flow of the sigma model at fixed external couplings. The additional metric equations of dilaton gravity do not enter the static calculation. We next turn to a quantum problem in which we can vary the four vertices of the plaquette by choosing the trajectories of the bare particles.

\section{Current-current perturbation of the \texorpdfstring{$SU(2)_1$}{SU(2) level-one} WZW model}\label{sec:wzw}

In section~\ref{sec:lambda} we found that the interaction between the right- and left-moving currents of the classical $SU(2)$ WZW model changes the velocities of propagation. Consequently, to determine the two families of light rays we first had to specify the interaction strength. Let us now consider the quantum problem at level one. By non-Abelian bosonization we can describe the interaction in terms of right- and left-moving fermions. The massless bare fermions propagate with velocities $+1$ and $-1$, respectively, irrespective of the interaction strengths. What we have to determine is how their spins scatter when two trajectories intersect. Suppose that we have solved this problem for interaction strengths which depend only on time. At a given time all the pairs of particles which collide scatter with the same strengths. How can we use this solution if two pairs colliding at the same time at different points scatter with different strengths? Let us first recall where the time of a collision enters the generalized Bethe ansatz.

\subsection{The generalized Bethe ansatz for time-dependent interactions}\label{sec:seed}\label{sec:aniso}

In the Kondo problem of ref.~\cite{Kondo}, an electron of unit velocity arriving at the impurity at the origin carries the coordinate $z=x-t$. It scatters at time $-z$. Thus a function of time in the Hamiltonian becomes a function of one electron coordinate in the bare $S$-matrix. The same coordinate occurs in the spin amplitude. On taking an electron around the system one has to change the argument of the amplitude as well as act on its spin. This is how the difference equations for the wavefunction arise~\cite{Kondo,PYK}.

In the chiral-invariant Gross-Neveu model~\cite{TimeGN} the second particle also moves. Denote the coordinates of the right and left movers by $z_r=x_r-t$ and $\bar z_l=x_l+t$, respectively. Their collision takes place at
\begin{equation}
 t_{lr}=\frac{\bar z_l-z_r}{2},\qquad
 x_{lr}=\frac{\bar z_l+z_r}{2}.
 \label{eq:collisionzx}
\end{equation}
The time-dependent interaction depends on the difference of the two coordinates at the collision. Now replace $\bar z_l$ and $z_r$ by functions of their respective arguments. The new difference can depend on both $t_{lr}$ and $x_{lr}$. What makes this observation useful is that the two arguments can be changed \emph{separately in the wavefunction} even when the particles are far apart. We shall carry out this calculation for the anisotropic interaction of ref.~\cite{TimeXXZ} and subsequently determine whether the GBA allows any further dependence on spacetime.

\subsubsection*{The anisotropic interaction}

Let us denote the time and space coordinates in the problem of ref.~\cite{TimeXXZ} by $\tau,X$. We use a tilde on the fields in these coordinates. The isospin sector of a free Dirac doublet realizes the $SU(2)_1$ WZW model~\cite{Witten,PWZW}. For each chirality $r=R,L$ write
\begin{equation}
 \widetilde\psi_r=(\widetilde\psi_{r\uparrow},\widetilde\psi_{r\downarrow})^{\mathsf T},
 \qquad
 \widetilde J_r^a=\tfrac12{:}\widetilde\psi_r^\dagger\tau^a\widetilde\psi_r{:},
 \label{eq:spinCurrents}
\end{equation}
where $\tau^a$ are the Pauli matrices. We shall refer to the isospin of a bare fermion as its spin. Choosing the $z$ axis as the axis of anisotropy, we take $H^{(0)}(\tau)=H_0+H_{\rm int}^{(0)}(\tau)$, with
\begin{align}
 H_0&=\int\dd X\,\left[-\ii\widetilde\psi_R^\dagger\partial_X\widetilde\psi_R
                 +\ii\widetilde\psi_L^\dagger\partial_X\widetilde\psi_L\right],
 \label{eq:gnH}\\
 H_{\rm int}^{(0)}(\tau)&=8\int\dd X\,
 \left[g_\parallel^{(0)}(\tau)\widetilde J_R^z\widetilde J_L^z+
 g_\perp^{(0)}(\tau)
 \left(\widetilde J_R^x\widetilde J_L^x+\widetilde J_R^y\widetilde J_L^y\right)\right].
 \label{eq:xxzH}
\end{align}
The interaction commutes with the charge currents, so the charge sector remains free. The $U(1)$ symmetry of the anisotropic Thirring model~\cite{JNW,TimeXXZ} refers here to spin rotations about the $z$ axis. For equal strengths we obtain the chiral-invariant $SU(2)$ Gross-Neveu model~\cite{AndreiLow,TimeGN,PWZW}.

As in ref.~\cite{PWZW}, the filled free sea specifies the normal ordering of the continuum currents. In constructing the wavefunction of $N$ bare fermions we act with $N$ creation operators on the empty Fock state. The subtraction in a single spin current is proportional to $\operatorname{tr}\tau^a=0$ and there is no free contraction between the two chiralities. Thus we can read off the two-particle contact from eq.~\eqref{eq:xxzH}. The calculation below concerns these finite bare particle sectors. We use the continuum current algebra separately in comparing the result with the static RG flow.

\subsubsection*{The time of a collision}

The interaction preserves the number of particles of each chirality. Put $c_i=1$ for a right mover and $c_i=-1$ for a left mover. Between collisions the coordinate $\widetilde s_i=\tau-c_iX_i$ is constant along the trajectory of particle $i$. Following refs.~\cite{TimeGN,PWZW,TimeXXZ}, write the wavefunction as
\begin{equation}
 \Psi_0(\mathbf X,\tau)
 =\mathsf{Alt}\sum_{Q\in S_N}\Theta_Q(\mathbf X)
 f_0^Q(\widetilde{\mathbf s}),\qquad
 \widetilde{\mathbf s}=(\widetilde s_1,\ldots,\widetilde s_N).
 \label{eq:seedwave}
\end{equation}
Here $\Theta_Q$ selects $X_{Q(1)}<\cdots<X_{Q(N)}$. The amplitudes $f_0^Q$ are spin tensors with the spin indices attached to the particle labels. In a component of fixed chiralities $\mathsf{Alt}$ antisymmetrizes the coordinate and spin labels within each chirality. The remaining components follow by fermionic antisymmetry.

A left mover $l$ and a right mover $r$ meet when $X_l=X_r$. Since their labels are $\widetilde u_l=\tau+X_l$ and $\widetilde v_r=\tau-X_r$, the time of this collision is
\begin{equation}
 \tau_{lr}=\frac{\widetilde u_l+\widetilde v_r}{2}.
 \label{eq:seedcollision}
\end{equation}
Let us recall the result for the exchange $rl\to lr$ on the regular real XXZ branch. In the smooth contact prescription which we derive in section~\ref{sec:contactST} the scattering matrix is $S_0^{rl}=e^{-\ii g_\parallel^{(0)}(\tau_{lr})}R_\chi(f_0(\tau_{lr}))$. In the basis $\uparrow\uparrow,\uparrow\downarrow,\downarrow\uparrow,\downarrow\downarrow$ we use
\begin{equation}
 R_\chi(f)=
 \begin{pmatrix}
 1&0&0&0\\
 0&b&c&0\\
 0&c&b&0\\
 0&0&0&1
 \end{pmatrix},\qquad
 b=\frac{\sinh f}{\sinh(f-\ii\chi)},\qquad
 c=\frac{-\ii\sin\chi}{\sinh(f-\ii\chi)} .
 \label{eq:anisoR}
\end{equation}
The argument $f_0$ and the crossing parameter $\chi$ are related to the two strengths at the collision by
\begin{equation}
 \cos\chi=\frac{\cos(2g_\parallel^{(0)})}{\cos(2g_\perp^{(0)})},
 \qquad \sinh f_0=\sin\chi\cot(2g_\perp^{(0)}) .
 \label{eq:seedangles}
\end{equation}
We start on the branch connected to $0<g_\perp^{(0)}<g_\parallel^{(0)}\ll1$. The continuous choice of angles when a spectral argument is translated outside this patch is given in appendix~\ref{app:exchange}.

In the time-dependent problem we found that consistency of the exchanges fixes the crossing parameter and makes the spectral argument linear in time~\cite{TimeXXZ}. In our convention write
\begin{equation}
 \chi=\text{constant},\qquad f_0(\tau)=\alpha\tau+\beta .
 \label{eq:seedaffine}
\end{equation}
For the moment let $\alpha\ne0$. By eq.~\eqref{eq:seedcollision} we can assign one spectral parameter to each trajectory,
\begin{equation}
 \begin{gathered}
  w_L^{(0)}(\widetilde u)=\tfrac12(\alpha\widetilde u+\beta), \\
  w_R^{(0)}(\widetilde v)=-\tfrac12(\alpha\widetilde v+\beta), \\
  f_0(\tau_{lr})=w_L^{(0)}(\widetilde u_l)-w_R^{(0)}(\widetilde v_r).
 \end{gathered}
 \label{eq:seedlabels}
\end{equation}
For an exchange $ij\to ji$ the spin matrix is $R_\chi(w_j^{(0)}-w_i^{(0)})$. In particular, let a left mover $l$ scatter successively from two right movers. The difference of the two collision arguments is
\begin{align}
 f_0(\tau_{l1})-f_0(\tau_{l2})
 &=\tfrac{\alpha}{2}(\widetilde v_1-\widetilde v_2)
  =w_R^{(0)}(\widetilde v_2)-w_R^{(0)}(\widetilde v_1).
 \label{eq:originpair}
\end{align}
The left mover has dropped out. The right hand side is precisely the argument of the matrix relating the two orderings of the right movers. These two particles never collide. As in the Gross-Neveu problem, their exchange relates the amplitudes in different orderings of the factorized wavefunction.

\subsubsection*{The amplitude in one ordering}

Let $Q_0=(N,\ldots,1)$, numbering the left movers first. Write $S_0^{ij}$ for the full exchange matrix, including the scalar phase for opposite chiralities. If $Q'$ follows from $Q$ by interchanging adjacent particles $i,j$, the GBA gives
\begin{equation}
 f_0^{Q'}(\widetilde{\mathbf s})=S_0^{ij}(\widetilde{\mathbf s})f_0^Q(\widetilde{\mathbf s}),\qquad
 f_0^Q(\widetilde{\mathbf s})=\mathsf U_Q^{(0)}(\widetilde{\mathbf s})f_0^{Q_0}(\widetilde{\mathbf s}).
 \label{eq:seedexchanges}
\end{equation}
Here $\mathsf U_Q^{(0)}$ is the product of the exchanges taking $Q_0$ to $Q$. The Yang-Baxter equation ensures that the two ways of reversing the order of three particles give the same result. Together with cancellation of inverse exchanges and commutativity of exchanges of disjoint pairs this makes $\mathsf U_Q^{(0)}$ independent of the sequence.

It remains to determine $f_0^{Q_0}$. Consider a system of length $L$ with periodic boundary conditions. Let particle $i$ pass through the boundary from $X_i=L$ to $X_i=0$ at fixed $\tau$. Denote the corresponding change of the arguments by $T_i$, and by $Z_i^{(0)}$ the transport operator obtained by multiplying the bare $S$-matrices needed to return to the reference ordering. Periodicity gives
\begin{equation}
 f_0^{Q_0}(T_i\widetilde{\mathbf s})
 =Z_i^{(0)}(\widetilde{\mathbf s}) f_0^{Q_0}(\widetilde{\mathbf s}),
 \qquad T_i\widetilde{\mathbf s}
 =\widetilde{\mathbf s}+c_iL\mathbf e_i ,
 \label{eq:seedshift}
\end{equation}
where $\mathbf e_i$ is the $i$th unit vector. If we now transport a second particle $j$ around the system, we must use the new arguments in $Z_j^{(0)}$. Transporting the two particles in either order must give the same amplitude. Thus
\begin{equation}
 Z_j^{(0)}(T_i\widetilde{\mathbf s})Z_i^{(0)}(\widetilde{\mathbf s})
 =Z_i^{(0)}(T_j\widetilde{\mathbf s})Z_j^{(0)}(\widetilde{\mathbf s}).
 \label{eq:seedflat}
\end{equation}
This is the shifted consistency condition we obtained in the Kondo and Gross-Neveu problems~\cite{Kondo,TimeGN}. Separating the scalar phases in eq.~\eqref{eq:seedshift} gives the trigonometric qKZ equations for the anisotropic model~\cite{TimeXXZ}. We solve these equations in appendix~\ref{app:qkz}. For the moment we can take any solution of eq.~\eqref{eq:seedshift} and ask how it changes when we change the time of each collision.

\subsection{Generating spacetime dependence by conformal transformations}\label{sec:generate}

Introduce laboratory coordinates $t,x$ and put $u=t+x$, $v=t-x$. As in the classical construction of ref.~\cite{HLT}, let us make independent changes of the two null coordinates. In this section we denote these functions by $U,V$,
\begin{equation}
 \widetilde u=U(u),\qquad \widetilde v=V(v),\qquad
 \tau=\frac{U(u)+V(v)}{2},\qquad X=\frac{U(u)-V(v)}{2}.
 \label{eq:driveUV}
\end{equation}
We first take smooth functions with $U',V'>0$. Since $-\dd\tau^2+\dd X^2=-U'V'\dd u\,\dd v$, the transformation preserves the two families of light rays. Here we are free to choose $U,V$. In section~\ref{sec:canonical} the propagation metric of the classical currents determined the null coordinates.

\subsubsection*{The fermionic action}

It is useful to see how this change of coordinates acts on the two terms of the Hamiltonian. With $g_x^{(0)}=g_y^{(0)}=g_\perp^{(0)}$ and $g_z^{(0)}=g_\parallel^{(0)}$, the action corresponding to eqs.~\eqref{eq:gnH} and~\eqref{eq:xxzH} is
\begin{equation}
 S^{(0)}=\int\dd\widetilde u\,\dd\widetilde v\,
 \left[\ii\widetilde\psi_R^\dagger\partial_{\widetilde u}\widetilde\psi_R
 +\ii\widetilde\psi_L^\dagger\partial_{\widetilde v}\widetilde\psi_L
 -4\sum_a g_a^{(0)}(\tau)\widetilde J_R^a\widetilde J_L^a\right].
 \label{eq:seedaction}
\end{equation}
The factor four follows from $\dd\tau\,\dd X=\tfrac12\dd\widetilde u\,\dd\widetilde v$ in the integration measure. In the kinetic terms the same factor of $1/2$ cancels the two in $\partial_\tau\pm\partial_X$.

A left mover carries the coordinate $u$. Transform its field with the square root of the corresponding Jacobian, and similarly for the right mover,
\begin{equation}
 \psi_L(u,v)=\sqrt{U'(u)}\,\widetilde\psi_L(U,V),\qquad
 \psi_R(u,v)=\sqrt{V'(v)}\,\widetilde\psi_R(U,V).
 \label{eq:pullfields}
\end{equation}
The derivative in the left kinetic term is $\partial_v$ and hence does not act on $\sqrt{U'}$. We find
\begin{equation}
 \begin{gathered}
  \psi_L^\dagger\partial_v\psi_L
  =U'V'\widetilde\psi_L^\dagger\partial_{\widetilde v}\widetilde\psi_L,\qquad
  \psi_R^\dagger\partial_u\psi_R
  =U'V'\widetilde\psi_R^\dagger\partial_{\widetilde u}\widetilde\psi_R, \\
  J_L^a=U'\widetilde J_L^a,\qquad J_R^a=V'\widetilde J_R^a .
 \end{gathered}
 \label{eq:pullcurrents}
\end{equation}
Thus the product of the two currents acquires exactly the Jacobian of the kinetic terms. Using $\dd\widetilde u\,\dd\widetilde v=U'V'\dd u\,\dd v$ in eq.~\eqref{eq:seedaction} gives the same action in $u,v$, with strengths
\begin{equation}
 g_a(t,x)=g_a^{(0)}\!\left(\frac{U(t+x)+V(t-x)}2\right),\qquad
 a=\parallel,\perp .
 \label{eq:pullstrengths}
\end{equation}
In particular the two strengths at each event are evaluated at the \emph{same} transformed time. We have obtained eq.~\eqref{eq:pullstrengths} by changing variables in the bare action. In section~\ref{sec:pull} we shall verify the transformation of the wavefunction directly.

\subsubsection*{The interaction on the two light rays}

Substitution in eqs.~\eqref{eq:seedangles} and~\eqref{eq:seedaffine} now gives
\begin{equation}
 f(u,v)=\beta+\frac{\alpha}{2}\big[U(u)+V(v)\big],
 \qquad \dd\chi=0,\qquad \partial_u\partial_v f=0 .
 \label{eq:generatedf}
\end{equation}
Let us compare this result with the transformation of the renormalized sources in section~\ref{sec:conformalRG}. Suppose the original change of scale is $\sigma_0(\tau)=\sigma_*+\nu\tau$. For the very same $U,V$ as in eq.~\eqref{eq:driveUV}, eq.~\eqref{eq:rgCombined} gives
\[
 \sigma_h(u,v)=\sigma_*+\frac{\nu}{2}\big[U(u)+V(v)\big]
              -\frac12\log U'(u)-\frac12\log V'(v) .
\]
The term proportional to $\nu$ comes from evaluating the strengths at the transformed time. The logarithms enter when we restore the Minkowski metric in the renormalized functional. No such terms enter the argument $f$ in eq.~\eqref{eq:generatedf}. For example, a constant bare interaction remains constant under eq.~\eqref{eq:pullstrengths}, whereas eq.~\eqref{eq:rgConstant} can give spatially varying sources starting from constant values on a running trajectory.

To see why the two calculations nevertheless give the same mixed derivative condition, consider the two collisions of a right mover with a pair of left movers. The extra change of scale in the renormalized theory between the two collisions is the last term in eq.~\eqref{eq:rgEdge}. A second right mover encounters the same pair of left movers and gives precisely the same extra term. Thus it drops out of the difference between the changes of scale along the two trajectories. In section~\ref{sec:fourcontacts} we shall see why the wavefunction requires $\D f=0$ independently of how the strengths were obtained. Relating the change in $f$ to a displacement in RG time also requires the static calculation of section~\ref{sec:xxzrg}.

Let us now impose periodic boundary conditions on a system of length $L$ and examine the freedom we have in choosing $U$ and $V$. Recall that in the time-dependent Kondo problem~\cite{PYK,PasRG} we could add a periodic function to the spectral argument without changing its increment as an electron goes once around the system. Here each of the two particles entering a collision can carry such a function. To see this, put
\[
 U(u)=u+P_L(u),\qquad V(v)=v+P_R(v),\qquad
 P_\nu(s+L)=P_\nu(s),\quad \nu=L,R .
\]
Under $x\to x+L$ the two arguments change by $L$ and $-L$, respectively. The periodic terms do not change, so that $\tau$ stays fixed and $X$ increases by $L$. For a regular change of coordinates we may choose the two smooth functions independently subject to $1+P_\nu'(s)>0$.

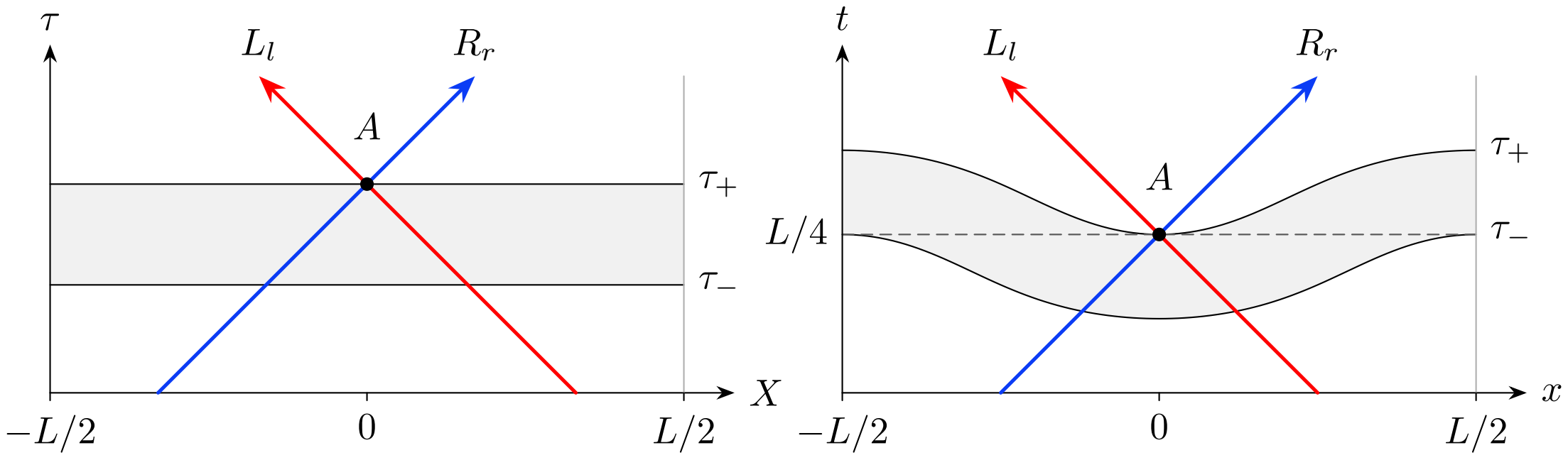
\begin{figure}[tb]
\centering
\begin{tikzpicture}[>=Stealth,font=\small,x=5.9cm,y=5.9cm,line cap=round,
  declare function={
    clockiter(\d,\q)=\d-(\d+.5*\q*cos(deg(\d))-.5)/(1-.5*\q*sin(deg(\d)));
    clockroot(\q)=clockiter(clockiter(clockiter(.5*(1-\q),\q),\q),\q);
    clockt(\x,\a)=.25+\a*clockroot(\a*cos(360*\x))/(2*pi);
  }]
% In units of L, d=2 pi (t-1/4) on the upper curve obeys
% d+cos(2 pi x) cos(d)/2=1/2. Three Newton steps give the plotted root.
\pgfmathsetmacro{\clocktop}{.25+1/(4*pi)}
\pgfmathsetmacro{\clocklow}{.25-1/(4*pi)}
\foreach \panel/\off/\xx/\tt/\hit in {1/0/X/\tau/\clocktop,2/1.25/x/t/.25}{
 \begin{scope}[shift={(\off,0)}]
 \ifnum\panel=1
  \fill[region] (-.5,\clocklow) rectangle (.5,\clocktop);
  \draw[black,thin] (-.5,\clocktop)--(.5,\clocktop) node[right] {$\tau_+$};
  \draw[black,thin] (-.5,\clocklow)--(.5,\clocklow) node[right] {$\tau_-$};
 \else
  \fill[region] plot[domain=-.5:.5,samples=101] (\x,{clockt(\x,1)})
   --plot[domain=.5:-.5,samples=101] (\x,{clockt(\x,-1)})--cycle;
  \draw[black,thin] plot[domain=-.5:.5,samples=101] (\x,{clockt(\x,1)}) node[right] {$\tau_+$};
  \draw[black,thin] plot[domain=-.5:.5,samples=101] (\x,{clockt(\x,-1)}) node[right] {$\tau_-$};
  \draw[projection] (-.5,.25) node[left] {$L/4$}--(.5,.25);
 \fi
 \draw[black,->] (-.5,0)--(.58,0) node[right] {$\xx$};
 \draw[black,->] (-.5,0)--(-.5,.55) node[above] {$\tt$};
 \draw[guideline] (.5,0)--(.5,.5);
 \foreach \p/\v in {-.5/{-L/2},0/0,.5/{L/2}}
   \draw[black] (\p,0)--(\p,-.012) node[below] {$\v$};
 \draw[blue line,->] (-\hit,0)--({.5-\hit},.5) node[above] {$R_r$};
 \draw[red line,->] (\hit,0)--({\hit-.5},.5) node[above] {$L_l$};
 \fill[black] (0,\hit) circle (1.8pt) node[above=8pt] {$A$};
 \ifnum\panel=1
  \node[panel] at (0,-.157) {(a) \enspace Time-dependent interaction};
 \else
  \node[panel] at (0,-.157) {(b) \enspace Spacetime-dependent interaction};
 \fi
 \end{scope}
}
\end{tikzpicture}
\caption{A right mover (blue) and a left mover (red) meet at $A$ in the two coordinate systems of eq.~\eqref{eq:clockex} for $\epsilon=1/2$. The shaded region lies between the curves $\tau_\pm=L/4\pm L/(4\pi)$. At the collision $(X,\tau)=(0,\tau_+)$ and $(x,t)=(0,L/4)$. Along the dashed line in (b) the laboratory time is constant, while $\tau$ changes from $\tau_+$ at the collision to $\tau_-$ at either end of the interval.}
\label{fig:spinclock}
\end{figure}

An interval of length $L$ can contain several periods of either function. If $d_\nu$ is the fundamental period of a nonconstant $P_\nu$, then $L=n_\nu d_\nu$ for some positive integer $n_\nu$. Thus $L$ is a period even when $d_\nu=L/n_\nu$ is smaller. There is no reason for the two integers to agree. For instance, take $k_\nu=2\pi n_\nu/L$ and choose
\begin{equation}
 U(u)=u+\frac{\epsilon_L}{k_L}\sin(k_Lu),\qquad
 V(v)=v+\frac{\epsilon_R}{k_R}\sin(k_Rv).
 \label{eq:sineUV}
\end{equation}
The factors of $1/k_\nu$ make $|\epsilon_\nu|<1$ sufficient for both derivatives to be positive for any choice of the harmonics. For $n_L=n_R=1$ and $\epsilon_L=\epsilon_R=\epsilon$ the addition formula for the sine gives
\begin{align}
 \tau(t,x)&=t+\frac{\epsilon L}{2\pi}
     \sin\frac{2\pi t}{L}\cos\frac{2\pi x}{L},\notag\\
 f(t,x)&=\alpha t+\beta+\frac{\alpha\epsilon L}{2\pi}
     \sin\frac{2\pi t}{L}\cos\frac{2\pi x}{L}.
 \label{eq:clockex}
\end{align}
For example, at $t=L/4$ the times entering the interactions at $x=0$ and $x=L/2$ differ by $\epsilon L/\pi$. Figure~\ref{fig:spinclock} shows how the lines of equal $\tau$ pass through these events. When $\epsilon=0$ we recover the original time-dependent interaction.

\subsection{Transformation of the many-body wavefunction}\label{sec:pull}

Consider the component of the wavefunction at positions $x_1,\ldots,x_N$ at time $t$. Under eq.~\eqref{eq:driveUV} these events generally have different times $\tau_i$. Which time should we use in eq.~\eqref{eq:seedwave}? In a given ordering this difficulty is resolved by the form of the GBA. Each particle enters the amplitude through a coordinate which is constant along its entire trajectory.
Write $s_i=t-c_ix_i$ and let
\begin{equation}
 W_i(s)=
 \begin{cases}
 U(s),&c_i=-1,\\
 V(s),&c_i=1 .
 \end{cases}
 \qquad
 \mathbf W(\mathbf s)=\big(W_1(s_1),\ldots,W_N(s_N)\big).
 \label{eq:particleW}
\end{equation}
Indeed, $\tau_i-c_i X_i=W_i(s_i)$. In the notation $z=x-t$, $\bar z=x+t$ of refs.~\cite{TimeGN,PWZW,TimeXXZ} the substitutions are $\bar z_l\to U(\bar z_l)$ and $z_r\to -V(-z_r)$. Applying eq.~\eqref{eq:pullfields} to each particle gives the following prescription for the amplitudes,
\begin{equation}
 f^Q(\mathbf s)=J_W(\mathbf s)\,f_0^Q\big(\mathbf W(\mathbf s)\big),
 \qquad J_W(\mathbf s)=\prod_{i=1}^N\sqrt{W_i'(s_i)} .
 \label{eq:pullspin}
\end{equation}
We use the ordering amplitudes on the domain of characteristic arguments where their exchange relations hold. The positions to be ordered are the original positions on the laboratory time slice. Thus
\begin{equation}
 \Psi(\mathbf x,t)=\mathsf{Alt}\sum_{Q\in S_N}
 \Theta_Q(\mathbf x)\,f^Q(\mathbf s),\qquad \mathbf s=(s_1,\ldots,s_N).
 \label{eq:spinwave}
\end{equation}

\subsubsection*{Free propagation and scattering}

Let us verify eq.~\eqref{eq:spinwave}. Between contacts the Schr\"odinger equation reads
\begin{equation}
 \left(\partial_t+\sum_{i=1}^N c_i\partial_{x_i}\right)\Psi=0.
 \label{eq:gnfree}
\end{equation}
The operator on the left annihilates each $s_i$, and therefore also every transformed argument and the factor $J_W$. This proves the equation in the interior of each ordering.
Next let a right mover pass a left mover at $(t,x)$. Their labels are $v_r=t-x$ and $u_l=t+x$. The time entering the original exchange is $[U(u_l)+V(v_r)]/2$, exactly the time entering both strengths in eq.~\eqref{eq:pullstrengths}. For the two orderings on either side of this collision we obtain
\begin{align}
 f^{\ldots lr\ldots}(\mathbf s)
 &=J_W(\mathbf s)\,S_0^{rl}\big(\mathbf W(\mathbf s)\big)
       f_0^{\ldots rl\ldots}\big(\mathbf W(\mathbf s)\big)\notag\\
 &=e^{-\ii g_\parallel(t,x)} R_\chi\big(f(u_l,v_r)\big)
       f^{\ldots rl\ldots}(\mathbf s).
 \label{eq:pullcontact}
\end{align}
In particular, the Jacobian is the same for both particle orderings at the point of interaction. The scalar phase and the spin matrix are both evaluated at the transformed collision.

Let us now repeat the calculation of eq.~\eqref{eq:originpair} for two right movers. The spectral parameters of the two chiralities are
\begin{equation}
 w_L(u)=\tfrac12\big[\alpha U(u)+\beta\big],\qquad
 w_R(v)=-\tfrac12\big[\alpha V(v)+\beta\big].
 \label{eq:STlabels}
\end{equation}
The coordinate of the left mover again drops out of the difference,
\begin{equation}
 f(u_l,v_1)-f(u_l,v_2)
 =w_R(v_2)-w_R(v_1)
 =\tfrac{\alpha}{2}\big[V(v_1)-V(v_2)\big].
 \label{eq:pairspin}
\end{equation}
In particular, the matrix relating the two orderings of the right movers is independent of which left mover scattered from them. For two left movers the argument of their exchange is $w_L(u_2)-w_L(u_1)$.

Write $w_i=w_R(v_i)$ or $w_L(u_i)$ according to the chirality and suppress the common $\chi$ in $R_\chi$. For $ij\to ji$ take $S^{ij}=\varphi_{ij} R_{ij}(w_j-w_i)$, with the phase $e^{-\ii g_\parallel}$ for $RL$, its inverse at the same event for $LR$ and unity for equal chiralities. If successive exchanges
$(i_1,j_1),\ldots,(i_m,j_m)$ take the reference ordering to $Q$, set
\begin{equation}
 \mathsf U_Q=S^{i_mj_m}\cdots S^{i_1j_1}.
 \label{eq:gnproducts}
\end{equation}
The reverse exchange cancels the forward exchange, and disjoint exchanges
commute. For three labels the two sequences reversing their order have
the same product of phases. Their spin parts agree by the Yang-Baxter
equation
\begin{equation}
 R_{ij}(a)R_{ik}(a+b)R_{jk}(b)
 =R_{jk}(b)R_{ik}(a+b)R_{ij}(a),
 \qquad a=w_j-w_i,\quad b=w_k-w_j .
 \label{eq:spinYB}
\end{equation}
The last identity follows by substitution of eq.~\eqref{eq:anisoR}. We can also read it off from the time-dependent solution. If $\alpha\ne0$ the two differences in the original problem can be varied independently by changing the three trajectories. The identity therefore continues to hold at the new arguments. This proves that $\mathsf U_Q(\mathbf s)=\mathsf U_Q^{(0)}(\mathbf W(\mathbf s))$ for every ordering and for every finite $N$.

\subsubsection*{Applying periodic boundary conditions}

We have seen how the periodic functions in section~\ref{sec:generate} change the strengths at a collision. They leave the step in the difference equations for the wavefunction unchanged. For the system to have the same length $L$ in both descriptions, we require $(\tau,X)\to(\tau,X+L)$ when $x\to x+L$. By eq.~\eqref{eq:driveUV} this is equivalent to
\begin{equation}
 U(u+L)=U(u)+L,\qquad V(v+L)=V(v)+L .
 \label{eq:lifts}
\end{equation}
Subtracting $u$ from $U(u)$ and $v$ from $V(v)$ gives precisely the two $L$-periodic functions $P_L,P_R$ introduced above. Thus the general spectral argument generated by these changes of coordinates is
\begin{equation}
 f(t,x)=\alpha t+\beta+\frac{\alpha}{2}
        \big[P_L(t+x)+P_R(t-x)\big].
 \label{eq:twoMods}
\end{equation}
At fixed $t$, let us translate the coordinate of a particle by $L$ in the positive $x$ direction. For a left mover $u$ increases by $L$ and for a right mover $v$ decreases by $L$. From eqs.~\eqref{eq:STlabels} and~\eqref{eq:lifts} both labels change by the same signed amount,
\begin{equation}
 w_L(u+L)-w_L(u)=w_R(v-L)-w_R(v)=p,\qquad
 p=\frac{\alpha L}{2} .
 \label{eq:seedstep}
\end{equation}
The factor $1/2$ follows from eq.~\eqref{eq:seedcollision}. We use $\alpha=\dd f_0/\dd\tau$ and measure $p$ in the argument of the matrix~\eqref{eq:anisoR}. In terms of $z=X-\tau$ and $\bar z=X+\tau$, the original labels are $w_R^{(0)}=(\alpha z-\beta)/2$ and $w_L^{(0)}=(\alpha\bar z+\beta)/2$. In eq.~(70) of \arxivref{2609.34248v1} the step is written as the coefficient of an individual characteristic times $L$. Here this coefficient is $\alpha/2$. Equivalently, the labels $2w_i$ have step $\alpha L$ and the argument of $R_\chi$ is half their difference. The periodic additions change the local slopes and leave the increments unchanged.

To compare the amplitude at $x_i=L$ with that at $x_i=0$, take the inverse translation $T_i\mathbf s=\mathbf s+c_i L\mathbf e_i$, where $\mathbf e_i$ is the $i$th unit vector. Equation~\eqref{eq:lifts} implies
\begin{equation}
 \mathbf W(T_i\mathbf s)=T_i\mathbf W(\mathbf s),\qquad
 J_W(T_i\mathbf s)=J_W(\mathbf s).
 \label{eq:pullwinding}
\end{equation}
We can now transform the difference equation obtained by applying periodic boundary conditions. Denote the transport operator in the laboratory by $Z_i$. Before crossing the boundary, particle $i$ encounters the other particles with arguments $\mathbf W(\mathbf s)$. After crossing it, the arguments are $\mathbf W(T_i\mathbf s)$. By eq.~\eqref{eq:pullwinding} these are precisely the arguments needed for the \emph{second} part of the product $Z_i^{(0)}$. Thus $Z_i(\mathbf s)=Z_i^{(0)}(\mathbf W(\mathbf s))$. Let us use eq.~\eqref{eq:pullspin} to compare the two sides of the transformed equation. Writing $\widetilde{\mathbf s}=\mathbf W(\mathbf s)$ we find
\begin{equation}
 f^{Q_0}(T_i\mathbf s)-Z_i(\mathbf s)f^{Q_0}(\mathbf s)
 =J_W(\mathbf s)\Big[
 f_0^{Q_0}(T_i\widetilde{\mathbf s})
 -Z_i^{(0)}(\widetilde{\mathbf s})f_0^{Q_0}(\widetilde{\mathbf s})\Big].
 \label{eq:spinwindtransform}
\end{equation}
The expression in brackets vanishes by eq.~\eqref{eq:seedshift}. Similarly $Z_j(T_i\mathbf s)=Z_j^{(0)}(T_i\mathbf W(\mathbf s))$. The two sides of the shifted identity~\eqref{eq:seedflat} consequently transform into the two sides of eq.~\eqref{wind:flat} in appendix~\ref{app:phases}. In this way the solution of the original difference equations gives a solution of the new ones, including the scalar phases.

It is instructive to compare the steps in this calculation with those in the time-dependent GBA. In the Kondo problem the coordinate of the impurity is fixed. In the Gross-Neveu problem the second particle has its own characteristic coordinate. In the present problem we can change each of these coordinates independently for the two chiralities. Table~\ref{tab:gbasteps} gives the corresponding equations.

\begin{table}[!htb]
\centering
\small
\setlength{\tabcolsep}{4pt}
\renewcommand{\arraystretch}{1.23}
\begin{tabularx}{\linewidth}{@{}Y c c c c@{}}
\toprule
 & \multicolumn{3}{c}{Time-dependent strengths} & Spacetime-dependent\\
\cmidrule(lr){2-4}
 & Kondo~\cite{Kondo} & GN~\cite{TimeGN} & $U(1)$~\cite{TimeXXZ} & strengths\\
\midrule
Ordering amplitudes & (17) & (43) & (58) & \eqref{eq:pullspin}, \eqref{eq:spinwave}\\
Pair exchanges & (19)-(21) & (44)-(46) & (59), (60) & \eqref{eq:pullcontact}, \eqref{eq:pairspin}\\
Yang-Baxter equations & (22), (23) & (47)-(50) & (61), (64) & \eqref{eq:spinYB}\\
Periodic boundary conditions & (18) & (51) & (65) & \eqref{eq:pullwinding}, \eqref{wind:Ti}\\
Transport of one particle & (24), (25) & (52), (53) & (66), (67) & \eqref{wind:product}, \eqref{wind:reference}\\
Transport of two particles & (26) & (54) & (71) & \eqref{wind:flat}\\
\bottomrule
\end{tabularx}
\caption{The steps in the GBA for the Kondo, Gross-Neveu (GN) and $U(1)$ Thirring or anisotropic current-current perturbed $SU(2)_1$ WZW ($U(1)$) models. The middle columns use the equation numbers in the preprint versions \arxivref{2505.20125v2}, \arxivref{2510.14764v1} and \arxivref{2609.34248v1}, respectively. We compare the operations on the amplitudes. The normalization of the spectral argument is specified in eqs.~\eqref{eq:seedlabels} and~\eqref{eq:seedstep}. We retain the scalar phases in the transport operators.}
\label{tab:gbasteps}
\end{table}

\subsection{Timelike, null and spacelike gradients}\label{sec:causal}

In transforming the two fermion fields we used the fact that $U$ and $V$ are increasing. Let us return to the exchange of two right movers in eq.~\eqref{eq:originpair}. In order to eliminate the left mover we only subtracted the two scattering arguments. This subtraction can be carried out even when the arguments of the scattering matrices cease to be good coordinates on spacetime.

\subsubsection*{Changing the arguments in the GBA}

Keep $\chi$ fixed and let $F_f$ and $G_f$ be two smooth real functions. Write
\begin{align}
 w_L(u)&=\tfrac{\beta}{2}+F_f(u),\qquad
 w_R(v)=-\tfrac{\beta}{2}-G_f(v),\notag\\
 f(u,v)&=w_L(u)-w_R(v)=\beta+F_f(u)+G_f(v).
 \label{eq:separatedspin}
\end{align}
For any $\alpha\ne0$ these are the labels of eq.~\eqref{eq:seedlabels} evaluated at $\widetilde u=2F_f(u)/\alpha$, $\widetilde v=2G_f(v)/\alpha$. The two strengths follow from eq.~\eqref{eq:seedangles} on the original patch and from the continuous choice of angles in eq.~\eqref{eq:exbranch} through $f=0$. On the line, wherever the original ordering amplitudes are regular and satisfy the exchange equations, put
\begin{equation}
 f^Q(\mathbf s)=B_{\rm lab}(\mathbf s)\,f_0^Q\big(\mathbf W(\mathbf s)\big),\qquad
 W_l(u)=\frac{2F_f(u)}{\alpha},\quad W_r(v)=\frac{2G_f(v)}{\alpha}.
 \label{eq:spinrelab}
\end{equation}
Here $B_{\rm lab}$ is a smooth scalar function common to all the orderings. In eq.~\eqref{eq:pullspin} it was fixed to be $J_W$ by the change of the fermion fields.
To verify eq.~\eqref{eq:spinrelab}, first observe that the free operator in eq.~\eqref{eq:gnfree} annihilates every argument and the common factor. At $x_l=x_r$ the exchange in eq.~\eqref{eq:pullcontact} uses $f(u_l,v_r)$ and the corresponding $g_\parallel$ on both sides of the substitution. Finally, eq.~\eqref{eq:pairspin} and the Yang-Baxter equation~\eqref{eq:spinYB} hold for the new labels. None of these steps involves division by a derivative of $F_f$ or $G_f$.

For example, take $G_f=0$. All the right movers now have the same spectral parameter, although they can be at different positions. Their mutual spin matrix is $R_\chi(0)=P$, the spin permutation. We must still order the particles by their positions $x_i$ in eq.~\eqref{eq:spinwave}. We can distinguish their trajectories by choosing $B_{\rm lab}$ to contain packets of disjoint support in the $v_r$'s. At a given set of positions at most one permutation of these packets contributes to the antisymmetrized wavefunction. More generally we can start with a regular spin tensor in the reference ordering and apply eq.~\eqref{eq:gnproducts} directly. This avoids evaluating a particular choice of Bethe vector at a pole or a zero. If we impose periodic boundary conditions, the reference amplitude must also satisfy the resulting difference equations, as we discuss in section~\ref{sec:wind}.

\subsubsection*{The slope of the interaction}

Let us determine which of these substitutions can be implemented by a regular change of spacetime coordinates. It suffices to examine $f$. On a patch where a strength is a locally invertible function of $f$, its gradient has the same causal character as that of $f$.
Consider first a constant slope on the line,
\begin{equation}
 f(t,x)=\beta+a_t t+a_x x,\qquad
 \eta^{\mu\nu}\partial_\mu f\,\partial_\nu f=a_x^2-a_t^2 .
 \label{eq:affineSpin}
\end{equation}
Here $\eta$ is the laboratory Minkowski metric. In eq.~\eqref{eq:spinrelab} we have simply put
\[
 W_l(u)=\frac{a_t+a_x}{\alpha}\,u,\qquad
 W_r(v)=\frac{a_t-a_x}{\alpha}\,v .
\]
For example, keeping $u$ fixed and replacing $v$ by $-v$ in the arguments of the time-dependent solution gives $f=\beta+\alpha x$. Replacing $v$ by zero gives $f=\beta+\alpha(t+x)/2$. In the first case one of the arguments changes orientation and in the second it drops out altogether.

Let us see how the same profiles appear to a moving observer. Suppose that $|a_t|>|a_x|$. An observer moving with velocity $v_{\rm B}=-a_x/a_t$ uses coordinates
\begin{equation}
 \tau=\Gamma_{\rm B}(t-v_{\rm B}x),\qquad
 X=\Gamma_{\rm B}(x-v_{\rm B}t),\qquad
 \Gamma_{\rm B}=(1-v_{\rm B}^2)^{-1/2}.
 \label{eq:spinboost}
\end{equation}
In these coordinates the coefficient of $X$ in $f$ is $\Gamma_{\rm B}(a_x+v_{\rm B}a_t)=0$. Both interactions depend only on $\tau$. If $|a_x|>|a_t|$ we can eliminate the coefficient of $\tau$ by choosing $v_{\rm B}=-a_t/a_x$. The interactions are then static and vary with $X$. At $|a_t|=|a_x|\ne0$ either choice would require a boost with unit speed. In this case $f$ depends on one null coordinate alone. More explicitly,
\begin{equation}
 f-\beta=
 \begin{cases}
 \sgn(a_t)\sqrt{a_t^2-a_x^2}\,\tau,& |a_t|>|a_x|,\\
 a_t(t\pm x),& a_x=\pm a_t,\quad a_t\ne0,\\
 \sgn(a_x)\sqrt{a_x^2-a_t^2}\,X,& |a_x|>|a_t|.
 \end{cases}
 \label{eq:slopespin}
\end{equation}
The terms timelike, null and spacelike refer to the \emph{gradient} of the interaction parameter. For example, in the first case the lines of constant interaction are spacelike. If both slopes vanish the affine profile is constant. For a general profile the gradient can also vanish at an isolated point.

For a varying slope we can use the separation in eq.~\eqref{eq:separatedspin} directly. We have
\begin{equation}
 f=\beta+F_f(u)+G_f(v),\qquad
 \eta^{\mu\nu}\partial_\mu f\,\partial_\nu f=-4F_f'(u)G_f'(v).
 \label{eq:causalspin}
\end{equation}
In a region with timelike gradient, $F_f'$ and $G_f'$ have the same nonzero sign. Choose a constant $\alpha$ of that sign and put
\begin{equation}
 U(u)=\frac{2F_f(u)}{\alpha},\qquad
 V(v)=\frac{2G_f(v)}{\alpha}.
 \label{eq:timelikeUV}
\end{equation}
Both maps are increasing and $f=\beta+\alpha\tau$. Conversely, eq.~\eqref{eq:generatedf} gives $-4F_f'G_f'=-\alpha^2U'V'<0$ for any such transformation. It follows that among the profiles in eq.~\eqref{eq:separatedspin} the ones with timelike gradient are precisely those generated locally by a regular conformal change of the two rays from an affine time dependence of nonzero slope.

In a region with spacelike gradient the signs are opposite. Choose $\alpha_X$ with the sign of $F_f'$ and take
\begin{equation}
 U(u)=\frac{2F_f(u)}{\alpha_X},\qquad
 V(v)=-\frac{2G_f(v)}{\alpha_X}.
 \label{eq:spacelikeUV}
\end{equation}
We again have $U',V'>0$, but now $f=\beta+\alpha_X X$. On an open patch with a nonzero null gradient, one derivative vanishes throughout a sufficiently small neighbourhood and $f$ is a single chiral wave. At an individual point where only one derivative vanishes, two regions of different causal character can meet.

Let us return to the harmonics in eq.~\eqref{eq:sineUV}. We now use $U,V$ as arguments in the GBA and relax the restrictions $|\epsilon_\nu|<1$. By eq.~\eqref{eq:causalspin},
\begin{equation}
 \eta^{\mu\nu}\partial_\mu f\,\partial_\nu f
 =-\alpha^2\big[1+\epsilon_L\cos(k_Lu)\big]
             \big[1+\epsilon_R\cos(k_Rv)\big].
 \label{eq:causalharmonics}
\end{equation}
For example, take $|\epsilon_L|<1$ and $\epsilon_R>1$. Follow a left mover along its trajectory, keeping $u$ fixed. At $v=0$ the gradient is timelike and at $v=L/(2n_R)$ it is spacelike. Between the two events the gradient is null where $\cos(k_Rv)=-1/\epsilon_R$. The left mover encounters two such transitions in each period $L/n_R$ of the modulation. For the equal harmonics of eq.~\eqref{eq:clockex} with $\epsilon>1$ we see the same change along $u=0$. We can choose $\beta$ so that these events lie on the regular branch. At the transition the coordinate transformation becomes singular, while the scattering matrices remain regular. Equation~\eqref{eq:spinrelab} applies on both sides and at the transition itself.

The boosts in eq.~\eqref{eq:spinboost} are statements on the line or on a local patch. Under $x\to x+L$ at fixed $t$ the boosted time changes by $-\Gamma_{\rm B}v_{\rm B}L$. In particular, an affine real $f$ with $a_x\ne0$ does not satisfy $f(t,x+L)=f(t,x)$. In section~\ref{sec:wind} we shall determine when a global change of coordinates preserves the periodic boundary conditions.

\subsection{What does the generalized Bethe ansatz require?}\label{sec:contactST}

We have obtained a solution by holding the crossing parameter fixed and changing the labels of the two particles. We now allow the two strengths to be arbitrary functions of $t,x$ and use the consistency of the exchanges to determine how the strengths are related and how the scattering argument can vary from one collision to another.

\subsubsection{The exchange fixed by the Hamiltonian}

Take the Hamiltonian in eqs.~\eqref{eq:gnH} and~\eqref{eq:xxzH} in the laboratory coordinates with prescribed $g_\parallel(t,x)$ and $g_\perp(t,x)$. Use eq.~\eqref{eq:spinwave} with unknown amplitudes. We assume that an exchange of adjacent particles acts by an invertible matrix on their two spins and depends only on the trajectories of these two particles. We require consistency for arbitrary initial spin data. In particular, we make no assumption that the matrices at different collisions are parametrized by differences of spectral parameters.

Consider two adjacent particles $i,j$.
Acting on the Heaviside step function for a given ordering, the differential
operator in~\eqref{eq:gnfree} gives
\begin{equation}
 (c_i\partial_{x_i}+c_j\partial_{x_j})\Theta(x_i-x_j)
 =(c_i-c_j)\delta(x_i-x_j).
 \label{eq:gnvelocity}
\end{equation}
For opposite chiralities there is also a contact interaction in
\eqref{eq:xxzH}. For equal chiralities both terms vanish. Thus the
Schr\"odinger equation relates the amplitudes across a right-left collision,
but leaves open how to relate the two orderings of a pair of right movers.
These particles keep their relative distance throughout the evolution.

Let a right mover $r$ pass a left mover $l$ at the event of eq.~\eqref{eq:collisionzx}. The ordering changes from $rl$ to $lr$. In terms of the two light rays this event is at $t_{lr}=(u_l+v_r)/2$, $x_{lr}=(u_l-v_r)/2$.
To calculate the exchange matrix we replace the delta function in their interaction by a smooth potential $V_\epsilon(x_r-x_l)$ of unit area and range $\epsilon$. The coefficient of this potential in eq.~\eqref{eq:xxzH} is
\[
 2\left[g_\parallel\tau_r^z\tau_l^z+
 g_\perp(\tau_r^x\tau_l^x+\tau_r^y\tau_l^y)\right].
\]
Along the two trajectories $\dd(x_r-x_l)/\dd t=2$. Thus the time integral of the potential during the collision is $1/2$. Taking $\epsilon\to0$ for smooth strengths gives
\begin{equation}
 S^{rl}=\exp\!\left\{-\ii\left[g_\parallel\tau_r^z\tau_l^z+
 g_\perp(\tau_r^x\tau_l^x+\tau_r^y\tau_l^y)\right]\right\},
 \label{eq:xxzcontact}
\end{equation}
where both strengths are evaluated at $(t_{lr},x_{lr})$.

On a parallel-spin state we obtain $e^{-\ii g_\parallel}$. On the two antiparallel states the longitudinal term gives the opposite phase and the transverse operator is twice the matrix interchanging the spins. Dividing by the parallel-spin phase gives the matrix on the left of eq.~\eqref{eq:anisoR} with
\begin{equation}
 b=e^{2\ii g_\parallel}\cos(2g_\perp),\qquad
 c=-\ii e^{2\ii g_\parallel}\sin(2g_\perp).
 \label{eq:localbc}
\end{equation}
To determine which member of the XXZ family occurs at this event, form the ratios
\begin{equation}
 \frac{1+b^2-c^2}{2b}=\frac{\cos(2g_\parallel)}{\cos(2g_\perp)},\qquad
 \frac{b}{c}=\ii\cot(2g_\perp).
 \label{eq:localinv}
\end{equation}
The corresponding ratios in eq.~\eqref{eq:anisoR} are $\cos\chi$ and $\ii\sinh f/\sin\chi$. Hence on the regular real branch connected to $0<g_\perp<g_\parallel\ll1$ we find
\begin{equation}
 \cos\chi=\frac{\cos(2g_\parallel)}{\cos(2g_\perp)},\qquad
 \sinh f=\sin\chi\cot(2g_\perp),\qquad
 0<\chi<\frac{\pi}{2},\quad f>0 .
 \label{eq:xangles}
\end{equation}
Substitution reproduces both entries in eq.~\eqref{eq:localbc}. We have recovered the parametrization~\eqref{eq:seedangles} at a single collision. At this stage both $\chi$ and $f$ can vary from one event to the next.

The factors of two in eq.~\eqref{eq:xangles} follow from the coefficient of the contact in eq.~\eqref{eq:xxzH} and the relative speed of the particles. The coefficient of $(\psi_R^\dagger\tau^a\psi_R)(\psi_L^\dagger\tau^a\psi_L)$ is $2g_a$ in our notation. The normalized matrix of the static model of ref.~\cite{PAA} has the same denominator $\sinh(f-\ii\chi)$ as in eq.~\eqref{eq:anisoR}.\footnote{For comparison with ref.~\cite{TimeXXZ}, denote the strengths multiplying $-8J_R^aJ_L^a$ in its eq.~(28) by $G_a$. For the same Hamiltonian $G_a=-g_a$. The matrix in its eq.~(52) agrees with eq.~\eqref{eq:anisoR} upon setting its crossing parameter to $\chi$ and its signed argument to $-f$. The map from the Hamiltonian strengths to these parameters is fixed here by eq.~\eqref{eq:xxzcontact}. In particular the cosine ratio contains $2G_\parallel,2G_\perp$ in this prescription, whereas eq.~(54) of the first version of that reference uses $G_\parallel,G_\perp$.}

Suppose now that we specify the initial positions of the particles and their spin tensor. For any smooth real strengths we can follow the particles and apply eq.~\eqref{eq:xxzcontact} in the order in which they meet. If the trajectories within each chirality are distinct, simultaneous collisions involve disjoint pairs and the corresponding matrices commute. This determines the evolution of the spins along the given trajectories without ever exchanging two right movers.

In the GBA we require in addition that the amplitudes in \emph{all} orderings be related by two-particle matrices, each independent of the other particles present. To compare the exchanges of a given pair of right movers obtained by scattering them off different left movers, it is convenient to choose coordinates in which the left movers stay at fixed positions.

\subsubsection{The multi-impurity Kondo problem}\label{sec:multikondo}

In the Kondo problem the electron is moving and the impurity is fixed. In the problem we are considering, both particles move. Since the trajectories of the left movers are null, no Lorentz boost can bring them to rest. We can, however, keep the equal-time slices of the laboratory and translate the origin of the spatial coordinate along a left-moving trajectory. Put
\begin{equation}
 y=x+t,\qquad T=2t,\qquad
 \Phi(\mathbf y,T)=\Psi\big(y_1-T/2,\ldots,y_N-T/2,T/2\big).
 \label{eq:Kshear}
\end{equation}
A left mover now stays at $y_l=u_l$ and a right mover follows $y_r=T-v_r$. The factor of two in $T$ gives the latter unit velocity. The length of the system is still $L$.

Let us make this change directly in the Schr\"odinger equation. Differentiating $\Phi$ at fixed $\mathbf y$ gives one half of $(\partial_t-\sum_i\partial_{x_i})\Psi$. The derivatives with respect to the positions of the left movers cancel. With $g_z=g_\parallel$ and $g_x=g_y=g_\perp$, we find
\begin{equation}
 \begin{gathered}
  \ii\partial_T\Phi
  =\left[-\ii\sum_r\partial_{y_r}
      +\sum_{r,l}\delta(y_r-u_l)\sum_{a=x,y,z}
           g_{a,l}^{(L)}(T)\,\tau_r^a\tau_l^a\right]\Phi , \\
  g_{a,l}^{(L)}(T)=g_a\big(T/2,u_l-T/2\big).
 \end{gathered}
 \label{eq:Ksites}
\end{equation}
The factor $1/2$ from the time derivative cancels the factor two in the contact potential. The integral of the regularized delta function in $T$ is now unity. Thus we recover exactly the scattering matrix in eq.~\eqref{eq:xxzcontact}, including its phase.

For each choice of distinct $u_l$, eq.~\eqref{eq:Ksites} describes a chiral anisotropic Kondo model with several impurities. The spin $\boldsymbol\tau_l/2$ at $u_l$ takes part in the scattering although its position is fixed. In the original problem the $u_l$ are particle coordinates. To construct the full bare wavefunction we retain the dependence on these coordinates and impose the fermionic antisymmetry of eq.~\eqref{eq:spinwave}.

We could equally well have put $y=t-x$, $T=2t$. The right movers would then stay at $y_r=v_r$ and the left movers would move with unit velocity along $y_l=T-u_l$. In eq.~\eqref{eq:Ksites} the kinetic term becomes $-\ii\sum_l\partial_{y_l}$ and the contact is now at $y_l=v_r$, with strength $g_a(T/2,T/2-v_r)$. This choice reverses the spatial order on an equal-time slice. We continue to label the orderings in eq.~\eqref{eq:spinwave} by increasing $x$.
Denote the scattering argument at an impurity in the two descriptions by $h_L$ and $h_R$, respectively. The subscript specifies the chirality held fixed. Since $T=u+v$, we have
\begin{equation}
 h_L(T;u_l)=f(u_l,T-u_l),\qquad
 h_R(T;v_r)=f(T-v_r,v_r).
 \label{eq:Kdrives}
\end{equation}
The two descriptions give the same $f_{lr}=f(u_l,v_r)$ at $T_{lr}=u_l+v_r$. The change of coordinates itself placed no restriction on the two strengths.

Let us now make the inverse transformation in eq.~\eqref{eq:Kshear}. An impurity at $y=u_l$ becomes a left mover at $x=u_l-t$. At the same time $T$ the strengths $g_{a,l}^{(L)}(T)$ at the different impurities are the values of $g_a(t,x)$ at the same laboratory time $t=T/2$ and at different positions $x=u_l-T/2$. Thus a spatially uniform interaction corresponds to assigning the \emph{same} time-dependent strengths to the impurities for every choice of their positions. Equality at a finite set of prescribed positions alone would give us no information about the strength elsewhere. In the isotropic limit we recover in this way the interaction in the spin sector of the chiral-invariant Gross-Neveu model, as we show in section~\ref{sec:gn}.

For a spacetime-dependent interaction the time dependence at one impurity can differ from that at another. The two are related by the requirement that we obtain the same exchange matrix for a given pair of electrons at either impurity.

\subsubsection{Three particles and the crossing parameter}\label{sec:crossing}

Let us first consider a single impurity and two electrons, as in ref.~\cite{PasRG}. In the laboratory we have two right movers, labeled by $v_1,v_2$, and a left mover $L_l$,
labeled by $u_l$. We assign $L_l$ to spin
space 3. Let $X_{12}$ relate the two orderings of the right movers. In the
factorized ansatz it is an invertible matrix acting on spins 1 and 2,
independent of all the other particles. Starting from the order $123$, we
can reach $321$ by exchanging either the first two or the last two labels
first. These are two ways of relating the same ordering amplitudes. The
order in which the left mover actually meets the two right movers is fixed
by their initial positions. Equality of the two products for arbitrary
initial spin gives
\begin{equation}
 X_{12}R_{13}^{(l1)}R_{23}^{(l2)}
 =R_{23}^{(l2)}R_{13}^{(l1)}X_{12},
 \qquad R_{r3}^{(lr)}=\big[R_{\chi_{lr}}(f_{lr})\big]_{r3}.
 \label{eq:gnInter}
\end{equation}
Here the superscript $(lr)$ specifies the event $(u_l,v_r)$ and the subscripts on the matrix specify the spin spaces on which it acts. The two right-left phases occur once on each side and cancel.

The two matrices involving spin 3 have been determined by scattering. To find the restrictions that the existence of $X_{12}$ imposes on these matrices, we start with all sixteen entries of $X_{12}$ unknown. Projecting spin 3 onto $\uparrow$ at both ends, the resulting product of the two contact matrices acts with eigenvalue one on $\uparrow\uparrow$. The other eigenvalues have modulus less than one on the branch of eq.~\eqref{eq:xangles}. It follows that $X_{12}$ cannot mix $\uparrow\uparrow$ with the remaining states. Projecting onto $\downarrow$ gives the corresponding statement for $\downarrow\downarrow$.

We can now let spin 3 enter and leave with opposite orientations. The two choices determine the same entries of $X_{12}$. Eliminating these entries, as shown in appendix~\ref{app:exchange}, gives a condition on the two contacts alone,
\begin{equation}
 \frac{1+b_{l1}^2-c_{l1}^2}{2b_{l1}}
 =\frac{1+b_{l2}^2-c_{l2}^2}{2b_{l2}},
 \label{eq:xinvariant}
\end{equation}
where $b_{lr},c_{lr}$ are the entries in eq.~\eqref{eq:anisoR} at $(u_l,v_r)$. Each side is the XXZ anisotropy at the corresponding collision. Since $v_1,v_2$ can be chosen independently, $\chi$ is constant along the trajectory of the left mover. In the coordinates of eq.~\eqref{eq:Kshear} the anisotropy is constant in time at that impurity. So far it could differ from site to site.

We can now use the other Kondo description. Repeating the calculation for two left movers and a common right mover replaces the two contact matrices by their inverses for the reversed order of the chiralities. Inversion changes $f$ to $-f$ and leaves $\cos\chi$ unchanged. We conclude that $\chi$ is constant along the second light ray as well. On our branch these two conditions fix a single crossing parameter throughout a connected region. We have thus recovered the constancy of $\chi$ without assigning a spectral parameter to any trajectory.

We can go one step further. On dividing $X_{12}$ by its common parallel-spin entry we obtain
\begin{equation}
 X_{12}=\big[R_\chi(a_l)\big]_{12},\qquad a_l=f_{l1}-f_{l2}.
 \label{eq:gnarg}
\end{equation}
Indeed, the ratio of a diagonal to an off-diagonal entry in its antiparallel block is $\ii\sinh(f_{l1}-f_{l2})/\sin\chi$. On the real axis this determines $a_l$ uniquely. The scalar factor left undetermined by eq.~\eqref{eq:gnInter} drops out of this ratio. We have inferred the exchange of two particles which never meet by scattering a third particle from both.
The restriction to a regular branch is important here. For instance, at $g_\perp=0$ all right-left contacts are diagonal and commute for arbitrary $g_\parallel(t,x)$. In that case $X_{12}=\one$ solves eq.~\eqref{eq:gnInter} and the above extraction of $a_l$ is unavailable. We discuss the scope of the test in appendix~\ref{app:exchange}.

\subsection{Four collisions and the curvature of spacetime}\label{sec:fourcontacts}

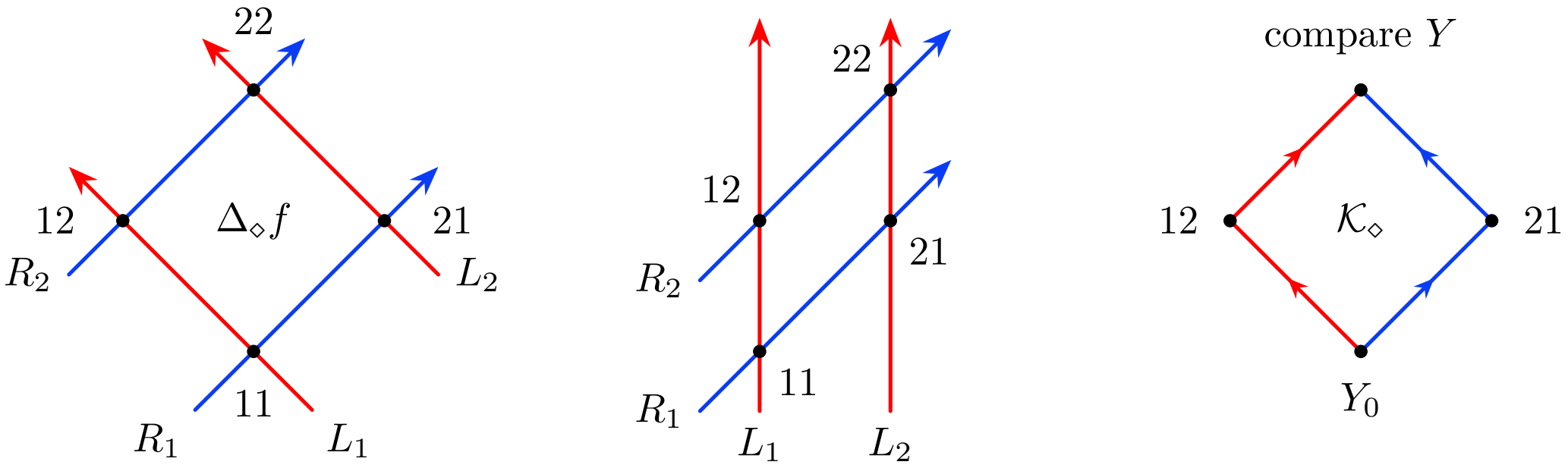
\begin{figure}[t]
\centering
\begin{tikzpicture}[x=1cm,y=1cm,>=Stealth,font=\small,line cap=round]
% (a) The labels are lr, with l the left mover and r the right mover.
\begin{scope}
 \draw[blue line,->] (-.51,-.51) node[below left=-1pt] {$R_1$} -- (1.61,1.61);
 \draw[blue line,->] (-1.61,.67) node[left] {$R_2$} -- (.45,2.73);
 \draw[red line,->] (.51,-.51) node[below right=-1pt] {$L_1$} -- (-1.61,1.61);
 \draw[red line,->] (1.61,.67) node[right] {$L_2$} -- (-.45,2.73);
 \foreach \x/\y in {0/0,1.14/1.14,0/2.28,-1.14/1.14} \node[event] at (\x,\y) {};
 \node[below=6pt] at (0,0) {$11$};
 \node[above=10pt] at (0,2.28) {$22$};
 \node[left=8pt] at (-1.14,1.14) {$12$};
 \node[right=8pt] at (1.14,1.14) {$21$};
 \node at (0,1.14) {$\D f$};
 \node[panel] at (0,-1.28) {(a) Laboratory};
\end{scope}
% (b) Left movers stationary, right movers with unit slope in (y,T).
\begin{scope}[shift={(4.98,0)}]
 \draw[red line,->] (-.57,-.52) node[below] {$L_1$} -- (-.57,2.91);
 \draw[red line,->] (.57,-.52) node[below] {$L_2$} -- (.57,2.91);
 \draw[blue line,->] (-1.09,-.52) node[left] {$R_1$} -- (1.1,1.67);
 \draw[blue line,->] (-1.09,.62) node[left] {$R_2$} -- (1.1,2.81);
 \foreach \x/\y in {-.57/0,.57/1.14,.57/2.28,-.57/1.14} \node[event] at (\x,\y) {};
 \node[below right=1pt] at (-.57,0) {$11$};
 \node[above left=1pt] at (-.57,1.14) {$12$};
 \node[below right=1pt] at (.57,1.14) {$21$};
 \node[above left=1pt] at (.57,2.28) {$22$};
 \node[panel] at (0,-1.28) {(b) Two impurities};
\end{scope}
% (c) Here the colors distinguish the two paths between the same vertices.
\begin{scope}[shift={(9.65,0)}]
 \draw[blue line,directed] (0,0)--(1.14,1.14);
 \draw[blue line,directed] (1.14,1.14)--(0,2.28);
 \draw[red line,directed] (0,0)--(-1.14,1.14);
 \draw[red line,directed] (-1.14,1.14)--(0,2.28);
 \foreach \x/\y in {0/0,1.14/1.14,0/2.28,-1.14/1.14} \node[event] at (\x,\y) {};
 \node[below=4pt] at (0,0) {$Y_0$};
 \node[above=5pt] at (0,2.28) {compare $Y$};
 \node[left=4pt] at (-1.14,1.14) {$12$};
 \node[right=4pt] at (1.14,1.14) {$21$};
 \node at (0,1.14) {$\K$};
 \node[panel] at (0,-1.28) {(c) Spectral transport};
\end{scope}
\end{tikzpicture}
\caption{The same four collisions in (a) the laboratory coordinates $(x,t)$ and (b) the coordinates $(y,T)$ of eq.~\eqref{eq:Kshear}. Time increases upwards. In (b) the left movers (red) are at rest. The two right movers (blue) pass each impurity $l$ at $T=u_l+v_1$ and $T=u_l+v_2$. In (c) the colors distinguish the two paths along which we transport $Y_0$. We first vary $u$ on the blue path through $21$ and $v$ on the red path through $12$.}
\label{fig:plaquette}
\end{figure}

Let us first keep one impurity at $u_l$ in eq.~\eqref{eq:Ksites}. The two electrons pass this impurity at $T=u_l+v_1$ and $T=u_l+v_2$. In terms of the time-dependent interaction at this site the exchange argument found in eq.~\eqref{eq:gnarg} is
\begin{equation}
 a_l=h_L(u_l+v_1;u_l)-h_L(u_l+v_2;u_l).
 \label{eq:Kpair}
\end{equation}
Now put two impurities at $u_1$ and $u_2>u_1$, as shown in figure~\ref{fig:plaquette}(a,b). An electron which passes the first impurity at $T=u_1+v_r$ passes the second at $T=u_2+v_r$. Thus to compare the exchanges of the \emph{same two electrons} we must shift both encounter times by $u_2-u_1$, keeping $v_1,v_2$ fixed. Using eq.~\eqref{eq:Kdrives} we obtain
\begin{equation}
 a_1=f_{11}-f_{12},\qquad a_2=f_{21}-f_{22},\qquad
 a_1-a_2=\D f.
 \label{eq:gnplaq}
\end{equation}
The single-impurity calculation fixes each $a_l$ separately. We can therefore evaluate their difference for any trial profile at fixed $\chi$, before imposing the requirement that the two sites give the same exchange.

We can also group the four terms in eq.~\eqref{eq:gnplaq} according to the electron whose motion we follow. In this case
\[
 a_1-a_2=(f_{22}-f_{12})-(f_{21}-f_{11}) .
\]
Here $f_{22}-f_{12}$ is the change in $f$ as electron 2 goes from the first impurity to the second, and $f_{21}-f_{11}$ is the corresponding change for electron 1. These are precisely the two edges of the plaquette compared in eq.~\eqref{eq:rgEdge}. To relate the two differences to changes of scale we still have to determine how $f$ varies along the static RG flow.

\subsubsection{The integrated curvature}

In the principal chiral model we obtained two values of the spectral coordinate $Y$ by following the two paths joining opposite vertices of the plaquette, as shown in figure~\ref{fig:plaquette}(c). Their difference was given by half the integrated curvature. To express the difference $a_1-a_2$ obtained from the four collisions in the same way, let us choose a reference value $f_*$ at fixed $\chi$ and put
\begin{equation}
 \sba=\frac{\pi}{2\chi}(f-f_*),\qquad
 \dd s_{\rm geom}^2=-e^{-2\sba}\dd u\,\dd v .
 \label{eq:xscale}
\end{equation}
We shall see in section~\ref{sec:xxzrg} how the weak-coupling flow fixes the leading behavior of the factor multiplying $f-f_*$. Since the curvature integral of this metric is $-4\D\sba$, eqs.~\eqref{eq:gnplaq} and~\eqref{eq:twoPaths} give
\begin{equation}
 a_1-a_2=-\frac{\chi}{2\pi}\K[\sba],\qquad
 Y_{u\to v}-Y_{v\to u}=\frac12\K[\sigma] .
 \label{eq:xxzcurve}
\end{equation}
The first calculation measures the change in the exchange argument of the same two electrons when we use a different impurity to determine it. The second compares two final values of a spectral coordinate transported from the same initial value. In both cases we measure the integrated curvature of the metric for the corresponding scale profile.

In the factorized wavefunction the exchange of spins 1 and 2 must be independent of the left mover used to determine it. The difference in eq.~\eqref{eq:gnplaq} must therefore vanish for arbitrary choices of the four trajectories. Combining this result with the three-particle calculation we find
\begin{equation}
 \dd\chi=0,\qquad \D f=0\quad\hbox{on every plaquette}.
 \label{eq:xflat}
\end{equation}
For smooth strengths the second condition is equivalent locally to $\partial_u\partial_v\sba=0$.
Let us express the same condition in terms of the time-dependent interactions at the two impurities. Write $h_i(T)=h_L(T;u_i)$ and let $d=u_2-u_1$. The electrons which reach the first impurity at $T_1$ and $T_2$ reach the second at $T_1+d$ and $T_2+d$, respectively. Equating the two exchange arguments in eq.~\eqref{eq:Kpair} gives
\[
 h_2(T_1+d)-h_1(T_1)=h_2(T_2+d)-h_1(T_2).
\]
Since we can vary the two arrival times independently, $h_2(T+d)-h_1(T)=C_{21}$ is independent of $T$. Thus, apart from an additive constant in the scattering argument, the time dependence at the second impurity is obtained by delaying that at the first by the time of flight of the electron.

Suppose we require the interaction at the two impurities to be identical, $h_1(T)=h_2(T)=h(T)$. Then $h(T+d)-h(T)$ must be independent of $T$. For a given pair of impurities this condition is imposed at one separation $d$. In the field theory the two positions are particle coordinates and we can vary their separation continuously. Requiring the same $h$ for all positions therefore gives $h'(T+d)=h'(T)$ for every $d$. Hence $h$ is affine in $T$. We have recovered the linear time dependence of the scattering argument for a spatially uniform interaction without imposing periodic boundary conditions.

\subsubsection*{Two independent restrictions}

Let us see what would go wrong if we imposed only one of the two conditions. In a small region of the regular branch take $f=\beta+\alpha t$ and $\chi=\chi_0+\epsilon u/\ell$, where $\ell$ is a fixed length and $\epsilon$ is dimensionless. The mixed difference vanishes on every plaquette. Two left movers scattering from one right mover nevertheless encounter different crossing parameters, in violation of the three-particle condition.

Conversely, keep $\chi=\chi_0$ and put
\begin{equation}
 f=\beta+\alpha t+\epsilon B(u)B(v).
 \label{eq:trialcoupling}
\end{equation}
At either impurity we can determine an exchange for the two right movers. Comparing the two results gives
\begin{equation}
 a_1-a_2=\epsilon\big[B(u_2)-B(u_1)\big]\big[B(v_2)-B(v_1)\big].
 \label{eq:trialobstruction}
\end{equation}
For $B(s)=s/\ell$ the discrepancy is proportional to the area of the plaquette in null coordinates. For a system of length $L$ with periodic boundary conditions, a particularly instructive choice is $B(s)=\sin(2\pi s/L)$. At \emph{every} fixed site in either description of eq.~\eqref{eq:Kdrives}, increasing $T$ by $L$ changes the scattering argument by $\alpha L/2$. Thus each site considered separately satisfies the constraint obtained by applying periodic boundary conditions in the time-dependent Kondo problem~\cite{PYK,PasRG}. Yet for $u_1=v_1=0$ and $u_2=v_2=L/4$ we obtain $a_1-a_2=\epsilon$. We can choose $\beta$ so that all four contacts are on the regular branch. Thus we can follow both electrons through the four collisions, but we cannot assign them a single exchange matrix consistent with scattering at both sites.

\subsubsection*{Recovering the two functions}

In section~\ref{sec:seed} we proposed to change the two arguments entering the time-dependent solution independently. We can now derive this form of the scattering argument directly from the consistency of the exchanges. Fix one corner $(u_0,v_0)$ in a rectangle on which the exchange test holds. Applying eq.~\eqref{eq:xflat} to the rectangle with opposite corner $(u,v)$ gives
\begin{equation}
 f(u,v)=f(u,v_0)+f(u_0,v)-f(u_0,v_0)
       \equiv w_L(u)-w_R(v).
 \label{eq:gnlabels}
\end{equation}

There is a simple way to read eq.~\eqref{eq:gnlabels} in terms of the two Kondo problems. Choose the origin at the reference event, $u_0=v_0=0$, and write $\beta=f(0,0)$. Hold a left mover fixed at the origin in the first description and a right mover fixed at the origin in the second. By eq.~\eqref{eq:Kdrives} the two scattering arguments are $h_L(T;0)=f(0,T)$ and $h_R(T;0)=f(T,0)$. Hence
\begin{equation}
 f(u,v)=h_R(u;0)+h_L(v;0)-\beta,\qquad
 h_R(0;0)=h_L(0;0)=\beta .
 \label{eq:Kreconstruct}
\end{equation}
We subtract $\beta$ since the reference collision occurs in both problems. Thus the interactions along two intersecting light rays determine the interaction at every event in the rectangle. We first add the changes in the scattering arguments and then use eq.~\eqref{eq:xangles} at the common $\chi$ to obtain the two strengths.
We can now identify $F_f(u)=h_R(u;0)-\beta$ and $G_f(v)=h_L(v;0)-\beta$ in eq.~\eqref{eq:separatedspin}. To see how the purely time-dependent case is contained in this result, impose $\partial_x f=0$. Then $F_f'(u)=G_f'(v)$ for independently variable $u,v$. Both derivatives are a constant $\alpha/2$ and we recover eq.~\eqref{eq:seedaffine}.

Thus on the regular real XXZ branch the two conditions in eq.~\eqref{eq:xflat} are necessary and sufficient locally for factorization of the bare exchanges in the GBA. Necessity follows from the three- and four-particle problems. For sufficiency, eq.~\eqref{eq:gnlabels} assigns a single spectral parameter to each trajectory and eqs.~\eqref{eq:gnproducts} and~\eqref{eq:spinYB} construct consistent amplitudes for arbitrary finite $N$. The result concerns the allowed interaction strengths. It does not require completeness of a particular set of Bethe vectors. A change of the two null coordinates with positive derivatives generates precisely the nonconstant solutions with timelike gradient on a patch, with the sign of $\alpha$ chosen as in section~\ref{sec:causal}. The substitution in the ordering amplitudes also gives the other causal cases.

There is a further geometric meaning to the two spectral labels. With the normalization in eq.~\eqref{eq:xscale} we have
\begin{equation}
 Y_{\rm q}=\frac{\pi}{2\chi}(w_L+w_R),\qquad
 \dd Y_{\rm q}=\alpha[\sba] .
 \label{eq:gndual}
\end{equation}
The difference of the two labels determines the interaction at the collision and their sum gives a potential for the geometric connection. Translating both labels by the same constant changes only the origin of $Y_{\rm q}$.

\subsection{The invariant and the running interaction strengths}\label{sec:xxzrg}

Let us first express the two conditions in eq.~\eqref{eq:xflat} in terms of the longitudinal and transverse interaction strengths in the Hamiltonian. The constancy of $\chi$ restricts $g_\parallel$ and $g_\perp$ to a curve in the plane of couplings. To follow a point on this curve, keep $\chi$ fixed and change $f$. On the branch in eq.~\eqref{eq:xangles} we have
\begin{equation}
 \cosh f=\frac{\sin(2g_\parallel)}{\sin(2g_\perp)},\qquad
 \cosh f\,\dd f=-2\sin\chi\,\csc^2(2g_\perp)\,\dd g_\perp .
 \label{eq:xdifferential}
\end{equation}
The first relation follows by squaring $\sinh f$ in eq.~\eqref{eq:xangles} and using the equation for $\cos\chi$. The second follows by differentiating $\sinh f=\sin\chi\cot(2g_\perp)$ at fixed $\chi$. Substituting $\dd f=(2\chi/\pi)\dd\sba$ gives the change of $g_\perp$, and the constancy of $\cos\chi$ then fixes the change of $g_\parallel$. We obtain
\begin{align}
 \frac{\dd g_\parallel}{\dd\sba}
 &=-\frac{\chi\cot\chi}{\pi}\sin^2(2g_\perp),\notag\\
 \frac{\dd g_\perp}{\dd\sba}
 &=-\frac{\chi}{\pi\sin\chi}\sin(2g_\parallel)\sin(2g_\perp).
 \label{eq:xflow}
\end{align}

We have obtained eq.~\eqref{eq:xflow} directly from the bare $S$-matrix without expanding either interaction strength. To compare it with the perturbative RG equations, we use the one-loop beta functions for the longitudinal and transverse interaction strengths in eq.~\eqref{eq:xxzH} derived in appendix~\ref{app:ope}. Denoting the one-loop part of $\B$ by $\B_1$, we find
\begin{equation}
 \B_1 g_\parallel=-\frac4\pi g_\perp^2,\qquad
 \B_1 g_\perp=-\frac4\pi g_\parallel g_\perp .
 \label{eq:xweak}
\end{equation}
The two equations imply $\B_1(g_\parallel^2-g_\perp^2)=0$. For $g_\parallel>g_\perp>0$, we introduce $A=\sqrt{g_\parallel^2-g_\perp^2}$ and parametrize the one-loop trajectory by $f_1$,
\begin{subequations}\label{eq:xxzcomparison}
\begin{equation}
 g_\parallel=A\coth f_1,\qquad g_\perp=A\,\operatorname{csch} f_1,
 \qquad \B_1 A=0,\qquad \B_1 f_1=\frac{4A}{\pi}.
 \label{eq:xparam}
\end{equation}
The last equality follows on substituting $g_\parallel=A\coth f_1$ in the first of eqs.~\eqref{eq:xweak}. Thus the displacement in one-loop RG time from a reference value $f_{1*}$ to $f_1$ is $\pi(f_1-f_{1*})/(4A)$.

We can now compare this expression directly with eq.~\eqref{eq:xscale}. In the one-loop solution $A$ is constant and $f_1$ changes at the rate $4A/\pi$ with RG time. In the GBA, $\chi$ is constant and $f$ changes at the rate $2\chi/\pi$ with $\sba$. This suggests replacing $A$ by $\chi/2$ and $f_1$ by $f$ in the parametrization of the two strengths in eq.~\eqref{eq:xparam}. We thus define
\begin{equation}
 \widetilde g_\parallel=\frac{\chi}{2}\coth f,\qquad
 \widetilde g_\perp=\frac{\chi}{2}\operatorname{csch} f .
 \label{eq:xxzmap}
\end{equation}
The two scattering parameters can be recovered from the new couplings since
\[
 \widetilde g_\parallel^2-\widetilde g_\perp^2=\frac{\chi^2}{4},
 \qquad
 \frac{\widetilde g_\parallel}{\widetilde g_\perp}=\cosh f .
\]
The first relation determines $\chi$ and the second determines $f$ on the branch $0<\chi<\pi/2$, $f>0$ of eq.~\eqref{eq:xangles}. The change of variables is singular at $f=0$, even though the scattering matrix is regular there.

Differentiating eq.~\eqref{eq:xxzmap} at fixed $\chi$ gives
\[
 \frac{\dd\widetilde g_\parallel}{\dd f}
 =-\frac{\chi}{2}\operatorname{csch}^2 f,\qquad
 \frac{\dd\widetilde g_\perp}{\dd f}
 =-\frac{\chi}{2}\coth f\,\operatorname{csch} f .
\]
Using $\dd f=(2\chi/\pi)\dd\sba$, we obtain
\begin{equation}
 \frac{\dd\widetilde g_\parallel}{\dd\sba}
 =-\frac{4}{\pi}\widetilde g_\perp^2,\qquad
 \frac{\dd\widetilde g_\perp}{\dd\sba}
 =-\frac{4}{\pi}\widetilde g_\parallel\widetilde g_\perp .
 \label{eq:xxzquadratic}
\end{equation}
Equations~\eqref{eq:xxzquadratic} have exactly the one-loop form of eq.~\eqref{eq:xweak}. We have used only the constancy of $\chi$ and the definition of $\sba$. The second condition in eq.~\eqref{eq:xflat} fixes the allowed spacetime dependence of $\sba$. Indeed, $\D f=0$ gives $\sba=F(u)+G(v)$ locally. For a spatially uniform interaction we recover $f=\alpha t+\beta$ and hence
\[
 \frac{\dd\sba}{\dd t}=\frac{\pi\alpha}{2\chi}.
\]
This is the common factor multiplying the two quadratic expressions in eq.~\eqref{eq:xxzquadratic} when we differentiate the couplings with respect to time. No weak-coupling expansion has entered this calculation.

To see how the new couplings are related to those in the Hamiltonian, we use eq.~\eqref{eq:xangles} to write $\operatorname{csch} f=\tan(2g_\perp)/\sin\chi$. Multiplying by $\cosh f$ from eq.~\eqref{eq:xdifferential} and using the expression for $\cos\chi$ in eq.~\eqref{eq:xangles} gives $\coth f=\cot\chi\tan(2g_\parallel)$. Thus
\begin{equation}
 \widetilde g_\parallel=\frac{\chi\cot\chi}{2}\tan(2g_\parallel),
 \qquad
 \widetilde g_\perp=\frac{\chi}{2\sin\chi}\tan(2g_\perp) .
 \label{eq:xxzbaremap}
\end{equation}
\end{subequations}
As a check, let $g_\parallel$ and $g_\perp$ approach the same value $g$ with $0<g<\pi/4$. Then $\chi\to0$ and both redefined couplings approach $\widetilde g=\tfrac12\tan(2g)$. Substituting in eq.~\eqref{eq:xxzquadratic} gives $\dd\widetilde g/\dd\sba=-4\widetilde g^2/\pi$, which is equivalent to the isotropic equation~\eqref{eq:gndg} of section~\ref{sec:gn}.

We now compare the two flows in the original strengths. Put $\epsilon=g_\parallel$ and keep $g_\perp/g_\parallel$ in a compact subinterval of $(0,1)$ as $\epsilon\to0$. Expanding eq.~\eqref{eq:xangles} gives $\chi=2A+O(\epsilon^3)$ and $f=f_1+O(\epsilon^2)$. Using $\chi\cot\chi=1-\chi^2/3+O(\chi^4)$ and $\chi/\sin\chi=1+\chi^2/6+O(\chi^4)$ in eq.~\eqref{eq:xxzbaremap}, we find
\[
 \begin{gathered}
  \widetilde g_\parallel=g_\parallel+\frac43g_\parallel g_\perp^2+O(\epsilon^5),\\
  \widetilde g_\perp=g_\perp+\frac23 g_\perp(g_\parallel^2+g_\perp^2)+O(\epsilon^5).
 \end{gathered}
\]
Thus the change of variables first affects the couplings at cubic order. The quadratic terms in eq.~\eqref{eq:xflow} agree with the one-loop beta functions~\eqref{eq:xweak} calculated in appendix~\ref{app:ope}.

Let us examine the role of the normalization in eq.~\eqref{eq:xscale}. At fixed $\chi$ we could have used $s=a(\chi)(f-f_*)$ with any nonzero $a(\chi)$. The condition on the plaquette is unchanged since $\D s=a(\chi)\D f$. On the other hand, for either strength $g_i$ we have
\[
 \frac{\dd g_i}{\dd s}
 =\frac{\pi}{2\chi\,a(\chi)}\frac{\dd g_i}{\dd\sba},
 \qquad i=\parallel,\perp .
\]
The same prefactor multiplies the derivatives of $\widetilde g_i$. For the choice of couplings in eq.~\eqref{eq:xxzmap}, retaining the coefficient $-4/\pi$ in both equations~\eqref{eq:xxzquadratic} fixes $a(\chi)=\pi/(2\chi)$. To reproduce the quadratic terms in the original strengths, the prefactor need only tend to unity. Thus the one-loop calculation fixes $a(\chi)\sim\pi/(2\chi)$ in the weak-coupling limit above. For example, $\sba$ and $(1+c\chi^2)\sba$ with $c>0$ constant give the same one-loop equations and different rates of change of the strengths at finite $\chi$.

Equations~\eqref{eq:xflow} and~\eqref{eq:xxzquadratic} describe the same exact variation of the couplings obtained from the bare $S$-matrix in the contact prescription of eq.~\eqref{eq:xxzcontact}. In eq.~\eqref{eq:xxzquadratic} we have differentiated $\widetilde g_i$ with respect to the scattering variable $\sba$. In the static theory the corresponding cutoff derivative is $\B\widetilde g_i=\sum_{j=\parallel,\perp}\bbeta^j\,\partial\widetilde g_i/\partial g_j$. The change of variables alone does not determine these static beta functions at finite coupling. To interpret the change of $\sba$ as a change of scale in the renormalized generating functional we use the source matching of section~\ref{sec:localRG} and appendix~\ref{app:matching}. At finite coupling, identifying $\sba$ with static RG time in this normalization would additionally require $\B\chi=0$ and $\B f=2\chi/\pi$ for the corresponding static beta functions.

There is an interesting point concerning the comparison of the two flows. The equations~\eqref{eq:xxzquadratic} governing the variation of $\widetilde g_\parallel$ and $\widetilde g_\perp$ with $\sba$ have precisely the one-loop form, even though we have made no weak-coupling expansion. Does the absence of higher-order terms in these equations imply that the correspondence between integrability and the RG flow is perturbative?

To understand this point it is instructive to recall how the RG equations arise in the Bethe ansatz solution of the static Kondo model~\cite{AFL}. The Kondo temperature is determined in terms of the ultraviolet cutoff and the bare exchange strength. Keeping the Kondo temperature fixed and varying the cutoff one obtains the beta function of the exchange strength. In the conventional momentum cutoff regularization the first two terms in the beta function give
\[
 \log\frac{T_0}{\mathcal D}
 =-\frac{1}{j}+\frac12\log j+O(1),
\]
where $\mathcal D$ is the bandwidth, $j$ is the dimensionless exchange strength and $T_0$ is a characteristic energy scale of the Kondo problem. In particular, the second term gives rise to a factor of $\sqrt{j}$ multiplying the exponential in the expression for $T_0$. On the other hand, this factor is absent in the expression for $T_0$ obtained in the Bethe ansatz regularization. Correspondingly, the cubic term in the beta function is absent.

To see whether this difference persists in physical quantities, Andrei, Furuya and Lowenstein~\cite{AFL} compared the impurity susceptibility obtained in the two regularizations. In the Bethe ansatz regularization the cutoff is imposed on the interacting many-body wavefunction, whereas in the momentum cutoff regularization it is imposed on the momenta of the noninteracting electrons. Denoting the dimensionless exchange strength in the former by $j_{\rm BA}$, they obtained
\[
 j=j_{\rm BA}-\frac12j_{\rm BA}^2\log j_{\rm BA}
       +O(j_{\rm BA}^2).
\]
Substituting this expression in the equation for $T_0$ we find
\[
 -\frac1j+\frac12\log j
 =-\frac{1}{j_{\rm BA}}+O(1).
\]
Thus the nonanalytic relation between the two exchange strengths accounts for the absence of the square root in the Bethe ansatz expression for $T_0$. The corresponding logarithmic correction is present in the high-temperature expansion of the impurity susceptibility, and the results obtained in the two regularizations agree in the scaling limit. We emphasize that eq.~\eqref{eq:xxzbaremap} relates two parametrizations of the same bare scattering matrix. Relating either of them to the interaction strengths in a different ultraviolet regularization is a separate problem.

There is another indication that the comparison of the integrability conditions with the RG equations can give information beyond the weak-coupling regime. Consider the spatially uniform interaction studied in ref.~\cite{TimeXXZ} in the regime in which LeClair, Rom\'an and Sierra~\cite{RGcycle} proposed a cyclic RG flow. To see how the periodicity arises, let us continue the scattering parameters in eq.~\eqref{eq:anisoR} to $\chi=\ii a$, $f=\ii\theta$, where $a>0$ is constant and $\theta=\alpha_I t+\beta_I$. Equation~\eqref{eq:xxzmap} then gives
\[
 \widetilde g_\parallel=\frac{a}{2}\cot\theta,\qquad
 \widetilde g_\perp=\frac{a}{2}\csc\theta .
\]
Both $\widetilde g_\parallel$ and $|\widetilde g_\perp|$ return to their original values upon increasing $\theta$ by $\pi$. The two expressions, however, diverge at $\theta=n\pi$.

To see whether these singularities also occur in the scattering matrix, let us substitute $\chi=\ii a$ and $f=\ii\theta$ in eq.~\eqref{eq:anisoR}. We obtain
\[
 b=\frac{\ii\sin\theta}{\sinh(a+\ii\theta)},\qquad
 c=\frac{\sinh a}{\sinh(a+\ii\theta)} .
\]
Since $|\sinh(a+\ii\theta)|^2=\sinh^2a+\sin^2\theta$, both matrix elements remain regular throughout the evolution. Further,
\[
 b(\theta+\pi)=b(\theta),\qquad
 c(\theta+\pi)=-c(\theta).
\]
Thus, after a time $\pi/|\alpha_I|$ the spin-flip matrix element $c$ of the normalized scattering matrix has changed sign. In a fixed spin basis the entire normalized scattering matrix returns to its original value only after a time $2\pi/|\alpha_I|$. The distinction between the two periods can therefore be made directly from the bare scattering matrix without making use of the RG equations.

To determine the period of the bare interaction strengths in the Hamiltonian, let us put $W(\theta)=\cosh a\sin\theta+\ii\sinh a\cos\theta$. Comparing the above expressions for $b$ and $c$ with eq.~\eqref{eq:localbc}, we choose the branch
\[
 2g_\perp=\arccos\frac{\sin\theta}{|W(\theta)|},\qquad
 2g_\parallel=\operatorname{Arg}W(\theta)\in(-\pi,\pi] .
\]
Indeed, $\sin(2g_\perp)=\sinh a/|W(\theta)|$ and $e^{2\ii g_\parallel}=W(\theta)/|W(\theta)|$ reproduce both matrix elements since $\sinh(a+\ii\theta)=\ii\,\overline{W(\theta)}$. As $\theta$ increases through $3\pi/2+2n\pi$, $2g_\parallel$ jumps from $-\pi$ to $\pi$. For a collision at the cut we first take the zero-range limit in eq.~\eqref{eq:xxzcontact} away from the cut and then approach the cut from larger values of $\theta$. Thus at the cut we take $2g_\parallel=\pi$. Between successive jumps the two strengths satisfy eq.~\eqref{eq:xflow} continued to $\chi=\ii a$. Both $\widetilde g_\parallel$ and $|\widetilde g_\perp|$ are unchanged on increasing $\theta$ by $\pi$, whereas $W(\theta+\pi)=-W(\theta)$. Thus $2g_\perp$ goes to $\pi-2g_\perp$ and $2g_\parallel$ changes by $\pm\pi$. Only after a second increase by $\pi$ do both bare strengths return to their original values. The phase $e^{-\ii g_\parallel}$ then also returns to its original value and hence the full bare $S$-matrix has period $2\pi/|\alpha_I|$.

It is interesting to compare the period of the normalized matrix with the periods obtained from the static RG equations. Let us first relate the parameter $a$ to the RG invariant $Q=-h^2/16$ of ref.~\cite{RGcycle}, where $h>0$. Dividing both strengths in eq.~\eqref{eq:xweak} by $\pi$ brings the coefficient of the quadratic terms in the two beta functions from $-4/\pi$ to $-4$, as in eq.~(9) of that reference. Thus in our normalization their one-loop invariant is $Q=(g_\parallel^2-g_\perp^2)/\pi^2$. On the other hand, putting $\chi=\ii a$ in eq.~\eqref{eq:xangles} and expanding $\cosh a=\cos(2g_\parallel)/\cos(2g_\perp)$ at weak coupling, we obtain
\[
 -\frac{h^2}{16}=Q=\frac{g_\parallel^2-g_\perp^2}{\pi^2}
 \simeq-\frac{a^2}{4\pi^2},\qquad h\simeq\frac{2a}{\pi}.
\]
The one-loop solution for the longitudinal strength has period $\pi/h$. On integrating the proposed all-orders beta functions over a complete cycle, LeClair, Rom\'an and Sierra~\cite{RGcycle} obtained a period $2\pi/h$. Thus we find the same factor of two in the two independent calculations~\cite{TimeXXZ},
\[
 \begin{aligned}
 T_{\rm weak}&=\frac{\pi}{|\alpha_I|},
 &\qquad T_{\rm exact}&=\frac{2\pi}{|\alpha_I|},\\
 \lambda_{\rm 1-loop}&=\frac{\pi}{h},
 &\qquad \lambda_{\rm all-orders}&=\frac{2\pi}{h}.
 \end{aligned}
\]
By eq.~\eqref{eq:xscale} we have $|\dd\sba/\dd t|=\pi|\alpha_I|/(2a)$. During one period $T_{\rm exact}$ we have $|\Delta\theta|=2\pi$ and hence $|\Delta\sba|=\pi^2/a$. Thus, although both bare interaction strengths return to their original values, we can determine from the change in $\sba$ how many times we have traversed the cycle. Identifying the change in $\sba$ with the change in $\ell$ at weak coupling, we thus obtain $|\dd\ell/\dd t|\simeq|\alpha_I|/h$. With this conversion the exact temporal period corresponds to the period of the proposed all-orders RG flow. The doubling of the temporal period follows independently of this conversion. Establishing the identification of the two periods throughout the cycle requires matching the RG invariant and the change of scale in the two descriptions beyond weak coupling.

\subsection{Periodic boundary conditions and the many-body wavefunction}\label{sec:wind}

\subsubsection*{The time dependence at a single impurity}

Let us now return to real $\chi$ and $f$ and consider periodicity in space. In section~\ref{sec:pull} we imposed periodic boundary conditions on the many-body wavefunction obtained by a conformal transformation of the time-dependent solution. We shall now determine how these boundary conditions restrict the two functions of the null coordinates obtained independently from the consistency of the exchanges in section~\ref{sec:fourcontacts}. It is instructive to start with a single Kondo impurity at the origin. An electron of unit velocity which scatters off the impurity at time $T$ returns to it at time $T+L$. For a constant exchange strength the periodic boundary conditions give an eigenvalue equation for the spin amplitude~\cite{STF,KBI,AndreiK,WiegmannK}. When the exchange strength depends on time, the electron can encounter a different strength on its return. The periodic boundary conditions now relate the spin amplitude at two different values of one of its arguments.

Denote the spectral argument of the electron-impurity scattering matrix at the time of the collision by $h_{\rm K}(T)$. In ref.~\cite{PYK} we found that consistency of the qKZ equations requires the change in this argument between successive encounters to be independent of $T$,
\[
 h_{\rm K}(T+L)-h_{\rm K}(T)=p_{\rm K}.
\]
Subtracting $p_{\rm K}T/L$ leaves a function of period $L$. Thus the general solution is
\[
 h_{\rm K}(T)=\frac{p_{\rm K}}{L}T+q_{\rm K}(T),\qquad
 q_{\rm K}(T+L)=q_{\rm K}(T).
\]
We refer to the solution with $q_{\rm K}$ constant as the fundamental solution.

\begin{samepage}
To see how the periodic function enters the comparison with the static RG, consider a weak antiferromagnetic exchange $J(T)\,\boldsymbol\tau_{\rm e}\cdot\boldsymbol\tau_{\rm imp}$, where $\boldsymbol\tau_{\rm e}$ and $\boldsymbol\tau_{\rm imp}$ are the Pauli matrices of the electron and the impurity. In the contact prescription of ref.~\cite{PYK} we obtain\footnote{The exchange strength in ref.~\cite{PYK} is $2J$ in our notation since the impurity spin is $\boldsymbol\tau_{\rm imp}/2$. An electron with coordinate $z=x-T$ reaches the origin at $T=-z$. Thus the function $g(z)$ of that reference is $h_{\rm K}(-z)$ here.}
\[
 h_{\rm K}(T)=\frac{1-3J^2(T)/4}{2J(T)}\simeq\frac{1}{2J(T)}.
\]
\end{samepage}
Let us now keep the interaction independent of time and change the ultraviolet cutoff from $\Lambda_*$ to $\Lambda$ at fixed Kondo temperature. Denoting the static exchange strength by $\bar J(\ell)$ we obtain from the one-loop scaling equation~\cite{AndersonScale}
\[
 \frac{1}{\bar J(\ell)}-\frac{1}{\bar J(0)}=\frac{2}{\pi}\ell,\qquad
 \ell=\log\frac{\Lambda}{\Lambda_*}.
\]
Let us take $\bar J(0)=J(0)$ and compare the two expressions for real exchange. To one-loop accuracy we obtain $J(T)$ from $\bar J(\ell)$ upon making the identification
\[
 \log\frac{\Lambda}{\Lambda_*}\ \longleftrightarrow\
 \ell_{\rm RG}(T)=\pi\big[h_{\rm K}(T)-h_{\rm K}(0)\big]
 =\omega T+P(T)-P(0),
\]
where $\omega=\pi p_{\rm K}/L$ and $P(T)=\pi q_{\rm K}(T)$. The ultraviolet cutoff in the time-dependent Hamiltonian is kept fixed throughout this calculation.\footnote{A nonlinear $\ell_{\rm RG}(T)$ changes the rate at which we traverse a given RG trajectory. For a complex exchange strength $J$, a real change of cutoff leaves $\operatorname{Im}(1/\bar J)$ unchanged at one loop. In the non-Hermitian Kondo model~\cite{TimeNHK}, integrability allows $\operatorname{Im}(1/J(T))$ to vary with time. The strengths can then pass from one RG trajectory to another. We shall encounter a similar situation in section~\ref{sec:coupled}. The identification of RG time for nonconstant $q_{\rm K}$ is also discussed in a forthcoming revision of the non-Hermitian Kondo paper.} Differentiating $J(T)=\bar J(\ell_{\rm RG}(T))$ we obtain to one-loop accuracy
\[
 \frac{\dd J}{\dd T}=-\frac{2}{\pi}J^2(T)\frac{\dd\ell_{\rm RG}}{\dd T}.
\]
Since we have nowhere divided by $\dd\ell_{\rm RG}/\dd T$, this equation holds even at a turning point of $\ell_{\rm RG}(T)$. When the derivative changes sign the exchange strength retraces the same RG trajectory.

For the fundamental solution we thus identify the logarithm of the cutoff, up to an additive constant, with a linear function of time. For the general solution we still have
\[
 \ell_{\rm RG}(T+L)-\ell_{\rm RG}(T)=\omega L .
\]
The rate at which we traverse the RG trajectory can now vary and even change sign between successive encounters with the impurity. In the anisotropic Kondo model the two exchange strengths depend on the same spectral argument~\cite{PasRG}. Keeping the anisotropy parameter of the scattering matrix fixed and adding a periodic function to this argument changes the rate at which we traverse the same curve in the plane of the two strengths.

\subsubsection*{The time dependence at different impurities}

Let us return to the Kondo problem of eq.~\eqref{eq:Ksites}. In applying the single-impurity result to several impurities, it is the condition on the change of the scattering argument between successive encounters with the same impurity that we shall use. The relation between this argument and the interaction strengths in eq.~\eqref{eq:Ksites} is fixed by the smooth contact prescription of eq.~\eqref{eq:xxzcontact}. Can we add the same periodic function to the scattering argument at two different impurities? Suppose first that we assign identical interactions to the two impurities. Imposing the single-impurity condition at each of them we can write their common scattering argument as
\[
 h(T)=\frac{p}{L}T+q(T),\qquad q(T+L)=q(T).
\]
For two impurities a distance $d$ apart the exchange condition obtained in section~\ref{sec:fourcontacts} gives
\[
 q(T+d)-q(T)=C_{21}-\frac{pd}{L}.
\]
Integrating over $0<T<L$ we find that the right hand side vanishes. Thus $d$ must also be a period of $q$. For instance, at $d=L/2$ we can use any function of period $L/2$. More generally, if $d/L=m/n$ with $m,n$ relatively prime, $L/n$ is a period of $q$. If $d/L$ is irrational, integer combinations of $d$ and $L$ are dense on the real line and a continuous $q$ must be constant.

The additional restriction on $q$ arose because we assigned identical interactions to the two impurities. Let us now allow the two interactions to vary differently in time. We keep one impurity at the origin and place the second at $y$. An electron arriving at the origin at time $T-y$ reaches the second impurity at time $T$. By the same two-impurity condition we now have
\[
 h_L(T;y)=A(y)+B(T-y),\qquad B(s)=h_L(s;0).
\]
The change $A(y)$ in the scattering argument is the same for every electron. We can determine it by following the electron which passes the origin at $T=0$. By eq.~\eqref{eq:Kdrives}, $A(y)=h_L(y;y)-h_L(0;0)=h_R(y;0)-\beta$. Putting $y=u$ and $T=u+v$ we recover $f(u,v)=A(u)+B(v)$, or equivalently eq.~\eqref{eq:Kreconstruct}. Thus, on allowing the position of the second impurity to vary, we have obtained the wave equation for $f$. It remains to impose the periodic boundary conditions on the bulk interaction.

For a single-valued real spectral argument we require $f(u+L,v-L)=f(u,v)$. Substituting eq.~\eqref{eq:Kreconstruct} and collecting the terms depending on each light ray gives
\begin{equation}
 h_R(u+L;0)-h_R(u;0)=h_L(v;0)-h_L(v-L;0)=p .
 \label{eq:Kcommon}
\end{equation}
The first difference depends only on $u$ and the second only on $v$. Since $u$ and $v$ are independent light-cone coordinates, both differences are equal to a constant $p$. We have recovered the single-impurity condition $h(T+L)-h(T)=p$ of refs.~\cite{PYK,PasRG} for each chirality. Spatial periodicity of the bulk interaction fixes the two increments to be the same.
As in the time-dependent Kondo model~\cite{PYK}, subtracting $pT/L$ leaves an arbitrary periodic function. Using the common value $\beta$ at the origin we can therefore write
\begin{equation}
 \begin{gathered}
  h_R(T;0)=\beta+\frac{p}{L}T+q_L(T),\qquad
  h_L(T;0)=\beta+\frac{p}{L}T+q_R(T), \\
  q_\nu(s+L)=q_\nu(s),\qquad q_\nu(0)=0,\qquad \nu=L,R .
 \end{gathered}
 \label{eq:Kperiodic}
\end{equation}
\begingroup\displaywidowpenalty=10000\relax
Here $q_\nu$ is carried by the \emph{moving} particle. For example, at a stationary left mover it is the right mover that supplies the varying argument $v$. Inserting these expressions in eq.~\eqref{eq:Kreconstruct} yields
\begin{equation}
 f(t,x)=\beta+\frac{2p}{L}t+q_L(t+x)+q_R(t-x).
 \label{eq:Kprofile}
\end{equation}\endgroup

Let us now compare the two functions in eq.~\eqref{eq:Kprofile} with $\ell_{\rm RG}(T)$ for a single impurity. Taking $f_*=\beta$ in eq.~\eqref{eq:xscale} we obtain
\[
 \sba(t,x)=\frac{1}{2}\big[\ell_L(t+x)+\ell_R(t-x)\big],\qquad
 \ell_a(s)=\frac{\pi}{\chi}\left[\frac{p}{L}s+q_a(s)\right],\quad a=L,R .
\]
Indeed, $\ell_L(s)=\pi[h_R(s;0)-\beta]/\chi$ and $\ell_R(s)=\pi[h_L(s;0)-\beta]/\chi$. Each function has the same form as the logarithmic change of scale at a single impurity, with the normalization now fixed by eq.~\eqref{eq:xscale}. By eq.~\eqref{eq:Kcommon} each changes by $\pi p/\chi$ when its argument increases by $L$. The separation into two functions and the equality of their increments follow from the exchange equations and the periodic boundary conditions at a fixed cutoff. Comparing with the static theory as in section~\ref{sec:xxzrg}, we identify half their sum with the logarithmic change of cutoff at one loop in the weak-coupling regime.

Let us now return to the exact scattering argument for an impurity at an arbitrary position $y=u_l$. Substituting $u=u_l$, $v=T-u_l$ in eq.~\eqref{eq:Kprofile} and using eq.~\eqref{eq:Kdrives}, we obtain
\begin{equation}
 h_L(T;u_l)=\beta+\frac{p}{L}T+q_L(u_l)+q_R(T-u_l).
 \label{eq:Kshifted}
\end{equation}
Changing the impurity changes the constant term and translates the same periodic function of time. Evaluating this expression at the two encounter times in eq.~\eqref{eq:Kpair} gives
\[
 a_l=\frac{p}{L}(v_1-v_2)+q_R(v_1)-q_R(v_2).
\]
All dependence on the impurity has dropped out. Holding the right movers fixed gives the same conclusion with the roles of the two functions interchanged. Thus we can choose the two periodic functions independently. Once chosen, they determine the interaction at \emph{every} impurity.

For example, consider the two choices
\[
 \begin{aligned}
  h^{(1)}_L(T;y)&=\beta+\frac{p}{L}T+\epsilon\sin\frac{2\pi T}{L},\\
  h^{(2)}_L(T;y)&=\beta+\frac{p}{L}T+\epsilon\sin\frac{2\pi(T-y)}{L}.
 \end{aligned}
\]
They agree at the origin and both satisfy the single-impurity condition at every $y$. Let us follow an electron which passes the origin at time $T$ and arrives at $y=L/2$ at time $T+L/2$. The changes in the two scattering arguments are
\[
 \begin{aligned}
  h^{(1)}_L(T+L/2;L/2)-h^{(1)}_L(T;0)&=\frac p2-2\epsilon\sin\frac{2\pi T}{L},\\
  h^{(2)}_L(T+L/2;L/2)-h^{(2)}_L(T;0)&=\frac p2 .
 \end{aligned}
\]
In the first case the change depends on the time of arrival of the electron. In the second the shift in the argument of the sine precisely cancels the time of flight. Transforming back to the laboratory by setting $T=2t$ and $y=t+x$ gives
\[
 \begin{aligned}
  f^{(1)}(t,x)&=\beta+\frac{2p}{L}t+\epsilon\sin\frac{4\pi t}{L},\\
  f^{(2)}(t,x)&=\beta+\frac{2p}{L}t+\epsilon\sin\frac{2\pi(t-x)}{L}.
 \end{aligned}
\]
For $\epsilon\ne0$ only the second satisfies the wave equation. The periodic function which we could add to the scattering argument of a single impurity has become a function of the coordinate of the right mover.

To see which period enters the difference equation, let us follow one electron until it returns to the same impurity. This takes $\Delta T=L$, or $\Delta t=L/2$ in the laboratory. For example, let $q_R$ have fundamental period $L/3$. By eq.~\eqref{eq:Kshifted}, $h_L$ changes by $p/3$ in time $L/3$, but the electron has then moved a distance of only $L/3$ in the $y$ coordinate. At its next encounter with the same impurity the change is $p$. The same reasoning applies for any $n_R$ and independently for any $n_L$ in the other description.
For $p\ne0$ we recover eq.~\eqref{eq:twoMods} by putting $\alpha=2p/L$ and $q_\nu=\alpha P_\nu/2$, up to the choice of additive constants. Equation~\eqref{eq:Kprofile} also applies for $p=0$, when the two periodic terms can remain nonconstant.

To determine whether all collisions can lie on the branch $f>0$ of eq.~\eqref{eq:xangles}, let us follow the interaction at a fixed point $x$ in the laboratory. By eq.~\eqref{eq:Kprofile} we have
\[
 f(t+nL,x)=f(t,x)+2np,\qquad n\in\mathbb Z .
\]
Thus for $p\ne0$ a continuous real $f$ defined for all times must pass through zero at each $x$. At such an event the angles in eq.~\eqref{eq:exbranch} give
\[
 g_\parallel=g_\perp=\frac{\pi}{4},\qquad
 b=0,\qquad c=1,\qquad S^{rl}=e^{-\ii\pi/4}P .
\]
The contact is regular and is the same for every $\chi$. The cosine ratio in eq.~\eqref{eq:xangles} is now $0/0$ and we cannot divide the last equation in~\eqref{eq:exsol} by $b_1b_2$ if either contact has $b=0$. Thus the argument establishing the necessity of eq.~\eqref{eq:xflat} applies on the regular branch. For the solution at fixed $\chi$, the matrices and their exchange identities continue smoothly through $f=0$. The weak-coupling comparison of section~\ref{sec:xxzrg} applies only where the strengths are small.

\subsubsection*{The period of the connection}

Let us relate the common increment to the geometry of the plaquette. Write $\sba=F(u)+G(v)$. With eq.~\eqref{eq:xscale} a convenient choice of the labels in eq.~\eqref{eq:gnlabels} is
\begin{equation}
 w_L(u)=\frac{f_*}{2}+\frac{2\chi}{\pi}F(u),\qquad
 w_R(v)=-\frac{f_*}{2}-\frac{2\chi}{\pi}G(v),\qquad f=w_L-w_R .
 \label{wind:labels}
\end{equation}
We may translate both labels by the same constant. From eqs.~\eqref{eq:Kprofile} and~\eqref{eq:xscale}, $F$ and $G$ each increase by $\pi p/(2\chi)$ when their respective arguments increase by $L$. The period of the connection is therefore
\begin{equation}
 \begin{gathered}
  \kern-1.5em \Pa_{\rm BA}=\Pa[\sba]=\int_0^L\partial_t\sba\,\dd x
               =2[F(s+L)-F(s)]=2[G(s+L)-G(s)],\kern-1.5em \\
  \partial_t\Pa_{\rm BA}=\int_0^L\partial_x^2\sba\,\dd x=0 .
 \end{gathered}
 \label{wind:period}
\end{equation}
Under $x\to x+L$ at fixed $t$, $u$ increases by $L$ and $v$ decreases by $L$. Equation~\eqref{wind:labels} gives
\begin{equation}
 w_L(u+L)-w_L(u)=w_R(v-L)-w_R(v)=p,\qquad
 p=\pT=\frac{\chi\Pa_{\rm BA}}{\pi} .
 \label{wind:step}
\end{equation}
Thus the change in the Kondo scattering argument between two successive encounters with one impurity agrees with the step read off from the period of the connection. For the interaction in eq.~\eqref{eq:twoMods} we find $\Pa_{\rm BA}=\pi\alpha L/(2\chi)$ and $p=\alpha L/2$, as in eq.~\eqref{eq:seedstep}.
With the more general normalization $s=a(\chi)(f-f_*)$ of section~\ref{sec:xxzrg} the same integration gives $\Pa[s]=2a(\chi)p$. The conversion factor changes with the choice of $s$, while the step $p$ in the scattering argument is unchanged.

Let us now determine which of the interactions in eq.~\eqref{eq:Kprofile} we can obtain by a conformal transformation of the time-dependent interaction on the cylinder. The two functions $F_f,G_f$ in eq.~\eqref{eq:separatedspin} each change by $p$ when their respective arguments increase by $L$. For $p\ne0$ the choice $\alpha=2p/L$ therefore gives $W_i(s+L)=W_i(s)+L$ in eq.~\eqref{eq:spinrelab}. This identity gives the required shift of the arguments in the ordered product of bare $S$-matrices. To obtain a periodic wavefunction from eq.~\eqref{eq:spinrelab} we also take $B_{\rm lab}$ to be $L$-periodic in each argument, as shown in appendix~\ref{app:seam}. For an everywhere timelike gradient both derivatives have the sign of $p$, giving a global conformal transformation with positive derivatives. A spacelike gradient everywhere would require opposite increments and is excluded for a single-valued real $f$ on the cylinder. There can still be spacelike regions, as we saw in section~\ref{sec:causal}.

For example, a nonconstant profile depending on a single null coordinate must have $p=0$. In this case the formula $\alpha=2p/L$ would give a constant time-dependent interaction and the substitutions in eq.~\eqref{eq:spinrelab} would be undefined. We shall impose periodicity directly on the ordering amplitudes. This will also give a construction valid for either sign of $p$.

\subsubsection*{The periodic wavefunction}

To impose the boundary condition we take particle $i$ from $x_i=L$ to $x_i=0$. This is the inverse translation, so that
\begin{equation}
 T_i\colon x_i\longmapsto x_i-L,\qquad
 T_i\mathbf s=\mathbf s+c_iL\mathbf e_i,\qquad
 \mathbf w(T_i\mathbf s)=\mathbf w(\mathbf s)-p\mathbf e_i .
 \label{wind:Ti}
\end{equation}
Here $\mathbf e_i$ is the $i$th coordinate vector. It is the individual label $w_i$ that changes by $-p$ in this comparison at fixed $t$. We work on branches on which the bare $S$-matrices are defined at the arguments in use, as specified in appendix~\ref{app:exchange}.

Let us number the left movers first. In the reference ordering $Q_0=(N,\ldots,1)$, particle $i$ crosses $i-1,\ldots,1$ on its way to $L$ and $N,\ldots,i+1$ on its return from $0$. Taking the ordered product of the bare $S$-matrices, including their scalar phases, gives the transport operator
\begin{equation}
 Z_i(\mathbf s)=
 \left[\prod_{k=i+1}^N S^{ik}(T_i\mathbf s)\right]
 \left[\prod_{k=1}^{i-1}S^{ik}(\mathbf s)\right].
 \label{wind:product}
\end{equation}
Here the indices increase from left to right in each product and the rightmost matrix acts first. Periodicity now gives an equation for the amplitude in the reference ordering,
\begin{equation}
 f^{Q_0}(T_i\mathbf s)=Z_i(\mathbf s)f^{Q_0}(\mathbf s).
 \label{wind:reference}
\end{equation}
The particle has returned to its place in $Q_0$. The change of its argument is still present. For $p\ne0$ separating the scalar phases as in appendix~\ref{app:phases} gives the qKZ equations of appendix~\ref{app:qkzstep}. To construct a periodic wavefunction for any $p$, we can first work with eq.~\eqref{wind:reference} itself.

For a translation $T^{\mathbf n}=\prod_i T_i^{n_i}$, denote the corresponding product of transport operators by $\mathcal Z_{\mathbf n}(\mathbf s)$. Each factor is evaluated at the current arguments. A backward step uses $Z_i(T_i^{-1}\mathbf s)^{-1}$. The compatibility condition~\eqref{wind:flat}, proved in appendix~\ref{app:phases}, makes this product independent of the order in which we transport the particles around the system.

Choose an interval of length $L$ for each $s_i$ and a smooth spin tensor $a_0(\mathbf s)$ with compact support in the interior of the product of these intervals. For given $\mathbf s$, translate each argument into the corresponding interval and transport the prescribed spin tensor back to $\mathbf s$. Inserting this amplitude in eq.~\eqref{eq:spinwave} gives
\begin{equation}
 \Psi(\mathbf x,t)=\mathsf{Alt}\sum_Q\Theta_Q(\mathbf x)\,
 \mathsf U_Q(\mathbf s)
 \sum_{\mathbf n\in\mathbb Z^N}
 \mathcal Z_{\mathbf n}(\mathbf s)^{-1}a_0(T^{\mathbf n}\mathbf s) .
 \label{wind:wave}
\end{equation}
At most one term in the inner sum contributes at any point. For example, we may take a nonzero spin tensor multiplied by smooth packets with disjoint supports modulo $L$ for particles of the same chirality. The supports then select a single permutation in the antisymmetrization. This construction also applies when $p=0$, since taking particle $i$ from $x_i=L$ to $x_i=0$ still shifts its light-cone coordinate $s_i$ by $c_iL$.

For $p\ne0$ a family of solutions in spectral variables is particularly useful for comparison with the time-dependent solutions~\cite{TimeGN,PWZW,TimeXXZ}. With $\boldsymbol\zeta=\mathbf w/p$ it reads
\begin{equation}
 f^{Q_0}(\mathbf s)=P_0(\mathbf s)\,\mathcal C(\mathbf w)\,A_0(\boldsymbol\zeta) .
 \label{wind:spectral}
\end{equation}
Here $P_0$ is $L$-periodic in each $s_i$, $\mathcal C$ accounts for the scalar phases and $A_0$ is the spin amplitude. We derive the trigonometric solution in appendix~\ref{app:off}, eq.~\eqref{wind:Jackson}. For fixed origins of the auxiliary rapidity lattices the choice of $P_0$ matters even when $A_0$ is nonzero. In appendix~\ref{app:cell} we show how to choose it so that the wavefunction survives fermionic antisymmetrization. Equation~\eqref{wind:pulled} shows explicitly how the transformation of section~\ref{sec:pull} acts on this solution. The step is fixed by the period, whereas the values of the two waves at the individual particles still enter the spin vector through $\boldsymbol\zeta$.

\subsection{The isotropic limit}\label{sec:gn}

Let both strengths approach the same $g$, with $0<g<\pi/4$. The crossing parameter goes to zero and so does $f$. It is their ratio that remains finite. By eqs.~\eqref{eq:anisoR} and~\eqref{eq:xangles},
\begin{equation}
 \frac{f}{\chi}\longrightarrow C=\cot(2g),\qquad
 R_\chi(\chi C)\longrightarrow R(C)=\frac{\ii C\one+P}{1+\ii C},
 \label{eq:xisolimit}
\end{equation}
where $P$ permutes the two spins. Including the parallel-spin phase we recover $S^{rl}=e^{-\ii g}R_{rl}(C)$ of the chiral-invariant Gross-Neveu model~\cite{TimeGN,PWZW}. We take $f_*/\chi\to C_*$ in eq.~\eqref{eq:xscale}. Using $a_1-a_2=\D f$ from eq.~\eqref{eq:gnplaq}, we divide the first relation in eq.~\eqref{eq:xxzcurve} by $\chi$ before taking the limit. We obtain
\begin{align}
 \sba&=\tfrac{\pi}{2}(C-C_*), \label{eq:gnscale}\\
 \D C&=-\frac{1}{2\pi}\K[\sba]. \label{eq:gncurve}
\end{align}
The rational exchange calculation in appendix~\ref{app:exchange}, eq.~\eqref{eq:exrat}, also gives the necessity of $\D C=0$ directly on the isotropic line. Combining this condition with the isotropic limit of eq.~\eqref{eq:xflow} gives
\begin{equation}
 \dd g=-\frac{\sin^2(2g)}{\pi}\,\dd\sba,\qquad \partial_u\partial_v\sba=0 .
 \label{eq:gndg}
\end{equation}
In the convention $\gb=2/C$ of ref.~\cite{PWZW}, this gives $\dd\gb/\dd\sba=-\gb^2/\pi$. The independent cutoff calculation of appendix~\ref{app:ope} gives
\begin{equation}
 \bbeta^g=-\frac4\pi g^2+O(g^3),\qquad
 \B C=-2\csc^2(2g)\,\bbeta^g=\frac2\pi+O(g).
 \label{eq:gnbetas}
\end{equation}
Write $C_{lr}=C(u_l,v_r)$. For bounded $C_{lr}-C_*$, taking $C_*\to+\infty$ gives $\sba=\sigma+o(1)$ at the four corners with the same choice of origin. In particular $\K[\sigma]=-\pi\D(1/g)+o(1)$, as in eq.~\eqref{eq:introedges}. The extension of eq.~\eqref{eq:gndg} to finite $g$ depends on the contact prescription.

Finally, let us take the limit of the transformation and of the difference equation obtained by applying periodic boundary conditions. Keep $U,V$ fixed and set $\alpha=\chi\alpha_{\rm rat}$ and $\beta=\chi\beta_{\rm rat}$. Dividing eq.~\eqref{eq:generatedf} by $\chi$ gives
\begin{equation}
 C(t,x)=\beta_{\rm rat}+
 \frac{\alpha_{\rm rat}}2\big[U(t+x)+V(t-x)\big].
 \label{eq:pullrat}
\end{equation}
This is the transform of $C_0(\tau)=\alpha_{\rm rat}\tau+\beta_{\rm rat}$. More generally, at fixed $\sba=F+G$ and $f_*=\chi C_*$, the two labels in eq.~\eqref{wind:labels} divided by $\chi$ become $w_L^{\rm rat}=C_*/2+2F/\pi$ and $w_R^{\rm rat}=-C_*/2-2G/\pi$. Thus
\begin{equation}
 \pR=\frac{\Pa_{\rm BA}}{\pi},\qquad \pT=\chi\pR .
 \label{wind:ratstep}
\end{equation}
For eq.~\eqref{eq:pullrat} with $U,V$ satisfying eq.~\eqref{eq:lifts} this gives $\pR=\alpha_{\rm rat}L/2$. In the notation $C_0(\tau)=2\alpha'\tau+\beta'$ this is $\alpha'L$, as in ref.~\cite{PWZW}. The two spectral arguments and the step rescale together. Taking this limit in the infinite sum for the spin amplitude requires a further argument. In appendix~\ref{app:regular} we take this limit at fixed origins of the auxiliary rapidity lattices in a region of absolute convergence and then continue the rational solution to the physical step.

\section{Spacetime variation of the one-loop RG invariants}\label{sec:coupled}

In section~\ref{sec:wzw} the two interaction strengths were functions of one spectral argument $f$. In particular any two strengths generated from a purely time-dependent interaction by a common change of coordinates satisfy
\begin{equation}
 g_a(t,x)=g_a^{(0)}\big(\tau(t,x)\big)
 \quad\Longrightarrow\quad \dd g_a\wedge\dd g_b=0 .
 \label{eq:onescalar}
\end{equation}
This follows immediately since both differentials are proportional to $\dd\tau$. Even when the gradient of $f$ changes its causal character in section~\ref{sec:causal}, the fixed crossing parameter still leaves only one running argument.

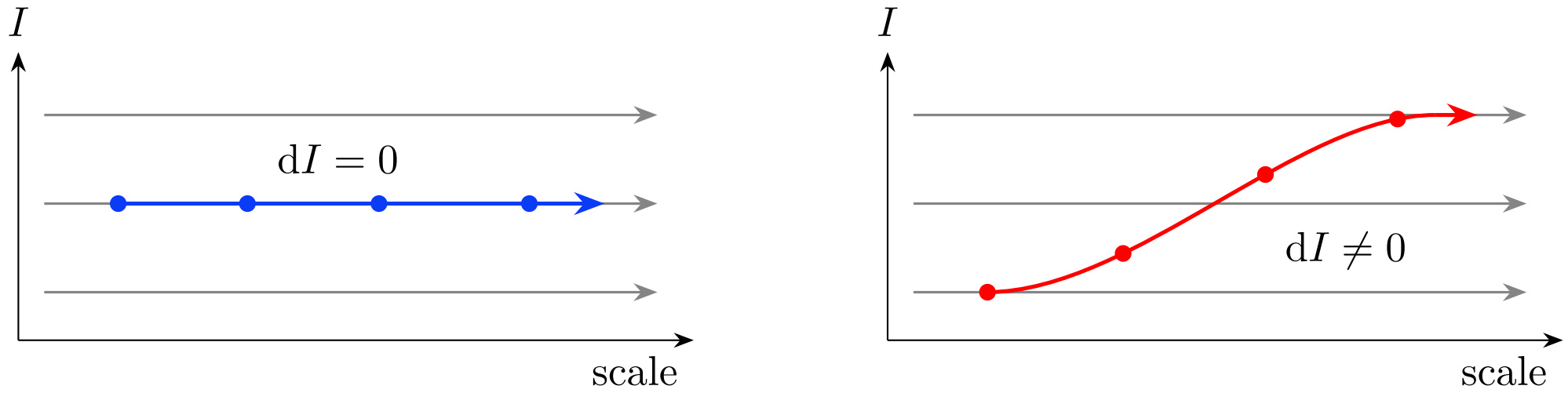
\begin{figure}[tb]
\centering
\begin{tikzpicture}[>=Stealth,x=.99cm,y=.9cm,font=\small]
\foreach \a in {0,7.4}{
 \begin{scope}[shift={(\a,0)}]
  \draw[->] (0,0)--(5.75,0) node[below left] {scale};
  \draw[->] (0,0)--(0,2.7) node[above] {$I$};
  \foreach \y in {.45,1.28,2.11}
     \draw[draw=black!48,semithick,->] (.22,\y)--(5.44,\y);
 \end{scope}}
\draw[blue line,->] (.85,1.28)--(4.99,1.28);
\foreach \x in {.85,1.95,3.07,4.35} \fill[rayblue] (\x,1.28) circle (2pt);
\node at (2.72,1.7) {$\dd I=0$};
\begin{scope}[shift={(7.4,0)}]
 \draw[red line] (.85,.45) .. controls (2.10,.46) and (3.50,2.11) .. (4.66,2.11)
   \foreach \s in {0,.3,.61,.91}{node[pos=\s,circle,fill=rayred,inner sep=0pt,minimum size=4pt] {}};
 \draw[red line,->] (4.66,2.11)--(5.02,2.11);
 \node at (3.9,.84) {$\dd I\ne0$};
\end{scope}
\node[panel] at (2.72,-.75) {(a) Fixed crossing parameter};
\node[panel] at (10.12,-.75) {(b) A varying invariant};
\end{tikzpicture}
\caption{The gray arrows are RG trajectories at fixed values of the invariant $I$. The dots represent the interaction strengths at successive points along a path in spacetime. In (a) all the points on the blue line can be reached from one reference point by changing the scale. In (b) the red curve passes from one trajectory to another. The reference strengths must also vary.}
\label{fig:orbits}
\end{figure}

Does the dependence of both strengths on a single variable $\tau$ imply that they lie on the same RG trajectory? In general the RG invariant can itself be a function of $\tau$. In section~\ref{sec:wzw} it was the constancy of the crossing parameter $\chi$ that fixed the one-loop RG invariant $A$ of eq.~\eqref{eq:xparam} throughout spacetime, since at weak coupling $\chi$ reduces to $2A$. In the non-Hermitian Kondo model~\cite{TimeNHK} we encountered a different possibility. The imaginary part of the inverse exchange strength is independent of the cutoff at one loop and yet can vary with time.
Let us express this distinction in terms of the two derivatives introduced in section~\ref{sec:rg}. The equation $\B_1 I=0$ tells us that $I$ is constant along a one-loop RG trajectory. It does not imply that $\dd I=0$ in spacetime. Indeed, the strengths at two spacetime points can lie on trajectories with different values of $I$, as illustrated in figure~\ref{fig:orbits}. We shall use the classical coupled Gross-Neveu model of \ks~\cite{KSWY} to determine what part of the variation of the strengths can be accounted for by a local change of scale when $\dd I\ne0$.

\subsection{Coupled chiral currents}

In section~6.3 of ref.~\cite{KSWY} the positions of the poles of the Lax connection determine the interaction strengths. Let us start instead with independent strengths for each pair of species. We shall require the Lax connection to be linear in the currents and use the current equations to determine both the form of the connection and the allowed spacetime dependence of the strengths.

Let $\psi_r$, $r=1,\ldots,n_L$, and $\xi_s$, $s=1,\ldots,n_R$, denote left- and right-moving fermion multiplets. Use Hermitian generators $T^a$ with $[T^a,T^b]=\ii f^{abc}T^c$ and an orthonormal basis for the invariant form. Define
\begin{equation}
 U_r^a=\psi_r^\dagger T^a\psi_r,\qquad V_s^a=\xi_s^\dagger T^a\xi_s,\qquad
 U_r=-\ii U_r^a T^a,\quad V_s=-\ii V_s^a T^a .
\end{equation}
We choose the normalization of the couplings $h_{rs}$ by writing the action as
\begin{equation}
 S=\int\dd u\,\dd v\,\left[
  \ii\sum_r\psi_r^\dagger\partial_v\psi_r+
  \ii\sum_s\xi_s^\dagger\partial_u\xi_s-
  \sum_{r,s}h_{rs}(u,v)\,U_r^a V_s^a\right].
 \label{eq:coupledS}
\end{equation}
For vanishing interactions $\psi_r$ depends only on $u$ and $\xi_s$ only on $v$. To see how this propagation enters the current equations, we work at equal time. The nonzero canonical graded brackets, together with those obtained by graded symmetry, are
\begin{align}
 \{\psi_{r\alpha}(x),\psi^\dagger_{p\beta}(y)\}_{\rm gr}
 &=-\ii\delta_{rp}\delta_{\alpha\beta}\delta(x-y),\notag\\
 \{\xi_{s\alpha}(x),\xi^\dagger_{d\beta}(y)\}_{\rm gr}
 &=-\ii\delta_{sd}\delta_{\alpha\beta}\delta(x-y).
\end{align}
For a single multiplet $\psi$ the bracket of $\psi^\dagger A\psi$ and $\psi^\dagger B\psi$ gives $-\ii\psi^\dagger[A,B]\psi$ times the delta function. Thus the two sets of currents satisfy
\begin{equation}
 \begin{gathered}
  \{U_r^a(x),U_p^b(y)\}=\delta_{rp}f^{abc}U_r^c(x)\delta(x-y), \\
  \{V_s^a(x),V_d^b(y)\}=\delta_{sd}f^{abc}V_s^c(x)\delta(x-y), \\
  \{U_r^a(x),V_s^b(y)\}=0 .
 \end{gathered}
 \label{eq:coupledPB}
\end{equation}
There is an important difference from the WZW currents of section~\ref{sec:lambda}. The classical bilinears in eq.~\eqref{eq:coupledPB} contain no spatial derivatives and their brackets have no central term. The spatial derivatives of the currents come from the brackets with the kinetic energy. Indeed, let
\begin{equation}
 P_\psi=\frac{\ii}{2}\int\dd x\,
 \left[\psi^\dagger\partial_x\psi-(\partial_x\psi^\dagger)\psi\right].
\end{equation}
Using the canonical brackets gives $\{\psi,P_\psi\}_{\rm gr}=\partial_x\psi$ and hence
$\{\psi^\dagger T^a\psi,P_\psi\}=\partial_x(\psi^\dagger T^a\psi)$. Since the Jacobian from $(t,x)$ to $(u,v)$ has absolute value two, the Hamiltonian following from eq.~\eqref{eq:coupledS} is
\begin{equation}
 H=\sum_r P_{\psi_r}-\sum_s P_{\xi_s}
      +2\int\dd x\,\sum_{r,s}h_{rs}\,U_r^aV_s^a .
 \label{eq:coupledH}
\end{equation}
For example, the interaction contributes $2\sum_s h_{rs}f^{abc}U_r^c V_s^b$ to $\partial_t U_r^a$. Combining this with the free translation and using $2\partial_v=\partial_t-\partial_x$, $2\partial_u=\partial_t+\partial_x$, we obtain
\begin{equation}
 \partial_v U_r=-\sum_s h_{rs}[U_r,V_s],\qquad
 \partial_u V_s=\sum_r h_{rs}[U_r,V_s].
 \label{eq:coupledE}
\end{equation}
The interaction transfers current from one chirality to the other. Summing over both sets of species gives $\partial_v\sum_r U_r+\partial_u\sum_s V_s=0$.

We now allow a separate spectral coefficient for each current,
\begin{equation}
 \mathcal L_x=\sum_r A_r U_r+\sum_s B_s V_s,\qquad
 \mathcal L_t=\sum_r C_r U_r+\sum_s D_s V_s .
\end{equation}
The coefficients are functions of $t,x$ and a constant spectral label $w$. The free translations give the diagonal entries $+1$ and $-1$ of the matrix $M$ in eq.~\eqref{eq:currentrows}. Thus cancellation of the spatial derivatives fixes $C_r=A_r$ and $D_s=-B_s$. It follows that $\mathcal L_u$ contains only left currents and $\mathcal L_v$ only right currents. Using eq.~\eqref{eq:coupledE} gives
\begin{equation}
 \frac{\mathcal F_{tx}}{2}
 =\sum_r(\partial_v A_r)U_r+\sum_s(\partial_u B_s)V_s
 +\sum_{r,s}\big[h_{rs}(B_s-A_r)+A_rB_s\big][U_r,V_s].
 \label{eq:coupledcurv}
\end{equation}
The first two terms are bilinear in the fermions. Each commutator is quartic and involves a particular pair of species. For independent fermion multiplets with generic non-Abelian currents their coefficients must vanish separately. On a patch where all $h_{rs},A_r,B_s$ are nonzero this gives
\begin{equation}
 A_r=A_r(u;w),\qquad B_s=B_s(v;w),\qquad
 \frac1{h_{rs}(u,v)}=\frac1{B_s(v;w)}-\frac1{A_r(u;w)} .
 \label{eq:coupledAB}
\end{equation}

The interaction strength in eq.~\eqref{eq:coupledAB} is independent of the spectral label. Evaluating the same equation at $w_0$ and subtracting, we find
\begin{equation}
 \frac1{A_r(u;w)}-\frac1{A_r(u;w_0)}
 =\frac1{B_s(v;w)}-\frac1{B_s(v;w_0)} .
\end{equation}
The left hand side is independent of $s,v$ and the right hand side is independent of $r,u$. Varying the two species and the two null coordinates independently shows that the change of every inverse coefficient is the same function of $w$ alone. For a nonconstant family we can use this function as a local spectral coordinate wherever its derivative is nonzero. Calling the new coordinate $w$ and denoting the values of $1/A_r$ and $1/B_s$ at the reference point by $-a_r(u)$ and $b_s(v)$, respectively, we obtain
\begin{equation}
 \mathcal L_u(t,x;w)=\sum_r\frac{U_r}{w-a_r(u)},\qquad
 \mathcal L_v(t,x;w)=-\sum_s\frac{V_s}{w+b_s(v)} .
 \label{eq:coupledL}
\end{equation}
Thus, starting with a connection linear in the currents, we have recovered both the simple poles and the interaction strengths of \ks~\cite{KSWY}. In our notation their result for the strengths, eq.~(6.26) of \arxivref{2607.02648v3}, reads
\begin{equation}
 q_{rs}\equiv\frac{1}{h_{rs}}=a_r(u)+b_s(v).
 \label{eq:coupledq}
\end{equation}

Conversely, for these couplings the curvature of eq.~\eqref{eq:coupledL} can be written before imposing the current equations as
\begin{equation}
 \mathcal F_{uv}=
 -\sum_r\frac{\partial_vU_r+\sum_s h_{rs}[U_r,V_s]}{w-a_r(u)}
 -\sum_s\frac{\partial_uV_s-\sum_r h_{rs}[U_r,V_s]}{w+b_s(v)} .
\end{equation}
Indeed, $\partial_v a_r=\partial_u b_s=0$ and partial fractions give the factor $1/(a_r+b_s)$ in each residue. Flatness for all $w$ thus recovers eq.~\eqref{eq:coupledE} for distinct poles. When poles of the same chirality coincide, the corresponding residue gives only the sum of their current equations. The connection describes the bilinear currents. To obtain the evolution of the individual fermions one must also specify their initial data and use their first-order equations.

There are two different four-point relations implicit in eq.~\eqref{eq:coupledq}. Let us first keep the spacetime point fixed and vary the species of the two particles. We recover the relation among the static couplings given in eq.~(6.21) of ref.~\cite{KSWY},
\begin{equation}
 q_{rs}-q_{r1}-q_{1s}+q_{11}=0 .
 \label{eq:species}
\end{equation}
Let us now keep $r,s$ fixed and compare the four collisions at the vertices of a light-cone plaquette. We find
\begin{equation}
 q_{rs}(u_1,v_1)-q_{rs}(u_1,v_2)-q_{rs}(u_2,v_1)+q_{rs}(u_2,v_2)=0 .
 \label{eq:events}
\end{equation}
Thus applying the scalar curvature test separately to each channel would miss eq.~\eqref{eq:species} and the chiral dependence of the pole positions. In fact, even eqs.~\eqref{eq:species} and~\eqref{eq:events} taken together would allow $q_{r1}-q_{11}$ to depend on $v$. The Lax equations, however, require this difference to depend on $u$ alone. We shall see that in the static theory this same difference is independent of the ultraviolet cutoff at one loop.

\subsection{Common running and chiral invariants}

The one-loop flow of the static current interactions is diagonal in the pair $(r,s)$~\cite{KSWY}. In the product of two perturbing operators, the logarithmic term renormalizing a current interaction arises from the simple pole of each chiral current algebra. The currents of different species have a regular product, so the two vertices must carry both the same $r$ and the same $s$. Contraction of the two structure constants gives the same adjoint Casimir in each channel. Denoting by $c_G$ the signed one-loop coefficient in our normalization, we have
\begin{equation}
 \B_1 h_{rs}=-c_G h_{rs}^2,\qquad \B_1 q_{rs}=c_G .
 \label{eq:coupledbeta}
\end{equation}
We take a non-Abelian simple algebra with $c_G\ne0$. Only the common coefficient in the inverse couplings enters the following decomposition.

Choose a reference value $q_*$ in channel $(1,1)$. We define the scale variable and the left- and right-moving invariants by
\begin{equation}
 \sigma=\frac{q_{11}-q_*}{c_G},\qquad
 I_r^{\rm L}=q_{r1}-q_{11},\qquad I_s^{\rm R}=q_{1s}-q_{11}.
 \label{eq:invars}
\end{equation}
Then $I_1^{\rm L}=I_1^{\rm R}=0$, $\B_1\sigma=1$, and $\B_1 I_r^{\rm L}=\B_1 I_s^{\rm R}=0$. Substituting eq.~\eqref{eq:coupledq} gives $I_r^{\rm L}=a_r-a_1$ and $I_s^{\rm R}=b_s-b_1$. Consequently
\begin{equation}
 \begin{aligned}
 q_{rs}&=q_*+c_G\sigma+I_r^{\rm L}+I_s^{\rm R},\\
 \partial_u\partial_v\sigma&=0,\qquad \partial_v I_r^{\rm L}=0,\qquad \partial_u I_s^{\rm R}=0,\\
 \bd q_{rs}&=\dd q_{rs}-c_G\dd\sigma=\dd I_r^{\rm L}+\dd I_s^{\rm R} .
 \end{aligned}
 \label{eq:coupledresult}
\end{equation}
Conversely, given a solution of eq.~\eqref{eq:coupledresult}, we can write $\sigma=F(u)+G(v)$. Setting $a_r=q_*+c_GF+I_r^{\rm L}$ and $b_s=c_GG+I_s^{\rm R}$ we recover eq.~\eqref{eq:coupledq}.

The first two lines of eq.~\eqref{eq:coupledresult} reproduce the separation into chiral and antichiral functions found by \ks~\cite{KSWY} in their description of the flow in terms of periods, eqs.~(5.45)-(5.50) of \arxivref{2607.02648v3}. To see which periods enter here, let us return to the surface defects of section~\ref{sec:introCoupled}. In the complex spectral plane the positions of the defects are the poles of the Lax connection. A period is obtained by integrating the one-form $\omega=\dd z$ from one such pole to another and is therefore just the difference of their positions. Integrating from $-b_1$ to $a_1$ gives $q_{11}$, whereas integrating from $a_1$ to $a_r$ and from $-b_s$ to $-b_1$ gives $I_r^{\rm L}$ and $I_s^{\rm R}$, respectively. The first period runs linearly with the logarithm of the cutoff at one loop and satisfies the wave equation in the spacetime-dependent model. The other two are one-loop RG invariants, one depending only on $u$ and the other only on $v$.

The last line of eq.~\eqref{eq:coupledresult} tells us what remains of the variation of each inverse strength once we have accounted for the change of scale measured by the pair $(1,1)$. For example, suppose $q_{11}=q_*$ throughout spacetime. We then have
\[
 \sigma=0,\qquad q_{rs}(u,v)=q_*+I_r^{\rm L}(u)+I_s^{\rm R}(v).
\]
Let us follow a right mover of species $1$ through two collisions with left movers of species $r$. The change in $q_{r1}$ is $I_r^{\rm L}(u_2)-I_r^{\rm L}(u_1)$, even though the pair $(1,1)$ measures no change of scale. A change of cutoff in the static model would have changed $q_{11}$ and $q_{r1}$ by the same amount.

We can now see the same transport law as in the single-trajectory examples directly in the Lax connection. From the two coefficients for the reference channel in eq.~\eqref{eq:coupledAB} form the sum of their reciprocals, with the normalization
\begin{equation}
 Y_{\rm GN}=-\frac{1}{c_G}\left(\frac{1}{A_1}+\frac{1}{B_1}\right)
       =\frac{a_1(u)-b_1(v)-2w}{c_G},\qquad
 \dd Y_{\rm GN}=\alpha[\sigma] .
 \label{eq:gnclassY}
\end{equation}
The difference of the two reciprocals gives the inverse interaction strength. Their sum gives a spectral coordinate, invariant under $a_r\to a_r+c$, $b_s\to b_s-c$, $w\to w+c$. Its transport gives the flat metric for the common displacement along the flow, while the relative pole positions within each chirality determine the invariants. Running the couplings back by this displacement leaves the reference inverse couplings $q_*+I_r^{\rm L}(u)+I_s^{\rm R}(v)$.

We saw in section~\ref{sec:introCoupled} that the RG invariants are constant for a spatially uniform solution. The spacetime dependence of the strengths can be more general than that obtained by evaluating arbitrary functions of time at a common $\tau(t,x)$. Let us take two species of each chirality and allow the scale to vary as well. The matrix of inverse strengths is
\begin{equation}
 (q_{rs})=
 \begin{pmatrix}
 q & q+I_2^{\rm R}(v)\\ q+I_2^{\rm L}(u)&q+I_2^{\rm L}(u)+I_2^{\rm R}(v)
 \end{pmatrix},\qquad q=q_*+c_G[F(u)+G(v)] .
 \label{eq:twobytwo}
\end{equation}
If $G'(I_2^{\rm L})'\ne0$, the two couplings in the first column give
\begin{equation}
 \dd q_{11}\wedge\dd q_{21}=-c_G G'(I_2^{\rm L})'\,\dd u\wedge\dd v\ne0 .
\end{equation}
This violates the necessary condition~\eqref{eq:onescalar}. Since taking the reciprocal is invertible for nonzero strengths, no change of the two null coordinates can generate this example from a single time-dependent set of couplings, even locally. Taking $I_2^{\rm L}=I_0^{\rm L}+\epsilon i(u)$ and $I_2^{\rm R}=I_0^{\rm R}+\epsilon j(v)$ with regular distinct pole positions continuously recovers a single RG trajectory at $\epsilon=0$.

\subsection{Dependence on the reference point}

In eq.~\eqref{eq:invars} we measured the change of scale in a particular channel. If we use channel $(r,s)$ instead, the scale changes by $(I_r^{\rm L}+I_s^{\rm R})/c_G$ up to a constant. This shift is again the sum of a function of $u$ and a function of $v$. Now let $c_0$ be a constant and change the origin on each trajectory by $c_0 I_2^{\rm L} I_2^{\rm R}$. We obtain
\begin{equation}
 \sigma'=\sigma+c_0 I_2^{\rm L}I_2^{\rm R},\qquad
 \partial_u\partial_v\sigma'=c_0 (I_2^{\rm L})'(I_2^{\rm R})'.
 \label{eq:refcurve}
\end{equation}
The same physical couplings are obtained by shifting the reference strengths back along the flow by the added amount. The new metric generally has curvature. Changing the reference in a way that depends on the trajectory is different from expressing the same two points on a trajectory in other coupling coordinates.

We can characterize the choices that preserve flatness for the full family. Write $\mathbf I^{\rm L}=(I_2^{\rm L},\ldots,I_{n_L}^{\rm L})$, $\mathbf I^{\rm R}=(I_2^{\rm R},\ldots,I_{n_R}^{\rm R})$. In the following sums $r=2,\ldots,n_L$ and $s=2,\ldots,n_R$. For a twice differentiable function $H(\sigma,\mathbf I^{\rm L},\mathbf I^{\rm R})$ one has
\begin{equation}
 \begin{aligned}
 \partial_u\partial_v H&=H_{\sigma\sigma}F'G'
 +\sum_s H_{\sigma I_s^{\rm R}}F'(I_s^{\rm R})' \\
 &\quad +\sum_r H_{I_r^{\rm L}\sigma}(I_r^{\rm L})'G'
 +\sum_{r,s}H_{I_r^{\rm L}I_s^{\rm R}}(I_r^{\rm L})'(I_s^{\rm R})' .
 \end{aligned}
 \label{eq:Huv}
\end{equation}
All slopes at a point can be varied independently on a regular product patch. Setting the first three coefficients to zero makes $H_\sigma$ constant. The last coefficient requires the remainder to separate. The general running coordinate with this property is therefore
\begin{equation}
 H=a\sigma+C_L(\mathbf I^{\rm L})+C_R(\mathbf I^{\rm R}),\qquad a\ne0.
 \label{eq:allowedH}
\end{equation}
Every such coordinate has vanishing mixed derivative. The normalization $\B_1 H=1$ fixes $a=1$. If the two added functions are single valued and satisfy periodic boundary conditions, their contribution to $\Pa$ is $[C_L-C_R]_{x=0}^{x=L}=0$. Both the local and global statements follow from the chiralities in eq.~\eqref{eq:coupledresult}. Thus the chiral variation of the invariants in this classical family is compatible with both the local flatness of the metric and an unchanged spectral shift $\Pa[\sigma]$.

\section{Discussion}\label{sec:discussion}

Let us return to the two questions raised after eq.~\eqref{eq:timeflow}. For the spatially uniform interaction between the two chiral currents on the regular real XXZ branch, integrability requires the crossing parameter to be constant and the scattering argument to be affine in time. On comparing with the static theory at weak coupling we found that specifying the strengths at one time fixes the one-loop RG trajectory. Further, equal intervals of time correspond to equal changes in the logarithm of the ultraviolet cutoff.

Suppose we replace $t$ by the same function $\tau(t,x)$ in all the strengths of a time-dependent solution. Any relation between the strengths which held at all times now holds at every spacetime point. To find out whether integrability requires such a relation, we started in section~\ref{sec:contactST} with two independent strengths $g_\parallel(t,x)$ and $g_\perp(t,x)$. On the regular real XXZ branch we obtained the two independent conditions of eq.~\eqref{eq:xflat},
\[
 \dd\chi=0,\qquad \D f=0 .
\]
The three-particle exchanges require the crossing parameter $\chi$ to be constant and hence restrict the strengths to a curve. Consistency at four collisions requires equal changes in the scattering argument $f$ along opposite edges of the plaquette. Both restrictions follow from the bare scattering matrices at a fixed cutoff.

Comparing with the static RG equations at weak coupling, we find that the first condition requires the one-loop invariant $g_\parallel^2-g_\perp^2$ to be constant throughout spacetime. The second gives the wave equation for the logarithmic change of scale along this trajectory. In the classical coupled Gross-Neveu model of \ks~\cite{KSWY} the one-loop RG invariants can vary from one light ray to another. As we discuss in section~\ref{sec:outlookinvariants}, the change of scale measured using any fixed pair of interacting currents still satisfies the same wave equation. Thus in both cases we find
\[
 \log\frac{\Lambda}{\Lambda_*}\ \longleftrightarrow\ \sigma(t,x),
 \qquad \Box_g\sigma=0 ,
\]
where $g$ is the metric of the spacetime in which the fields propagate. In the first case the single function $\sigma$ accounts for the entire spacetime dependence of the strengths. In the second we must also specify the variation of the invariants.

The metric determines the two families of light rays. In the massive Thirring model we followed the ratio of the two components of a Dirac spinor along these rays. In the classical models we transported the spectral argument of the Lax connection along the two paths joining opposite vertices of the plaquette. In each case we can compare the two answers for a trial interaction strength. Let $s$ denote the function of the strengths determined by this calculation. With $\widehat g=e^{-2s}g$, eqs.~\eqref{eq:relativePlaquette} and~\eqref{eq:relativeLocal} give
\[
 -2\D s=\frac12\int_\diamond\big(R[\widehat g]\,\dd V_{\widehat g}-R[g]\,\dd V_g\big)
       =\int_\diamond (\Box_g s)\,\dd V_g .
\]
Agreement on every sufficiently small plaquette therefore requires $\Box_g s=0$. If $g$ is flat, as in the Dirac equation, the rescaled metric is also flat. For a curved reference metric the two curvature densities are equal even though neither Ricci scalar need vanish.

In the classical WZW model we could follow the origin of the reference metric starting with the Hamiltonian. The central terms in the current brackets differentiate both the currents and the interaction strengths. The coefficients of the derivatives of the currents determine the velocities of propagation and hence the null curves. The terms in which a derivative acts on a strength are equally important. They enter the calculation of the Lax connection and lead to the transport equation~\eqref{eq:currentAlpha} on the same null curves. In particular one obtains the relation~\eqref{eq:trialCC} between the two curvature densities and the derivatives of the prescribed interaction without solving for either current.

There is a second way to see why these particular light rays enter the calculation. Using them to introduce conformal coordinates, we obtained the two currents on the new spatial curves. Their brackets have the same central terms as in the original Hamiltonian, and the generator of evolution in the new time is the Hamiltonian of the isotropic $\lambda$-model. This result holds for arbitrary smooth external strengths on a common region of Cauchy evolution. The restriction on the strength arises when we require a nondegenerate family of Lax connections of the form studied here. The coordinate transformation brings the propagation metric to a multiple of the Minkowski metric. Removing this common factor from the two metrics leaves the relative transport unchanged by eq.~\eqref{eq:commonWeyl}. This explains how a solution with two nonzero curvature densities in the laboratory description gives the usual flatness condition in the $\lambda$-model description.

The consistency of the solution determined a function $s$ of the strengths and required $\Box_g s=0$, independently of the static beta functions. To relate this function to the logarithm of the cutoff, let us evaluate it on a running trajectory of the static theory. Writing $\ell=\log(\Lambda/\Lambda_*)$, $s_{\rm static}(\Lambda)=s(\bar b(\ell))$ and $s_*=s_{\rm static}(\Lambda_*)$, we have
\[
 \frac{\dd s_{\rm static}}{\dd\log\Lambda}
 =(\B s)\big(\bar b(\ell)\big),\qquad
 \B s=\sum_a\bbeta^a(b)\frac{\partial s}{\partial b^a}.
\]
If $\B s=c$ is a nonzero constant on this trajectory, integration gives
\[
 s_{\rm static}(\Lambda)-s_*=c\log\frac{\Lambda}{\Lambda_*}.
\]
Let us first consider the models in which the integrability conditions fix all the RG invariants to the accuracy of the comparison. The strengths at different spacetime points then lie on the same RG trajectory. Since $c\ne0$, the value of $s$ at $(t,x)$ fixes the change of cutoff which reproduces all these strengths in the static theory. Comparing the two results we obtain
\[
 \log\frac{\Lambda}{\Lambda_*}\ \longleftrightarrow\
 \sigma(t,x)=\frac{s(t,x)-s_*}{c}.
\]
Since $\Box_g s=0$, it follows that $\Box_g\sigma=0$. In the null coordinates $u,v$ of $g$ this gives $\partial_u\partial_v\sigma=0$. Hence the change in $\sigma$ on going from $u_1$ to $u_2$ is independent of the value of $v$ at which we make the comparison.

We saw in eq.~\eqref{eq:affinetest} why varying the strengths along \emph{both} light rays tests the constancy of $\B s$. For the marginal interactions we make the comparison with the static RG at one loop. For example, the current algebra and the spectral equations determine the nonlinear dependence of $\Theta$ on $\lambda$, whereas the static calculation gives $\B_1\Theta=-2/k$ in eq.~\eqref{eq:lamBeta}. In the massive Thirring model we evaluate $\B s$ for $s=-\log(\lambda_{\rm B}/\lambda_{\rm B,*})$ keeping the dimensionless reference mass and the four-fermion coupling fixed. To scaling accuracy we obtain $c=y_m$. At a common cutoff the ratio of the two dimensionless masses is simply $\mb(t,x)/m_*$ as in eq.~\eqref{eq:massdisplacement}.

In section~9 of ref.~\cite{KSWY}, \ks{} ask why the same geometric data in four-dimensional Chern-Simons theory determine both the time dependence of the interaction strengths and their one-loop RG flow. Our two-dimensional calculation uses the static beta functions as an independent input. The change of scale allowed by the local RG is further restricted by integrability.
To see the role of the local RG of Jack and Osborn, let us return to the example in section~\ref{sec:affine} where we took $\sigma=uv/\ell_0^2$ in flat spacetime. Starting from constant sources we can move along a single RG trajectory by this amount at every point. Yet $\partial_u\partial_v\sigma=1/\ell_0^2$ and the changes of scale along opposite edges of the plaquette differ. The local RG allows this choice of $\sigma$. On the regular XXZ branch it is excluded by the four-particle condition in eq.~\eqref{eq:xflat}.

When the bare and renormalized strengths can be matched point by point as in section~\ref{sec:localRG} and appendix~\ref{app:matching}, and the scalar sources form a closed set, the local RG relates the common change of scale to the Weyl rescaling $g\to e^{-2\sigma}g$. It is the wave equation obtained from integrability which ensures that this rescaling preserves the curvature density. The local term in the generating functional in eq.~\eqref{eq:finiteJO} can survive even when the rescaled metric is flat.

Suppose now that the changes of scale along opposite edges agree. A conformal transformation $u\to U(u)$, $v\to V(v)$ changes the times of the four collisions as well as the lengths of intervals at the four vertices. On restoring the Minkowski metric, the local RG gives an additional displacement along the trajectory. Between the two collisions of a right mover this contributes $-\tfrac12\log[U'(u_2)/U'(u_1)]$ to the change in the logarithm of the scale, by eq.~\eqref{eq:rgEdge}. This contribution is independent of the coordinate $v$ of the right mover. Thus, if the changes of scale agreed for the two right movers before the transformation, they agree also after it.

In flat spacetime we can even start with constant sources on the chosen trajectory. Changing the two light-cone coordinates and restoring the Minkowski metric gives a solution of the wave equation. Conversely, given any solution $\sigma=F(u)+G(v)$, eq.~\eqref{eq:rgConverse} determines such a change of coordinates locally. The correspondence in eq.~\eqref{eq:timeflow} is the spatially uniform limit of this result for the bulk interactions. Indeed, when the strengths depend only on time in Minkowski coordinates the wave equation reduces to $\partial_t^2\sigma=0$ and hence
\begin{equation}
 \sigma=\sigma_0+\nu t,\qquad
 \frac{\dd b^a}{\dd t}=\nu\,\bbeta^a,\qquad
 \Pa[\sigma]=\nu L .
 \label{eq:homog}
\end{equation}
The choice of time in this statement matters. For $H[n,q]$ with $n$ and $q$ depending on $t$ alone the corresponding equations are
\begin{equation}
 \partial_t(N^{-1}\partial_t\Theta)=0,\qquad
 \Theta=\Theta_0+K\int_{t_0}^{t}N(t')\,\dd t',\qquad
 \Pa_{g_N}[\Theta]=KL .
 \label{eq:homogN}
\end{equation}
Thus the additive variable is affine in the time of the $\lambda$-model. For $n=1$ the same equation in laboratory time is $\dot q=K q^2(1-q)$. For spatially varying $q$ the comparison requires transforming the spatial curves as well. The null coordinates then depend on the profile. Local compatibility by itself does not guarantee a globally smooth continuation in laboratory time.

The quantum comparison follows directly from the GBA. In the massive Thirring model the marginal interaction is fixed and $\mb=m_*e^{-y_m\sigma}$ to scaling accuracy. Thus $\kappa=-y_m\nu$ and $\pv=\kappa L$ as in ref.~\cite{TimeMT}. For the anisotropic and isotropic current interactions the exact statement for spatially uniform strengths is $\sba=\sigma_{{\rm BA},0}+\nu_{\rm BA}t$. The spectral steps are $\chi\nu_{\rm BA}L/\pi$ and $\nu_{\rm BA}L/\pi$, respectively. The one-loop operator product calculation of appendix~\ref{app:ope} identifies the weak-coupling limits of these flows with the RG equations. The signed shifts depend also on the direction in which a particle crosses the boundary, as specified in eqs.~\eqref{mt:shift} and~\eqref{wind:Ti}.

To see where the weak-coupling approximation enters this comparison, let us consider the two interaction strengths in the current-current perturbation of the $SU(2)_1$ WZW model. Starting with the bare scattering matrices we obtained eq.~\eqref{eq:xflow} without expanding either strength. On expressing the same equations in terms of the interaction strengths~\eqref{eq:xxzbaremap}, we found that their dependence on $\sba(t,x)$ has precisely the form of the one-loop RG equations of the static model. Thus, given the values of the two redefined strengths at one collision, their values at any other collision on the same regular branch are obtained by integrating the one-loop RG equations between the corresponding values of $\sba$. No small coupling approximation is involved in this statement. It is when we compare the equations for the original strengths in the Hamiltonian directly with the independently calculated perturbative beta functions that we make use of the weak-coupling expansion.

The example of the static Kondo model discussed in section~\ref{sec:xxzrg} illustrates why some care is needed in interpreting this result. The beta function obtained in the Bethe ansatz regularization lacks the cubic term obtained in the conventional momentum cutoff regularization. Nevertheless, the logarithmic correction associated with this term is present in the physical susceptibility~\cite{AFL}. In the anisotropic current-current interaction we can also compare a property of the solution which requires following the interaction strengths through the strong-coupling region. In the regime of cyclic RG flows, we found that, with the branch prescription of section~\ref{sec:xxzrg}, both the bare interaction strengths in the Hamiltonian and the full bare $S$-matrix have twice the period of the longitudinal interaction strength obtained from the one-loop equations~\cite{TimeXXZ}. Interestingly, LeClair, Rom\'an and Sierra~\cite{RGcycle} obtained the same factor of two on comparing the period of the proposed all-orders RG flow with that of the one-loop solution for the longitudinal strength.

It would thus be interesting to determine the change of scale directly from the physical quantities of the static model. For instance, in the isotropic model we obtained the cutoff dependence of the Bethe coupling by keeping the mass gap fixed~\cite{PWZW}. In the anisotropic model we would have to follow the cutoff dependence of two independent interaction strengths. Keeping the physical mass scale and anisotropy fixed, do we obtain $\B\chi=0$ and $\B f=2\chi/\pi$ in the regularization used to construct the many-body wavefunction? This would allow us to compare the logarithmic change of cutoff obtained from the static Bethe ansatz with the function $\sba(t,x)$ determined independently from the consistency of the spacetime-dependent many-body wavefunction.

To understand why the scattering argument $f$ is a linear function of time for the spatially uniform interaction between the two chiral currents, it is instructive to return to the Kondo problem. At a single impurity the electron returns after a time $L$. The logarithmic change of scale inferred at weak coupling from the real exchange strength is $\ell_{\rm RG}(T)=\omega T+P(T)-P(0)$, where $P(T+L)=P(T)$. Thus two intervals of the same duration can give different changes of scale, although the change between successive encounters is always $\omega L$. Let us now consider the impurities of eq.~\eqref{eq:Ksites}. If two impurities a distance $d$ apart have identical interactions, consistency of the exchange of two electrons requires the change in the scattering argument over a time $d$ to be independent of the time of arrival. For the spatially uniform bulk interaction this holds for every $d$.

If we allow the strengths to depend on position, an electron carries the same value of $q_R$ from one impurity to the next, as in eq.~\eqref{eq:Kshifted}. In the laboratory the electron and the impurity are a right mover and a left mover. Each can carry its own periodic function. In fact, taking $f_*=\beta$ in eq.~\eqref{eq:xscale}, we obtain from eq.~\eqref{eq:Kprofile}
\[
 \sba(t,x)=\nu_{\rm BA}t+
 \frac{\pi}{2\chi}\big[q_L(t+x)+q_R(t-x)\big],\qquad
 \nu_{\rm BA}=\frac{\pi p}{\chi L}.
\]
In eq.~\eqref{eq:Kshifted} the position $u_l$ of the impurity stays fixed and $T-u_l$ advances by $L$ between successive encounters with the same electron. The change in $f$ is $p$. At a fixed laboratory position both $t+x$ and $t-x$ advance by $L$ in time $L$. Hence $f(t+L,x)-f(t,x)=2p$ and the change in $\sba$ is $\pi p/\chi$. These statements about the scattering argument are exact.

In a region in which the strengths remain weak we can now compare with the static RG equations. To one-loop accuracy, allowing for a change of the reference cutoff, we obtain
\[
 \log\frac{\Lambda}{\Lambda_*}\ \longleftrightarrow\
 \sigma(t,x)=\sigma_0+\nu t+\delta\sigma_L(t+x)+\delta\sigma_R(t-x).
\]
Here $\nu=\pi p/(\chi L)$ and $\delta\sigma_i=\pi q_i/(2\chi)$, $i=L,R$, to the accuracy of the comparison in section~\ref{sec:xxzrg}. The same two periodic functions enter both interaction strengths through $\sigma$. At fixed $x$ we have $\sigma(t+L,x)-\sigma(t,x)=\nu L$ since both functions have period $L$. What relates the time dependence at different positions is precisely the wave equation $\partial_t^2\sigma=\partial_x^2\sigma$.

In particular, we can choose the two functions so that at $x=0$ the logarithmic change of scale at time $t$ is precisely $\ell_{\rm RG}(t)$ obtained for a single Kondo impurity. It suffices to take $\nu=\omega$ and choose the same function for the two light rays,
\[
 \sigma(t,x)-\sigma(0,0)=\frac{1}{2}
 \big[\ell_{\rm RG}(t+x)+\ell_{\rm RG}(t-x)\big].
\]
Under $x\to x+L$ the first term in the brackets changes by $\omega L$ and the second by $-\omega L$. Thus the interaction is spatially periodic and at $x=0$ we obtain precisely $\sigma(t,0)-\sigma(0,0)=\ell_{\rm RG}(t)$. If we now require the strengths to be the same at every position, we must have $\sigma(t,x)=\sigma(0,0)+\ell_{\rm RG}(t)$ throughout the system. The wave equation then gives $\dd^2\ell_{\rm RG}/\dd t^2=0$ and we recover eq.~\eqref{eq:homog}. Thus it is by allowing the strengths to vary in space that we recover the periodic freedom of the single impurity. In fact, as we saw in section~\ref{sec:wind}, the periodic functions on the two light rays need not be the same.

We can also follow the change from time-dependent to spacetime-dependent interactions in the many-body wavefunction. In the GBA the exchange of two particles depends on the arguments carried by those particles. Replacing the arguments in the time-dependent solution changes the value of both strengths at the collision and preserves the exchange identities. Conversely, for a given $\chi$ we can use a plaquette with one vertex fixed at $(u_0,v_0)$ to obtain $f(u,v)=f(u,v_0)+f(u_0,v)-f(u_0,v_0)$, as in eq.~\eqref{eq:gnlabels}. Thus the two functions carried by the particles suffice to parametrize all the allowed local profiles on the regular XXZ branch. This conclusion concerns the interaction strengths. A regular change of the two null coordinates generating the interaction from a nonconstant affine time dependence requires a timelike gradient. A spacelike gradient allows a static description in a conformal coordinate system, and a nonzero null gradient on a patch gives a single chiral wave. In eq.~\eqref{eq:clockex} with $\epsilon>1$ the wavefunction can be constructed across the transition by keeping the particle orderings in the laboratory coordinates.

The construction starting with constant sources allows all three types of gradient. To see why, let us compare eqs.~\eqref{eq:rgConverse} and~\eqref{eq:timelikeUV}. To generate the interaction by changing the time of an existing solution, the two functions entering the scattering argument must themselves give good coordinates, up to rescalings and translations. To obtain $\sigma=F+G$ from constant sources, it is $e^{-2F}$ and $e^{-2G}$ that give the \emph{derivatives} of the coordinates. These remain positive even at a zero of $F'$ or $G'$. The second construction relates sources and metrics in the generating functional, up to the local term in eq.~\eqref{eq:finiteJO}. The ordering amplitudes and their consistency at a collision have to be determined from the Hamiltonian.

There is also a distinction when we impose periodic boundary conditions. For a change of coordinates of the form $U(u)=u+P_L(u)$, $V(v)=v+P_R(v)$ in section~\ref{sec:generate}, the two logarithms in eq.~\eqref{eq:rgCombined} are periodic functions of their respective arguments. Together they contribute zero to $\int_0^L\partial_t\sigma_h\,\dd x$. Starting with $\sigma_0(\tau)=\sigma_*+\nu\tau$ we therefore obtain $\Pa[\sigma_h]=\nu L$. In particular, to obtain a nonzero period from constant sources we must allow the identification in the flat coordinates to change, as in eq.~\eqref{eq:affineUV}.

For an admissible profile the integral of $\alpha_g[s]$ around the boundary of every contractible plaquette vanishes by eq.~\eqref{eq:relativePlaquette}. The integral of the same one-form along a spatial curve going once around the system, $\Pa_g[s]$ in eq.~\eqref{eq:commonWeyl}, can nevertheless be nonzero. Its value is unchanged as we deform the curve within a region where the plaquette condition holds. For the current-current Hamiltonian $H[1,q]$ we can evaluate it at equal laboratory time,
\begin{equation}
 \Pa_{g_{\rm cc}}[\Theta]=\int_0^L\frac{q_t}{q^2(1-q)}\,\dd x .
 \label{eq:ccperiod}
\end{equation}
Its time derivative vanishes by eq.~\eqref{lam:cc} and periodicity. If the conformal coordinates preserve the periodic boundary conditions, we obtain the same period at equal $\lambda$-model time. In particular the comparison of the two Hamiltonians preserves the spectral shift. A shift relates different spectral arguments at the endpoints of the classical monodromy, as in eq.~\eqref{eq:pcmmonod}. Constructing an involutive family of global charges requires a separate analysis. In the quantum models we impose periodic boundary conditions on the many-body wavefunction. Transporting a particle once around the system shifts its rapidity in the massive model and gives the step of the qKZ equations in the spin models. A nonzero shift generates a lattice with an arbitrary origin for each massive particle. When this shift vanishes we obtain the Bethe equations~\eqref{mt:zerop}, even for the spatially varying masses described there. In the spin models independent periodic waves can change the interactions at the collisions without changing the qKZ step.

\subsection{Spacetime-dependent one-loop RG invariants}\label{sec:outlookinvariants}

In section~\ref{sec:wind} we saw that the rate at which we traverse an RG trajectory can vary with time. Consider now the non-Hermitian Kondo model~\cite{TimeNHK} at two instants at which $\operatorname{Im}(1/J)$ has different values. Since this quantity is invariant under a real change of cutoff at one loop, no choice of $\ell_{\rm RG}(T)$ can relate the two strengths by the static RG flow. For fixed $\operatorname{Im}(1/J)$, the periodic function in $\ell_{\rm RG}(T)$ can change the rate and even the direction in which we traverse a given trajectory. A change in $\operatorname{Im}(1/J)$ takes us from one trajectory to another. We have encountered both possibilities in the field theories considered here. In section~\ref{sec:wzw} the two periodic functions enter the common change of scale along a single RG trajectory. In section~\ref{sec:coupled} the RG invariants themselves can vary along the light rays.

To separate the change of scale from the variation of the invariants, we can compare the strengths at the four vertices of the plaquette with those of the static theory. In the static coupled Gross-Neveu model the one-loop equations~\eqref{eq:coupledbeta} give $\dd q_{rs}/\dd\log\Lambda=c_G$ for every inverse strength $q_{rs}=1/h_{rs}$. Thus $I_r^{\rm L}=q_{r1}-q_{11}$ and $I_s^{\rm R}=q_{1s}-q_{11}$ are independent of the cutoff. Choosing $q_{11}=q_*$ as the reference point on each trajectory in the family satisfying eq.~\eqref{eq:species}, we obtain
\[
 q_{rs}^{\rm static}(\Lambda)=q_*+c_G\log\frac{\Lambda}{\Lambda_*}
                         +I_r^{\rm L}+I_s^{\rm R}.
\]
From the Lax equations we recovered the result of \ks~\cite{KSWY}, $q_{rs}(u,v)=a_r(u)+b_s(v)$. Comparing the two results for $r=s=1$, we identify $\log(\Lambda/\Lambda_*)$ with $\sigma=(q_{11}-q_*)/c_G$. For all other pairs of species eq.~\eqref{eq:coupledresult} then gives
\[
 q_{rs}(u,v)=q_*+c_G\sigma(u,v)+I_r^{\rm L}(u)+I_s^{\rm R}(v).
\]
Thus the identification accounts for the term common to all the inverse strengths. The remaining variation comes from the separations of poles of the same chirality in the Lax connection.

In general we cannot generate this additional dependence by changing the time argument of a time-dependent solution. If $q_{11}$ and $q_{21}$ were both functions of $\tau(t,x)$, we would have $\dd q_{11}\wedge\dd q_{21}=0$ by eq.~\eqref{eq:onescalar}. In the example of eq.~\eqref{eq:twobytwo} this product is nonzero wherever $G'(v)(I_2^{\rm L})'(u)\ne0$. Running the strengths back by $\sigma$ leaves the inverse strengths $q_*+I_r^{\rm L}(u)+I_s^{\rm R}(v)$. Under the assumptions of section~\ref{sec:localRG}, the Weyl rescaling therefore accounts for the common change of scale, while the reference sources retain their dependence on the two light rays.

To see why the equation for $\sigma$ remains unchanged, let us follow two opposite edges of the plaquette, keeping the species $r,s$ fixed. As we go from $u_1$ to $u_2$ at fixed $v$, the change in $I_r^{\rm L}$ is the same for both right movers, while $I_s^{\rm R}$ is unchanged along either edge. Subtracting the changes of the inverse strength along the two edges we obtain
\[
 \begin{aligned}
 \D q_{rs}&=c_G\D\sigma+\D I_r^{\rm L}+\D I_s^{\rm R}\\
          &=c_G\D\sigma .
 \end{aligned}
\]
By eq.~\eqref{eq:events} the left hand side vanishes. Since $c_G\ne0$, we again obtain $\D\sigma=0$ on every plaquette, or $\partial_u\partial_v\sigma=0$. The invariants can therefore contribute to the change of the inverse strength along an edge even though their contributions cancel when we compare opposite edges. The chiral dependence which makes this cancellation possible follows from the Lax equations. Testing the curvature separately in each channel would miss this dependence as well as the relation~\eqref{eq:species} between the different channels.

Changing the reference channel adds $(I_r^{\rm L}+I_s^{\rm R})/c_G$ to $\sigma$, up to a constant. The same cancellation therefore applies. A more general change of the reference point on each trajectory can affect the curvature. For instance, the product $I_2^{\rm L}(u)I_2^{\rm R}(v)$ in eq.~\eqref{eq:refcurve} has a nonzero mixed derivative wherever both factors have nonzero derivatives. With the normalization $\B_1 H=1$, eq.~\eqref{eq:allowedH} gives all the changes of reference which preserve the wave equation for the whole family.

For spatially uniform interactions in the coupled Gross-Neveu model, the difference $q_{r1}-q_{11}$ is independent of $x$. Since it is a function of $t+x$ alone, it must also be independent of $t$. The same argument applies to $q_{1s}-q_{11}$, which is a function of $t-x$. Thus all the strengths lie on a single RG trajectory. Further, $\partial_u\partial_v\sigma=0$ reduces to $\ddot\sigma=0$, so that $\dot\sigma=\nu$ and $\dot h_{rs}=-\nu c_G h_{rs}^2$. We have recovered both restrictions in eq.~\eqref{eq:timeflow} at one loop.

It is instructive to compare this result with the non-Hermitian Kondo model. Specifying the exchange strength as a function of time at a single impurity is quite different from requiring a bulk interaction to be spatially uniform. At the impurity we compare successive encounters of an electron at the same position. There is no requirement that electrons at different positions at a given time carry the same value of the scattering argument. In the coupled Gross-Neveu model it is precisely the requirement that $I_r^{\rm L}(t+x)$ and $I_s^{\rm R}(t-x)$ be independent of $x$ that precludes any time dependence of these invariants.
Once we allow the bulk interaction strengths to vary with position, the RG invariants can again vary along the light rays. Even in this case the logarithmic change of the cutoff inferred from any fixed pair of interacting currents satisfies $\Box_g\sigma=0$.

Can the one-loop RG invariants of an integrable quantum field theory in the bulk also depend on the light-cone coordinates? One way to investigate this question is to start from the bare exchange equations. In section~\ref{sec:crossing} the consistency of factorized exchanges with a common third particle fixed the crossing parameter on the regular XXZ branch. For several species we can ask which differences of spectral arguments must be common to all the collisions and which can be carried along a single particle trajectory. In the latter case the classical result~\eqref{eq:allowedH} suggests testing whether a change of the reference strengths that leaves the spectral shift unchanged also preserves the plaquette condition.

\subsubsection*{Higher-spin conservation laws and time-dependent boundary conditions}

In section~\ref{sec:mt} we found that consistency of the generalized Bethe ansatz requires the bare mass in the massive Thirring model to be a product of a function of $t+x$ and a function of $t-x$. Can we obtain the same restriction on the bare mass from the conservation of a local higher-spin current? In the bosonized description the mass term gives rise to the cosine interaction of the sine-Gordon model~\cite{Coleman}. Using a Lax pair with a spacetime-dependent spectral parameter, Kundu~\cite{Kundu} obtained the same factorized dependence for the mass parameter of the sine-Gordon model. In the quantum sine-Gordon model the problem is to determine whether the higher-spin currents can be modified so that they remain conserved when the strength of the cosine interaction depends on space and time. If so, we can compare the restriction on the local change of scale imposed by their conservation with that obtained from the consistency of the many-body wavefunction. This is the subject of our forthcoming publication. 

In this work we have considered periodic boundary conditions. In ref.~\cite{PBQ} we used the boundary qKZ equations to determine the time-dependent boundary conditions compatible with integrability when the interaction strengths in the bulk depend only on time. Let us now consider the interaction of section~\ref{sec:wzw} on the interval $0\leq x\leq L$ and allow the strengths to vary in space as well as time. A right mover which reaches the boundary at $x=L$ at time $t$ carries
the coordinate $v=t-L$, whereas the reflected left mover carries $u=t+L$. It remains to determine whether consistency of the reflections at the two ends allows us to choose the two functions in $\sigma(t,x)=F(u)+G(v)$ independently.
By identifying the logarithmic change of scale at the two ends with $\sigma(t,0)$ and $\sigma(t,L)$, respectively, we can then test whether the static RG equations reproduce the time dependence of the boundary strengths.
It would be interesting to investigate how such a variation of the bulk and boundary strengths affects the boundary zero modes in symmetry protected topological phases~\cite{PAA,BoundarySPT,MTBoundary,SPTThirring,SPTCircuit}
and the screening of quantum impurities at the ends of a one-dimensional superconductor~\cite{KondoWire,YSR,BoundarySUSY}. Related questions arise in the study of spin fractionalization and boundary phase transitions in spin chains with boundary magnetic fields~\cite{HeisenbergBoundary,XXZFractionalization,XXZBoundary}.

\subsection{Dilaton gravity and the string worldsheet}\label{sec:outlookdilaton}

To examine the role of a single dilaton in the models of sections~\ref{sec:pcm} and~\ref{sec:coupled}, let us consider the coupling $\int\sqrt{-g}\,\Phi R[g]\,\dd^2x$ to a dilaton $\Phi$, with the interaction strengths in a classically Weyl invariant matter action taken to be functions of $\Phi$~\cite{KSWY}. Varying the conformal factor gives $\Box_g\Phi=0$. If the strengths lie on a regular part of a single running RG trajectory, the logarithmic change of scale is locally a function of $\Phi$. Writing $\sigma=S(\Phi)$ and $\Phi=F(u)+G(v)$, we obtain $\partial_u\partial_v\sigma=S''(\Phi)F'(u)G'(v)$. As in eq.~\eqref{eq:affinetest}, requiring this derivative to vanish for arbitrary $F$ and $G$ gives $S''(\Phi)=0$. Thus by choosing the strengths along the trajectory so that $\sigma=a\Phi+b$, where $a$ and $b$ are constants and $a\ne0$, we can account for both functions of the null coordinates with a single dilaton. Where its gradient is timelike we can also use $\Phi$ locally as a time coordinate.

In the deformed example of section~\ref{sec:cosettransport} the scalar with this property is $\Phi_C$. Indeed, on choosing $s=\Phi_C$ the condition obtained by transporting the spectral argument around the plaquette is precisely the equation obtained by varying the conformal factor. The other metric variations provide an additional test, as we saw explicitly in the undeformed example~\eqref{eq:orbitconstraints}. It would be interesting to carry out the comparison also for the auxiliary-field deformation of ref.~\cite{COgrav}, in which the auxiliaries modify the equations of the matter fields and of the gravitational fields together~\cite{BCgrav}.

The same wave equation arises on the string worldsheet. Let us return to the principal chiral model. In section~\ref{sec:pcmpaths} we used the curvature of the two-dimensional metric $e^{-2\sigma}\eta$ to compare the transport of the spectral argument along two paths. In the string construction of Tseytlin~\cite{TseytlinNull} and Hoare, Levine and Tseytlin~\cite{HLT} the interaction strength enters the metric of the target space. We introduce two additional light-cone coordinates $X^+,X^-$ with line element $-2\dd X^+\dd X^-$ and multiply the metric on the group by $h(X^+)$. For a suitable dilaton linear in $X^-$, the conditions for Weyl invariance in the transverse directions give the static RG equation for $h$~\cite{TseytlinNull,HLT}. We can therefore normalize $X^+$ so that $\dd h/\dd X^+=c$ at one loop, with $c$ as in section~\ref{sec:pcmpaths}. Up to a choice of origin we then have $X^+=h/c=\sigma$ as in eq.~\eqref{eq:pcmY}.

On a flat worldsheet $X^-$ enters the action only through the kinetic term $-\partial_t X^+\partial_t X^-+\partial_x X^+\partial_x X^-$, up to an overall normalization. Varying $X^-$ gives $\partial_u\partial_v X^+=0$. As discussed by \ks{} in section~8.2 of ref.~\cite{KSWY}, taking $X^+$ proportional to $t$ gives the time-dependent interaction. If we retain both functions in $X^+=F(u)+G(v)$, we see from eqs.~\eqref{eq:pcmalpha} and~\eqref{eq:pcmsol} that the sum of the two functions determines the strength and their difference determines $Y-w$. In particular $\partial_x Y=\partial_t X^+$. Thus for spatially periodic $X^+$ on a time interval on which $h>0$ we obtain
\[
 Y=w+F(u)-G(v),\qquad
 Y(t,x+L)-Y(t,x)=\int_0^L\partial_t X^+\,\dd x=\Pa[\sigma] .
\]
With the kinetic term normalized as above, the momentum conjugate to $X^-$ is $P_-=-\int_0^L\partial_t X^+\,\dd x$. Hence the spectral shift in eq.~\eqref{eq:pcmwind} is $-P_-$. Here $Y-w$ is the scalar dual to $X^+$ on the worldsheet and is distinct from the target coordinate $X^-$. To obtain a classical string solution one must also satisfy the Virasoro constraints.

The limitation of a single dilaton discussed by \ks{} in section~8.1 of ref.~\cite{KSWY} applies equally to strengths which depend on a single coordinate $X^+$. To see this, let us return to the coupled Gross-Neveu model. If the strengths $b^a(\Phi)$ lie on one RG trajectory, then $\dd I/\dd\Phi=0$ for every RG invariant. Even if we allow $q_{11}$ and $q_{21}$ to be arbitrary functions of $\Phi$, we still have $\dd q_{11}\wedge\dd q_{21}=0$. The two inverse strengths in the first column of eq.~\eqref{eq:twobytwo} violate this condition whenever $G'(I_2^{\rm L})'\ne0$.

\subsection{Three-dimensional Einstein gravity and boundary conditions}\label{sec:outlookads}

In three-dimensional Einstein gravity with cosmological constant $-1/\ell^2$ the dualized spin connection $\omega$ and triad $e$ combine into two flat $SL(2,\mathbb R)$ connections $A=\omega+e/\ell$ and $\bar A=\omega-e/\ell$~\cite{ATgrav,Witgrav}. In a radial gauge one can write $A=b_r^{-1}(\dd+a)b_r$ and $\bar A=b_r(\dd+\bar a)b_r^{-1}$ with $b_r$ depending only on the radial coordinate~\cite{GRgrav}. It is instructive to compare the two reduced connections $a$ and $\bar a$ with the Lax connection of the deformed model of section~\ref{sec:cosettransport} evaluated at two different values of its spectral argument.

Recall that in deriving the wave equation for $\Phi_C$ we excluded two values of $X$ when we introduced $Y_C$. For $X=\mp1/C$, both derivatives of $X$ vanish for \emph{any} profile $\rho$. Solving for $z$ and taking the positive roots gives $z_\pm=[(1\pm\eta)/(1\mp\eta)]^{1/2}$, where $\eta=C\rho$. Evaluating eq.~\eqref{eq:cosetLax} at $z_+$ and $z_-$, respectively, we obtain
\begin{equation}
 \begin{aligned}
 a_u&=B_u+(1+\eta)P_u, &\qquad a_v&=B_v+(1-\eta)P_v,\\
 \bar a_u&=B_u+(1-\eta)P_u, &\qquad \bar a_v&=B_v+(1+\eta)P_v .
 \end{aligned}
 \label{eq:adsevals}
\end{equation}
Conversely, adding and subtracting the two flatness equations and separating the antisymmetric and symmetric parts gives exactly eq.~\eqref{eq:cosetcurrent}. The antisymmetric components of the two connections coincide. To go from $a$ to $\bar a$ we multiply the symmetric components along $u$ and $v$ by $\lambda_{\rm s}=(1-\eta)/(1+\eta)$ and $\lambda_{\rm s}^{-1}$, respectively. Since $\log\lambda_{\rm s}=-2C\Phi_C$, we recognize the same logarithmic dependence as in the last row of table~\ref{tab:models}. This comparison is at the level of the additive variable.

Equation~\eqref{eq:adsevals} can therefore be read as a boundary condition on the two reduced connections. The reconstructed triad must be invertible. Related uses of two Chern-Simons connections in the construction of integrable models are discussed in ref.~\cite{Schgrav}.

To calculate the boundary variation when $\eta$ depends on both $u$ and $v$, let us consider the difference of the two Chern-Simons actions before adding boundary terms. Keep the radial frame $b_r$ and the boundary coordinates fixed. On a solution, the contribution to the variation from a surface of constant $r$ is, up to an overall factor and orientation, the integral of $\mathcal V\,\dd u\wedge\dd v$, where
\[
 \mathcal V=\operatorname{tr}\!\left(
 a_u\delta a_v-a_v\delta a_u
 -\bar a_u\delta\bar a_v+\bar a_v\delta\bar a_u\right).
\]
Let the variations preserve the form of eq.~\eqref{eq:adsevals}. The terms involving only $B$ cancel between the two connections. The trace of a product of an antisymmetric and a symmetric matrix vanishes. The terms containing $\delta P$ also cancel since the product of the two coefficients of $P$ is $1-\eta^2$ in either connection. Varying these coefficients gives $-2\operatorname{tr}(P_uP_v)\delta\eta$ from $a$ and the opposite contribution from $\bar a$ before subtraction. Thus
\[
 \mathcal V=-4\operatorname{tr}(P_uP_v)\,\delta\eta,\qquad
 \delta\mathcal V=4\,\delta\eta\wedge\delta\operatorname{tr}(P_uP_v).
\]
Here $\delta$ is the exterior derivative on the space of fields. If we prescribe $\eta(u,v)$, we have $\delta\eta=0$ even when $\dd\eta\ne0$. The boundary variation then vanishes. If we allow $\eta$ to vary independently of $\operatorname{tr}(P_uP_v)$ the symplectic flux through the boundary can be nonzero.

To see why two flat connections by themselves do not fix the dilaton profile, take $B=0$, $P=T\,\dd t/\eta(t)$, where $T=\tfrac12\left(\begin{smallmatrix}0&1\\1&0\end{smallmatrix}\right)$. Then $a=T(\dd t/\eta+\dd x)$ and $\bar a=T(\dd t/\eta-\dd x)$ are flat. With $b_r=\operatorname{diag}(e^{r/2},e^{-r/2})$ and $\dd\ell_3^2=2\operatorname{tr}(e^2)$ we get
\begin{equation}
 \frac{\dd\ell_3^2}{\ell^2}=\dd r^2+\cosh^2 r\,\dd x^2
              -\sinh^2 r\,\frac{\dd t^2}{\eta(t)^2}.
 \label{eq:adscollar}
\end{equation}
On $r>0$ this metric is regular for any smooth profile with $0<\eta(t)<1$. Introducing $\dd\tau=\dd t/\eta(t)$ removes the profile from the line element. For this particular solution $P_u=P_v$, so flatness alone does not require their coefficients to vanish separately. In deriving eq.~\eqref{eq:cosetpair} we required the connection to be flat for arbitrary solutions of the current equations. It is the compatibility of the two equations for the spectral argument at a generic value of $z$ that gives $\partial_t^2\Phi_C=0$ in the original coordinates. This requirement goes beyond flatness at the two special values.

We can also check the flux on this family of solutions. Replace $P$ by $cT\,\dd t/\eta(t)$, with $c>0$ constant. Both connections remain flat and the coefficients of $\dd x^2$ and $\dd t^2$ in eq.~\eqref{eq:adscollar} acquire a common factor $c^2$. Since $\dd t=(\dd u+\dd v)/2$ and $\operatorname{tr}(T^2)=1/2$, we find
\[
 \operatorname{tr}(P_uP_v)=\frac{c^2}{8\eta^2},\qquad
 \delta\mathcal V=\frac{c}{\eta^2}\,\delta\eta\wedge\delta c .
\]
Thus even on this family of flat connections two independent variations can give a nonzero flux density. To allow $\eta$ to vary while maintaining vanishing flux we would have to impose further boundary conditions or introduce boundary dynamics.

One can also ask whether the equation for $\Phi_C$ can be obtained by adding a curvature coupling $\int\sqrt{-h}\,\Phi_C R[h]\,\dd^2x$ at the boundary. Varying the conformal factor of an independent metric $h$ would give this equation in conformal coordinates, provided the remaining boundary terms are Weyl invariant. This introduces additional dynamics. The induced metric on a constant-$r$ surface in eq.~\eqref{eq:adscollar} is already flat for every $\eta(t)$.

\subsection{Integrability and holographic renormalization}\label{sec:outlookholo}

The example of eq.~\eqref{eq:adscollar} leaves open how a change of the interaction strength is related to a displacement in the radial direction. In the field theories considered here the local RG relates a change of scale along the static flow to a Weyl rescaling of the spacetime metric. In a theory admitting a holographic description, radial evolution of the on-shell action gives a Hamilton-Jacobi formulation of the RG equations~\cite{dBVV,Erdm}. Near the conformal boundary a bulk diffeomorphism with a position-dependent radial component implements a Weyl transformation of the boundary metric~\cite{PBH}. This raises the following question. Under what conditions does the radial evolution of the sources preserve the equality of curvature densities in eq.~\eqref{eq:relativeDensity}?

It is useful to examine what is involved in asking the same question at a finite radial cutoff. In Poincar\'e coordinates write the $\mathrm{AdS}_3$ metric as
\begin{equation}
 \dd\ell_3^2=\frac{\ell^2}{Z^2}\big(\dd Z^2+g^{(0)}_{ab}\dd x^a\dd x^b\big),
 \qquad g^{(0)}_{ab}\dd x^a\dd x^b=-\dd t^2+\dd x^2 .
\end{equation}
If we move the surface $Z=Z_0$ to $Z=Z_0e^{s(t,x)}$, keeping the coordinates $t,x$ fixed, the induced metric $h$ of the new surface satisfies
\begin{equation}
 \frac{Z_0^2}{\ell^2}h_{ab}
 =e^{-2s}g^{(0)}_{ab}+Z_0^2\,\partial_a s\,\partial_b s .
 \label{eq:wallweyl}
\end{equation}
We take the surface to be timelike. For a fixed smooth profile only the first term survives as $Z_0\to0$. At a finite cutoff consider the simple example $s=\nu t$ with $\nu\ne0$. It satisfies the plaquette condition in the metric $g^{(0)}$. If instead we use the light rays of the induced metric, we have
\begin{equation}
 h_{ab}\dd x^a\dd x^b=\frac{\ell^2}{Z^2}(-N^2\dd t^2+\dd x^2),\qquad
 N^2=1-Z_0^2\nu^2 e^{2\nu t},\qquad
 \partial_t\left(\frac{\partial_t s}{N}\right)
 =\frac{Z_0^2\nu^4 e^{2\nu t}}{N^3}.
 \label{eq:walltime}
\end{equation}
Thus the same $s$ fails the plaquette test with $h$ as the reference metric. We encountered this dependence on the choice of time in eq.~\eqref{eq:homogN}. Here one has to determine which light rays enter the boundary Hamiltonian and how its time is related to the displacement of the surface.

The $T\bar T$ deformation of a holographic CFT provides a setting in which to study this problem. For a constant strength and the appropriate sign of the deformation, the large central charge description in pure gravity relates the stress tensor to data on a finite radial surface~\cite{MMV,KLM}. The role of mixed boundary conditions and the limitations of this interpretation in the presence of bulk matter were explained in ref.~\cite{GMcut}. A position-dependent strength also enters the stress tensor Ward identity through its derivatives~\cite{MSSlocal}. Can one derive the relation between radial displacement and physical time from the gravitational boundary conditions, the radial constraints and this Ward identity? To compare the resulting time dependence with that selected independently by integrability we need a holographic dictionary which is left undetermined by both the reduction in section~\ref{sec:orbit} and the two evaluations in eq.~\eqref{eq:adsevals}. We are studying this question for the time-dependent $T\bar T$ deformation in a separate work~\cite{TimeTTbar}.

\subsection{Quantum spectral transport}\label{sec:outlookquantum}

So far we have asked how the local restriction on the interaction strengths could arise in a gravitational description. With periodic boundary conditions we can also compare what happens to the spectral argument on going once around the system. In section~\ref{sec:orbit} the shift on a regular time interval was the change of the dual of the orbit area under $x\to x+L$ at fixed $t$. In the spin models it is a displacement of one of the arguments of a many-body amplitude. The latter operation also acts on the spin indices by the ordered product of scattering matrices in eq.~\eqref{wind:product}. Two profiles can have the same period while the strengths entering these matrices at the individual collisions are different.

In the quantization of dimensionally reduced gravity, a modified system of differential Knizhnik-Zamolodchikov equations arises in the isomonodromic sector~\cite{NKSgrav}. In sections~3.1 and~9 of ref.~\cite{KSWY}, \ks{} discuss the connection between time-dependent integrability and isomonodromic deformations and announce a further study of this problem.
In our problem, transporting a particle once around the system and imposing periodic boundary conditions on the many-body wavefunction gives a finite difference equation. A gravitational interpretation of this equation would have to account for the finite shift of the spectral argument as well as the matrix multiplying the amplitude. Can one construct two gravitational transport operators whose products in opposite orders obey the shifted consistency relation~\eqref{wind:flat} derived in appendix~\ref{app:qkz}? This would give a way of testing whether the spacetime geometry obtained from the consistency of the many-body wavefunction has a higher-dimensional gravitational interpretation.

\acknowledgments
We acknowledge the use of OpenAI's ChatGPT in developing and checking derivations, including those of the spectral transport equations and the difference equations obtained by imposing periodic boundary conditions. We also used it to prepare the figures in \LaTeX{} and to assist in drafting and revising the manuscript.

\appendix

\section{Spinor compatibility and the many-particle contact condition}\label{app:spinor}

\subsection{Separation of the spinor ratios}

Let $\rho=r_a/r_b$. Combining eqs.~\eqref{mt:xi} and~\eqref{mt:mobius} we obtain the map from $\rho$ to the exchange factor at the point of contact,
\begin{equation}
 \rho\ \longmapsto\
 \frac{(2\ii+g_0)\rho+2\ii-g_0}{(2\ii-g_0)\rho+2\ii+g_0}.
 \label{mt:projective}
\end{equation}
The determinant is $8\ii g_0$. Thus for $g_0\ne0$ the exchange fixes $\rho$ even when $r_a+r_b=0$. For $g_0=0$ it gives no restriction.
Where the spinor components are nonzero, eqs.~\eqref{mt:logeq}--\eqref{mt:edge} give $\mb/r=D_+(u)$ and $\mb r=D_-(v)$. Since $D_+D_-=\mb^2>0$, the phases of the two functions are constant and opposite on a connected product neighbourhood. Absorbing a constant in $r$ and its inverse in the $c_a$ we can write $D_+=m_*A^2$ and $D_-=m_*B^2$. Hence $r=B/A$, as used in section~\ref{mt:rapidity}.

\subsection{The contact in an arbitrary bare particle sector}

With $\boldsymbol\alpha=(\alpha_1,\ldots,\alpha_N)$ and $\mathbf x=(x_1,\ldots,x_N)$ our convention for the state is
\begin{equation}
 |\Psi(t)\rangle=\frac{1}{\sqrt{N!}}
 \sum_{\boldsymbol\alpha}\int\dd^N x\,
 \Psi_{\boldsymbol\alpha}(\mathbf x,t)
 \psi^\dagger_{\alpha_1}(x_1)\cdots\psi^\dagger_{\alpha_N}(x_N)|0\rangle ,
\end{equation}
where the coefficient is antisymmetric under simultaneous permutation of coordinate and component slots. Using~\eqref{mt:car} we obtain the first-quantized Hamiltonian
\begin{equation}
 H_N(t)=\sum_{j=1}^N\big[-\ii\tau^z_j\partial_{x_j}
                   -\mb(t,x_j)\tau^y_j\big]
 +2g_0\sum_{j<k}\delta(x_j-x_k)
              \frac{\mathbf 1-\tau^z_j\tau^z_k}{2} .
 \label{mt:HN}
\end{equation}
The Pauli matrices act on the ordered component basis $(R,L)$. The projector in the interaction selects the two mixed components. For the $RL$ component at $r=x_j-x_k=0$, the differential operator normal to the contact is $-\ii(\partial_{x_j}-\partial_{x_k})=-2\ii\partial_r$. We use
\begin{equation}
 \delta(r)\Psi(r)=\tfrac12\delta(r)\big[\Psi(0^+)+\Psi(0^-)\big].
\end{equation}
The singular terms in the Schr\"odinger equation now give~\eqref{mt:jump}. The $LR$ equation follows by antisymmetry. For $RR$ and $LL$ both the normal velocity and the contact interaction vanish.

At an isolated two-particle coincidence the particles occupy adjacent positions in the ordering. Fix the rapidities and slots of all other particles. Let $C$ be the amplitude with the two remaining labels $a,b$ in this order and $C'$ the amplitude with the reverse order, with the permutation signs kept outside these amplitudes. Suppressing the common spectator factor and the common sign, we find that the two one-sided limits of the $RL$ component of~\eqref{mt:line} are
\begin{equation}
 \Psi^-_{RL}=C R_aL_b-C'R_bL_a,\qquad
 \Psi^+_{RL}=C'R_aL_b-C R_bL_a .
\end{equation}
The jump is satisfied for $C'=S_{\mu_{\rm MT}}(\theta_{ab})C$, independently of the spectator data. This is the change of~\eqref{mt:inversions} under the adjacent transposition, including when $a>b$ by $S_{\mu_{\rm MT}}(-\theta)=1/S_{\mu_{\rm MT}}(\theta)$. The derivatives in~\eqref{mt:HN} are first order, so differentiating ordering functions produces only single surface delta functions. Intersections of contact surfaces have zero measure on each such surface. The prescription above includes only the indicated pair interactions.

\section{Periodic wavefunctions of the massive Thirring model}\label{app:orbit}

\subsection{Regularity of the scalar amplitudes}

Let $\pv\ne0$. For the parameters of~\eqref{mt:q}, $0<q<1$, $|z|=1$ and $z\ne-1$ for finite real $g_0$. Both products entering~\eqref{mt:H} converge locally uniformly on the real $y$ axis, have no real zeros and are complex conjugates there. Hence $h$ is smooth and $|h|=1$. On using $(a;q)_\infty=(1-a)(qa;q)_\infty$ we obtain
\begin{equation}
 \frac{H(y-P)}{H(y)}
 =\frac{z+e^{-y}}{1+ze^{-y}}
 =\frac{2\ii(1+e^{-y})+g_0(1-e^{-y})}
        {2\ii(1+e^{-y})-g_0(1-e^{-y})} .
\end{equation}
This proves the recursion for $H$. For $\pv=-P$, $h(\theta+P)/h(\theta)=H(-\theta)/H(-\theta-P)=1/S_{\mu_{\rm MT}}(-\theta)$.

We will also need bounds on derivatives at large rapidity difference. The logarithmic derivative $l=h'/h$ obeys $l(\theta-\pv)-l(\theta)=S_{\mu_{\rm MT}}'(\theta)/S_{\mu_{\rm MT}}(\theta)$. The right hand side and each of its derivatives decay exponentially at both ends of the real axis. Starting in one compact interval of length $P$ and summing the increments in either direction gives uniform bounds on $l$ and all its derivatives. Since $|h|=1$, every derivative of $h$ is bounded. For fixed $N$ this proves the same bounds on the products~\eqref{mt:inversions} with~\eqref{mt:aid}.

\subsection{Convergence for fixed lattice origins and for wave packets}

It is useful to consider first the one-particle sum. At a fixed event the squared norm of the spinor of rapidity $\beta_n=\bt+n\pv$ is
\begin{equation}
 \|\widehat f_{\beta_n}(x,t)\|^2
 =B(v)^2e^{\beta_n}+A(u)^2e^{-\beta_n}.
\end{equation}
Thus even a single summand fails to tend to zero as $|n|\to\infty$. To justify the shift of the summation index used in imposing the periodic boundary condition, we first integrate against a smooth function of time. We can then make use of the increasingly rapid oscillations of the spinors towards either end of the lattice.

For a term of~\eqref{mt:line} denote the sum of its $N$ phases by $\Phi$. At fixed coordinates its time derivative is
\begin{equation}
 \partial_t\Phi=\frac{m_*}{2}\sum_{a=1}^N
 \left[e^{-\beta_{Q(a)}}A(t+x_{\pi(a)})^2
       +e^{\beta_{Q(a)}}B(t-x_{\pi(a)})^2\right]
 \ \ge c\sum_{j=1}^N e^{|\beta_j|} .
 \label{mt:lower}
\end{equation}
Here $c>0$ can be chosen uniformly on a compact spacetime set. Higher time derivatives of the phase are bounded by a constant times $D=\sum_j e^{|\beta_j|}$. The spinor prefactors and their time derivatives are bounded by constants times $D^{N/2}$. Pairing with a smooth test function of compact support in $t$ and applying $\ii(\partial_t\Phi)^{-1}\partial_t$ to the exponential, we can integrate by parts $k$ times to obtain a bound $C_k D^{N/2-k}$ on the paired term. On the lattice in~\eqref{mt:sum}, $D$ grows at least as a constant times $\exp(P\max_j|n_j|)$. The bound is therefore summable for $k>N/2$. Increasing $k$ accommodates any fixed number of derivatives within an ordering. These estimates extend to the one-sided limits and justify the shifts of summation indices used at the ends of the interval.

Having obtained a solution for each choice of origins, we may now superpose them. Put $P=|\pv|$ and let $W$ be any smooth function periodic with period $P$ in each argument. Define
\begin{equation}
 \Psi_W(\mathbf x,t)=
 \int_{[0,P)^N}\!\dd^N\widetilde\beta\,
 W(\widetilde{\bmta})\Psi^{\rm per}(\mathbf x,t\mid\widetilde{\bmta}) .
 \label{mt:packet}
\end{equation}
The weight $W$ specifies the superposition. A $P$-periodic multiplier of the lattice amplitudes in section~\ref{mt:statesec} is constant on each lattice and can be included in $W$.

For the packet~\eqref{mt:packet}, combining the integrals over successive intervals of length $P$ in each rapidity gives the oscillatory integral
\begin{equation}
 \Psi_W(\mathbf x,t)=\int_{\mathbb R^N}\dd^N\beta\,
                 W(\bmta)\Psi(\mathbf x,t\mid\bmta).
 \label{mt:unfold}
\end{equation}
This equality holds first after pairing in time. To see the regularity of the integral itself, note that $U,V$ in~\eqref{mt:primitives} have the same sign and are bounded away from zero on any compact spacetime set. Hence
\begin{equation}
 \left|\partial_\beta\Phi_\beta\right|
 =\frac{m_*}{2}\left|e^\beta V-e^{-\beta}U\right|
 \ge c' e^{|\beta|}
 \qquad (|\beta|\ \text{large}).
\end{equation}
Partition each rapidity axis smoothly into a compact interval and its two tails. In each tail variable integrate by parts using $\ii(\partial_\beta\Phi_\beta)^{-1}\partial_\beta$. Every integration gains a factor bounded by a constant times $e^{-|\beta|}$. The amplitude bounds above and periodic smoothness of $W$ allow arbitrarily many integrations. Equivalently we can first insert smooth cutoffs and then send them to infinity. These bounds control all spacetime derivatives within each ordering and their one-sided limits at its boundaries, so the packets solve the equations with the prescribed jumps.

\subsection{Nonvanishing and the choice of the real branch}

To exhibit a nonzero packet choose $0<x_1<\cdots<x_N<L$ at some $t_0$. For each spinor the phase has a unique stationary rapidity
\begin{equation}
 \beta_*(x)=\tfrac12\log\frac{U(t_0+x)}{V(t_0-x)},\qquad
 \partial_x\beta_*=\tfrac12\left(\frac{A^2}{U}+\frac{B^2}{V}\right).
\end{equation}
This derivative has the sign of $\pv$, and $\beta_*(x+L)=\beta_*(x)+\pv$. The $N$ stationary rapidities are therefore distinct modulo $P$. Choose the periodic weight to have support, modulo $P$, in a product of small disjoint intervals, one about each $\beta_*(x_j)$ in the indicated order, and to be nonzero at this ordered tuple.

Consider the solution on the full cylinder at $t=t_0+nL$. Every phase is multiplied by $\lambda=e^{n\pv}$ and the product of the spinor prefactors by $\lambda^{N/2}$. As $n\pv\to+\infty$, only the identity assignment of labels has a stationary point in the support. The Hessian is diagonal there, with entries $\partial_\beta^2\Phi_\beta=\Phi_\beta\ne0$ evaluated at $t_0$. In the component with every index $R$, all prefactors and the amplitude at this point are nonzero. The leading stationary phase contribution has magnitude proportional to $\lambda^{-N/2}$ before multiplication by $\lambda^{N/2}$. All other terms decay after this multiplication by repeated integrations by parts, including on the tails by the preceding bounds. This gives a nonzero periodic state.

Let us return to one particle. For $\mb=m_*e^{\kappa t}$, $\kappa\ne0$, set $\gamma=\beta-\kappa x$ and $Z=m_*e^{\kappa t}/\kappa$. The packet becomes
\begin{equation}
 e^{\kappa t/2}\int_{\mathbb R}\dd\gamma\,W(\gamma+\kappa x)
  \begin{pmatrix}e^{\gamma/2}\\-\ii e^{-\gamma/2}\end{pmatrix}
  e^{-\ii Z\cosh\gamma}.
\end{equation}
We can now see how the lattice origin is related to momentum in the time-dependent model of ref.~\cite{TimeMT}. Since $\pv=\kappa L$, a Fourier harmonic $W_j(\bt)=\exp(2\pi\ii j\bt/\pv)$ with $j\in\mathbb Z$ gives
\begin{align}
 W_j(\gamma+\kappa x)&=e^{\ii k_j x}W_j(\gamma),\qquad k_j=\frac{2\pi j}{L},\notag\\
 \Psi_{W_j}(x,t)&=e^{\ii k_j x}
 \begin{pmatrix}R_j(t)\\L_j(t)\end{pmatrix}.
 \label{mt:originmomentum}
\end{align}
Thus superposing the lattice origins with a single harmonic gives a mode of definite momentum. Substitution in eq.~\eqref{mt:dirac} gives $\dot R_j=-\ii k_jR_j+\mb L_j$ and $\dot L_j=\ii k_jL_j-\mb R_j$, precisely the momentum equations in ref.~\cite{TimeMT}. This interpretation uses spatial translation invariance. The construction in eq.~\eqref{mt:packet} applies also when the mass depends on space.

There is a restriction on the initial data described by the real rapidities. Spatial averaging replaces $W$ by its mean over a period. Reflection of $\gamma$ then shows that the zero-momentum spinor is proportional to $(1,-\ii)^{\mathsf T}$. The periodic solution $(1,\ii)^{\mathsf T}e^{\ii Z}$ of~\eqref{mt:dirac} is orthogonal to all these packets. Thus the real branch alone does not span general Dirac initial data.

\subsection{Vanishing rapidity shift}

For $\pv=0$ set $A\mapsto a A$, $B\mapsto B/a$ with $a^4=C_B/C_A$ and $a>0$. The increments under $x\to x+L$ at fixed $t$ are then $\ell_{\rm eff}$ for $U$ and $-\ell_{\rm eff}$ for $V$. The phase $\Phi_\beta$ changes by $-m_*\ell_{\rm eff}\sinh\beta$. Matching at the ends gives $A_{j,Q'}=e^{\ii m_*\ell_{\rm eff}\sinh\beta_j}A_{Q',j}$, yielding~\eqref{mt:zerop}.
To see that real solutions exist, take $\delta(\theta)=-2\arctan[(g_0/2)\tanh(\theta/2)]$ so that $S_{\mu_{\rm MT}}(\theta)=e^{\ii\delta(\theta)}$. For distinct integers $I_j$ the continuous map with components
\begin{equation}
 \bmta\ \longmapsto\
 \operatorname{arsinh}\left(\frac{2\pi I_j-\sum_{k\ne j}\delta(\theta_{jk})}
              {m_*\ell_{\rm eff}}\right)
\end{equation}
takes a sufficiently large closed cube into itself since $\delta$ is bounded. Brouwer's fixed point theorem gives a solution. Coincident rapidities at a fixed point would imply equal integers, so the rapidities are distinct.

\section{One-loop beta functions of the current-current interactions}\label{app:ope}

We give the short-distance calculation for the isotropic and anisotropic perturbations in a common normalization. Take the strengths constant in this appendix and use the Euclidean interaction
\begin{equation}
 S_{\rm int}=8\int\dd\tau\,\dd x\sum_{a=1}^3 g_a\,\OO_a,\qquad
 \OO_a=J_R^aJ_L^a\quad\text{(no sum on $a$)}.
 \label{eq:opeact}
\end{equation}
We use the current normalization of section~\ref{sec:aniso} and the interaction in eq.~\eqref{eq:xxzH}. In the free theory write $z_R=\tau-\ii x$, $z_L=\tau+\ii x$. The fermion contraction in chirality $r$ is $\delta_{\alpha\beta}/(2\pi z_r)$. Wick contraction gives the level-one current algebra~\cite{Witten,BK}
\begin{equation}
 J_r^a(z_r)J_r^b(0)\sim
 \frac{\delta^{ab}}{8\pi^2z_r^2}
 +\frac{\ii\epsilon^{abc}}{2\pi z_r}J_r^c(0).
 \label{eq:opejj}
\end{equation}
The double pole contains $\operatorname{tr}(\tau^a\tau^b)/4$. The two single contractions give the commutator of the generators $\tau^a/2$. Right and left currents have regular mutual products.

For $a\ne b$ the two simple poles in the product of the perturbations give
\begin{equation}
 \OO_a(\tau,x)\OO_b(0)\supset
 -\frac{1}{4\pi^2(\tau^2+x^2)}\,\OO_c(0),
 \qquad \{a,b,c\}=\{1,2,3\}.
 \label{eq:opeprod}
\end{equation}
For $a=b$ the structure constant vanishes. Let $\dd\ell_{\rm IR}$ denote an infinitesimal increase in the logarithm of the short-distance length. To compute the contribution to $g_3$, integrate the relative separation over an annulus of radii $\Lambda^{-1}$ and $e^{\dd\ell_{\rm IR}}\Lambda^{-1}$. Its integral with the weight $(\tau^2+x^2)^{-1}$ is $2\pi\dd\ell_{\rm IR}$. Both orderings $(1,2)$ and $(2,1)$ occur in the second cumulant. The resulting change in the coefficient of $\OO_3$ on increasing the short-distance length is
\begin{equation}
 8\,\delta g_3=
 -\frac12\,8^2(2g_1g_2)
 \left(-\frac{1}{4\pi^2}\right)2\pi\dd\ell_{\rm IR}
 =\frac{32}{\pi}g_1g_2\,\dd\ell_{\rm IR} .
 \label{eq:opeann}
\end{equation}
The beta functions of eq.~\eqref{eq:bareflow} are defined in the direction of increasing cutoff. At fixed $\mu$ we have $\dd\ell_{\rm UV}=\dd\log\Lambda=-\dd\ell_{\rm IR}$. Thus cyclic permutation gives
\begin{equation}
 \B_1 g_1=-\frac4\pi g_2g_3,\qquad
 \B_1 g_2=-\frac4\pi g_3g_1,\qquad
 \B_1 g_3=-\frac4\pi g_1g_2 .
 \label{eq:opebeta}
\end{equation}
Setting $g_1=g_2=g_3=g$ gives eq.~\eqref{eq:gnbetas} to the order shown. Setting $g_1=g_2=g_\perp$ and $g_3=g_\parallel$ gives eq.~\eqref{eq:xweak}. This calculation determines the one-loop beta functions independently of the spectral parametrizations of the two bare $S$-matrices.

\section{Bare \texorpdfstring{$S$}{S}-matrices and their scalar phases}\label{app:exchange}

\subsection{The unrestricted two-spin exchange}

Let us solve eq.~\eqref{eq:gnInter} for the exchange of the two right movers, keeping all sixteen entries of $X$ independent. Write $b_k=b_{lk}$ and $c_k=c_{lk}$ for the entries of the two contact matrices~\eqref{eq:anisoR}. Since these matrices are symmetric we have
\begin{equation}
 A=R_{13}(b_1,c_1)R_{23}(b_2,c_2),\qquad X_{12} A=A^{\mathsf T}X_{12}.
 \label{eq:exAX}
\end{equation}
We take $c_1c_2\ne0$ and $|b_k|<1$. Projecting spin 3 onto $\uparrow$ at both ends gives $XM=M^{\mathsf T}X$, where
\begin{equation}
 M=\langle\uparrow_3|A|\uparrow_3\rangle
 =\begin{pmatrix}
 1&0&0&0\\
 0&b_2&0&0\\
 0&c_2c_1&b_1&0\\
 0&0&0&b_2b_1
 \end{pmatrix}.
 \label{eq:exM}
\end{equation}
The lower block has eigenvalues $b_1,b_2,b_1b_2$, all different from one. Thus the first row and column of $X$ vanish off the diagonal. Projecting onto $\downarrow$ gives the same result for the last row and column. Hence
\begin{equation}
 X=\begin{pmatrix}
 p_+&0&0&0\\
 0&A_1&B_1&0\\
 0&B_2&A_2&0\\
 0&0&0&p_-
 \end{pmatrix}.
\end{equation}
The same two projections give $B_1=B_2=j$ and $c_1c_2 A_1=c_1c_2 A_2=j(b_1-b_2)$. Put $A_1=A_2=h$. For opposite initial and final orientations of spin 3 we find $p_\pm c_1=jc_2+hb_2c_1$. Thus $p_+=p_-\ne0$ since $X$ is invertible. Normalizing this entry to one, the independent equations reduce to
\begin{equation}
 c_1c_2h=j(b_1-b_2),\qquad c_1=jc_2+hb_2c_1,\qquad c_2b_1=hc_2+jb_2c_1 .
 \label{eq:exthree}
\end{equation}
Defining $Q=c_2^2+b_2(b_1-b_2)$ and eliminating $h,j$ gives
\begin{equation}
 Qj=c_1c_2,\qquad Qh=b_1-b_2,\qquad
 b_1(1+b_2^2-c_2^2)=b_2(1+b_1^2-c_1^2).
 \label{eq:exsol}
\end{equation}
Since $c_1c_2\ne0$, we must have $Q\ne0$. Conversely, for $Q\ne0$ eqs.~\eqref{eq:exsol} solve all the components of eq.~\eqref{eq:exAX}.

On the branch~\eqref{eq:xangles} we can divide the last equation in~\eqref{eq:exsol} by $2b_1b_2$. Thus the two collisions give the same value of
\begin{equation}
 \frac{1+b_k^2-c_k^2}{2b_k}
 =\left.\frac{\cos(2g_\parallel)}{\cos(2g_\perp)}\right|_{(u_l,v_k)}
 =\cos\chi_{lk}.
\end{equation}
Since $0<\chi_{lk}<\pi/2$, we have $\chi_{l1}=\chi_{l2}=\chi$. Substituting eq.~\eqref{eq:anisoR} with $f_k=f_{lk}$ gives
\begin{equation}
 \frac{h}{j}=\ii\frac{\sinh(f_1-f_2)}{\sin\chi},\qquad
 j=\frac{-\ii\sin\chi}{\sinh(f_1-f_2-\ii\chi)}.
 \label{eq:exdiff}
\end{equation}
We thus obtain $X=R_\chi(f_1-f_2)$. Taking $f_1=a+b$, $f_2=b$ in eq.~\eqref{eq:exAX} gives the Yang-Baxter equation~\eqref{eq:spinYB}, which extends to all real $a,b$ by analyticity. Starting instead with $L_1L_2R_r$, the inverse contacts have arguments $-f_{1r},-f_{2r}$. We obtain the same restriction on $\chi$ and the argument $f_{2r}-f_{1r}$ for the exchange of the left movers.

For the rational matrix we can use eq.~\eqref{eq:exsol} directly. With $C_k=C(u_l,v_k)$, $b_k=\ii C_k/(1+\ii C_k)$ and $c_k=1/(1+\ii C_k)$, the last equation holds identically and the first two give, for all finite real $C_k$,
\begin{equation}
 \frac{h}{j}=\ii(C_1-C_2),\qquad
 j=\frac{1}{1+\ii(C_1-C_2)} .
 \label{eq:exrat}
\end{equation}
Thus $X=R(C_1-C_2)$ up to a scalar. Independence of the left mover
requires $\D C=0$ also in the rational theory.

\subsection{Orientation of the exchange}

Let $a=w_j-w_i$ in the initial ordering $ij$, with $c_i,c_j$ again
denoting the velocities. We denote the normalized
matrix by $R_{ij}(a)$, suppressing the fixed $\chi$ in the XXZ case.
For particles of opposite chiralities put $d=w_L-w_R$ and
$\rho(d)=\exp[-\ii g_\parallel(d)]$. Here $d=f$ for the anisotropic
interaction and $d=C$, $g_\parallel=g$ in the isotropic case. Keeping
the spin indices attached to the particle labels, we write the full
bare $S$-matrix as
\begin{equation}
 S^{ij}=\varphi_{ij}R_{ij}(a),\qquad
 \varphi_{ij}=
 \begin{cases}
 \rho(a), & (c_i,c_j)=(1,-1),\\
 \rho(-a)^{-1}, & (c_i,c_j)=(-1,1),\\
 1, & c_i=c_j .
 \end{cases}
 \label{eq:spinphase}
\end{equation}
The second line inverts the phase at precisely the same collision as the
first. Since $R_{ji}(-a)R_{ij}(a)=\mathbf 1$, this gives
$S^{ji}S^{ij}=\mathbf 1$. For example, if a left mover
crosses the periodic boundary before crossing a right mover, the $LR$ argument
in~\eqref{eq:spinphase} is $a=w_R-(w_L-p)$, giving
$1/\rho(w_L-w_R-p)$ as in appendix~\ref{app:phases}.

When transporting a particle around the system takes the spectral argument outside the weak-coupling interval,
a continuous real choice for the smooth regularization of the contact interaction is
\begin{align}
 2g_\perp&=\arg(\sinh f+\ii\sin\chi),\qquad
 2g_\parallel=\arg\sinh(f+\ii\chi),\notag\\
 2g&=\arg(C+\ii)
 \label{eq:exbranch}
\end{align}
with arguments in $(0,\pi)$. The last line follows by taking $f=\chi C$
and letting $\chi\to0^+$. Substitution reproduces the trigonometric
and rational matrices for all real $f,C$. At $f=0$ the normalized matrix is $P$
and the angle relation continues as
$\cos(2g_\parallel)=\cos\chi\cos(2g_\perp)$. Its quotient form is
indeterminate there.

\subsection{Scope of the consistency test}

For $g_\perp=0$ we have $c=0$ and $|b|=1$. The contacts are diagonal and $X=\one$ solves eq.~\eqref{eq:gnInter} for arbitrary $g_\parallel(t,x)$. For an example with $b=0$ take $g_\perp=\pi/4$ and $2g_\parallel=\pi/2+\theta$. The normalized matrix $P_\theta$ exchanges opposite spins with phase $e^{\ii\theta}$ and leaves parallel spins unchanged. For $\theta=A(u)+B(v)$ we can assign the labels $A(u)$ and $-B(v)$. Indeed, $P_\alpha,P_{\alpha+\beta},P_\beta$ obey eq.~\eqref{eq:spinYB}. Both products reverse the spin order and give a factor $e^{\ii(\alpha+\beta)}$ for each pair of neighbouring spins that were initially opposite. Here the division by $b_1b_2$ in obtaining eq.~\eqref{eq:xinvariant} is inadmissible.

The importance of testing the exchange on the full spin space can be seen directly in the rational case. Put $a_l=C_{l1}-C_{l2}$, where $C_{lr}=C(u_l,v_r)$. Let $E_l(a)$ be the left-hand side of eq.~\eqref{eq:gnInter} minus the right-hand side for $X_{12}=R_{12}(a)$. Expanding in permutations we obtain
\begin{equation}
 (1+\ii a)(1+\ii C_{l1})(1+\ii C_{l2})E_l(a)
 =\ii(a_l-a)[P_{12},P_{23}].
\end{equation}
For $l=1$ and $a=a_2$ the coefficient of the commutator is $\ii\D C$. The commutator annihilates the fully polarized states but does not vanish on the full spin space. Moreover, at fixed $C_{lr}-C_*$, $E_1(a_2)$ tends to zero as $C_*\to\infty$ even for $\D C\ne0$. We must therefore compare the two arguments before taking the weak-coupling limit.

\section{Changes of coordinates and local matching}\label{app:geometry}

\subsection{Flat coordinates and the spectral argument}

For $s=F(u)+G(v)$ we have $\alpha[s]=\dd(F-G)$. To bring the metric $-e^{-2s}\dd u\,\dd v$ to the form $-\dd U\,\dd V$ we take
\begin{equation}
 U'(u)=e^{-2F(u)},\qquad V'(v)=e^{-2G(v)}.
 \label{eq:flatUV}
\end{equation}
Under $x\to x+L$ at fixed $t$, periodicity of $s$ gives $\Delta F+\Delta G=0$, while $\Delta F-\Delta G=\Pa[s]$. Thus $\Delta F=-\Delta G=\Pa[s]/2$. Integrating eq.~\eqref{eq:flatUV} we obtain
\begin{equation}
 U(u+L)=e^{-\Pa[s]}U(u)+A_0,\qquad
 V(v-L)=e^{\Pa[s]}V(v)+B_0 .
 \label{eq:affineUV}
\end{equation}
For $\Pa[s]\ne0$ we can remove $A_0,B_0$ by choosing the origins of $U,V$. For $\Pa[s]=0$ the translations remain, as in eq.~\eqref{mt:zerop}.

In the principal chiral model we must also invert eq.~\eqref{eq:pcmY} to recover the spectral argument. Since $z^2=(Y-\sigma)/(Y+\sigma)$, we compare the two paths on the same branch, away from $Y=\pm\sigma$. For $h\ne0$ this is possible for an open set of initial parameters on a sufficiently small plaquette. At $z=1,-1$ we obtain the Maurer-Cartan connection and the zero connection, respectively. Neither alone imposes the field equation.

\subsection{Changing the time of an interaction}

To obtain $s=F(u)+G(v)$ from $s_0(\tau)=\nu\tau$ we can instead take $\widetilde u=2F/\nu$, $\widetilde v=2G/\nu$ in eq.~\eqref{eq:driveUV}, with $F',G'$ and $\nu$ of the same nonzero sign.
Under this change of time the two terms in eq.~\eqref{eq:pcmE} acquire the same factor $\widetilde u'\widetilde v'$ since $J_u=\widetilde u'J_{\widetilde u}$ and $J_v=\widetilde v'J_{\widetilde v}$. For the quantum spin models the ordering amplitudes transform as in eq.~\eqref{eq:pullspin}. For example, for $s=\nu t$ we can take the identity map, whereas $U,V$ in eq.~\eqref{eq:flatUV} are exponential. At a zero of $F'$ or $G'$ the Jacobian of the change of time vanishes, whereas the flat coordinates~\eqref{eq:flatUV} remain regular.

\subsection{Precision of the source matching}\label{app:matching}

Equations~\eqref{eq:bareflow} and~\eqref{eq:sourcechange} specify the change of coupling coordinates at a common cutoff. The accuracy needed in this change can be seen directly in the isotropic limit of section~\ref{sec:gn}, where the argument of the rational scattering matrix is $C=\cot(2g)$ by eq.~\eqref{eq:xisolimit}. Suppose that the bare strength assigned to a local source differs from the value assigned by the uniform matching function by $\delta g$. Then, for $|\delta g|\ll|g|\ll1$,
\begin{equation}
 \delta C=-2\csc^2(2g)\,\delta g+
 O\!\left(\frac{(\delta g)^2}{|g|^3}\right) .
 \label{eq:uniformmatch}
\end{equation}
A correction of order $g^2$ can thus produce a finite shift of the spectral coordinate. A common constant shift cancels between the four corners. A sufficient condition for agreement of the plaquette integrals in the weak-coupling limit is $\delta g=o(g^2)$ at each of the four events. In the anisotropic problem the comparison concerns both the displacement $\pi(f-f_*)/(2\chi)$ and the fixed crossing parameter $\chi$. This is why the one-loop comparison in section~\ref{sec:xxzrg} is made directly in both bare strengths.

For an independently renormalized functional we must also require that local variations generate no additional surviving operator sources that alter this matching. For the diagonal spin perturbations a logarithmic counterterm linear in a derivative of a marginal source would need a dimension-one vector. In the product of two diagonal current interactions a single current would come from a double pole in one chirality and a simple pole in the other. The double pole sets the two spin indices equal and the remaining structure constant vanishes~\cite{BK}. More generally simultaneous spin rotations by $\pi$ about the principal axes forbid any term linear in a single spin current. The charge sector is decoupled. Derivative terms multiplying the identity remain possible. These observations explain the scalar-sector hypothesis in perturbation theory. A microscopic derivation of all the local subtractions for a Bethe density regulator goes beyond the bare exchange calculation.

\section{The many-body wavefunction and the off-shell Bethe ansatz}\label{app:qkz}

As in the GBA for the time-dependent interactions~\cite{TimeGN,PWZW,TimeXXZ}, it suffices to determine the amplitude in one ordering of the particles. For a given nonzero step and crossing parameter we shall see how the same solution of the qKZ equations gives this amplitude for both the time-dependent and the spacetime-dependent interactions.

\subsection{Transporting a particle around the system}\label{app:seam}

In the time-dependent problem~\cite{TimeXXZ} take $f_0(\tau)=\alpha\tau+\beta$ and $w_i=w_i^{(0)}(\widetilde s_i)$ as in eq.~\eqref{eq:seedlabels}. To see where the shifted argument enters the product~\eqref{wind:product}, start with three particles in the order $(3,2,1)$ and move particle 2 past 1. At the boundary we identify the amplitude in the order $(3,1,2)$ at $X_2=L$ with that in the order $(2,3,1)$ at $X_2=0$. Exchanging 2 and 3 restores $Q_0$. Thus
\begin{equation}
 f_0^{Q_0}(T_2\widetilde{\mathbf s})=
 S_0^{23}(T_2\widetilde{\mathbf s})S_0^{21}(\widetilde{\mathbf s})f_0^{Q_0}(\widetilde{\mathbf s}).
 \label{wind:three}
\end{equation}
Since $T_2$ takes $w_2$ to $w_2-p$ for either chirality, the spin part is $R_{23}(w_3-w_2+p)R_{21}(w_1-w_2)$, where $R=R_\chi$ and $p=\alpha L/2$. For a left mover the forward propagation in ref.~\cite{PWZW} uses the inverse translation $T_l^{-1}$ and hence the operator $Z_l^{(0)}(T_l^{-1}\widetilde{\mathbf s})^{-1}$.

Now replace $\widetilde{\mathbf s}$ by $\mathbf W(\mathbf s)$ as in eq.~\eqref{eq:spinrelab}. For $p\ne0$ put $\alpha=2p/L$. Since $F_f$ and $G_f$ each change by $p$ when their arguments increase by $L$, we have
\begin{equation}
 \mathbf W(T_i\mathbf s)=T_i\mathbf W(\mathbf s),\qquad
 Z_i(\mathbf s)=Z_i^{(0)}\big(\mathbf W(\mathbf s)\big).
 \label{wind:covZ}
\end{equation}
Indeed, the first identity gives the correct arguments for every exchange after crossing the boundary, including its phase. The calculation in eq.~\eqref{eq:spinwindtransform} therefore goes through with any common factor $B_{\rm lab}$ of period $L$ in each $s_i$ in place of $J_W$. For the first identity in eq.~\eqref{wind:covZ} we used only the increments of $U(u)=W_l(u)$ and $V(v)=W_r(v)$. Their derivatives need not be positive. We use regular amplitudes and the continuation of the bare matrices specified in eq.~\eqref{eq:exbranch}.

\subsection{The scalar phases and consistency of the transport operators}\label{app:phases}

For a left mover $l$ and a right mover $r$ put $d=w_l-w_r$ and $\rho(d)=\exp[-\ii g_\parallel(d)]$ as in appendix~\ref{app:exchange}. For $p\ne0$ write $f_0^{Q_0}=\mathcal C f_{\rm s}^{Q_0}$, where
\begin{equation}
 \mathcal C(\mathbf w)=\prod_{l=1}^{N_L}\prod_{r=N_L+1}^N H(w_l-w_r),\qquad
 H(d+p)=\rho(d)H(d).
 \label{wind:C}
\end{equation}
The translation $T_r$ changes $d$ to $d+p$, giving the phase $\rho(d)$ of the exchange before crossing the boundary. The translation $T_l$ gives $H(d-p)/H(d)=1/\rho(d-p)$, the phase of the inverse exchange after crossing it. Thus the same function supplies the phases for both translations. We determine $H$ by iteration from one interval of length $|p|$, matching the endpoint values and derivatives by eq.~\eqref{wind:C}.
Since the scalar phase is unity for particles of the same chirality, eq.~\eqref{eq:seedshift} now gives
\begin{align}
 f_{\rm s}^{Q_0}(T_i\widetilde{\mathbf s})&=Z'_i(\mathbf w)f_{\rm s}^{Q_0}(\widetilde{\mathbf s}),\label{wind:spin}\\
 Z'_i(\mathbf w)&=
 \left[\prod_{k=i+1}^N R_{ik}(w_k-w_i+p)\right]
 \left[\prod_{k=1}^{i-1}R_{ik}(w_k-w_i)\right].\label{wind:Z}
\end{align}

\subsubsection*{Transporting two particles around the system}

Transporting two particles around the system in either order must give the same amplitude. For the full matrices in eq.~\eqref{wind:product} this requires
\begin{equation}
 Z_j(T_i\mathbf s)Z_i(\mathbf s)=Z_i(T_j\mathbf s)Z_j(\mathbf s).
 \label{wind:flat}
\end{equation}
This is precisely the shifted compatibility condition~\eqref{eq:seedflat} of the time-dependent GBA~\cite{TimeGN,PWZW} evaluated at $\widetilde{\mathbf s}=\mathbf W(\mathbf s)$ for $p\ne0$. For example, after transporting particle $i$ around the system we must replace $w_i$ by $w_i-p$ in the transport operator for particle $j$. Hence this condition does not require the matrices $Z'_i(\mathbf w)$ to commute at a common $\mathbf w$.

For three particles set $x=w_2-w_1$ and $y=w_3-w_2$. Using the order of factors in eq.~\eqref{wind:Z}, the spin products for the two paths are
\begin{align}
 Z'_2(\mathbf w-p\mathbf e_1)Z'_1(\mathbf w)
 &=R_{23}(y+p)R_{12}(-x-p)R_{12}(x+p)R_{13}(x+y+p),\notag\\
 Z'_1(\mathbf w-p\mathbf e_2)Z'_2(\mathbf w)
 &=R_{12}(x)R_{13}(x+y+p)R_{23}(y+p)R_{12}(-x).
 \label{wind:flatthree}
\end{align}
The middle factors of the first line cancel. In the second line apply the Yang-Baxter equation to the first three factors and cancel the last pair. Both paths give $R_{23}(y+p)R_{13}(x+y+p)$. For $N$ particles, reversing the order in which we transport particles $i$ and $j$ around the system interchanges the order in which they scatter off each of the other particles. Each interchange uses the same three-factor identity, with the current values of the three labels. Factors acting on disjoint pairs commute. The two mutual exchanges cancel because $S^{ij}(T_iT_j\mathbf s)=S^{ij}(\mathbf s)$ and $S^{ji}=\big(S^{ij}\big)^{-1}$ at common arguments. This also accounts for the scalar phases, since every spectator has the same pair of arguments along both paths.

\subsection{The trigonometric qKZ equations}\label{app:qkzstep}

For $p\ne0$ measure the labels in units of the step, $\zeta_i=w_i/p$. In the time-dependent problem and in the laboratory, respectively, we obtain
\begin{align}
 \zeta_l&=\frac{\tau+X_l}{L}+\frac{\beta}{\alpha L},&
 \zeta_r&=\frac{X_r-\tau}{L}-\frac{\beta}{\alpha L},\label{wind:seedzeta}\\
 \zeta_l&=\frac{U(u_l)}{L}+\frac{\beta}{\alpha L},&
 \zeta_r&=-\frac{V(v_r)}{L}-\frac{\beta}{\alpha L}.\label{wind:labzeta}
\end{align}
In both cases $T_i$ decreases $\zeta_i$ by one and leaves the remaining arguments unchanged. Thus for $\widehat R(z)=R_\chi(pz)$ the same spin amplitude $A_0(\boldsymbol\zeta)$ solves eqs.~\eqref{wind:spin} and~\eqref{wind:Z} if
\begin{align}
 A_0(\boldsymbol\zeta-\mathbf e_i)&=Z'_i(p\boldsymbol\zeta)A_0(\boldsymbol\zeta),\label{wind:qkz}\\
 Z'_i(p\boldsymbol\zeta)&=
 \left[\prod_{k=i+1}^N\widehat R_{ik}(\zeta_k-\zeta_i+1)\right]
 \left[\prod_{k=1}^{i-1}\widehat R_{ik}(\zeta_k-\zeta_i)\right].\notag
\end{align}
These are the trigonometric qKZ equations~\cite{FR,TV}. In the antiparallel spin block of eq.~\eqref{eq:anisoR}, the diagonal and off-diagonal entries of $\widehat R(z)$ are respectively
\begin{equation}
 b(z)=\frac{[z]}{[z+a]},\qquad c(z)=\frac{[a]}{[z+a]},\qquad
 [z]=\sinh(hz),\qquad h=|p|,\qquad a=-\frac{\ii\chi}{p}.
 \label{wind:bc}
\end{equation}
The two parallel-spin entries are unity. For $p<0$ the change of sign in the numerator and denominator of each ratio cancels. The use of $h$ will allow us to write convergent products for either sign of the step.

For fixed $p,\chi$ the dependence of the spin equations on the positions and time is entirely through $\boldsymbol\zeta$. In solving eq.~\eqref{wind:qkz} we shall treat its components as independent variables. The resulting equation can then be evaluated even on a set of labels on which some of the $\zeta_i$ coincide, provided the solution is regular there.

\subsection{Solution by the off-shell Bethe ansatz}\label{app:off}

In the ordinary algebraic Bethe ansatz one constructs a spin vector depending on auxiliary rapidities. Requiring that the transfer matrix reproduce the vector up to an eigenvalue gives the Bethe equations for these rapidities. Here the right hand side of eq.~\eqref{wind:qkz} must reproduce a vector at \emph{shifted} arguments. We shall see how the off-shell Bethe ansatz~\cite{ReshJackson,TV,BJK} meets this requirement by summing over the auxiliary rapidities. We follow the construction for the time-dependent isotropic interaction~\cite{TimeGN,PWZW}, now with the trigonometric matrix of ref.~\cite{TimeXXZ}. The isotropic limit will give the rational equations, for which Babujian, Karowski and Zapletal~\cite{BJK} developed the nested Bethe ansatz for $SU(N)$.

Start with the polarized spin state $|\Omega\rangle=|\uparrow\cdots\uparrow\rangle$. Introduce an auxiliary spin space $0$ and the monodromy matrix
\begin{equation}
 T_0(\lambda)=\prod_{j=1}^N\widehat R_{j0}(\zeta_j-\lambda)
  =\begin{pmatrix} A(\lambda)&B(\lambda)\\ C_{\rm mon}(\lambda)&D_{\rm mon}(\lambda)\end{pmatrix}_{0}.
 \label{wind:mon}
\end{equation}
The auxiliary rapidity $\lambda$ is measured in the same units as $\zeta_i$. The entry $B(\lambda)$ lowers the total spin projection by one. The Yang-Baxter equation gives $[B(\lambda),B(\lambda')]=0$. For $M$ reversed spins introduce
\begin{equation}
 |\boldsymbol\lambda\,;\boldsymbol\zeta\rangle=
 \prod_{m=1}^M B(\lambda_m)|\Omega\rangle,\qquad S^z=N/2-M .
 \label{wind:bethe}
\end{equation}
These vectors are off shell. We impose no transfer matrix eigenvalue condition on the auxiliary rapidities.

\subsubsection*{One reversed spin}

Let $|j\rangle$ denote the state with only spin $j$ down. To obtain this state from $B(\lambda)|\Omega\rangle$ the auxiliary spin enters the product in eq.~\eqref{wind:mon} pointing down, passes sites $N,\ldots,j+1$ without changing its orientation and flips at site $j$. It leaves the remaining sites with both spins pointing up. Thus
\begin{equation}
 B(\lambda)|\Omega\rangle=\sum_{j=1}^N
 c(\zeta_j-\lambda)\prod_{k=j+1}^N b(\zeta_k-\lambda)\,|j\rangle .
 \label{wind:onevector}
\end{equation}
The substitution from eq.~\eqref{wind:seedzeta} to eq.~\eqref{wind:labzeta} changes the argument at each particle. The auxiliary rapidity is common to all these factors. To combine these vectors into a solution of the qKZ equations, we first determine the action of the transport operator on each of them.

Replace the $i$th factor in \eqref{wind:mon} by $P_{i0}$ and use the arguments of \eqref{wind:qkz} at all other sites. Denote the resulting $Q$-monodromy matrix by $Q_{i0}$ and its upper right entry by $B_i^Q$. Its trace over $0$ is $Z'_i(p\boldsymbol\zeta)$. Let $B_i(\lambda)$ be the ordinary creation operator at $\boldsymbol\zeta-\mathbf e_i$. Using the algebra derived in appendix~\ref{app:action}, we obtain
\begin{align}
 Z'_i(p\boldsymbol\zeta)B(\lambda)|\Omega\rangle
 &=\frac{B_i(\lambda)|\Omega\rangle}{b(\zeta_i-\lambda-1)}
 -\left[r(\zeta_i-\lambda-1)+r(\lambda-\zeta_i)d_0(\lambda)\right]B_i^Q|\Omega\rangle,
 \label{wind:one}\\
 r(z)&=\frac{c(z)}{b(z)}=\frac{[a]}{[z]},\qquad
 d_0(\lambda)=\prod_j b(\zeta_j-\lambda).\notag
\end{align}
Only the first term is proportional to the Bethe vector at the required arguments. Multiply by $\mathcal W(\boldsymbol\zeta,\lambda)=\prod_j\psi(\zeta_j-\lambda)$ with $\psi(z+1)=b(z)\psi(z)$. The denominator in the first term then converts $\mathcal W$ into $\mathcal W(\boldsymbol\zeta-\mathbf e_i,\lambda)$. To cancel the two unwanted contributions proportional to $B_i^Q|\Omega\rangle$, observe that
\begin{equation}
 \mathcal W(\boldsymbol\zeta,\lambda-1)=d_0(\lambda)\mathcal W(\boldsymbol\zeta,\lambda),
 \qquad r(\zeta_i-\lambda)=-r(\lambda-\zeta_i).
 \label{wind:onecancel}
\end{equation}
The contribution of the first $r$ at $\lambda-1$ cancels that of the second at $\lambda$. This is the reason for summing over a lattice of auxiliary rapidities spaced one unit apart.

\subsubsection*{Several reversed spins}

With several reversed spins the commutations also produce factors involving pairs of auxiliary rapidities. We obtain the following Jackson-type sum over the auxiliary rapidities
\begin{align}
 A_0(\boldsymbol\zeta)&=
 \sum_{\boldsymbol\ell\in\mathbb Z^M}\mathcal W(\boldsymbol\zeta,\boldsymbol\lambda)
 |\boldsymbol\lambda\,;\boldsymbol\zeta\rangle,\qquad
 \lambda_m=\widetilde\lambda_m-\ell_m,\label{wind:Jackson}\\
 \mathcal W(\boldsymbol\zeta,\boldsymbol\lambda)&=
 \prod_{j,m}\psi(\zeta_j-\lambda_m)
 \prod_{m<n}\tau(\lambda_m-\lambda_n).\notag
\end{align}
Here $\tau(z)$ denotes the weight for a pair of auxiliary rapidities. The origins $\widetilde\lambda_m$ of the lattices are arbitrary subject to regularity. We hold them fixed as we sum over the integers $\ell_m$. Appendices~\ref{app:weights} and~\ref{app:regular} give the kernels and specify the summation prescription. In particular, the cancellation in \eqref{wind:onecancel} requires a prescription permitting translation of the summation index.
The replacement of the site arguments therefore changes each $\psi(\zeta_j-\lambda_m)$ and each factor of the monodromy in eq.~\eqref{wind:mon}. Both the pair weight $\tau(\lambda_m-\lambda_n)$ and the lattices of the $\lambda_m$ remain unchanged.

\subsection{Action of the transport operator and cancellation of unwanted terms}\label{app:action}

With the ordering in \eqref{wind:mon}, the $Q$-monodromy matrix used in \eqref{wind:one} is
\begin{equation}
 Q_{i0}=
 \left[\prod_{j<i}\widehat R_{j0}(\zeta_j-\zeta_i)\right]P_{i0}
 \left[\prod_{j>i}\widehat R_{j0}(\zeta_j-\zeta_i+1)\right]
 =\begin{pmatrix}A_i^Q&B_i^Q\\ C_i^Q&D_i^Q\end{pmatrix}_0.
 \label{wind:qmon}
\end{equation}
Moving $P_{i0}$ to the right and tracing over $0$ gives the product in \eqref{wind:qkz}, with the $j>i$ factors on the left. Denote the ordinary monodromy at $\boldsymbol\zeta-\mathbf e_i$ by $T^{(i)}$. In auxiliary spaces $0,k$ the mixed Yang-Baxter relation reads~\cite{BJK,TimeGN,PWZW}
\begin{equation}
 Q_{i0}T_k(\lambda)\widehat R_{0k}(\zeta_i-1-\lambda)
 =\widehat R_{0k}(\zeta_i-\lambda)T_k^{(i)}(\lambda)Q_{i0}.
 \label{wind:mixed}
\end{equation}
To see the change of argument, move the auxiliary $R$ from right to left through the factors of the two monodromies. The Yang-Baxter equation applies at each $j\ne i$. At $i$ the permutation interchanges the two arguments $\zeta_i-\lambda$ and $\zeta_i-1-\lambda$. Taking matrix elements gives
\begin{align}
 A_i^Q B(\lambda)&=\frac{B_i(\lambda)A_i^Q}{b(\zeta_i-\lambda-1)}
 -r(\zeta_i-\lambda-1)B_i^Q A(\lambda),\notag\\
 D_i^Q B(\lambda)&=\frac{B_i(\lambda)D_i^Q}{b(\lambda-\zeta_i)}
 -r(\lambda-\zeta_i)B_i^Q D_{\rm mon}(\lambda),\qquad
 B_i^Q B(\lambda)=B_i(\lambda)B_i^Q .
 \label{wind:AB}
\end{align}
On $|\Omega\rangle$ the eigenvalues of $A,D_{\rm mon}$ are $1,d_0$ and those of $A_i^Q,D_i^Q$ are $1,0$, respectively. The zero comes from $b(0)=0$ at the permutation site. These relations prove \eqref{wind:one}.

For $M$ auxiliary rapidities the term containing the shifted Bethe vector has coefficient $\prod_m b(\zeta_i-\lambda_m-1)^{-1}$. The other terms multiply
$B_i^Q\prod_{n\ne m}B(\lambda_n)|\Omega\rangle$. Their coefficients from the two diagonal entries, before multiplication by $\mathcal W$, are
\begin{align}
 U_m^A(\boldsymbol\lambda)&=-r(\zeta_i-\lambda_m-1)
       \prod_{n\ne m}b(\lambda_m-\lambda_n)^{-1},\notag\\
 U_m^D(\boldsymbol\lambda)&=-r(\lambda_m-\zeta_i)d_0(\lambda_m)
       \prod_{n\ne m}b(\lambda_n-\lambda_m)^{-1}.
 \label{wind:unwanted}
\end{align}
For example, commute $B(\lambda_m)$ to the front and take the second term in the first line of \eqref{wind:AB}. Commuting $A(\lambda_m)$ through the remaining $B$'s without replacing another rapidity gives the product in $U_m^A$. If a later rapidity is replaced, $\lambda_m$ reappears among the creation operators. Combining the terms for each missing rapidity gives \eqref{wind:unwanted}. Equivalently, the induction on $M$ uses
$r(x+y)[b(x)^{-1}-b(-y)^{-1}]=r(x)r(y)$, which follows from the addition formula for the brackets in \eqref{wind:bc}.

We can now determine the weight required in eq.~\eqref{wind:Jackson}. In the example of one reversed spin we obtained the cancellation by translating the summation index by one unit. For several reversed spins the same operation must account also for the factors involving pairs of auxiliary rapidities in eq.~\eqref{wind:unwanted}. This leads to the two recurrences
\begin{equation}
 \psi(z+1)=b(z)\psi(z),\qquad
 \frac{\tau(z+1)}{\tau(z)}=\frac{b(-z-1)}{b(z)} .
 \label{wind:weightrec}
\end{equation}
The first reproduces the coefficient of the shifted vector when $\zeta_i$ decreases by one. To verify the cancellation of the remaining terms use $\mathbf e_m$ in the auxiliary rapidity space. Both recurrences give
\begin{equation}
 \frac{\mathcal W(\boldsymbol\zeta,\boldsymbol\lambda-\mathbf e_m)}
 {\mathcal W(\boldsymbol\zeta,\boldsymbol\lambda)}
 =d_0(\lambda_m)\prod_{n\ne m}
 \frac{b(\lambda_m-\lambda_n-1)}{b(\lambda_n-\lambda_m)} .
 \label{wind:Wshift}
\end{equation}
For $n<m$ the argument of $\tau$ increases by one, and for $n>m$ it decreases by one. Both changes give the same factor in \eqref{wind:Wshift}. Since $r$ is odd, $(\mathcal W U_m^A)(\boldsymbol\lambda-\mathbf e_m)=-(\mathcal W U_m^D)(\boldsymbol\lambda)$. The vector multiplying these terms is independent of $\lambda_m$. The shift $\ell_m\to\ell_m+1$ therefore cancels them pairwise.

\subsection{The trigonometric weights and convergence}\label{app:weights}

To solve the two recurrences in eq.~\eqref{wind:weightrec}, recall that the Gamma function obeys $\Gamma(z+1)=z\Gamma(z)$. In the present problem the role of $z$ in this relation is played by $\sinh(hz)$. Putting $q=e^{-2h}$, we define
\begin{equation}
 G_h(z)=e^{hz(z-1)/2}
 \left(\frac{1-q}{2}\right)^{z-1}\Gamma_q(z),\qquad
 \Gamma_q(z)=(1-q)^{1-z}\prod_{k=0}^\infty
 \frac{1-q^{k+1}}{1-q^{k+z}} .
 \label{wind:qgamma}
\end{equation}
Taking the ratio at $z+1$ and $z$ gives $G_h(z+1)/G_h(z)=e^{hz}(1-q^z)/2=\sinh(hz)$. It follows that we can choose
\begin{equation}
 \psi(z)=\frac{G_h(z)}{G_h(z+a)},\qquad
 \tau(z)=\sinh(hz)\,\frac{G_h(z+a)}{G_h(z+1-a)} .
 \label{wind:trigkernel}
\end{equation}
In the ratio $\tau(z+1)/\tau(z)$ the two $G_h$ factors give $[z+a]/[z+1-a]$. The remaining factor $[z+1]/[z]$ gives precisely the second recurrence in eq.~\eqref{wind:weightrec}.

Choose the origins $\widetilde\lambda_m$ of the auxiliary rapidity lattices so that the summands and commutation formulas are regular on the lattices in use. For real $p\ne0$, $0<\chi<\pi$, the hyperbolic weights are bounded along each such lattice. Indeed, the moduli of their successive ratios in \eqref{wind:weightrec} approach one with exponentially summable errors at either end. Each term in $B(\lambda)$ contains at least one off-diagonal entry $c(\zeta_j-\lambda)$ and is $O(e^{-h|\operatorname{Re}\lambda|})$. The same bound holds for $r$ in the missing rapidity in \eqref{wind:unwanted}. Thus the sums in this calculation converge absolutely for regular arguments.

\subsection{The spacetime-dependent many-body wavefunction}\label{app:cell}

Let us put the solution back into the wavefunction. For the time-dependent interaction, eqs.~\eqref{wind:C}, \eqref{wind:spin} and~\eqref{wind:Jackson} give
\begin{equation}
 f_0^{Q_0}(\widetilde{\mathbf s})
 =P_0(\widetilde{\mathbf s})\,\mathcal C(\mathbf w)\,A_0(\boldsymbol\zeta),
 \qquad \mathbf w=p\boldsymbol\zeta ,
 \label{wind:seedamplitude}
\end{equation}
with the arguments of eq.~\eqref{wind:seedzeta} and $P_0$ smooth and $L$-periodic in each $\widetilde s_i$. The translation $T^{\mathbf n}$ replaces $\boldsymbol\zeta$ by $\boldsymbol\zeta-\mathbf n$~\cite{PWZW}. For each such argument we sum over the auxiliary integers $\boldsymbol\ell$ in eq.~\eqref{wind:Jackson}. In the massive model of section~\ref{sec:mt} we summed over the images of the one-particle spinors. Here $\mathbf n$ specifies the argument at which we evaluate the entire spin amplitude.

\subsubsection*{Antisymmetrization of the wavefunction}

To see the effect of taking $P_0=1$ in eq.~\eqref{wind:seedamplitude}, consider two particles of the same chirality with consecutive labels $i$ and $j=i+1$. Let $\boldsymbol\zeta^{ij}$ denote the arguments obtained by interchanging $\zeta_i$ and $\zeta_j$. In the monodromy matrix~\eqref{wind:mon} at these arguments the two adjacent factors are $\widehat R_{i0}(x)\widehat R_{j0}(y)$, with $x=\zeta_j-\lambda$ and $y=\zeta_i-\lambda$. By the Yang-Baxter equation
\[
 \widehat R_{ij}(x-y)\widehat R_{i0}(x)\widehat R_{j0}(y)
 =\widehat R_{j0}(y)\widehat R_{i0}(x)\widehat R_{ij}(x-y).
\]
Multiplying from the left by the spin permutation $P_{ij}$ restores the two factors on the right to their original sites and arguments. The other sites are unaffected. Thus, with $D_{ij}=P_{ij}\widehat R_{ij}(\zeta_j-\zeta_i)$,
\[
 D_{ij}T_0(\lambda\mid\boldsymbol\zeta^{ij})
 =T_0(\lambda\mid\boldsymbol\zeta)D_{ij}.
\]
Taking the upper right entry gives the same relation for $B(\lambda)$. We can now move $D_{ij}$ through all the creation operators in eq.~\eqref{wind:bethe} and use $D_{ij}|\Omega\rangle=|\Omega\rangle$. With the lattice origins held fixed, the weight $\mathcal W$ is symmetric in the site arguments. We obtain, term by term in eq.~\eqref{wind:Jackson},
\[
 P_{ij}\widehat R_{ij}(\zeta_j-\zeta_i)
 A_0(\boldsymbol\zeta^{ij})=A_0(\boldsymbol\zeta).
\]

To apply this relation to the wavefunction, denote by $G^Q$ the ordering amplitudes obtained with $P_0=1$, and by $Q^{ij}$ the ordering with labels $i,j$ interchanged. In $Q_0$ the two particles occur in the order $ji$. At the interchanged arguments the exchange $ji\to ij$ gives precisely $\widehat R_{ij}(\zeta_j-\zeta_i)$. The scalar $\mathcal C$ is symmetric within each chirality and the exchange of the two particles has unit scalar phase. Hence
\[
 P_{ij}G^{Q^{ij}}(\widetilde{\mathbf s}^{ij})=G^Q(\widetilde{\mathbf s})
\]
for $Q=Q_0$. Relabeling each successive exchange in eq.~\eqref{eq:seedexchanges} gives the same equality for every $Q$, including the phases at the right-left contacts.

The interchange of the two positions also takes $\Theta_Q$ into $\Theta_{Q^{ij}}$. Since consecutive interchanges generate all permutations within each chirality, $\mathsf{Alt}$ in eq.~\eqref{eq:seedwave} acts only on $P_0$. Thus for the solution~\eqref{wind:Jackson} the wavefunction vanishes if $P_0$ is symmetric under the interchange of even one pair of particles of the same chirality. This happens for $P_0=1$ whenever $N_L\ge2$ or $N_R\ge2$. A simple choice which avoids this cancellation is
\[
 P_0(\widetilde{\mathbf s})=
 \prod_{\substack{1\le i<j\le N\\ c_i=c_j}}
 \left(e^{2\pi\ii\widetilde s_i/L}-e^{2\pi\ii\widetilde s_j/L}\right).
\]
This function changes sign on interchanging two particles of the same chirality and is $L$-periodic in each particle coordinate. At distinct positions modulo $L$ none of the factors vanishes. We therefore obtain a nonzero wavefunction wherever the spin amplitude is regular and nonzero in the interior of an ordering. We check a component with one reversed spin at the end of appendix~\ref{app:regular}.

Alternatively we can choose a product of smooth periodic packets with disjoint supports modulo $L$ within each chirality. On the product of their supports only one permutation contributes. This argument also applies when we solve the difference equations obtained by imposing periodic boundary conditions without assuming any symmetry of the spin amplitude.

\subsubsection*{The amplitude in the laboratory}

For the conformal transformation of section~\ref{sec:pull}, evaluate eq.~\eqref{wind:seedamplitude} at $\widetilde{\mathbf s}=\mathbf W(\mathbf s)$ and multiply by $J_W$. The spectral arguments are now given by eq.~\eqref{wind:labzeta}. With $\boldsymbol\lambda=\widetilde{\boldsymbol\lambda}-\boldsymbol\ell$ and $\mathbf w=p\boldsymbol\zeta$ we obtain
\begin{equation}
 \begin{aligned}
 f^{Q_0}(\mathbf s)
 &=J_W(\mathbf s)P_0\big(\mathbf W(\mathbf s)\big)\,\mathcal C(\mathbf w)\\
 &\quad\times
 \sum_{\boldsymbol\ell\in\mathbb Z^M}
 \mathcal W(\boldsymbol\zeta,\boldsymbol\lambda)
 |\boldsymbol\lambda\,;\boldsymbol\zeta\rangle .
 \end{aligned}
 \label{wind:pulled}
\end{equation}
Since $J_W$ is symmetric within each chirality, the alternating factor $P_0$ retains its exchange property. For the more general substitution~\eqref{eq:spinrelab} let us start with the amplitudes $G^Q$ for which $P_0=1$. Before antisymmetrizing we multiply $G^Q\big(\mathbf W(\mathbf s)\big)$ by $B_{\rm lab}(\mathbf s)$, periodic in each $s_i$ with period $L$. Thus $B_{\rm lab}$ replaces the entire product $J_W(P_0\circ\mathbf W)$. We can use the same product of differences with $\widetilde s_i$ replaced by $s_i$ to distinguish trajectories even when their spectral labels coincide, provided the spin solution is regular there. Applying eq.~\eqref{eq:gnproducts} gives the remaining amplitudes in eq.~\eqref{eq:spinwave}, where the step functions order the laboratory positions.

\subsubsection*{Periodic data in the light-cone coordinates}

For $p=0$ the translation $T_i$ leaves all spectral parameters fixed but still changes $s_i$ by $c_iL$. We can then use the wavefunction~\eqref{wind:wave} directly. To verify its periodicity for any $p$, observe that eq.~\eqref{wind:flat} allows us to transport particle $i$ first in the product $\mathcal Z_{\mathbf m+\mathbf e_i}$. Hence
\begin{equation}
 \mathcal Z_{\mathbf m}(T_i\mathbf s)^{-1}
 =Z_i(\mathbf s)\mathcal Z_{\mathbf m+\mathbf e_i}(\mathbf s)^{-1}.
\end{equation}
Substituting this identity in the inner sum of eq.~\eqref{wind:wave} at $T_i\mathbf s$ and shifting the summation index by $\mathbf e_i$ gives eq.~\eqref{wind:reference}. The packet vanishes near the ends of the intervals, so its extension is smooth. For real couplings the transport matrices are invertible. The disjoint supports chosen in section~\ref{sec:wind} thus give a nonzero state in each finite bare particle sector independently of the completeness of the off-shell Bethe vectors.

\subsection{The isotropic limit and analytic continuation}\label{app:regular}

\subsubsection*{The step of the rational equations}

To obtain a finite step in the rational qKZ equations as $\chi\to0$, we keep $\sba$ and its nonzero period fixed. We then have from eqs.~\eqref{wind:labels} and~\eqref{wind:ratstep}, with $f_*=\chi C_*$,
\begin{equation}
 p=\pT=\chi\pR,\qquad
 w_i=\chi w_i^{\rm rat},\qquad
 \zeta_i=\frac{w_i^{\rm rat}}{\pR},\qquad
 a=-\frac{\ii}{\pR}.
 \label{wind:scaling}
\end{equation}
Thus $T_i$ still decreases $\zeta_i$ by one. For the transformation~\eqref{eq:pullrat} we also keep $J_W$ and $P_0\circ\mathbf W$ fixed. At fixed $\boldsymbol\zeta$ eq.~\eqref{wind:bc} gives
\begin{equation}
 \widehat R_{ij}^{\rm rat}(z)=\frac{z\one+aP_{ij}}{z+a}
 =\frac{\ii\pR z\one+P_{ij}}{\ii\pR z+1},
 \label{wind:R}
\end{equation}
with $\pR=\alpha_{\rm rat}L/2$ for eq.~\eqref{eq:pullrat}, in agreement with ref.~\cite{PWZW}.

For the phase set $\widehat H_\chi(C)=H_\chi(\chi C)$. On the branch of eq.~\eqref{eq:exbranch}, eq.~\eqref{wind:C} gives
\begin{equation}
 \frac{\widehat H_\chi(C+\pR)}{\widehat H_\chi(C)}
 =\exp\!\left[-\frac{\ii}{2}\arg\sinh\!\left(\chi(C+\ii)\right)\right]
 \ \longrightarrow\ \exp\!\left[-\frac{\ii}{2}\arg(C+\ii)\right].
\end{equation}
This is the parallel-spin phase $e^{-\ii g(C)}$. If the data for $\widehat H_\chi$ on one interval of length $|\pR|$ have a limit, finite iteration gives the isotropic phases on every translate.

\subsubsection*{The limit of the Bethe vectors and their weights}

The monodromy in eq.~\eqref{wind:mon} is a finite product. At fixed $\boldsymbol\zeta,\boldsymbol\lambda$ away from poles it therefore gives the rational Bethe vector by replacing each matrix by eq.~\eqref{wind:R}. To obtain the weight of this vector, use $\Gamma_q(z)\to\Gamma(z)$ as $q\to1^-$~\cite{DLMFq}. Equation~\eqref{wind:qgamma} then gives $h^{1-z}G_h(z)\to\Gamma(z)$. Denoting the weights in eq.~\eqref{wind:trigkernel} by $\psi_h,\tau_h$, we find
\begin{equation}
 h^a\psi_h(z)\ \longrightarrow\ \frac{\Gamma(z)}{\Gamma(z+a)},\qquad
 h^{-2a}\tau_h(z)\ \longrightarrow\ z\,\frac{\Gamma(z+a)}{\Gamma(z+1-a)} .
 \label{wind:ratkernel}
\end{equation}
These are the rational weights of refs.~\cite{TimeGN,PWZW}. In eq.~\eqref{wind:Jackson} each of the $M$ auxiliary rapidities is paired with all $N$ particles and the auxiliary rapidities form $M(M-1)/2$ pairs among themselves. Hence the two factors of $h$ in eq.~\eqref{wind:ratkernel} amount to multiplying the entire spin amplitude by
\begin{equation}
 h^{aNM-2aM(M-1)/2}=h^{aM(N-M+1)} .
 \label{wind:normlim}
\end{equation}
This normalization is independent of $\boldsymbol\zeta$ and leaves the qKZ equations unchanged.

\subsubsection*{Taking the limit under the sum}

We still have to sum over arbitrarily large $\lambda_m$. The exponential falloff used in appendix~\ref{app:weights} is lost as $h\to0$. In the rational model $B(\lambda)$ falls off only as $1/|\lambda|$. We therefore first take the limit in a region of absolute convergence and then continue the resulting rational amplitude to the real step in eq.~\eqref{wind:scaling}.
For this purpose regard $a$ in eq.~\eqref{wind:bc} as an independent complex parameter with $\delta=\operatorname{Re}a>0$. The exchange algebra and the recurrences in eq.~\eqref{wind:weightrec} continue to hold. It suffices to treat $M\le N/2$, since simultaneous reversal of all spins preserves the matrices. Choose generic origins for the auxiliary rapidity lattices and keep the arguments away from poles. For $0<h\le h_0$ with $h_0$ sufficiently small, put
\begin{equation}
 H_h(n)=\frac{\sinh(h(1+|n|))}{h},\qquad n\in\mathbb Z.
\end{equation}
For fixed $z$ the weights on either end of a translated integer lattice obey
\begin{equation}
 |h^a\psi_h(z+n)|\le C_1 H_h(n)^{-\delta},\qquad
 |h^{-2a}\tau_h(z+n)|\le C_2 H_h(n)^{2\delta},
 \label{wind:uniformweights}
\end{equation}
where $C_1,C_2$ are independent of $h,n$.

To see this, consider the change in the first weight when we increase its argument by one. For a large positive integer $k$, eq.~\eqref{wind:bc} gives
\begin{equation}
 \log|b(z\pm k)|=\mp\delta h\coth(hk)+O(k^{-2}).
\end{equation}
For $w$ within a fixed distance of $\pm k$, the second derivative of $\log\sinh(hw)$ has modulus $h^2/|\sinh(hw)|^2=O(k^{-2})$. This makes the error uniform in $h$. Similarly, $\log H_h(k+1)-\log H_h(k)=h\coth(hk)+O(k^{-2})$. Iterating the first recurrence in eq.~\eqref{wind:weightrec} forwards on the positive tail and backwards on the negative tail proves the first bound. The second recurrence gives twice the leading logarithmic change with opposite sign. The errors are summable and the remaining finite terms are bounded by eq.~\eqref{wind:ratkernel}.

Each creation operator contributes at least one factor $c(z+n)$, bounded by a constant times $H_h(n)^{-1}$. The other matrix elements are uniformly bounded. Using $H_h(n-m)\le H_h(n)H_h(m)$ and $H_h(n)\ge1+|n|$, we can bound the norm of a summand after the normalization~\eqref{wind:normlim} by
\begin{equation}
 C_3\prod_{m=1}^M H_h(\ell_m)^{-1-\delta[N-2(M-1)]}
 \ \le\ C_3\prod_{m=1}^M(1+|\ell_m|)^{-1-\delta[N-2(M-1)]}.
 \label{wind:ratbound}
\end{equation}
To see the bound on $H_h(n-m)$ put $x=h|n|$ and $y=h|m|$. Then $\sinh(x+h)\sinh(y+h)=\sinh h\,\sinh(x+y+h)+\sinh x\,\sinh y$ and $\sinh h\ge h$. The same estimate holds for the weighted terms in eq.~\eqref{wind:unwanted}, since $r$ supplies the decay in the missing rapidity. The right hand side of eq.~\eqref{wind:ratbound} is summable. Dominated convergence now gives the rational Jackson sum with weights~\eqref{wind:ratkernel} and the rational qKZ equations for $\delta>0$.

\subsubsection*{Continuation to the physical step}

At the desired value $a_0=-\ii/\pR$ we have $\delta=0$. We continue both sides of the qKZ equations from $\delta>0$. This order of operations is important. The bound in eq.~\eqref{wind:ratbound} does not justify taking the isotropic limit term by term at $a=a_0$. The construction gives a regulated rational solution. We do not assume convergence of the trigonometric state if $a$ is held at its physical value throughout the limit.
For example, with one auxiliary rapidity the two tails of the rational summand at $\ell=\pm n$ have the form $v_\pm(a)n^{-1-Na}+O(n^{-2-N\delta})$ by reflection and Stirling's formula. The spin vectors $v_\pm(a)$ are independent of $n$. Subtract the leading term in each tail starting at $n=1$ and add back $(v_++v_-)\zeta_{\rm R}(1+Na)$, with $\zeta_{\rm R}$ the Riemann zeta function. The remainder converges near the imaginary $a$ axis and the zeta factor is regular there for $a\ne0$.

For several auxiliary rapidities we have to allow any subset of them to become large together. We continue $a$ near $a_0$ keeping the dimensionless spectral arguments fixed and choose generic lattice origins so that the finite factors and the sine ratios arising from reflection are regular. Denote the rational summand by $V(\boldsymbol\ell)$. Choose an integer $d>1$ and partition each integer axis into shells
\begin{equation}
 |\ell|<d\quad(k=0),\qquad d^k\le|\ell|<d^{k+1}\quad(k\ge1).
\end{equation}
Order the $M$ shell indices by decreasing size, breaking ties by the original index. We treat each permutation separately and use the ordered indices $k_1\ge\cdots\ge k_M$ in the proof. Let $g_j=k_j-k_{j+1}$, $k_{M+1}=0$. In a given permutation each $g_j$ has a fixed lower bound $0$ or $1$. Write $S(\mathbf g)$ for the finite sum of $V$ on this block and extend it by zero below the bounds.

Increasing $g_j$ by one increases $k_1,\ldots,k_j$ by one. For $g_j$ large the leading change of the block sum under this dilation is multiplication by
\begin{equation}
 Q_j=d^{-aD_j},\qquad
 D_j=Nj-2\left[j(M-j)+\tfrac12 j(j-1)\right]
     =j(N-2M+j+1)>0 .
 \label{wind:Dj}
\end{equation}
In fact, uniformly on a sufficiently small compact neighborhood of $a_0$, with $\delta=\operatorname{Re}a$,
\begin{equation}
 \|S(\mathbf g+\mathbf e_j)-Q_j S(\mathbf g)\|
 \le C\,d^{-g_j/2+C'|\delta|\sum_i k_i}.
 \label{wind:shelldiff}
\end{equation}
To verify the estimate, reflect Gamma functions with large negative arguments before applying Stirling's formula. On an integer translate the sine ratios from reflection are constant. For each sign the leading powers in a large integer $n$ are $|n|^{-a}$ for a site weight and $|n|^{2a}$ for a pair weight, with errors smaller by one power. The rational creation operator has an expansion starting at order $n^{-1}$, with an error of order $n^{-2}$. In particular the sum of norms on any block is bounded by $C d^{C'|\delta|\sum_i k_i}$, since each creation operator compensates the size of its shell.

For each of the first $j$ integers replace $|\ell_i|$ by $d|\ell_i|+r_i$, $0\le r_i<d$, keeping its sign. For $g_j$ large we obtain each point of the enlarged block exactly once. The multiplicity $d^j$ cancels the factor $d^{-j}$ from the creation operators. There are $Nj$ dilated site weights. Every pair with at least one dilated member contributes a factor $d^{2a}$ at leading order. For a pair across the gap the relative error from the undilated member is $O(d^{-g_j})$. For two dilated members with $|\ell_i-\ell_l|\ge d^{g_j/2}$ the error in the power approximation is $O(d^{-g_j/2})$. The exceptional pairs with smaller separation occupy at most a fraction $O(d^{-g_j/2})$ of the block, as is seen by fixing one of the integers and counting the allowed values of the other. The same counting bound holds after the dilation, using the uniform bound per summand obtained above. These estimates give eq.~\eqref{wind:shelldiff}, enlarging $C$ for bounded gaps.

Let $E_jS(\mathbf g)=S(\mathbf g-\mathbf e_j)$. In the absolutely convergent domain the sum over this permutation is
\begin{equation}
 \sum_{\mathbf g}S(\mathbf g)=
 \frac{\displaystyle\sum_{\mathbf g}
       \left[\prod_{j=1}^M(1-Q_jE_j)\right] S(\mathbf g)}
      {\displaystyle\prod_{j=1}^M(1-Q_j)} .
 \label{wind:reg}
\end{equation}
For each term in the numerator apply the difference belonging to the largest gap first. The other differences form a finite linear combination of the same estimate at neighboring blocks. Since $\sum_i k_i=\sum_j jg_j\le M(M+1)\max_j g_j/2$, the numerator converges normally in a strip about $\operatorname{Re}a=0$. Either $d=2$ or $d=3$ avoids all zeros of the denominator at $a_0$. A resonance for each base would imply that $\log 2/\log 3$ is rational, since the $D_j$ are positive integers. Equation~\eqref{wind:reg} thus defines the continuation at every real nonzero step for regular generic choices of the lattice origins. Its value is independent of the grouping by uniqueness of continuation. The shifted spin equations and the site interchange relation of appendix~\ref{app:cell} hold by the same continuation from $\delta>0$. For the other spin sectors one reverses all spins. This prescription makes no assertion of absolute convergence of the unregulated sum.

We can now use the rational $R$-matrix in eq.~\eqref{wind:R} and the weights in eq.~\eqref{wind:ratkernel} in the spin sum of eq.~\eqref{wind:pulled}, with the summation prescription just derived. The original choice of $\widetilde\lambda_m$ can be kept whenever it is regular for the continuation. The arguments in eq.~\eqref{wind:labzeta} are the same whether we substitute the two functions $U,V$ before taking this regulated limit or afterwards. The two operations therefore give the same rational amplitude with the same choice of periodic and scalar data.

\subsubsection*{A nonzero spin amplitude}

Let us check that the sum gives a nonzero solution in a nontrivial spin sector. For $N\ge2$, $M=1$ project onto the state with its last spin down. By eq.~\eqref{wind:onevector} this component of the spin amplitude is
\begin{equation}
 \sum_{\ell\in\mathbb Z}c(x_N+\ell)\prod_{j=1}^N\psi(x_j+\ell),
 \qquad x_j=\zeta_j-\widetilde\lambda_1 .
\end{equation}
Consider this meromorphic expression at $x_1=1-a$, with the remaining arguments generic. All terms with $\ell<0$ vanish due to a zero of $\psi(x_1+\ell)$. At $x_N=0$ the term with $\ell=0$ has a nonzero residue, since $c(0)=1$ and $\psi$ has a simple pole there. The positive tail is regular by absolute convergence in the trigonometric case and by the one-variable subtraction in the rational case. Hence this component is not identically zero. The argument concerns a meromorphic component and gives nonzero values for generic arguments away from its poles.

\section{Canonical structure and spacetime-dependent WZW currents}\label{app:classical}

\subsection{Comparison with the auxiliary-field equations}\label{app:auxWZW}

We first check the terms containing derivatives of $\lambda$ in the Hamiltonian equations of section~\ref{sec:lambda} by comparing them with the equations of the gauged WZW formulation. In this subsection we write $t,x$ for the $\lambda$-model coordinates $\tau,\xi$ and $R,L,q$ for the currents and strength in these coordinates. Thus $u=t+x$ and $v=t-x$. Let $Q$ denote the group field, written as $h$ in ref.~\cite{PWZW}. The auxiliary fields~\eqref{lam:A} obey the algebraic equations~\cite{HMS,AH,PWZW}
\begin{align}
 Q^{-1}\partial_u Q+Q^{-1}A_u Q&=\lambda^{-1}A_u,\notag\\
 -(\partial_v Q)Q^{-1}+QA_vQ^{-1}&=\lambda^{-1}A_v .
 \label{eq:lamAlg}
\end{align}
For Lie algebra elements $P,S$ write $\mathcal F(P,S)=\partial_u S-\partial_v P+[P,S]$. The group-field equation is $\mathcal F(Q^{-1}\partial_u Q+Q^{-1}A_u Q,A_v)=0$. Conjugating the two differential operators by $Q$ gives the equivalent equation $\mathcal F(A_u,-(\partial_v Q)Q^{-1}+QA_vQ^{-1})=0$. Substituting eq.~\eqref{eq:lamAlg} in the two expressions gives
\begin{equation}
 \mathcal F(\lambda^{-1}A_u,A_v)=0,\qquad
 \mathcal F(A_u,\lambda^{-1}A_v)=0 .
 \label{eq:lamPair}
\end{equation}
To recover these equations from the Hamiltonian formalism, use eqs.~\eqref{lam:map} and~\eqref{lam:A} to write
\begin{equation}
 \begin{aligned}
 \lambda^{-1}A_u-A_v&=-\gamma L,&
 \lambda^{-1}A_u+A_v&=-\gamma n_\lambda(L+qR),\\
 \lambda^{-1}A_v-A_u&=-\gamma R,&
 \lambda^{-1}A_v+A_u&=-\gamma n_\lambda(R+qL).
 \end{aligned}
\end{equation}
Moreover $\lambda^{-1}[A_u,A_v]=-\gamma^2n_\lambda q[R,L]/2$. Combining
these identities gives the two off-shell relations
\begin{equation}
 \mathcal F(\lambda^{-1}A_u,A_v)=\frac{\gamma}{2}\mathcal E_L,\qquad
 \mathcal F(A_u,\lambda^{-1}A_v)=-\frac{\gamma}{2}\mathcal E_R .
 \label{lam:off}
\end{equation}
Here $\mathcal E_R,\mathcal E_L$ denote the residuals of the two current equations~\eqref{lam:eom} at $n=n_\lambda$. The sums of the fields in these identities enter through spatial derivatives, and their differences through time derivatives. This proves both identities for a general smooth $\lambda(t,x)$ even before imposing the integrability condition. In particular the term from the central extension of each current algebra differentiates precisely the combination required by the auxiliary-field equations.

For comparison with the spectral parametrization of ref.~\cite{HLT}, we can differentiate eq.~\eqref{eq:lamPsi} using $\Psi_u=\Theta_u$ and $\Psi_v=-\Theta_v$. This gives
\begin{align}
 z_u&=\frac{z(1+z)[1+\lambda^2-\lambda(1+z)]}{\lambda(1-\lambda^2)}\lambda_u,
 \notag\\
 z_v&=-\frac{(1+z)[1+\lambda^2-\lambda(1+z^{-1})]}{\lambda(1-\lambda^2)}\lambda_v .
 \label{eq:lamzu}
\end{align}
These equations are interchanged by $u\leftrightarrow v$ and $z\leftrightarrow z^{-1}$. Equality of their mixed derivatives gives the same condition as eq.~\eqref{eq:lamTransport} on a regular branch.

\subsection{Hamiltonian evolution on spacelike curves}\label{app:slices}

Let $t,x$ again denote the time and space coordinates of $H[1,q]$. To compute the brackets on a curve of constant $\lambda$-model time we can start with a horizontal line $t=t_0$ and follow the currents as we deform this line. We use $s$ in this calculation to parametrize the deformation. The points of the curve have coordinates $t=T(s,\xi)$, $x=X(s,\xi)$, with $T(0,\xi)=t_0$ and $X(0,\xi)=\xi$. We keep $q$, $T$ and $X$ fixed when varying the initial WZW fields. We assume that the curves are spacelike Cauchy curves for the propagation metric on the region considered and that the evolution is smooth and reversible. For integrations by parts we take periodic data or assume that the surface terms vanish.

With $M_0$ evaluated at $\widetilde q=q(T,X)$ let $F_i=X_i\one+T_iM_0$ for $i=s,\xi$. Equation~\eqref{eq:sliceCurrent} gives $j=F_\xi\mathsf J(T,X)$ and $V=F_s\mathsf J(T,X)$. The inverse needed to eliminate $\mathsf J$ is
\begin{equation}
 F_\xi^{-1}=\frac{X_\xi\one-T_\xi M_0}{X_\xi^2-\widetilde\rho^2 T_\xi^2},\qquad B=F_sF_\xi^{-1}.
 \label{eq:appSliceB}
\end{equation}
For an infinitesimal deformation the coefficient $a_\Sigma$ of eq.~\eqref{eq:surfaceB} gives the component of the displacement along the curve. Indeed, the scalar product in $g_{\rm cc}$ of the displacement $(T_s,X_s)$ with the tangent $(T_\xi,X_\xi)$ is $a_\Sigma D_\Sigma$, and the squared norm of the tangent is $D_\Sigma$. One can therefore write the generator~\eqref{eq:currentGenerator} as
\begin{equation}
 \mathcal H_s=\int\dd\xi\,\big[a_\Sigma\,\mathfrak p+b_\Sigma\,\mathfrak h\big],\quad
 \mathfrak p=\frac{\gamma}{2}(j_L^2-j_R^2),\quad
 \mathfrak h=\frac{\gamma}{2}(j_R^2+j_L^2+2\widetilde q\,j_R\cdot j_L).
 \label{eq:appSliceGenerator}
\end{equation}
For instance, moving the parametrization along a fixed curve gives $(T_s,X_s)=a_\Sigma(T_\xi,X_\xi)$, so $b_\Sigma=0$ and $V=a_\Sigma j$. Equation~\eqref{eq:surfaceEq} then gives $\partial_s j_i=\partial_\xi(a_\Sigma j_i)$. The term $(\partial_\xi a_\Sigma)j_i$ is required since the currents are components of one-forms on the curve. It arises from differentiating the smearing function of the momentum density in the central term of the affine algebra.

We can choose the conformal coordinates in eq.~\eqref{eq:conformalChart} so that the initial curve is the same for the two Hamiltonians. To this end solve
\begin{equation}
 u_t=\rho u_x,\qquad v_t=-\rho v_x,\qquad
 u(t_0,x)=x,\qquad v(t_0,x)=-x .
 \label{eq:appNullChart}
\end{equation}
These are linear equations since $\rho$ is prescribed. The equations for the gradients are $(\partial_t-\rho\partial_x)u_x=\rho_x u_x$ and $(\partial_t+\rho\partial_x)v_x=-\rho_x v_x$. Thus $u_x>0$ and $v_x<0$ along the respective null curves as long as the chart is regular. Setting $\tau=(u+v)/2$, $\xi=(u-v)/2$ gives the positive Jacobian $-\rho u_xv_x$. Inverting the derivatives gives eq.~\eqref{eq:conformalChart} with $s=\tau$ and the required initial data. For periodic $q$ the shifts of $u,v$ under $x\mapsto x+L$ are $L,-L$, respectively, by uniqueness in eq.~\eqref{eq:appNullChart}. Hence $\tau$ is single valued and $\xi$ increases by $L$. For other choices of conformal coordinates the same spatial translation can act differently on $\tau$ and $\xi$.

\subsection{Poisson brackets on a deformed curve}\label{app:brackets}

To calculate the bracket of the currents on the curve, let us vary the initial currents keeping the curve and the interaction fixed. Write $\delta j(s)=U(s)\delta j(0)$. Since $\delta S=0$ in eq.~\eqref{eq:surfaceS}, varying eq.~\eqref{eq:surfaceEq} gives
\begin{equation}
 \partial_s U=\mathcal L_{\rm lin} U,\qquad
 \mathcal L_{\rm lin}=\mathcal P_j S+\operatorname{ad}_h,\qquad U(0)=\one ,
 \label{eq:appP}
\end{equation}
where $h=Sj$, or $h_i=\gamma\varepsilon_i V_i$. For a functional $A$ of $j(s)$ the chain rule gives $\delta A/\delta j(0)=U^\dagger\delta A/\delta j(s)$, with the adjoint taken in the invariant product integrated over $\xi$. Applying this relation to both functionals in their bracket on the initial line gives
\begin{equation}
 \Pi_s=U\mathcal P_{j(0)}U^\dagger,\qquad
 \partial_s\Pi_s=\mathcal L_{\rm lin}\Pi_s+\Pi_s\mathcal L_{\rm lin}^\dagger .
 \label{eq:appPi}
\end{equation}
By eq.~\eqref{eq:surfaceCancel}, $\mathcal P_{j(s)}$ satisfies the same evolution equation as $\Pi_s$. Since the evolution is reversible we can use eqs.~\eqref{eq:appP} and~\eqref{eq:appPi} to obtain
\begin{equation}
 \partial_s\big[U^{-1}(\Pi_s-\mathcal P_{j(s)})(U^{-1})^\dagger\big]=0 .
 \label{eq:appPcancel}
\end{equation}
The expression in brackets vanishes on the initial line by eq.~\eqref{lam:PB}. Thus $\Pi_s=\mathcal P_{j(s)}$ on every curve in the family, which proves eq.~\eqref{eq:inducedPB}.

\subsection{The WZW group field and its initial value}\label{app:group}

The brackets in eq.~\eqref{eq:inducedPB} suffice for observables constructed from the currents. To establish the canonical transformation on the WZW phase space we have to include the group field. For example, the currents $R=L=0$ allow an arbitrary constant $Q$. In the conventions of appendix~\ref{app:auxWZW} we can take $Q$ and $R$ as independent data. The additional brackets and the expression for $L$ are
\begin{align}
 \{Q(x),Q(y)\}&=0,\qquad \{Q(x),J_R^a(y)\}=t_aQ(x)\delta(x-y),\notag\\
 L&=-Q^{-1}RQ-\gamma^{-1}Q^{-1}Q_x .
 \label{eq:appQ}
\end{align}
The first bracket is understood entry by entry. To check the last relation in $\lambda$-model coordinates, subtract the two derivatives of $Q$ obtained from eq.~\eqref{eq:lamAlg}. Using eq.~\eqref{lam:A} gives
\[
 (\partial_u-\partial_v)Q
 =Q(\lambda^{-1}A_u-A_v)-(A_u-\lambda^{-1}A_v)Q
 =-\gamma(Q L+R Q) .
\]
The same relation holds for the canonical WZW variables independently of the Hamiltonian chosen to evolve them~\cite{HMS,PWZW}.

For a test function $f$ in the Lie algebra, the generator $\int\dd x\,f\cdot R$ gives $\delta_f Q=fQ$ and $\delta_f R=[f,R]-\gamma^{-1}f_x$. The two terms with $f_x$ in $\delta_f L$ cancel, giving $\delta_f L=0$. The generator $\int\dd x\,f\cdot L$ consequently has zero bracket with $R$, and eq.~\eqref{eq:appQ} gives $\delta_f Q=-Qf$. Substitution in the same equation gives $\delta_f L=[f,L]+\gamma^{-1}f_x$. This recovers the signs in eq.~\eqref{lam:PB}.

The Hamiltonian $H[1,q]$ gives $Q_t=\gamma[(R+qL)Q-Q(L+qR)]$. Together with $Q_x$ this determines the full differential
\begin{equation}
 \dd Q=-\gamma(\mathcal C_R Q+Q\mathcal C_L).
 \label{eq:appdQ}
\end{equation}
Consequently $\widetilde Q=Q(T,X)$ satisfies
\begin{equation}
 \partial_\xi\widetilde Q=-\gamma(j_R\widetilde Q+\widetilde Qj_L),\qquad
 \partial_s\widetilde Q=-\gamma(V_R\widetilde Q+\widetilde Q V_L).
 \label{eq:appQslice}
\end{equation}
On the original WZW phase space the generator~\eqref{eq:currentGenerator} acts on the group field as $h_R\widetilde Q-\widetilde Qh_L$, which is exactly the second equation in~\eqref{eq:appQslice}. Hence the restrictions of the group field and currents to the curve and the Hamiltonian evolution from the initial data solve the same initial-value problem. This proves the canonical transformation including the initial value of the group field. In particular the brackets on the curve are
\begin{align}
 \{\widetilde Q(\xi),j_R^a(\xi')\}
    &=t_a\widetilde Q(\xi)\delta(\xi-\xi'),\notag\\
 \{\widetilde Q(\xi),j_L^a(\xi')\}
    &=-\widetilde Q(\xi)t_a\delta(\xi-\xi'),\qquad
 \{\widetilde Q(\xi),\widetilde Q(\xi')\}=0.
\end{align}
For a system with periodic boundary conditions we start with a periodic group field. Indeed, let $U_R,U_L$ have initial value $\one$ at $\xi=0$ and satisfy $\partial_\xi U_R=-\gamma j_RU_R$, $\partial_\xi U_L=\gamma j_LU_L$. The first equation in~\eqref{eq:appQslice} gives $\widetilde Q(\xi)=U_R(\xi)\widetilde Q(0)U_L^{-1}(\xi)$. Periodicity therefore requires $U_R(L)\widetilde Q(0)=\widetilde Q(0)U_L(L)$ in the chart~\eqref{eq:appNullChart}. The evolution preserves periodic data. Choosing the two current holonomies independently could violate this condition.

\bibliographystyle{JHEP}
\interlinepenalty=10000
\bibliography{references}
\end{document}